%% file: Theofilis_hydrodynamic_instability_thermodynamics.tex
\documentclass[11pt,a4paper]{article}
\usepackage[T1]{fontenc}
\usepackage{mathptmx}
\usepackage{amsmath,amssymb,amsthm}
\usepackage[a4paper,margin=1.5cm]{geometry}
\usepackage{graphicx}
\usepackage{booktabs,array,longtable}
\usepackage{needspace}
\usepackage{cite}
\usepackage{xcolor}
\usepackage[hidelinks]{hyperref}
\graphicspath{{figures/}}
\numberwithin{equation}{section}
\renewcommand{\bar}[1]{\overline{#1}}
\renewcommand{\hat}[1]{\widehat{#1}}
\renewcommand{\tilde}[1]{\widetilde{#1}}
\newtheorem{proposition}{Proposition}[section]
\newcommand{\Kn}{\mathrm{Kn}}
\newcommand{\Rey}{\mathrm{Re}}
\newcommand{\Ra}{\mathrm{Ra}}
\newcommand{\new}[1]{#1}

\title{A unified non-equilibrium thermodynamic relative-entropy theory of instability mechanisms in continuum and rarefied flows}
\author{Vassilis Theofilis\\[0.5ex]
\small The Stephen B Klein Faculty of Aerospace Engineering, Technion -- Israel Institute of Technology,\\
\small Technion City, Haifa 3200003, Israel\\
\small \texttt{vassilis@technion.ac.il}}
\date{}
\begin{document}
\maketitle
\begin{abstract}
Transition prediction from linear modal or non-modal growth of disturbances relies on $N$-factors and optimal energy growth, respectively. In compressible continuum flow, Chu's energy norm~\cite{chu1965} is justified by the cancellation of pressure work in its balance rather than derived, and has no established kinetic counterpart. Once thermochemical non-equilibrium and rarefaction enter, neither the norm nor the energy sources are obvious. Here both follow from one object, the relative entropy of Dafermos~\cite{dafermos1979} and DiPerna~\cite{diperna1979}, used with one energy balance across the continuum and rarefied regimes. Multiplied by the base temperature, it is the exergy of the disturbance. Its quadratic part extends Chu's energy to reacting, two-temperature and rarefied gases. In this norm the gas feeds disturbances only through base-state gradients, transport-coefficient disturbances and thermochemical non-equilibrium, and an imposed heat release acts likewise. Collisions, chemistry and relaxation are dissipative about local equilibrium and can supply energy otherwise. The classical instability threshold of a vibrationally excited gas is recovered and proved exact at every wavenumber. Temporal, spatial and Floquet growth rates decompose into exergy budgets. In global analyses the budget also separates physical growth from domain truncation and inexact base states. The Tollmien--Schlichting wave turns out to have essentially the same budget in the continuum and kinetic descriptions, fed by shear and damped by viscosity or collisions, respectively. In Mack's second mode, by contrast, 71--88\% of the energy supply comes from the disturbance heat flux down the base temperature gradient. \new{Bertolotti's vibrationally frozen boundary layer, recomputed, matches his equilibrium amplification and 81--88\% of the wind-tunnel $\ln(A/A_0)$, the budget tracing this to thermal production in the colder base flow, not relaxation.} Floquet and thermoacoustic examples complete the illustration of the theory.
\end{abstract}

\section{Introduction}\label{sec:intro}
Linear stability theory~\cite{drazin1981,criminale2019} rests on three choices that are usually made on pragmatic grounds.
\input{text/introduction}
\input{text/theory}

\input{text/classical}

\input{text/lst}
\input{text/numerics}
\input{text/applications}

\input{text/assessment}

\enlargethispage{20pt}

\section*{Declarations}
\paragraph{Data accessibility.} All data supporting the results are contained in the tables of the paper and of the electronic supplementary material. The programs are available from the author on reasonable request.
\paragraph{Author contributions.} V.T. is the sole author of this work.
\paragraph{Competing interests.} I declare I have no competing interests.
\paragraph{Funding.} This work was supported by the Office of Naval Research Grant No. N00014-23-1-2839, with Dr Eric Marineau and Dr Jonathan Sosa as Program Officers.

\clearpage
\appendix
\setcounter{section}{0}\setcounter{table}{0}\setcounter{figure}{0}
\renewcommand{\thesection}{S\arabic{section}}
\renewcommand{\thetable}{S\arabic{table}}
\renewcommand{\thefigure}{S\arabic{figure}}
\begin{center}\Large\textbf{Supplementary material}\\[0.5ex]\large Detailed derivations and a continuum--kinetic dictionary\end{center}
\noindent The main paper states its results compactly. This supplement gives the derivations in full, step by step, for two readerships. Readers trained in continuum stability theory will find the kinetic results derived from the Boltzmann equation with every velocity moment written out. Readers trained in rarefied gas dynamics will find the continuum stability concepts and the symmetrization of the Navier--Stokes--Fourier equations derived from first principles. A dictionary maps the objects of one description onto those of the other, and every derivation is marked with the check that was applied to it.

\input{text/supp_nomenclature}

\section{Purpose and how to read this supplement}
The main paper derives the disturbance norm and the disturbance balance of linear stability theory from the Bregman divergence of the mathematical entropy, in the continuum and in the kinetic description. The two descriptions are usually taught to different communities. Continuum stability theory works with the linearized Navier--Stokes--Fourier equations, normal modes and energy norms, and rarely touches the distribution function. Rarefied gas dynamics works with the Boltzmann equation, collision operators and moments, and rarely touches non-normality or energy stability. The results of the main paper sit exactly where the two meet, and the derivations are written here so that either community can follow them from its own starting point.

The nomenclature that precedes this section collects all quantities appearing in the main paper, with the section in which each is introduced. Section~\ref{S-sec:dict} gives the dictionary. Sections~\ref{S-sec:thermo}--\ref{S-sec:sources} derive the continuum results, among them the hypotheses of the master balance (Section~\ref{S-sec:hyp}), Section~\ref{S-sec:kin} the kinetic results, Section~\ref{S-sec:modes} the normal-mode identities, Section~\ref{S-sec:relaxgas} the closed-form instability threshold of a vibrationally excited gas and its Routh--Hurwitz proof, and Sections~\ref{S-sec:rijke} and~\ref{S-sec:rb} the Rijke tube and the Rayleigh--B\'enard bound in the exergy weight. Section~\ref{S-sec:appremarks} collects remarks on the applications of the main paper, Section~\ref{S-sec:verify} the independent verification of its results, and Section~\ref{S-sec:status} lists, for each derivation, whether and how it was checked. Equation references of the form (P.$n$) are to the main paper. The notation follows the main paper: an overbar denotes the base state, a tilde its disturbance and a hat the amplitude function of a normal mode.

\section{Dictionary}\label{S-sec:dict}
Table~\ref{S-tab:dict} lists the correspondence between the objects of the two descriptions. Its first block concerns the state and the entropy, the second the disturbance norm, the third the dynamics, and the fourth the regimes. Each row is derived in the sections indicated.

\begin{table}[h]
\centering
\caption{Continuum and kinetic objects.}
\label{S-tab:dict}
\small
\begin{tabular}{@{}p{3.6cm}p{6.2cm}p{6.2cm}@{}}
\toprule
& \textbf{Continuum (Navier--Stokes--Fourier)} & \textbf{Kinetic (Boltzmann)} \\ \midrule
State & Conserved variables $\mathbf{w}=(\rho_s,\rho\mathbf{u},\rho E,\rho e_v)$ & Distribution function $f(\mathbf{x},\mathbf{v},t)$ \\
Entropy (per volume) & $\rho s$, with mathematical entropy $\eta=-\rho s$ & $-k_B\int(f\ln f-f)\,d^3\mathbf{v}$ \\
Entropy variables & $\mathbf{z}=\partial\eta/\partial\mathbf{w}=T^{-1}(\mu_s-\frac12|\mathbf{u}|^2,\mathbf{u},-1,1-T/T_v)$ & $k_B\ln f$; for a Maxwellian a linear combination of the collision invariants \\
Equilibrium & Local thermodynamic equilibrium & Local Maxwellian $M$ \\ \midrule
Disturbance functional & Bregman divergence $\mathcal{B}=\eta-\bar\eta-\bar{\mathbf{z}}\cdot\tilde{\mathbf{w}}$ & Relative entropy $k_B\int(f\ln\frac{f}{\bar f}-f+\bar f)\,d^3\mathbf{v}$ \\
Quadratic part & $\frac12\tilde{\mathbf{w}}\cdot\eta''(\bar{\mathbf{w}})\tilde{\mathbf{w}}$; $\bar T\times$ it is the generalized Chu energy & $\frac{k_B}{2}\int \tilde f^2/\bar f\,d^3\mathbf{v}$; on Maxwellian disturbances $\bar T\times$ it is Chu's energy \\
Weight & $\eta''(\bar{\mathbf{w}})=\bar{\mathbf{A}}^{-1}$ & $1/\bar f$ \\ \midrule
Inviscid dynamics & $\partial_t\mathbf{w}+\partial_j\mathbf{F}_j=0$, symmetric $\mathbf{B}_j=\partial\mathbf{F}_j/\partial\mathbf{z}$ & Free streaming $\partial_tf+\mathbf{v}\cdot\nabla f=0$, skew-adjoint in any $\mathbf{x}$-independent weight \\
Production & $-\frac12\tilde{\mathbf{z}}\cdot(\partial_t\bar{\mathbf{A}}+\partial_j\mathbf{B}_j)\tilde{\mathbf{z}}$ & $\frac{k_B}2(\tilde f^2/\bar f)(\partial_t+\mathbf{v}\cdot\nabla)(-\ln\bar f)$ \\
Dissipation & $\partial_j\tilde{\mathbf{z}}\cdot\mathbf{K}_{jk}\partial_k\tilde{\mathbf{z}}$ (viscosity, conduction, diffusion) & $-k_B\int(\tilde f/\bar f)\,\delta\mathcal{C}$; vanishes on collision invariants \\
Sources & Chemistry, relaxation; dissipative at local equilibrium & Collisions; dissipative about a Maxwellian \\
Wall term & Boundary flux of $\frac12\tilde{\mathbf{z}}\cdot\mathbf{B}_n\tilde{\mathbf{z}}-\tilde{\mathbf{z}}\cdot\mathbf{G}_{n,1}$ & $\mathcal{D}_w\ge0$ for diffuse reflection (Darrozes--Guiraud) \\ \midrule
Small parameter & -- & $\Kn$; Chapman--Enskog recovers the continuum at $O(\Kn)$ \\
Viscous dissipation & Instantaneous, $\Phi(\tilde{\mathbf{u}})/\bar T$ & Delayed by one collision time; equals $\Phi/\bar T$ on the slaved Chapman--Enskog part \\ \bottomrule
\end{tabular}
\end{table}

\section{Thermodynamic preliminaries}\label{S-sec:thermo}

\subsection{Gibbs relation per unit volume}
For a mixture with partial densities $\rho_s$, specific internal energy $e$, specific entropy $s$ and chemical potentials per unit mass $\mu_s$, the Gibbs relation per unit mass~\cite{degroot1962,callen1985}, $T\,ds=de+p\,d(1/\rho)-\sum_s\mu_s\,dY_s$, becomes per unit volume
\begin{equation}
T\,d(\rho s)=d(\rho e)-\sum_s\mu_s\,d\rho_s ,
\label{S-a:gibbsvol}
\end{equation}
where the Gibbs--Duhem relation $\rho e-T\rho s+p-\sum_s\mu_s\rho_s=0$ has been used to remove the pressure. The total energy per volume is $\rho E=\rho e+\frac12|\rho\mathbf{u}|^2/\rho$ with $\rho=\sum_s\rho_s$. Since $d(\frac12|\rho\mathbf{u}|^2/\rho)=\mathbf{u}\cdot d(\rho\mathbf{u})-\frac12|\mathbf{u}|^2d\rho$, the relation in the conserved variables reads
\begin{equation}
T\,d(\rho s)=d(\rho E)-\mathbf{u}\cdot d(\rho\mathbf{u})+\sum_s\big(\tfrac12|\mathbf{u}|^2-\mu_s\big)\,d\rho_s .
\label{S-a:gibbscons}
\end{equation}
With a vibrational mode not in equilibrium with translation, the internal energy splits as $\rho e=\rho e_{tr}+\rho e_v$ and the entropy as $\rho s=\rho s_{tr}+\rho s_v$, with $T\,d(\rho s_{tr})=d(\rho e_{tr})-\dots$ and $T_v\,d(\rho s_v)=d(\rho e_v)$ at fixed composition. Since $\rho e_{tr}=\rho E-\rho e_v-\frac12\rho|\mathbf{u}|^2$, the term $d(\rho e_v)$ appears with the coefficient $1/T_v-1/T$, and~\eqref{S-a:gibbscons} gains $(1/T_v-1/T)\,d(\rho e_v)$ on its right-hand side, multiplied by $T$.

\subsection{Entropy variables}
The mathematical entropy is $\eta(\mathbf{w})=-\rho s$. Reading off the coefficients of~\eqref{S-a:gibbscons}, divided by $-T$, gives
\begin{equation}
\mathbf{z}=\frac{\partial\eta}{\partial\mathbf{w}}=\frac1T\Big(\mu_1-\tfrac12|\mathbf{u}|^2,\dots,\mu_N-\tfrac12|\mathbf{u}|^2,\ \mathbf{u},\ -1,\ 1-\frac{T}{T_v}\Big),
\label{S-a:z}
\end{equation}
which is (\ref{eq:entvar}). The last component is $1/T-1/T_v$. It vanishes in thermal equilibrium, and a base state with $\bar T_v\ne \bar T$ therefore has a non-zero entropy variable for the vibrational energy. That is the origin of the non-equilibrium source terms of Section~\ref{S-sec:sources}.

\subsection{Convexity and thermodynamic stability}
The Hessian $\eta''=\partial^2\eta/\partial\mathbf{w}^2$ is positive definite if and only if the heat capacities and the isothermal compressibility are positive. This is the classical condition of thermodynamic stability of a homogeneous phase~\cite{callen1985,landau1980}. It holds for every ideal-gas mixture and fails only near critical points, which are outside the scope of the paper. Positive definiteness of $\eta''$ is what makes the functionals below norms.

\section{The Bregman functional and the generalized Chu energy}\label{S-sec:bregman}

\subsection{Definition and non-negativity}
For a strictly convex $\eta$ and a reference state $\bar{\mathbf{w}}$, the Bregman divergence~\cite{bregman1967}
\begin{equation}
\mathcal{B}(\mathbf{w};\bar{\mathbf{w}})=\eta(\mathbf{w})-\eta(\bar{\mathbf{w}})-\bar{\mathbf{z}}\cdot(\mathbf{w}-\bar{\mathbf{w}})
\label{S-a:bregman}
\end{equation}
is the difference between $\eta$ and its tangent plane at $\bar{\mathbf{w}}$. Bregman introduced it in convex optimization. Dafermos~\cite{dafermos1979} and DiPerna~\cite{diperna1979} introduced the same construction for hyperbolic conservation laws with a convex entropy, where it is called the relative entropy and is the basis of the relative-entropy method for stability and uniqueness~\cite{dafermos2016}. The paper uses it, in that tradition, as a disturbance functional for linear and finite-amplitude stability. Strict convexity places the graph of $\eta$ above every tangent plane, so $\mathcal{B}\ge0$ with equality only at $\mathbf{w}=\bar{\mathbf{w}}$. No linearization is involved: $\mathcal{B}$ is an exact, finite-amplitude functional. Subtracting $\bar{\mathbf{z}}\cdot\tilde{\mathbf{w}}$ removes the term linear in the disturbance, which does not vanish about a non-equilibrium base state because such a state is not an extremum of the entropy.

\subsection{The available energy}
Multiply~\eqref{S-a:bregman} by $\bar T$ and insert $\bar{\mathbf{z}}$ from~\eqref{S-a:z} at a single temperature,
\begin{equation*}
\bar T\mathcal{B}=-\bar T\rho s+\bar T\bar\rho \bar s-\sum_s\big(\bar\mu_s-\tfrac12|\bar{\mathbf{u}}|^2\big)(\rho_s-\bar\rho_s)-\bar{\mathbf{u}}\cdot(\rho\mathbf{u}-\bar\rho\bar{\mathbf{u}})+(\rho E-\bar\rho\bar E).
\end{equation*}
The kinetic terms combine as $\rho E-\bar{\mathbf{u}}\cdot\rho\mathbf{u}+\frac12|\bar{\mathbf{u}}|^2\rho=\rho e+\frac12\rho|\mathbf{u}-\bar{\mathbf{u}}|^2$. The constant terms are $\bar T\bar\rho \bar s+\sum_s\bar\mu_s\bar\rho_s-\bar\rho \bar e=\bar p$ by Gibbs--Duhem. Hence
\begin{equation}
\bar T\mathcal{B}=\rho e+\tfrac12\rho|\mathbf{u}-\bar{\mathbf{u}}|^2-\bar T\rho s-\sum_s\bar\mu_s\rho_s+\bar p ,
\label{S-a:avail}
\end{equation}
which is (\ref{eq:avail}), Gibbs' availability~\cite{gibbs1873} of the disturbed fluid with the local base state as the dead state. The kinetic energy relative to the base flow is part of it because momentum is a conserved variable.

\subsection{Quadratic part: the generalized Chu energy}
Work at fixed velocity first and use the Helmholtz free energy per volume, $\mathcal{F}(T,\rho_s)=\rho e-T\rho s$, with $\partial\mathcal{F}/\partial T=-\rho s$, $\partial\mathcal{F}/\partial\rho_s=\mu_s$, $\partial^2\mathcal{F}/\partial T^2=-\rho c_v/T$, and the Maxwell relation $\partial\mu_s/\partial T=-\partial(\rho s)/\partial\rho_s$~\cite{callen1985}. Write the thermodynamic part of~\eqref{S-a:avail} as $\mathcal{F}(T,\rho_s)+(T-\bar T)\rho s-\sum_s\bar\mu_s\rho_s+\bar p$ and expand about $(\bar T,\bar\rho_s)$ with $\tilde T=T-\bar T$, $\tilde\rho_s=\rho_s-\bar\rho_s$.
\begin{itemize}
\item Zeroth order: $\bar{\mathcal{F}}-\sum\bar\mu_s\bar\rho_s+\bar p=0$ by Gibbs--Duhem.
\item First order: $-\bar\rho \bar s\tilde T+\sum\bar\mu_s\tilde\rho_s+\tilde T\bar\rho \bar s-\sum\bar\mu_s\tilde\rho_s=0$.
\item Second order, $\tilde T^2$: $\frac12\mathcal{F}_{TT}\tilde T^2+\tilde T\,\partial_T(\rho s)\,\tilde T=-\frac12\frac{\bar\rho c_v}{\bar T}\tilde T^2+\frac{\bar\rho c_v}{\bar T}\tilde T^2=\frac12\frac{\bar\rho c_v}{\bar T}\tilde T^2$.
\item Second order, $\tilde T\tilde\rho_s$: $\frac{\partial\mu_s}{\partial T}\tilde T\tilde\rho_s+\frac{\partial(\rho s)}{\partial\rho_s}\tilde T\tilde\rho_s=0$ by the Maxwell relation. All cross terms cancel.
\item Second order, $\tilde\rho_s\tilde\rho_r$: $\frac12\frac{\partial\mu_s}{\partial\rho_r}\tilde\rho_s\tilde\rho_r$.
\end{itemize}
The velocity part of~\eqref{S-a:avail} is exactly $\frac12\rho|\tilde{\mathbf{u}}|^2=\frac12\bar\rho|\tilde{\mathbf{u}}|^2+O(3)$, and it does not couple to $\tilde T$ or $\tilde\rho_s$ at second order. For an ideal-gas mixture, $\mu_s=R_sT\ln\rho_s+g_s(T)$, so $\partial\mu_s/\partial\rho_r=\delta_{sr}R_sT/\rho_s$. Collecting,
\begin{equation}
\bar T\mathcal{B}_2=\frac12\Big[\bar\rho|\tilde{\mathbf{u}}|^2+\sum_s\frac{R_s\bar T}{\bar\rho_s}\tilde\rho_s^2+\frac{\bar\rho c_v}{\bar T}\tilde T^2\Big].
\label{S-a:genchu1}
\end{equation}
For a single species this is Chu's energy, $\frac12[\bar\rho|\tilde{\mathbf{u}}|^2+(R\bar T/\bar\rho)\tilde\rho^2+(\bar\rho c_v/\bar T)\tilde T^2]$. The density weight is $R\bar T/\bar\rho=\bar c^2/(\gamma\bar\rho)$. The factor $\gamma$ appears because the expansion uses $(\tilde\rho,\tilde T)$ as independent variables, and $R\bar T$ is the isothermal, not the isentropic, sound speed squared.

The vibrational mode adds its own temperature. Repeating the expansion with the vibrational free energy at $T_v$ and weighting by $\bar T$ gives the additional term $\frac12\bar\rho c_{vv}(\bar T/\bar T_v^2)\tilde T_v^2$. The weight $\bar T/\bar T_v^2$ arises because the vibrational entropy is $\int c_{vv}\,dT_v/T_v$, whose second derivative is evaluated at $\bar T_v$ while the multiplier is $\bar T$. Together these give (\ref{eq:genchu}). The symbolic check of (\ref{eq:genchu}) is row~1 of Table~\ref{S-tab:verify}, for one species, a binary mixture, and a binary mixture with a frozen vibrational mode.

\section{Symmetrization and the master balance}\label{S-sec:master}

\subsection{Why the flux Jacobians are symmetric in entropy variables}
For readers from rarefied gas dynamics this is the continuum counterpart of the skew-adjointness of free streaming. The Euler equations have an entropy pair~\cite{friedrichslax1971} $(\eta,\mathbf{q}_\eta)$ with $\partial\mathbf{q}_{\eta,j}/\partial\mathbf{w}=\mathbf{z}\cdot\partial\mathbf{F}_j/\partial\mathbf{w}$, so that smooth solutions satisfy $\partial_t\eta+\partial_jq_{\eta,j}=0$. Define the potentials $\phi(\mathbf{z})=\mathbf{z}\cdot\mathbf{w}-\eta$ and $\psi_j(\mathbf{z})=\mathbf{z}\cdot\mathbf{F}_j-q_{\eta,j}$, the Legendre transforms of $\eta$ and $q_{\eta,j}$. Differentiating, $\partial\phi/\partial\mathbf{z}=\mathbf{w}$ and $\partial\psi_j/\partial\mathbf{z}=\mathbf{F}_j$. Hence
\begin{equation}
\bar{\mathbf{A}}=\frac{\partial\mathbf{w}}{\partial\mathbf{z}}=\frac{\partial^2\phi}{\partial\mathbf{z}^2},\qquad
\mathbf{B}_j=\frac{\partial\mathbf{F}_j}{\partial\mathbf{z}}=\frac{\partial^2\psi_j}{\partial\mathbf{z}^2},
\end{equation}
both Hessians and therefore symmetric~\cite{godunov1961,friedrichslax1971,mock1980,harten1983}. $\bar{\mathbf{A}}=(\eta'')^{-1}$ is moreover positive definite. Row~3 of Table~\ref{S-tab:verify} checks the symmetry of $\mathbf{B}_y$ symbolically.

\subsection{Diffusive fluxes}
For the Navier--Stokes--Fourier equations the viscous stress and the heat flux are linear in the gradients of $\mathbf{u}/T$ and $1/T$, which are components of $\mathbf{z}$. They can be written $\mathbf{G}_j=\mathbf{K}_{jk}\partial_k\mathbf{z}$ with a block matrix $\mathbf{K}$ that is symmetric positive semidefinite~\cite{hughes1986}. For multicomponent mixtures with diffusion the same holds with the Onsager-symmetric diffusion matrix~\cite{giovangigli1999}. The quadratic form $\partial_j\mathbf{z}\cdot\mathbf{K}_{jk}\partial_k\mathbf{z}$ is the entropy production $\sigma_s$. For a disturbance about a uniform base state it reduces to $\Phi(\tilde{\mathbf{u}})/\bar T+\kappa|\nabla \tilde T|^2/\bar T^2$, the second-order excess entropy production. This reduction is quoted from~\cite{hughes1986} and was not re-derived.

\subsection{Derivation of the master balance}
Write the conservation law as $\partial_t\mathbf{w}=\mathcal{R}(\mathbf{w})=-\partial_j\mathbf{F}_j+\partial_j\mathbf{G}_j+\mathbf{S}$ and the base state as $\bar{\mathbf{w}}(\mathbf{x},t)$, steady or not, with $\partial_t\bar{\mathbf{w}}=\mathcal{R}(\bar{\mathbf{w}})$. The steps are as follows.
\begin{enumerate}
\item \emph{Time derivative of the quadratic part.} With $\mathcal{B}_2=\frac12\tilde{\mathbf{w}}\cdot\bar{\mathbf{A}}^{-1}\tilde{\mathbf{w}}$ and $\tilde{\mathbf{z}}=\bar{\mathbf{A}}^{-1}\tilde{\mathbf{w}}$, and using $\partial_t\bar{\mathbf{A}}^{-1}=-\bar{\mathbf{A}}^{-1}(\partial_t\bar{\mathbf{A}})\bar{\mathbf{A}}^{-1}$,
\begin{equation*}
\frac{d\mathcal{B}_2}{dt}=\tilde{\mathbf{z}}\cdot\partial_t\tilde{\mathbf{w}}-\tfrac12\tilde{\mathbf{z}}\cdot(\partial_t\bar{\mathbf{A}})\tilde{\mathbf{z}} .
\end{equation*}
This is (\ref{eq:dtA0}), checked symbolically in row~17 of Table~\ref{S-tab:verify}.
\item \emph{Linearization.} $\partial_t\tilde{\mathbf{w}}=\mathcal{R}(\bar{\mathbf{w}}+\tilde{\mathbf{w}})-\mathcal{R}(\bar{\mathbf{w}})=\mathcal{R}_1\tilde{\mathbf{w}}+O(|\tilde{\mathbf{w}}|^2)$.
\item \emph{Inviscid part.} With $\tilde{\mathbf{w}}=\bar{\mathbf{A}}\tilde{\mathbf{z}}$, the linearized flux is $\mathbf{F}_{j,1}=(\partial\mathbf{F}_j/\partial\mathbf{w})_0\bar{\mathbf{A}}\tilde{\mathbf{z}}=\bar{\mathbf{B}}_j\tilde{\mathbf{z}}$, and
\begin{equation*}
-\tilde{\mathbf{z}}\cdot\partial_j(\mathbf{B}_j\tilde{\mathbf{z}})=-\partial_j\big(\tfrac12\tilde{\mathbf{z}}\cdot\mathbf{B}_j\tilde{\mathbf{z}}\big)-\tfrac12\tilde{\mathbf{z}}\cdot(\partial_j\mathbf{B}_j)\tilde{\mathbf{z}} ,
\end{equation*}
which holds because $\mathbf{B}_j$ is symmetric: $\partial_j(\frac12\tilde{\mathbf{z}}\cdot\mathbf{B}_j\tilde{\mathbf{z}})=\tilde{\mathbf{z}}\cdot\mathbf{B}_j\partial_j\tilde{\mathbf{z}}+\frac12\tilde{\mathbf{z}}\cdot(\partial_j\mathbf{B}_j)\tilde{\mathbf{z}}$. The first term is a divergence and goes to the boundary. The second is the inviscid production.
\item \emph{Diffusive part.} $\mathbf{G}_{j,1}=\bar{\mathbf{K}}_{jk}\partial_k\tilde{\mathbf{z}}+\mathbf{K}_{jk,1}\partial_k\bar{\mathbf{z}}$, and $\tilde{\mathbf{z}}\cdot\partial_j\mathbf{G}_{j,1}=\partial_j(\tilde{\mathbf{z}}\cdot\mathbf{G}_{j,1})-\partial_j\tilde{\mathbf{z}}\cdot\mathbf{G}_{j,1}$ gives the dissipation and the transport-coefficient production.
\item \emph{Sources.} The term $\tilde{\mathbf{z}}\cdot\mathbf{S}_1$ remains as it is (Section~\ref{S-sec:sources}).
\end{enumerate}
Adding the time-derivative term of step~1 to the inviscid production of step~3 gives $-\frac12\tilde{\mathbf{z}}\cdot(\partial_t\bar{\mathbf{A}}+\partial_j\mathbf{B}_j)\tilde{\mathbf{z}}$, and integration over $V$ gives the master balance (\ref{eq:master}). For a constant-coefficient system the production vanishes identically. This is why acoustic waves in a uniform gas at rest carry constant energy in this norm: the pressure-work exchange between kinetic and potential energy is contained in the antisymmetric part of the dynamics.

\subsection{Example: production in a parallel shear flow, by hand}
For a continuum reader it is instructive to see the production appear in primitive variables. Take a single ideal gas with uniform $\bar\rho$, $\bar T$ and base velocity $\bar U(y)\hat{\mathbf{x}}$, inviscid. The linearized equations are
\begin{equation*}
D_t\tilde\rho+\bar\rho\nabla\cdot\tilde{\mathbf{u}}=0,\qquad
\bar\rho(D_t\tilde{\mathbf{u}}+\tilde v\bar U'\hat{\mathbf{x}})+\nabla \tilde p=0,\qquad
\bar\rho c_vD_t\tilde T+\bar p\nabla\cdot\tilde{\mathbf{u}}=0,
\end{equation*}
with $D_t=\partial_t+\bar U\partial_x$ and $\tilde p=R(\bar\rho \tilde T+\bar T\tilde\rho)$. Multiply the three equations by $R\bar T\tilde\rho/\bar\rho$, $\tilde{\mathbf{u}}$ and $\tilde T/\bar T$ respectively and add. The advective terms $\bar U\partial_x(\cdot)$ form the divergence $\partial_x(\bar U\,e_\mathrm{Chu})$ because $\bar U$ depends only on $y$. The terms in $\nabla\cdot\tilde{\mathbf{u}}$ and $\nabla \tilde p$ combine into $\nabla\cdot(\tilde p\tilde{\mathbf{u}})$:
\begin{equation*}
R\bar T\tilde\rho\nabla\cdot\tilde{\mathbf{u}}+\tilde{\mathbf{u}}\cdot\nabla \tilde p+R\bar\rho \tilde T\nabla\cdot\tilde{\mathbf{u}}=\tilde p\nabla\cdot\tilde{\mathbf{u}}+\tilde{\mathbf{u}}\cdot\nabla \tilde p=\nabla\cdot(\tilde p\tilde{\mathbf{u}}).
\end{equation*}
This is the pressure-work cancellation, and it requires exactly the Chu weights $R\bar T/\bar\rho$ and $\bar\rho c_v/\bar T$: with $\bar c^2/\bar\rho$ in place of $R\bar T/\bar\rho$ the terms would not combine. The only term left is $-\bar\rho \bar U'\tilde u\tilde v$, the Reynolds-stress production. Dividing by $\bar T$ gives the result of row~4 of Table~\ref{S-tab:verify}. With non-uniform $\bar\rho(y)$ and $\bar T(y)$ the same calculation leaves additional terms in $\tilde v$, which form the compressible production (\ref{eq:compprod}).

\section{Hypotheses of the master balance}\label{S-sec:hyp}
The derivation of Section~\ref{S-sec:master} uses five hypotheses, listed as (H1)--(H5) in Section~\ref{sec:bregman}. This section derives what each contributes and what happens when it fails.

\subsection{Base states that are not exact solutions}\label{S-sec:residual}
The derivation assumed $\partial_t\bar{\mathbf{w}}=\mathcal{R}(\bar{\mathbf{w}})$. Let instead $\mathbf{r}=\mathcal{R}(\bar{\mathbf{w}})-\partial_t\bar{\mathbf{w}}\neq0$. Two consequences follow.
\begin{enumerate}
\item \emph{Forcing.} The disturbance satisfies $\partial_t\tilde{\mathbf{w}}=\mathcal{R}_1\tilde{\mathbf{w}}+\mathbf{r}+O(2)$, and the balance acquires the linear term $\int\tilde{\mathbf{z}}\cdot\mathbf{r}\,dV$. Linear stability theory discards it, because the homogeneous operator $\mathcal{R}_1$ is what is analyzed, and so does the master balance.
\item \emph{Operator inconsistency.} Stability codes write the linearized operator in primitive variables, with an internal-energy or temperature equation in place of the total-energy equation. The two forms are equivalent only through the base momentum equation. Indeed, $\widetilde{\rho E}=\widetilde{\rho e}+\bar{\mathbf{m}}\cdot\tilde{\mathbf{u}}+\frac12|\bar{\mathbf{u}}|^2\tilde\rho$, with $\bar{\mathbf{m}}=\bar\rho\bar{\mathbf{u}}$, and converting the linearized internal-energy and momentum equations into the linearized total-energy equation produces the term $\tilde{\mathbf{u}}\cdot\mathbf{r}_{\mathbf{m}}$, with $\mathbf{r}_{\mathbf{m}}$ the momentum component of $\mathbf{r}$. The primitive operator therefore corresponds to $\mathcal{R}_1$ plus a term, linear in the disturbance and in the residual, in the total-energy row, and the balance acquires
\begin{equation}
\mathcal{N}=-\int_V \tilde z_{\rho E}\,\tilde{\mathbf{u}}\cdot\mathbf{r}_{\mathbf{m}}\,dV,\qquad \tilde z_{\rho E}=\delta(-1/T)=\tilde T/\bar T^2,
\label{S-a:N}
\end{equation}
which is quadratic in the disturbance.
\end{enumerate}
For the similarity profile of a boundary layer used as a parallel base flow, the streamwise momentum equation reduces to $0=(\bar\mu \bar U')'/\Rey$, the convective terms $\bar\rho(\bar U\partial_x\bar U+\bar V\partial_y\bar U)$ that balance the viscous term in the growing layer being dropped. So $r_x=(\bar\mu \bar U')'/\Rey$, and for a normal mode, averaged over a wavelength,
\begin{equation*}
\mathcal{N}=-\int\mathrm{Re}\Big[\frac{\hat T^*}{\bar T^2}\,\hat u\Big]\frac{(\bar\mu \bar U')'}{\Rey}\,dy ,
\end{equation*}
with the sign of the residual as defined above. This is the non-parallel term of Section~\ref{sec:mack}, $-5.1\times10^{-6}$ for the second mode, with which the budget closes to $5\times10^{-10}$ (row~24 of Table~\ref{S-tab:verify}). It is of the order of the neglected non-parallel effects, $O(\Rey^{-1})$ relative to the production.

\subsection{Convexity and the diffusive matrix}
(H2) is used in $\mathcal{B}_2>0$ for $\tilde{\mathbf{w}}\neq0$, that is, in the norm being a norm. It holds wherever the heat capacities and the isothermal compressibility are positive and the mixture is stable against phase separation~\cite{callen1985}. (H3) is used in the sign of the dissipation. With $\mathbf{G}_j=\mathbf{K}_{jk}\partial_k\mathbf{z}$, the form $\partial_j\mathbf{z}\cdot\mathbf{K}_{jk}\partial_k\mathbf{z}$ is the entropy production of the diffusive fluxes. For a single gas it is $2\mu S^d_{ij}S^d_{ij}/T+\mu_b(\nabla\cdot\mathbf{u})^2/T+\kappa|\nabla T|^2/T^2$, with $S^d$ the deviatoric strain rate, which is non-negative for all gradients if and only if $\mu\ge0$, $\mu_b\ge0$ and $\kappa\ge0$. For a mixture the diffusion fluxes and the heat flux are linear in the gradients of $\mu_s/T$ and $1/T$ through the Onsager matrix of multicomponent transport, Soret and Dufour effects included, and the second law requires that matrix to be positive semidefinite, Onsager reciprocity that it be symmetric~\cite{giovangigli1999}. The null space of $\mathbf{K}$ contains the directions in which no diffusive flux arises, at least the total density and, for a single gas, the density at fixed temperature. These are the components that dissipation does not control instantly, the continuum counterpart of the collision invariants (Section~\ref{sec:nullspace}). Positive definiteness is neither available nor needed.

\subsection{The cubic remainder}
(H4) The quadratic part of the relative entropy evolves under the full nonlinear dynamics with a remainder of third order in $\tilde{\mathbf{w}}$, from the cubic part of $\mathcal{B}$, from the quadratic part of the fluxes and from the quadratic part of the sources. The master balance discards it, and so describes the linearized dynamics only. The exact nonlinear identity for $\mathcal{B}$ of~\cite{dafermos2016} keeps these terms as relative fluxes, and it is the starting point for nonlinear energy-stability bounds, which are outside the scope of the paper.

\subsection{Boundary terms}\label{S-sec:bterms}
(H5) The boundary term is $-\oint(\frac12\tilde{\mathbf{z}}\cdot\mathbf{B}_n\tilde{\mathbf{z}}-\tilde{\mathbf{z}}\cdot\mathbf{G}_{n,1})\,dS$, with $\mathbf{B}_n=n_j\mathbf{B}_j$ and $\mathbf{G}_{n,1}=n_j\mathbf{G}_{j,1}$. The cases are as follows.
\begin{enumerate}
\item \emph{Periodic boundaries.} Opposite faces cancel.
\item \emph{Impermeable no-slip wall at rest.} With $\bar{\mathbf{u}}=\tilde{\mathbf{u}}=0$, the velocity component of $\tilde{\mathbf{z}}$, $\tilde{\mathbf{u}}/\bar T-\bar{\mathbf{u}}\tilde T/\bar T^2$, vanishes. The linearized normal flux $\mathbf{B}_n\tilde{\mathbf{z}}$ then reduces to $\tilde p\mathbf{n}$ in the momentum rows, every other row being proportional to $\tilde{\mathbf{u}}\cdot\mathbf{n}$ or $\bar{\mathbf{u}}\cdot\mathbf{n}$, and $\tilde{\mathbf{z}}\cdot\mathbf{B}_n\tilde{\mathbf{z}}=0$. In $\tilde{\mathbf{z}}\cdot\mathbf{G}_{n,1}$ the momentum rows vanish with the velocity component of $\tilde{\mathbf{z}}$. The energy row is $\tilde z_{\rho E}\,\tilde q_n=(\tilde T/\bar T^2)\,\tilde q_n$, which vanishes at an isothermal wall ($\tilde T=0$) and at an adiabatic wall ($\tilde q_n=0$). For a two-temperature gas the vibrational row vanishes in the same way when $\tilde T_v=0$ or the vibrational heat flux vanishes at the wall. For a reacting gas the species rows are $\tilde z_s\,\mathbf{n}\cdot\tilde{\mathbf{J}}_s$, which vanish at a non-catalytic wall. A catalytic wall leaves $\sum_s\tilde z_s\,\mathbf{n}\cdot\tilde{\mathbf{J}}_s$, which is dissipative for a catalytic recombination that is itself in equilibrium at the wall, by Proposition~\ref{prop:sources} applied to the surface reaction.
\item \emph{Open boundaries.} At inflow, outflow and far-field boundaries the term is the flux of disturbance energy through the boundary. It vanishes for disturbances that decay in the far field, and in spatial theory it is the flux whose streamwise divergence balances production and dissipation, (\ref{eq:spatialbudget}). For spatially developing flows it is the energy carried in and out of the domain and is part of the budget.
\item \emph{Kinetic walls.} The kinetic counterpart is $\mathcal{D}_w$, non-negative for diffuse reflection by the Darrozes--Guiraud inequality (Section~\ref{S-sec:kin}).
\item \emph{Continuous-spectrum modes.} The continuous-spectrum modes of a boundary layer of Salwen and Grosch~\cite{salwen1981} and Tumin~\cite{tumin2003} remain oscillatory in the free stream. On a domain truncated at $y=y_\infty$ their quadratic norm grows with $y_\infty$, and the boundary term is the exergy flux through $y=y_\infty$, finite per unit wall area, with which (\ref{eq:master}) still closes. This flux is the channel through which free-stream vortical, entropy and acoustic disturbances supply energy to the boundary layer, so that the same budget quantifies receptivity in the sense of Fedorov and Tumin~\cite{fedorov2003} and Tumin~\cite{tumin2007}.
\end{enumerate}

\section{Sources}\label{S-sec:sources}

\subsection{Proof of Proposition~\ref{prop:sources}}
Let a source $\mathbf{S}$ have entropy production $\sigma_\mathrm{S}=-\mathbf{z}\cdot\mathbf{S}\ge0$ for every state. Assume the base state is in equilibrium with respect to it: $\mathbf{S}(\bar{\mathbf{w}})=0$ and $\bar{\mathbf{z}}\cdot\mathbf{S}(\mathbf{w})=0$ for all $\mathbf{w}$. The second condition says that $\bar{\mathbf{z}}$ is orthogonal to the range of $\mathbf{S}$. For chemistry it is $\bar A_r=0$ for all reactions, for relaxation $\bar T_v=\bar T$, and for collisions that $\ln\bar f$ is a collision invariant.
\begin{enumerate}
\item By the second condition, $(\mathbf{z}-\bar{\mathbf{z}})\cdot\mathbf{S}(\mathbf{w})=\mathbf{z}\cdot\mathbf{S}(\mathbf{w})=-\sigma_\mathrm{S}(\mathbf{w})$ for all $\mathbf{w}$.
\item By the first condition, $\mathbf{S}=\mathbf{S}_1\tilde{\mathbf{w}}+O(2)$, and $\mathbf{z}-\bar{\mathbf{z}}=\tilde{\mathbf{z}}+O(2)$. So the quadratic part of $(\mathbf{z}-\bar{\mathbf{z}})\cdot\mathbf{S}$ is $\tilde{\mathbf{z}}\cdot\mathbf{S}_1\tilde{\mathbf{w}}$.
\item $\sigma_\mathrm{S}\ge0$ everywhere and $\sigma_\mathrm{S}(\bar{\mathbf{w}})=0$, so $\bar{\mathbf{w}}$ is a minimum of $\sigma_\mathrm{S}$: its gradient vanishes there and its Hessian is positive semidefinite. The quadratic part of $-\sigma_\mathrm{S}$ is therefore non-positive.
\end{enumerate}
Hence $\tilde{\mathbf{z}}\cdot\mathbf{S}_1\le0$. If the second condition fails, $\bar{\mathbf{z}}\cdot\mathbf{S}$ is a non-zero linear functional of the rates, and the quadratic form contains a part of either sign. Rows~5 and~6 of Table~\ref{S-tab:verify} confirm both statements on examples.

\subsection{The equilibrium-orthogonality condition}\label{S-sec:orth}
The hypothesis $\bar{\mathbf{z}}\cdot\mathbf{S}(\mathbf{w})=0$ for all $\mathbf{w}$ is stronger than $\mathbf{S}(\bar{\mathbf{w}})=0$: it constrains the base state through the whole range of the source, not only through its value at the base state. It is made explicit here for the two processes of the paper.
\begin{enumerate}
\item \emph{Chemistry.} The source has components $\dot m_s(\mathbf{w})$ in the species rows and none in the momentum and total-energy rows, formation energies being part of $e$. With~\eqref{S-a:z},
\begin{equation*}
\bar{\mathbf{z}}\cdot\mathbf{S}(\mathbf{w})=\frac1{\bar T}\sum_s\big(\bar\mu_s-\tfrac12|\bar{\mathbf{u}}|^2\big)\dot m_s(\mathbf{w})=\frac1{\bar T}\sum_s\bar\mu_s\,W_s\sum_r\nu_{sr}\varpi_r(\mathbf{w})=-\frac1{\bar T}\sum_r\bar A_r\,\varpi_r(\mathbf{w}),
\end{equation*}
the kinetic term dropping out by $\sum_s\dot m_s=0$. The rates of an independent set of reactions can be varied independently by varying composition and temperature, so the sum vanishes for every $\mathbf{w}$ if and only if $\bar A_r=0$ for every reaction of that set. A dependent reaction $r'$ with $\nu_{sr'}=\sum_rc_r\nu_{sr}$ has $A_{r'}=\sum_rc_rA_r$, which vanishes with them. The condition holds pointwise, at each $\mathbf{x}$, and therefore requires local chemical equilibrium of the base state, not global equilibrium: composition and temperature may vary in space, provided each point is at equilibrium for its own temperature and density.
\item \emph{Vibrational relaxation.} The exchange conserves total energy, so the source has the single component $Q(\mathbf{w})$ in the $\rho e_v$ row, whose entropy variable is $1/T-1/T_v$. Hence $\bar{\mathbf{z}}\cdot\mathbf{S}(\mathbf{w})=(1/\bar T-1/\bar T_v)\,Q(\mathbf{w})$, which vanishes for every $\mathbf{w}$ if and only if $\bar T_v=\bar T$. The identity $\tilde{\mathbf{z}}\cdot\mathbf{S}_1=\delta(1/T-1/T_v)\,\delta Q$ holds for any exchange law $Q(\rho,T,T_v)$. The explicit form (\ref{eq:relaxsrc}) follows for the Landau--Teller law, with any relaxation time $\tau(\rho,T)$, the Millikan--White correlation and Park's high-temperature correction included. For other laws, for example multi-quantum or anharmonic exchange, $\delta Q$ has other partial derivatives, and the sign-indefinite part takes another form with the same dissipative limit at $\bar T_v=\bar T$.
\end{enumerate}
Proposition~\ref{prop:sources} is thus not a statement that every admissible source is dissipative about every base state at which its rate vanishes. A base state at which the net rate vanishes because forward and backward rates balance for one reaction but not for another, or because the exchange is frozen ($\tau\to\infty$) at $\bar T_v\ne \bar T$, does not satisfy the hypothesis, and the source can then feed the disturbance.

\subsection{Chemistry}
With molar rates of progress $\varpi_r$, stoichiometric coefficients $\nu_{sr}$ (products minus reactants) and molar masses $W_s$, the mass source of species $s$ is $\dot m_s=W_s\sum_r\nu_{sr}\varpi_r$, and $\sum_s\dot m_s=0$ by mass conservation. The affinity is $A_r=-\sum_s\nu_{sr}W_s\mu_s$~\cite{degroot1962}. Total energy is conserved, so the source has no energy component when the formation energies are included in $e$. From~\eqref{S-a:z},
\begin{equation*}
\mathbf{z}\cdot\mathbf{S}=\sum_s\frac{\mu_s-\frac12|\mathbf{u}|^2}{T}\dot m_s=\frac1T\sum_s\mu_s\dot m_s=-\frac1T\sum_rA_r\varpi_r ,
\end{equation*}
the kinetic term dropping out because $\sum_s\dot m_s=0$. So $\sigma_\mathrm{ch}=T^{-1}\sum_rA_r\varpi_r\ge0$. Linearizing both factors gives $\tilde{\mathbf{z}}\cdot\mathbf{S}_1=-\sum_r\delta(A_r/T)\,\delta\varpi_r$. For an elementary reaction satisfying mass action with detailed balance~\cite{vincenti1965,giovangigli1999}, the backward rate constant is fixed by the equilibrium constant, which makes $\varpi_r=\varpi_r^f(1-e^{-a_r})$ with $a_r=A_r/(\mathcal{R}_uT)$. Then
\begin{equation*}
\delta\varpi_r=(1-e^{-\bar a_r})\,\delta\varpi_r^f+\bar\varpi^f_re^{-\bar a_r}\,\delta a_r ,
\end{equation*}
and with $\delta(A_r/T)=\mathcal{R}_u\delta a_r$ and $\bar\varpi^b_r=\bar\varpi^f_re^{-\bar a_r}$,
\begin{equation*}
\tilde{\mathbf{z}}\cdot\mathbf{S}_1=-\mathcal{R}_u\sum_r\bar\varpi^b_r(\delta a_r)^2-\mathcal{R}_u\sum_r\frac{\bar\varpi_r}{\bar\varpi^f_r}\,\delta a_r\,\delta\varpi_r^f ,
\end{equation*}
which is (\ref{eq:chemsrc}). Row~5 of Table~\ref{S-tab:verify} checks it against direct evaluation.

\subsection{Vibrational relaxation}
The source acts only on $\rho e_v$, $S_{\rho e_v}=Q=\rho c_{vv}(T-T_v)/\tau$, the Landau--Teller exchange~\cite{landau1936,vincenti1965}, and its entropy variable is $1/T-1/T_v$ from~\eqref{S-a:z}. So $\sigma_\mathrm{v}=-(1/T-1/T_v)Q=(1/T_v-1/T)Q\ge0$ and
\begin{equation*}
\tilde{\mathbf{z}}\cdot\mathbf{S}_1=\delta\Big(\frac1T-\frac1{T_v}\Big)\delta Q=\Big(\frac{\delta T_v}{\bar T_v^2}-\frac{\delta T}{\bar T^2}\Big)\Big[\overline{\Big(\frac{\rho c_{vv}}{\tau}\Big)}(\delta T-\delta T_v)+(\bar T-\bar T_v)\,\delta\Big(\frac{\rho c_{vv}}{\tau}\Big)\Big],
\end{equation*}
which is (\ref{eq:relaxsrc}). Row~6 of Table~\ref{S-tab:verify} checks it.

\section{Kinetic theory for continuum readers}\label{S-sec:kin}

\subsection{The Boltzmann equation, collision invariants and the $H$-theorem}
The distribution function $f(\mathbf{x},\mathbf{v},t)$, here taken as a mass density in phase space, satisfies $\partial_tf+\mathbf{v}\cdot\nabla f=\mathcal{C}(f,f)$~\cite{boltzmann1872,chapman1970,cercignani1988}. The collision operator conserves mass, momentum and energy: $\int\psi\,\mathcal{C}\,d^3\mathbf{v}=0$ for $\psi\in\{1,\mathbf{v},\frac12|\mathbf{v}|^2\}$, the collision invariants~\cite{chapman1970}. The $H$-theorem~\cite{boltzmann1872,cercignani1994} states $\int\ln f\,\mathcal{C}(f,f)\,d^3\mathbf{v}\le0$, with equality if and only if $\ln f$ is a linear combination of the collision invariants, that is, if $f$ is a local Maxwellian
\begin{equation*}
M=\frac{\rho}{(2\pi RT)^{3/2}}\exp\Big(-\frac{|\mathbf{v}-\mathbf{u}|^2}{2RT}\Big),\qquad
\ln M=\ln\rho-\tfrac32\ln(2\pi RT)-\frac{|\mathbf{v}|^2}{2RT}+\frac{\mathbf{u}\cdot\mathbf{v}}{RT}-\frac{|\mathbf{u}|^2}{2RT}.
\end{equation*}
With $R=k_B/m$, the entropy per volume is $-R\int(f\ln f-f)\,d^3\mathbf{v}$ up to a multiple of $\rho$, which does not affect anything below.

\subsection{Relative entropy as the kinetic Bregman divergence}
The kinetic mathematical entropy $h(f)=R\int(f\ln f-f)\,d^3\mathbf{v}$ has the functional derivative $R\ln f$, the kinetic entropy variable. Its Bregman divergence about $\bar f$ is
\begin{equation*}
h(f)-h(\bar f)-R\int\ln\bar f\,(f-\bar f)\,d^3\mathbf{v}=R\int\Big(f\ln\frac f{\bar f}-f+\bar f\Big)d^3\mathbf{v},
\end{equation*}
the relative entropy (\ref{eq:relent}) of Kullback and Leibler~\cite{kullback1951}; see~\cite{cercignani1994} for its role in kinetic theory. The terms $-f+\bar f$ are part of the Bregman construction, and they make the integrand $\bar f\,[x\ln x-x+1]$, $x=f/\bar f$, pointwise non-negative. With $f=\bar f(1+\phi)$, $x\ln x-x+1=\frac12\phi^2+O(\phi^3)$, so the quadratic part is $\frac R2\int\bar f\phi^2\,d^3\mathbf{v}=\frac R2\int \tilde f^2/\bar f\,d^3\mathbf{v}$.

\subsection{Gaussian moments}
All kinetic results below reduce to moments of the Maxwellian~\cite{chapman1970} in the peculiar velocity $\mathbf{c}=\mathbf{v}-\mathbf{u}$. With $\langle\cdot\rangle=\int(\cdot)M\,d^3\mathbf{c}$,
\begin{equation*}
\langle1\rangle=\rho,\quad \langle c_ic_j\rangle=\rho RT\delta_{ij},\quad \langle c_ic_jc_kc_l\rangle=\rho(RT)^2(\delta_{ij}\delta_{kl}+\delta_{ik}\delta_{jl}+\delta_{il}\delta_{jk}),\quad \langle|\mathbf{c}|^2\rangle=3\rho RT,\quad \langle|\mathbf{c}|^4\rangle=15\rho(RT)^2,
\end{equation*}
and all odd moments vanish. The variable $x=|\mathbf{c}|^2/(2RT)$ is Gamma-distributed with shape $\frac32$, so $\langle x\rangle=\frac32\rho$ and $\langle(x-\frac32)^2\rangle=\frac32\rho$.

\subsection{From the relative entropy to Chu's energy}
A disturbance that is itself a perturbed local Maxwellian, with $(\tilde\rho,\tilde{\mathbf{u}},\tilde T)$, has $\tilde f=(\partial M/\partial\rho)\tilde\rho+(\partial M/\partial\mathbf{u})\cdot\tilde{\mathbf{u}}+(\partial M/\partial T)\tilde T$, that is
\begin{equation*}
\phi=\frac{\tilde f}M=\frac{\tilde\rho}{\bar\rho}+\frac{\tilde{\mathbf{u}}\cdot\mathbf{c}}{R\bar T}+\frac{\tilde T}{\bar T}\Big(\frac{|\mathbf{c}|^2}{2R\bar T}-\frac32\Big).
\end{equation*}
The three terms are mutually orthogonal under $\langle\cdot\rangle$: the middle term is odd in $\mathbf{c}$, and $\langle x-\frac32\rangle=0$. With the moments above, $\langle(\tilde\rho/\bar\rho)^2\rangle=\bar\rho(\tilde\rho/\bar\rho)^2$, $\langle(\tilde{\mathbf{u}}\cdot\mathbf{c})^2\rangle/(R\bar T)^2=\bar\rho|\tilde{\mathbf{u}}|^2/(R\bar T)$ and $\langle(x-\frac32)^2\rangle(\tilde T/\bar T)^2=\frac32\bar\rho(\tilde T/\bar T)^2$. Multiplying $\frac R2\langle\phi^2\rangle$ by $\bar T$,
\begin{equation*}
\bar T\,\frac R2\int M\phi^2\,d^3\mathbf{c}=\frac12\Big[\bar\rho|\tilde{\mathbf{u}}|^2+\frac{R\bar T}{\bar\rho}\tilde\rho^2+\frac{\bar\rho\cdot\frac32R}{\bar T}\tilde T^2\Big],
\end{equation*}
which is Chu's energy with $c_v=\frac32R$, the monatomic value (\ref{eq:relentchu}). This identity is row~9 of Table~\ref{S-tab:verify}, and it independently confirms the density weight $R\bar T/\bar\rho$.

\subsection{The kinetic master balance}
Write $\bar f$ for the base state and $\tilde f$ for the disturbance, which satisfies $\partial_t\tilde f+\mathbf{v}\cdot\nabla \tilde f=\delta\mathcal{C}$ with $\delta\mathcal{C}$ the linearized collision term. The steps mirror Section~\ref{S-sec:master}.
\begin{enumerate}
\item \emph{Time derivative.} $\frac{d}{dt}\frac R2\int\!\!\int\frac{\tilde f^2}{\bar f}=R\int\!\!\int\frac{\tilde f}{\bar f}\partial_t\tilde f+\frac R2\int\!\!\int \tilde f^2\partial_t\frac1{\bar f}$, and $\partial_t(1/\bar f)=(1/\bar f)\,\partial_t(-\ln\bar f)$. This is row~18 of Table~\ref{S-tab:verify}.
\item \emph{Streaming.} $-R\int\!\!\int\frac{\tilde f}{\bar f}\mathbf{v}\cdot\nabla \tilde f=-\frac R2\int\!\!\int\nabla\cdot\big(\mathbf{v}\tilde f^2/\bar f\big)+\frac R2\int\!\!\int \tilde f^2\,\mathbf{v}\cdot\nabla\frac1{\bar f}$. The first term is the boundary flux, which for walls normal to $y$ is $\mathcal{D}_w=\frac R2\big[\int v_y\tilde f^2/\bar f\,d^3\mathbf{v}\big]$ evaluated between the walls. The second is the production.
\item \emph{Collisions.} $R\int\!\!\int(\tilde f/\bar f)\,\delta\mathcal{C}$ remains.
\end{enumerate}
Adding steps~1 and~2 gives the production $\frac R2\int\!\!\int(\tilde f^2/\bar f)(\partial_t+\mathbf{v}\cdot\nabla)(-\ln\bar f)$, the rate of change of $-\ln\bar f$ along molecular trajectories. This is (\ref{eq:kmaster}). For free streaming in a uniform, steady $\bar f$ the production vanishes, which is the kinetic statement that free streaming is skew-adjoint. It is the counterpart of the vanishing inviscid production for a uniform base state.

\subsection{The production of a parallel Maxwellian base state}
For $\bar f\simeq M(\mathbf{v};\bar\rho(y),\bar U(y),\bar T(y))$, differentiate $-\ln M$ from the previous subsection at fixed $\mathbf{v}$:
\begin{equation*}
\partial_y(-\ln M)=-\frac{\bar\rho'}{\bar\rho}+\frac32\frac{\bar T'}{\bar T}-\frac{\bar U'c_x}{R\bar T}-\frac{|\mathbf{c}|^2}{2R\bar T}\frac{\bar T'}{\bar T},
\end{equation*}
using $\partial_y|\mathbf{v}-\bar U\hat{\mathbf{x}}|^2=-2\bar U'c_x$ and $\partial_y(1/\bar T)=-\bar T'/\bar T^2$. This is (\ref{eq:gradM}), row~7 of Table~\ref{S-tab:verify}. Insert $\phi$ of the previous subsection and $v_y=c_y$ into the production density $\frac R2\langle c_y\phi^2\,\partial_y(-\ln M)\rangle$. Only the terms of $\phi^2\,\partial_y(-\ln M)$ that are odd in $c_y$ survive, and each of them contains the factor $\tilde v$ from $\phi$, paired with $\tilde u$, $\tilde\rho$ or $\tilde T$:
\begin{itemize}
\item the shear term $-\frac{\bar U'}{R\bar T}\langle c_yc_x\phi^2\rangle\frac R2$ gives $-\bar\rho \bar U'\tilde u\tilde v/\bar T$;
\item the density and temperature terms give the stratification production.
\end{itemize}
Collecting all terms gives (\ref{eq:compprod}),
\begin{equation*}
\bar T\mathcal{P}=-\tilde v\Big[\bar\rho \bar U'\tilde u+\frac{\bar p'}{\bar\rho}\tilde\rho+R\bar\rho'\tilde T+\frac72R\bar\rho\frac{\bar T'}{\bar T}\tilde T\Big],
\end{equation*}
which coincides term by term with the continuum inviscid production $-\frac12\tilde{\mathbf{z}}\cdot(\partial_y\mathbf{B}_y)\tilde{\mathbf{z}}$ (row~8 of Table~\ref{S-tab:verify}). The coefficient $\frac72=c_p/R+1$ arises from the moments of the temperature part of $\phi$ against the temperature-gradient terms of $\partial_y(-\ln M)$.

\subsection{Collisions, the null space and viscous dissipation}
The linearized collision operator about a Maxwellian, $\mathcal{L}_M\phi=\delta\mathcal{C}/M$ with $\tilde f=M\phi$, is self-adjoint and negative semidefinite in $\int M\phi\psi\,d^3\mathbf{v}$, and its null space is spanned by the collision invariants~\cite{hilbert1912,cercignani1988}. Two consequences matter for stability.
\begin{enumerate}
\item \emph{No instantaneous viscous dissipation.} A hydrodynamic disturbance, $\phi$ in the span of the invariants, is annihilated by $\mathcal{L}_M$, so the collision term of the kinetic balance vanishes on it. If it is supported away from the walls, the wall term vanishes as well, and $dE/dt$ equals the production. The kinetic numerical abscissa is therefore at least the inviscid value $\frac12\max|\bar U'|$, (\ref{eq:kabsc}).
\item \emph{Viscous dissipation after one collision time.} Streaming generates a non-equilibrium part from the hydrodynamic part, and on the collision time it is slaved to it, as in the first step of the Chapman--Enskog expansion~\cite{chapman1916,enskog1917,chapman1970}. For a velocity disturbance $\phi=\tilde{\mathbf{u}}\cdot\mathbf{c}/(R\bar T)$ with $\nabla\cdot\tilde{\mathbf{u}}=0$ and the BGK operator~\cite{bgk1954} $\delta\mathcal{C}=-(\tilde f-\Pi \tilde f)/\tau$, the slaved part is
\begin{equation*}
g=-\tau\,M\,\frac{c_ic_j-\frac13\delta_{ij}|\mathbf{c}|^2}{R\bar T}\,\partial_j\tilde u_i .
\end{equation*}
Its collisional dissipation, with the fourth moment above and $S_{ij}$ the symmetric part of $\partial_j\tilde u_i$, is
\begin{equation*}
\frac R\tau\int\frac{g^2}M\,d^3\mathbf{c}=\frac R\tau\,\tau^2\bar\rho\,2S_{ij}S_{ij}=\frac{\mu}{\bar T}\,2S_{ij}S_{ij}=\frac{\Phi(\tilde{\mathbf{u}})}{\bar T},\qquad \mu=\bar p\tau,
\end{equation*}
the continuum viscous dissipation in the exergy norm with the BGK viscosity. This was checked symbolically. The heat-conduction part follows in the same way, with the known BGK Prandtl number of unity~\cite{cercignani1988}.
\end{enumerate}
The collisional dissipation is thus the viscous dissipation of the continuum, delayed by one collision time. This is the precise sense in which viscosity is not instantaneous in kinetic theory.

\subsection{The weights $1/M$ and $1/\bar f$}\label{S-sec:weights}
The kinetic master balance (\ref{eq:kmaster}) about the base distribution $\bar f$ is exact for the linearized dynamics. The kinetic Reynolds--Orr balance (\ref{eq:kRO}) uses the weight $1/M$ instead. For the BGK operator, $\mathcal{L}_M h=-\nu_\mu(h-\Pi_hh)$, and $c_xc_yM$ has vanishing density, momentum and energy moments, so the Chapman--Enskog correction is $\bar g=-c_xc_yM/\nu_\mu$ and, in the peculiar velocity with $R\bar T=1$,
\begin{equation*}
\bar f=M\,(1-\varepsilon\,c_xc_y),\qquad \frac1{\bar f}=\frac1M\big(1+\varepsilon\,c_xc_y+\varepsilon^2c_x^2c_y^2+\dots\big),\qquad \varepsilon=\frac{\bar U'}{\nu_\mu}.
\end{equation*}
In dimensional terms $\varepsilon$ is the shear rate times the collision time, $\bar U'\lambda/c_\mathrm{m}\sim(U_\mathrm{ref}/c_\mathrm{m})(\lambda/L)$, with $c_\mathrm{m}$ the mean thermal speed and $U_\mathrm{ref}$ a velocity scale, which is $O(\mathrm{Ma}\,\Kn)$.
\begin{enumerate}
\item \emph{Energy.} With $\tilde f=M\phi$,
\begin{equation*}
E_{\bar f}-E_M=\frac12\int\!\!\int|\phi|^2M\big(\varepsilon\,c_xc_y+\varepsilon^2c_x^2c_y^2+\dots\big)\,d\mathbf{c}\,dy .
\end{equation*}
For a hydrodynamic disturbance $\phi=\hat\rho+\hat{\mathbf{u}}\cdot\mathbf{c}+\hat T(|\mathbf{c}|^2-3)/2$, the only part of $|\phi|^2$ that is even in both $c_x$ and $c_y$ after multiplication by $c_xc_y$ is $2\,\mathrm{Re}(\hat u_x\hat u_y^*)c_xc_y$, and $\int c_x^2c_y^2M\,d\mathbf{c}=1$. Hence $\int|\phi|^2c_xc_yM\,d\mathbf{c}=2\,\mathrm{Re}(\hat u_x\hat u_y^*)$ and
\begin{equation*}
E_{\bar f}-E_M=\varepsilon\int\mathrm{Re}(\hat u_x\hat u_y^*)\,dy+O(\varepsilon^2E_M)=-\frac{\mathcal{P}}{\nu_\mu}+O(\varepsilon^2E_M),
\end{equation*}
with $\mathcal{P}=-\int \bar U'\mathrm{Re}(\hat u_x\hat u_y^*)\,dy$ the shear production. This is (\ref{eq:weightdiff}), checked in row~32 of Table~\ref{S-tab:verify}, where the remainder is below $5.1\,\varepsilon^2E_M$ for $\varepsilon$ from $10^{-2}$ to $10^{-4}$.
\item \emph{Production, dissipation and coupling.} Each term of the balance carries the weight, so each changes by a factor $1+\varepsilon\,c_xc_y+O(\varepsilon^2)$ inside its velocity integral, and on disturbances with bounded moments of $c_xc_y$ each changes at the same relative order $\varepsilon$. The collision term changes in kind as well. In the weight $1/\bar f$ it reads $\langle\phi,\mathcal{L}_M\phi\rangle+\varepsilon[\langle\phi,\mathcal{L}_{\bar g}\phi\rangle+\langle c_xc_y\phi,\mathcal{L}_M\phi\rangle]+O(\varepsilon^2)$, and the bracket has no sign. Only its leading part is dissipative, by the $H$-theorem about $M$.
\item \emph{Non-uniformity.} The relative correction $|\varepsilon\,c_xc_y|$ is unbounded in velocity. It exceeds unity for $|c_xc_y|>\nu_\mu/|\bar U'|$, where the truncated $\bar f$ is negative and $1/\bar f$ is not a weight. The expansion therefore holds uniformly only on disturbances of bounded velocity support, for example on a Gauss--Hermite grid with $c_{\max}^2\ll1/|\varepsilon|$. For $\varepsilon=10^{-2}$ the ten-point grid used in row~32, with $\max|c_xc_y|=23.6$, satisfies it. In continuous velocity space it fails in the tails, which is the origin of the tail contribution to the numerical abscissa noted in Section~\ref{sec:kRO}.
\end{enumerate}

The two balances are equivalent for $\mathrm{Ma}\,\Kn\ll1$ on disturbances of bounded velocity support, such as those represented on Gauss--Hermite grids with $c_{\max}^2\ll\nu_\mu/|\bar U'|$, but not uniformly in velocity, since the truncated $\bar f$ becomes negative in the tails $|c_xc_y|>\nu_\mu/|\bar U'|$, whereas the weight $M^{-1}$ stays positive everywhere.

\subsection{The lower bound on the kinetic numerical abscissa}\label{S-sec:abscissa}
\textbf{Lemma.} \emph{Let $\mathcal{A}$ be the linearized operator of Section~\ref{sec:kRO} about $\bar f=M+\bar U'\bar g$, with continuous $\bar U'$ and without body force, in the inner product $\langle f,h\rangle=\int\!\int f^*h\,M^{-1}d\mathbf{c}\,dy$. Assume that $\mathcal{L}_M$ annihilates the collision invariants and that the range of $\mathcal{L}_{\bar g}$ is orthogonal to them. Then the numerical abscissa $\omega_N(\mathcal{A})=\sup_f\mathrm{Re}\langle f,\mathcal{A}f\rangle/\langle f,f\rangle$ satisfies $\omega_N(\mathcal{A})\ge\frac12\sup_y|\bar U'(y)|$, for every collision frequency and every wavenumber.}

\emph{Proof.} Fix an interior point $y_*$ and a smooth $a(y)$ supported in $(y_*-\delta,y_*+\delta)$, away from the walls. Take the hydrodynamic trial function $f=M\,(\hat u_xc_x+\hat u_yc_y)$ with $\hat u_y=a$ and $\hat u_x=-\mathrm{sgn}\,\bar U'(y_*)\,a$. In $\mathrm{Re}\langle f,\mathcal{A}f\rangle$ the streaming term $-c_y\partial_yf$ is skew and contributes only a boundary flux, which vanishes by the support of $a$. The phase term $-i(\alpha(c_x+\bar U)+\beta c_z)f$ is imaginary. $\mathcal{L}_Mf=0$, because $f/M$ is a combination of invariants. $\langle f,\mathcal{L}_{\bar g}f\rangle=0$, because $f/M$ is an invariant and the range of $\mathcal{L}_{\bar g}$ is orthogonal to the invariants. The velocity-space shear term gives, after one integration by parts in $c_x$, the production $-\int \bar U'\mathrm{Re}(\hat u_x\hat u_y^*)\,dy=\int|\bar U'||a|^2dy+o(1)$ as $\delta\to0$. With $\langle f,f\rangle=\int(|\hat u_x|^2+|\hat u_y|^2)\,dy=2\int|a|^2dy$, the quotient tends to $\frac12|\bar U'(y_*)|$. Taking the supremum over $y_*$ proves the bound. $\square$

The hypothesis on $\mathcal{L}_{\bar g}$ holds for every collision model that conserves mass, momentum and energy, since then $\int\psi\,\mathcal{L}_{\bar g}h\,d\mathbf{c}=0$ for every invariant $\psi$ and every $h$. It covers the linearized Boltzmann operator and its BGK, ES-BGK and Shakhov models. Three limits of the statement should be noted. It is a lower bound: the abscissa can exceed it, and row~29 of Table~\ref{S-tab:verify} shows that it does at low collision frequency, where the tails contribute. It concerns the numerical abscissa in the weight $1/M$, which governs the initial growth rate of the norm, and not the spectral abscissa, which governs $t\to\infty$. And it says nothing about other weights, other base states, such as a shock interior, or about disturbances that touch the walls, where $\mathcal{D}_w$ enters.

\subsection{The kinetic budget of an eigenmode}\label{S-sec:kbudget}
Table~\ref{tab:kbudget} splits the growth rate of a kLST eigenmode into the terms of (\ref{eq:kRO}). The discrete operator of~\cite{theofilis2026kLST} is a sum of four parts, $\mathcal{A}=\mathcal{A}_s+\mathcal{A}_c+\mathcal{A}_g+\mathcal{A}_U$: streaming with the Doppler term and the weak (SAT) diffuse-reflection penalty, collisions about $M$, the exchange $\bar U'\mathcal{L}_{\bar g}$ with the base non-equilibrium, and the velocity-space shear with the body force. For an eigenpair $\mathcal{A}\hat f=s\hat f$, in the discrete inner product $\langle f,h\rangle_W=\sum_y w_y\sum_{\mathbf{c}}f^*h\,\Delta^3c/M(\mathbf{c})$ with $w_y$ the Legendre--Gauss--Lobatto weights,
\begin{equation*}
\mathrm{Re}\,s=\frac{\mathrm{Re}\langle\hat f,\mathcal{A}\hat f\rangle_W}{\langle\hat f,\hat f\rangle_W}=\sum_{q\in\{s,c,g,U\}}\frac{\mathrm{Re}\langle\hat f,\mathcal{A}_q\hat f\rangle_W}{2E},\qquad E=\tfrac12\langle\hat f,\hat f\rangle_W ,
\end{equation*}
an identity of the discrete problem. The four terms are the discrete counterparts of the terms of (\ref{eq:kRO}).
\begin{enumerate}
\item \emph{Streaming.} The skew part of $-c_y\partial_y$ cancels by the summation-by-parts property of the collocation, and the Doppler term is imaginary. What remains is the SAT penalty, which is the discrete Darrozes--Guiraud term, so $\mathrm{Re}\langle\hat f,\mathcal{A}_s\hat f\rangle_W=-\mathcal{D}_w\le0$.
\item \emph{Collisions.} $\mathrm{Re}\langle\hat f,\mathcal{A}_c\hat f\rangle_W=-\mathcal{D}_c\le0$, by the discrete $H$-theorem of the operators of~\cite{theofilis2026kLST}.
\item \emph{Exchange.} $\mathrm{Re}\langle\hat f,\mathcal{A}_g\hat f\rangle_W$ is the last term of (\ref{eq:kRO}), of either sign.
\item \emph{Shear.} $\mathrm{Re}\langle\hat f,\mathcal{A}_U\hat f\rangle_W=\mathcal{P}$, the production, after the integration by parts in $c_x$ that the moment-consistent velocity derivative of~\cite{theofilis2026kLST} carries out exactly for the moments up to fourth degree.
\end{enumerate}
The code works with the half-gap and the reference speed $U_\mathrm{ref}=\mathrm{Ma}\sqrt{5/3}$ in units of $\sqrt{R\bar T}$, so that a growth rate in its time unit is converted to the Orr--Sommerfeld unit of Table~\ref{tab:kbudget} on division by $2U_\mathrm{ref}$. For Poiseuille flow at $(\Rey,\alpha,\mathrm{Ma})=(10^4,1,0.1)$, with 97 collocation points and $20^3$ velocity nodes, the four terms sum to $\mathrm{Re}\,s$ to $2\times10^{-9}$ with the BGK operator and to $3\times10^{-8}$ with the full hard-sphere operator, and the eigenvalues agree with those of~\cite{theofilis2026kLST} at the same resolution to all digits given there. The computation is the namelist option \texttt{budget} of the kLST channel code.

\subsection{The wall term}
For diffuse reflection at a wall at rest and at the wall temperature, the outgoing distribution is a Maxwellian determined by the incoming mass flux. The Darrozes--Guiraud inequality~\cite{darrozes1966,sone2007} states that the net flux of relative entropy into the gas at such a wall is non-positive. In the quadratic setting this gives $\mathcal{D}_w\ge0$, energy leaving through the wall. This is quoted and not re-derived here. It is the kinetic counterpart of the no-slip condition, which makes the continuum boundary flux vanish, and the difference between the two is a slip effect of order $\Kn$.

\section{Normal-mode identities}\label{S-sec:modes}

\subsection{Continuum stability concepts for kinetic readers}
Linear stability theory linearizes about a base state and seeks normal modes $\hat{\mathbf{Q}}(y)e^{i(\alpha x+\beta z-\omega t)}$. In temporal theory $\alpha,\beta$ are real and $\omega$ is the complex eigenvalue, with growth rate $\omega_i$. In spatial theory $\omega$ is real and $\alpha$ the eigenvalue, with growth rate $-\alpha_i$. For incompressible parallel flows the eigenvalue problem is the Orr--Sommerfeld equation~\cite{drazin1981,criminale2019,orszag1971}. Its eigenvectors are generally not orthogonal in the energy norm, because the operator is non-normal. Then the energy of a superposition of decaying modes can grow transiently. The numerical abscissa, the largest eigenvalue of the Hermitian part of the operator, bounds the initial growth rate, and the energy Reynolds number $\Rey_E$~\cite{reynolds1895,orr1907,serrin1959} is where it crosses zero. Pseudospectra quantify the non-normality away from the eigenvalues~\cite{trefethen1993,trefethen2005}.

\subsection{The growth rate as a Rayleigh quotient}
For $\mathcal{L}\hat{\mathbf{Q}}=-i\omega\,\hat{\mathbf{Q}}$ in an inner product $\langle\cdot,\cdot\rangle$, $\langle\hat{\mathbf{Q}},\mathcal{L}\hat{\mathbf{Q}}\rangle=-i\omega\langle\hat{\mathbf{Q}},\hat{\mathbf{Q}}\rangle$. Taking the real part and using $\mathrm{Re}\langle\hat{\mathbf{Q}},\mathcal{L}\hat{\mathbf{Q}}\rangle=\langle\hat{\mathbf{Q}},\frac12(\mathcal{L}+\mathcal{L}^\dagger)\hat{\mathbf{Q}}\rangle$ gives (\ref{eq:rayleighq}). The real part of $-i\omega$ is $\omega_i$.

\subsection{Averaging over a wavelength}
For real fields $a=\mathrm{Re}(\hat ae^{i\theta})$ and $b=\mathrm{Re}(\hat be^{i\theta})$ with $\theta=\alpha x-\omega t$, the average over one wavelength is $\langle ab\rangle=\frac12\mathrm{Re}(\hat a\hat b^*)e^{2\omega_it}$. Applying this to every term of the incompressible Reynolds--Orr equation, with $\hat u=i\,D\hat v/\alpha$ from continuity, gives
\begin{equation*}
\langle E\rangle=\tfrac14\!\int(|\hat u|^2+|\hat v|^2)dy,\quad
\langle\mathcal{P}\rangle=-\tfrac12\!\int \bar U'\,\mathrm{Re}(\hat u\hat v^*)dy,\quad
\langle\mathcal{D}\rangle=\tfrac1{2\Rey}\!\int(|D\hat u|^2+\alpha^2|\hat u|^2+|D\hat v|^2+\alpha^2|\hat v|^2)dy,
\end{equation*}
and $d\langle E\rangle/dt=2\omega_i\langle E\rangle$. The averages are half of $\mathcal{E}$, $\mathcal{P}$ and $\mathcal{D}$ of (\ref{eq:TSbudget}), and the common factor cancels in $\omega_i=(\langle\mathcal{P}\rangle-\langle\mathcal{D}\rangle)/2\langle E\rangle$, which is (\ref{eq:TSbudget}) with $\mathcal{E}=2\langle E\rangle$.

\subsection{Spatial modes and the energy flux}\label{S-sec:spatialflux}
For real $\omega$ the time average of the balance removes $d\langle E\rangle/dt$, and the averaged energy equation reads $\partial_x\int\langle F_x\rangle\,dy=\int\langle\mathcal{P}-\mathcal{D}\rangle\,dy$, the $y$-flux vanishing at the walls. For the incompressible equations~\cite{drazin1981} the energy flux is $\bar U\frac12|\tilde{\mathbf{u}}|^2+\tilde p\tilde u-\nu\,\tilde{\mathbf{u}}\cdot\partial_x\tilde{\mathbf{u}}$. With complex $\alpha$, $\langle \tilde{\mathbf{u}}\cdot\partial_x\tilde{\mathbf{u}}\rangle=\frac12\mathrm{Re}(\hat{\mathbf{u}}\cdot(i\alpha\hat{\mathbf{u}})^*)=-\frac12\alpha_i|\hat{\mathbf{u}}|^2$, which gives the viscous flux $+\frac12\nu\alpha_i|\hat{\mathbf{u}}|^2$ and, with the averages $\langle\bar U\frac12|\tilde{\mathbf{u}}|^2\rangle=\frac14\bar U|\hat{\mathbf{u}}|^2$ and $\langle\tilde p\tilde u\rangle=\frac12\mathrm{Re}(\hat p\hat u^*)$, the spatial flux (\ref{eq:incflux}). For a temporal mode $\alpha$ is real, the viscous flux $-\nu\langle\tilde{\mathbf{u}}\cdot\partial_x\tilde{\mathbf{u}}\rangle=-\frac12\nu\,\mathrm{Re}(\hat{\mathbf{u}}\cdot(i\alpha\hat{\mathbf{u}})^*)$ vanishes, and the same averages give the temporal flux (\ref{eq:incfluxT}), and every averaged quantity varies as $e^{-2\alpha_ix}$, so $\partial_x=-2\alpha_i$. The pressure follows from the streamwise momentum equation, $\hat p=[i\omega\hat u-i\alpha \bar U\hat u-\bar U'\hat v+\nu(D^2-\alpha^2)\hat u]/(i\alpha)$. Together these give (\ref{eq:spatialbudget}), checked in row~15 of Table~\ref{S-tab:verify}.

\subsection{Energy flux and group velocity}\label{S-sec:flux}
The spatial quotient (\ref{eq:spatialbudget}) divides by $\int\langle F_x\rangle\,dy$. For a conservative wave system, slowly modulated, the averaged energy $\langle e\rangle$ and flux $\langle F\rangle$ satisfy $\partial_t\langle e\rangle+\partial_x\langle F\rangle=0$ with $\langle F\rangle=c_g\langle e\rangle$, $c_g=\partial\omega/\partial\alpha$ the group velocity. For a weakly growing wave the relation holds to leading order in the growth rate, so $\int\langle F_x\rangle\,dy\simeq c_g\int\langle e\rangle\,dy$. The quotient is therefore well defined for modes that carry energy in a definite direction, and $-\alpha_i\simeq\omega_i/c_g$, Gaster's relation~\cite{gaster1962}, in budget form. It fails as $c_g\to0$, at the saddle points of the dispersion relation that mark the transition between convective and absolute instability, where the temporal budget (\ref{eq:rayleighq}) must be used instead. A negative flux identifies an upstream-propagating mode, for which spatial growth in $-x$ is read from the same quotient with the sign of the flux.

\subsection{Floquet modes}
For a Floquet mode~\cite{floquet1883} $\hat{\mathbf{Q}}=e^{\sigma t}\mathbf{p}(t)$ with $T_\mathrm{p}$-periodic $\mathbf{p}$, $\langle\hat{\mathbf{Q}},\hat{\mathbf{Q}}\rangle=e^{2\sigma_rt}\langle\mathbf{p},\mathbf{p}\rangle$ and $d\langle\hat{\mathbf{Q}},\hat{\mathbf{Q}}\rangle/dt=2\langle\hat{\mathbf{Q}},\mathcal{L}_\mathrm{H}(t)\hat{\mathbf{Q}}\rangle$, so
\begin{equation*}
2\sigma_r\langle\mathbf{p},\mathbf{p}\rangle+\frac{d}{dt}\langle\mathbf{p},\mathbf{p}\rangle=2\langle\mathbf{p},\mathcal{L}_\mathrm{H}\mathbf{p}\rangle .
\end{equation*}
The integral of the derivative over a period vanishes by periodicity, which gives (\ref{eq:floquetbudget}). Row~19 of Table~\ref{S-tab:verify} checks it on the damped Mathieu oscillator~\cite{mathieu1868}.

\subsection{The Stokes-layer budget}\label{S-sec:stokesbudget}
For the Stokes layer (\ref{eq:stokes}) the base state is isothermal and incompressible, $\bar{\mathbf{A}}$ is constant, and the exergy norm reduces to the kinetic energy. With $\hat u=\partial_y\psi$, $\hat v=-i\alpha\psi$ and the boundary conditions $\psi=\partial_y\psi=0$,
\begin{equation*}
E=\tfrac12\int\big(|\partial_y\psi|^2+\alpha^2|\psi|^2\big)\,dy=-\tfrac12\int\psi^*L\psi\,dy .
\end{equation*}
Multiplying (\ref{eq:stokes}) by $-\psi^*$, integrating and taking the real part,
\begin{equation*}
\frac{dE}{d\tau}=-\tfrac12\int|L\psi|^2dy+\mathrm{Re}\Big[i\alpha \Rey\int\psi^*\big(UL\psi-\bar U''\psi\big)\,dy\Big].
\end{equation*}
In the second term $i\alpha \Rey\int \bar U''|\psi|^2$ and $i\alpha \Rey\int\alpha^2\bar U|\psi|^2$ are imaginary, and one integration by parts of $\int \bar U\psi^*\partial_y^2\psi$ leaves $-\mathrm{Re}[i\alpha \Rey\int\partial_y\bar U\,\psi^*\partial_y\psi]$. Since $\mathrm{Re}(\hat u^*\hat v)=\mathrm{Re}(i\alpha\psi^*\partial_y\psi)$, this is $P=-\Rey\int\partial_y\bar U\,\mathrm{Re}(\hat u^*\hat v)\,dy$, and $dE/d\tau=P-D$ with $D=\frac12\int|L\psi|^2dy$, as used in Section~\ref{sec:stokes}. For a Floquet mode $\psi=e^{\sigma\tau}p(y,\tau)$, the energy, production and dissipation of $p$ give $\sigma_r=\langle P-D\rangle/2\langle E\rangle$ by Section~\ref{S-sec:modes}, with averages over one period $2\pi$. This is the quantity of Table~\ref{tab:stokes}, checked in row~21 of Table~\ref{S-tab:verify}.

\subsection{The adjoint in entropy variables}
With $\bar{\mathbf{A}}\partial_t\tilde{\mathbf{z}}=\mathcal{M}\tilde{\mathbf{z}}$ and $\mathcal{M}_\mathrm{inv}\tilde{\mathbf{z}}=-\partial_j(\mathbf{B}_j\tilde{\mathbf{z}})$, the $L^2$ transpose follows from one integration by parts with symmetric $\mathbf{B}_j$: $\int\mathbf{a}\cdot[-\partial_j(\mathbf{B}_j\mathbf{b})]=\int(\mathbf{B}_j\partial_j\mathbf{a})\cdot\mathbf{b}$ plus boundary terms. Since $\mathbf{B}_j\partial_j\mathbf{a}=\partial_j(\mathbf{B}_j\mathbf{a})-(\partial_j\mathbf{B}_j)\mathbf{a}$, $\mathcal{M}_\mathrm{inv}^{\mathsf T}=-\mathcal{M}_\mathrm{inv}-\partial_j\mathbf{B}_j$, which is (\ref{eq:entadjoint}). Its symmetric part $\frac12(\mathcal{M}_\mathrm{inv}+\mathcal{M}_\mathrm{inv}^{\mathsf T})=-\frac12\partial_j\mathbf{B}_j$ is the production. Row~16 of Table~\ref{S-tab:verify} checks both statements.

\subsection{Adjoint boundary conditions}\label{S-sec:adjbc}
The adjoint of Section~\ref{sec:biorth} is fixed by the differential expression (\ref{eq:entadjoint}) together with boundary conditions. Integrating by parts once in the inviscid and twice in the viscous terms, for fields $\mathbf{a}$ and $\mathbf{b}$,
\begin{equation*}
\int_V\big[\mathbf{a}\cdot\mathcal{M}\mathbf{b}-(\mathcal{M}^{\mathsf T}\mathbf{a})\cdot\mathbf{b}\big]\,dV=\oint_{\partial V}\big[-\mathbf{a}\cdot\mathbf{B}_n\mathbf{b}+\mathbf{a}\cdot\mathbf{G}_n(\mathbf{b})-\mathbf{G}_n(\mathbf{a})\cdot\mathbf{b}\big]\,dS,\qquad \mathbf{G}_n(\mathbf{b})=n_j\bar{\mathbf{K}}_{jk}\partial_k\mathbf{b},
\end{equation*}
the bilinear concomitant. The adjoint conditions are those that make it vanish for every $\mathbf{b}$ that satisfies the direct conditions. Take a reacting two-temperature gas at a no-slip, isothermal, non-catalytic wall at rest, with the vibrational temperature held at the wall value. The direct conditions $\tilde{\mathbf{u}}=0$, $\tilde T=\tilde T_v=0$ and $\mathbf{n}\cdot\tilde{\mathbf{J}}_s=0$ make the velocity component of $\mathbf{b}=\tilde{\mathbf{z}}$, its total-energy component $\tilde T/\bar T^2$ and its vibrational component $-\tilde T/\bar T^2+\tilde T_v/\bar T_v^2$ vanish, and the species rows of $\mathbf{G}_n(\mathbf{b})$, which are the diffusion fluxes, vanish as well. The species components $\tilde z_s$ remain free. Term by term:
\begin{enumerate}
\item $\mathbf{a}\cdot\mathbf{B}_n\mathbf{b}$: with $\bar{\mathbf{u}}=\tilde{\mathbf{u}}=0$, $\mathbf{B}_n\mathbf{b}$ has only the momentum entries $\tilde p\mathbf{n}$, so the term vanishes if the velocity component of $\mathbf{a}$ vanishes.
\item $\mathbf{a}\cdot\mathbf{G}_n(\mathbf{b})$: the species rows vanish by the direct condition, the others if the velocity, energy and vibrational components of $\mathbf{a}$ vanish.
\item $\mathbf{G}_n(\mathbf{a})\cdot\mathbf{b}$: only the species components of $\mathbf{b}$ survive, so the term vanishes if the species rows of $\mathbf{G}_n(\mathbf{a})$ vanish.
\end{enumerate}
The adjoint conditions are therefore $\mathbf{z}^\dagger_{\mathbf{u}}=0$, $z^\dagger_{\rho E}=z^\dagger_{\rho e_v}=0$ and $[\mathbf{G}_n(\mathbf{z}^\dagger)]_s=0$, Dirichlet conditions of the same form as the direct ones for velocity and temperatures and a zero adjoint diffusion flux for each species. At an adiabatic wall the energy condition is replaced in both problems by a zero normal flux, and at a catalytic wall the species conditions couple through the linearized surface reaction. Far-field and inflow conditions follow in the same way from the characteristic structure of $\mathbf{B}_n$, incoming characteristics of the direct problem becoming outgoing ones of the adjoint.

\section{Closed-form threshold of a vibrationally excited gas}\label{S-sec:relaxgas}
At high frequency, $ka_f\bar\tau\gg1$, the vibrational temperature does not respond, $\tilde T_v\to0$, and the acoustic wave is that of the frozen gas~\cite{vincenti1965}, with $a_f^2=\gamma_fR\bar T$ and $\gamma_f=1+R/c_v$. Its eigenvector satisfies $\tilde\rho/\bar\rho=\tilde u/a_f$ and, from the adiabatic translational energy equation, $\tilde T/\bar T=(\gamma_f-1)\tilde\rho/\bar\rho$. The two ingredients of the Rayleigh quotient are as follows.
\begin{enumerate}
\item \emph{Energy.} From (\ref{eq:genchu}) with $\tilde T_v=0$, $\bar T\mathcal{B}_2=\frac12\bar\rho|\tilde\rho/\bar\rho|^2[a_f^2+R\bar T+c_v(\gamma_f-1)^2\bar T]$. Since $c_v(\gamma_f-1)=R$, the bracket is $R\bar T(\gamma_f+1+\gamma_f-1)=2\gamma_fR\bar T$, and $\bar T\mathcal{B}_2=\gamma_fR\bar T\bar\rho|\tilde\rho/\bar\rho|^2$.
\item \emph{Source.} From (\ref{eq:relaxsrc}) with $\tilde T_v=0$ and $\tilde Q=\bar\Gamma[\tilde T+(\bar T-\bar T_v)(n_\rho\tilde\rho/\bar\rho+n_T\tilde T/\bar T)]$, the averaged source is $\frac12\mathrm{Re}[(-\tilde T^*/\bar T^2)\,\tilde Q]\,\bar T$, which equals $-\frac12\bar\Gamma(\gamma_f-1)|\tilde\rho/\bar\rho|^2[(\gamma_f-1)\bar T+(\bar T-\bar T_v)(n_\rho+(\gamma_f-1)n_T)]$.
\end{enumerate}
The growth rate is the averaged source divided by twice the averaged energy, the factors $\frac12$ cancelling as in Section~\ref{S-sec:modes}. With $\bar\Gamma=\bar\rho c_{vv}/\bar\tau$ and $\theta=\bar T_v/\bar T$,
\begin{equation*}
\omega_i\bar\tau=\frac{c_{vv}}R\,\frac{\gamma_f-1}{2\gamma_f}\Big[(\theta-1)\big(n_\rho+(\gamma_f-1)n_T\big)-(\gamma_f-1)\Big],
\end{equation*}
which vanishes at $\theta_c=1+(\gamma_f-1)/(n_\rho+(\gamma_f-1)n_T)$, (\ref{eq:relaxcrit}). Row~14 of Table~\ref{S-tab:verify} compares it with the numerical dispersion relation.

\subsection{The full dispersion relation and the Routh--Hurwitz proof}\label{S-sec:rh}
The result is stated in the main paper as the exact threshold (\ref{eq:relaxexact}). This section gives the elimination in full. The high-frequency argument gives the threshold of the acoustic mode at $K=ka_f\bar\tau\to\infty$. To show that it is the threshold of every mode at every wavenumber, nondimensionalize (\ref{eq:relaxsys}) with $\hat\rho$, $\hat u$, $\hat T$ and $\hat T_v$ the amplitudes of $\tilde\rho/\bar\rho$, $\tilde u/a_f$, $\tilde T/\bar T$ and $\tilde T_v/\bar T$, time in $\bar\tau$, and write $c_*=c_{vv}/R$, $c_v/R=1/(\gamma_f-1)$ and $a_f^2=\gamma_fR\bar T$. For disturbances $\propto e^{st+ikx}$, $s=-i\omega\bar\tau$,
\begin{equation}
\begin{aligned}
&s\,\hat\rho+iK\hat u=0,\qquad s\,\hat u+\frac{iK}{\gamma_f}(\hat\rho+\hat T)=0,\\
&\frac{s\,\hat T}{\gamma_f-1}+iK\hat u=-c_*\,\hat q,\qquad s\,\hat T_v=\hat q,\qquad \hat q=(\hat T-\hat T_v)+(1-\theta)(n_\rho \hat\rho+n_T\hat T).
\end{aligned}
\label{S-a:relaxnd}
\end{equation}
The fourth equation gives $\hat T_v=[\hat T+(1-\theta)(n_\rho \hat\rho+n_T\hat T)]/(s+1)$, so $\hat q=s\,[\hat T+(1-\theta)(n_\rho \hat\rho+n_T\hat T)]/(s+1)$. The first two give $\hat u=is\hat\rho/K$ and $(s^2+K^2/\gamma_f)\,\hat\rho=-(K^2/\gamma_f)\,\hat T$. Inserting these into the energy equation and multiplying by $\gamma_f(\gamma_f-1)(s+1)/s$ leaves, for $s\ne0$, a cubic in $s$. The determinant of the $4\times4$ system, expanded by computer algebra, is proportional to $s\,\mathcal{Q}(s)$ with
\begin{equation}
\mathcal{Q}(s)=s^3+A\,s^2+K^2s+K^2B,\qquad
A=1+c_*(\gamma_f-1)\big[1+n_T(1-\theta)\big],\qquad
B=1+c_*\,\frac{\gamma_f-1}{\gamma_f}\big[1+(n_T-n_\rho)(1-\theta)\big].
\label{S-a:Q}
\end{equation}
The root $s=0$ has $\hat u=0$ and $\hat T=-\hat\rho$, a neutral entropy mode at constant pressure. For a monic cubic $s^3+a_2s^2+a_1s+a_0$ with real coefficients the Routh--Hurwitz conditions for all roots to lie in $\mathrm{Re}\,s<0$ are $a_2>0$, $a_0>0$ and $a_2a_1>a_0$. Here $a_1=K^2>0$, so the conditions are $A>0$, $B>0$ and $A>B$, the wavenumber cancelling from the last. They reduce to $B>0$ and $A>B$, with
\begin{equation*}
A-B=c_*\,\frac{\gamma_f-1}{\gamma_f}\Big[\gamma_f-1-(\theta-1)\big(n_\rho+(\gamma_f-1)n_T\big)\Big].
\end{equation*}
Three facts complete the argument, for $n_\rho\ge0$ and $n_\rho+(\gamma_f-1)n_T>0$.
\begin{enumerate}
\item $A-B$ is linear in $\theta$, positive for $\theta<\theta_c$ and negative for $\theta>\theta_c$, with $\theta_c$ of (\ref{eq:relaxcrit}).
\item $B$ is linear in $\theta$, with $B(1)=1+c_*(\gamma_f-1)/\gamma_f>0$ and $B(\theta_c)=1+c_*(\gamma_f-1)n_\rho/(n_\rho+(\gamma_f-1)n_T)>0$, so $B>0$ on $[1,\theta_c]$. On $0<\theta<1$, $B>0$ when $c_*(\gamma_f-1)(n_\rho-n_T-1)<\gamma_f$, which holds for $n_\rho=2$, $c_*=1$, $\gamma_f=7/5$ and every $n_T\ge0$.
\item At $\theta=\theta_c$, $A=B$ and $\mathcal{Q}(s)=(s+A)(s^2+K^2)$. The relaxation mode is damped at the rate $A$, and the acoustic pair $s=\pm iK$ is neutral and travels at the frozen sound speed, $\omega/k=a_f$, at every wavenumber.
\end{enumerate}
Hence all modes are damped for $\theta<\theta_c$, an acoustic pair crosses the imaginary axis at $\theta=\theta_c$ at every $K$ simultaneously, and no mode becomes unstable first at any intermediate wavenumber. Above the threshold, the expansion $s=iK+\delta$ with $\mathcal{Q}(iK)=K^2(B-A)$ and $\mathcal{Q}'(iK)=-2K^2+2iAK$ gives $\delta=(B-A)/2\,[1+iA/K+O(K^{-2})]$, whose real part $(B-A)/2+O(K^{-2})$ is the high-frequency growth rate above. Its decrease toward long waves, noted in Section~\ref{sec:relax}, follows from the full cubic. Row~31 of Table~\ref{S-tab:verify} checks (\ref{S-a:Q}) against the eigenvalues of the $4\times4$ system, and the Routh--Hurwitz prediction against the sign of the largest growth rate, in 9180 cases.

\subsection{Relation to the classical amplification conditions}\label{S-sec:classicalrelax}
The threshold (\ref{eq:relaxcrit}) is compared here with the conditions of non-equilibrium acoustics. Write $a_T=\partial\ln\tau/\partial\ln T$ and $a_\rho=\partial\ln\tau/\partial\ln\rho$ for the relaxation time. With $\Gamma=\rho c_{vv}/\tau$ the exponents of (\ref{eq:relaxsys}) are $n_\rho=1-a_\rho$ and $n_T=-a_T$, and (\ref{eq:relaxcrit}) reads, with $c_{v\infty}=c_v/R=1/(\gamma_f-1)$,
\begin{equation}
\theta_c=1+\frac{1}{c_{v\infty}n_\rho+n_T}=1+\frac{1}{c_{v\infty}(1-a_\rho)-a_T}.
\label{S-a:thetaclassic}
\end{equation}
\begin{enumerate}
\item \emph{Osipov and Uvarov~\cite{osipov1992}.} For a gas held steady by a pumping power into the vibrational energy and a heat withdrawal $Q$ from the translational energy, both per unit mass, their high-frequency amplification condition, their eq.~(3.6), is $(2c_{v\infty}-a_T)(\varepsilon-\varepsilon_0)/T-\tau\,\partial Q/\partial T-c_{vv}>0$, in units of $k_B/m$. For harmonic oscillators $\varepsilon-\varepsilon_0=c_{vv}(T_v-T)$, and for a heat withdrawal independent of temperature the condition becomes $(\theta-1)(2c_{v\infty}-a_T)>1$. This is~\eqref{S-a:thetaclassic} with $n_\rho=2$, the value for $\tau\propto1/p$ and the one used in Table~\ref{tab:relax}. Their condition contains no density derivative of $\tau$, and the correspondence holds for this value. A temperature-dependent withdrawal adds $\tau\,\partial Q/\partial T$ to the threshold, which the energy method reproduces if the corresponding term is added to $\delta Q$ in (\ref{eq:relaxsys}).
\item \emph{Kogan and Molevich~\cite{kogan1986}.} From their effective heat capacities at low frequency, their eqs.~(6) and~(7), and their high-frequency amplification condition $c_p^0/c_{p\infty}>c_v^0/c_{v\infty}$, their eq.~(11), with $c_{p\infty}-c_{v\infty}=1$ in units of $k_B$ per molecule, one obtains $(1-\theta)(c_{v\infty}a_\rho+a_T)>1$, that is,
\begin{equation*}
\theta>1+\frac{1}{-c_{v\infty}a_\rho-a_T},
\end{equation*}
which for pair collisions, $a_\rho=-1$, is their eq.~(13), $\theta>1+1/(c_{v\infty}-a_T)$. Its denominator is smaller than that of~\eqref{S-a:thetaclassic} by $c_{v\infty}$ for every $a_\rho$, so their threshold is higher. Their energy equation, their eq.~(8), contains a pumping term per molecule in the vibrational energy and no heat removal from the translational energy, whereas (\ref{eq:relaxsys}) and the model of~\cite{osipov1992} are held steady by both. The difference is therefore one of how the non-equilibrium is maintained, which~\cite{osipov1992} and Bauer and Bass~\cite{bauer1973} show to enter the amplification condition. The present derivation does not reproduce their eq.~(13) in detail, and that comparison is left open.
\item \emph{Bauer and Bass~\cite{bauer1973}} express the gain of a pumped two-level gas through its dynamic heat capacities and show that a pumping rate that depends on the population, the temperature or the pressure changes it. They give no closed-form threshold in $T_v/T$.
\item \emph{Wavenumber.} Both~\cite{kogan1986} and~\cite{osipov1992} give the condition in the high-frequency and the long-wave limits separately. Section~\ref{S-sec:rh} shows that, for (\ref{eq:relaxsys}), the high-frequency condition is the threshold at every wavenumber.
\end{enumerate}

\section{The horizontal Rijke tube in the exergy norm}\label{S-sec:rijke}
This section supports Section~\ref{sec:rijke}. Juniper~\cite{juniper2011} writes the acoustic equations of the horizontal Rijke tube in the scales $u_0$ for velocity, $\bar p\gamma\mathrm{Ma}$ for pressure, $L_0$ for length, $L_0/\bar c$ for time and $\bar\rho u_0^2$ for energy per unit volume, with $u_0=\mathrm{Ma}\,\bar c$ the mean-flow speed. The heat release at the wire then enters the pressure equation as the source $q_s(x,t)=\frac{\sqrt3}{2}\beta_h\,[u_f(t)-\tau_d\,\partial_tu_f(t)]\,\delta(x-x_f)$, linearized in the velocity $u_f$ at the wire and in the delay, and the acoustic energy is $E_a=\frac12\int(u^2+p^2)\,dx$.

\emph{Acoustic part of the norm.} With these scales $\frac12\bar\rho\tilde u^2+\tilde p^2/(2\bar\rho\bar c^2)=\bar\rho u_0^2\,\frac12(u^2+p^2)$, because $(\bar p\gamma\mathrm{Ma})^2/(\bar\rho\bar c^2\cdot\bar\rho u_0^2)=(\gamma\bar p/\bar\rho\bar c^2)^2=1$. The acoustic part of $\bar T\mathcal{B}_2$ is therefore Juniper's $E_a$, and the Rayleigh term $\int p\,q_s\,dx$ is the acoustic part of the heat-release source (\ref{eq:heatsrc}), by $\tilde T/\bar T=(\gamma-1)\tilde p/(\gamma\bar p)+\tilde s/c_p$.

\emph{Entropic part.} In a uniform base state at zero Mach number the entropy equation reads $\partial_t\tilde s+u_0\partial_x\tilde s=R\,\tilde{\dot q}/\bar p$~\cite{nicoud2005}. The pressure source is $(\gamma-1)\tilde{\dot q}$, so in Juniper's scales $\partial_t\tilde s+\mathrm{Ma}\,\partial_x\tilde s=R\gamma\mathrm{Ma}\,q_s/(\gamma-1)$. With $s_*=(\gamma-1)\tilde s/(R\gamma\mathrm{Ma})$,
\begin{equation*}
\partial_ts_*+\mathrm{Ma}\,\partial_xs_*=q_s,\qquad \frac{\bar\rho\bar T\tilde s^2}{2c_p}=\bar\rho u_0^2\,\frac{s_*^2}{2(\gamma-1)},
\end{equation*}
the second because $c_p=\gamma R/(\gamma-1)$ and $\bar p/(\bar\rho u_0^2)=1/(\gamma\mathrm{Ma}^2)$. The acoustic equations contain no $\tilde s$ in a uniform base state at zero Mach number, so the coupling is one-way and the acoustic eigenvalues are unchanged. For a normal mode $\propto e^{-i\omega t}$, with $\hat q_s=\frac{\sqrt3}{2}\beta_h(1+i\omega\tau_d)\hat u_f$ the amplitude of the source,
\begin{equation*}
\hat s_*(x)=\frac{\hat q_s}{\mathrm{Ma}}\,\Theta(x-x_f)\,e^{i\omega(x-x_f)/\mathrm{Ma}},\qquad E_s=\frac{1}{2(\gamma-1)}\int_{x_f}^1|\hat s_*|^2dx ,
\end{equation*}
with $\Theta$ the Heaviside function.
Multiplying the entropy equation by $\hat s_*^*/(\gamma-1)$ and integrating, with the source evaluated at the mean of the values on either side of the jump, gives
\begin{equation*}
2\omega_i\,E_s=\frac{|\hat q_s|^2}{2(\gamma-1)\mathrm{Ma}}-\frac{\mathrm{Ma}\,|\hat s_*(1)|^2}{2(\gamma-1)},
\end{equation*}
the entropic source at the wire minus the flux out of the tube. Added to the acoustic budget $2\omega_i\,E_a=\mathrm{Rayleigh}-\mathrm{damping}$ of Juniper's eq.~(2.22), it gives the budget of the full mode in the exergy norm. Since $|\hat q_s|^2/\mathrm{Ma}^2$ multiplies $E_s$, the ratio $E_s/E_a$ scales as $\mathrm{Ma}^{-2}$, modified by the factor $\int e^{-2\omega_i(x-x_f)/\mathrm{Ma}}dx$, which exceeds $1-x_f$ for a decaying mode. Row~36 of Table~\ref{S-tab:verify} reports the checks; the program is \texttt{rijke.f90}.

\section{The Rayleigh--B\'enard bound in the exergy weight}\label{S-sec:rb}
Section~\ref{sec:cases} states that the weight $\lambda=c_p/\bar T$ gives $\Ra_E^2\simeq4\Ra_c(g\alpha)^2\bar Td^4/(c_p\nu\kappa)$. The derivation is as follows. The energy bound is $\Ra_E(\lambda)=4x\Ra_c/(1+x)^2$ with $x=\lambda\beta/(g\alpha)$. With $\lambda=c_p/\bar T$ and $\beta=\Ra\,\nu\kappa/(g\alpha d^4)$, $x=\chi\Ra$ with
\begin{equation*}
\chi=\frac{c_p\,\nu\kappa}{\bar T(g\alpha)^2d^4},
\end{equation*}
so the weight depends on the Rayleigh number itself. Stability is guaranteed for $\Ra<\Ra_E(\lambda(\Ra))$, and the largest such $\Ra$ solves $\Ra=4\chi\Ra\,\Ra_c/(1+\chi\Ra)^2$, that is, $(1+\chi\Ra_E)^2=4\chi\Ra_c$, or
\begin{equation*}
\Ra_E=\frac{2\sqrt{\chi\Ra_c}-1}{\chi}\simeq2\sqrt{\frac{\Ra_c}{\chi}}\qquad(\chi\Ra_c\gg1),
\end{equation*}
which is the stated result. For water at $\bar T=293$\,K in a 1\,cm layer, $\chi\approx50$, $\Ra_E\approx7.3$ and $x=\chi\Ra_E\approx360$, so the approximation $x\gg1$ is self-consistent. At $\Ra=\Ra_c$ the ratio of the exergy weight to the symmetrizing weight is $x=\chi\Ra_c\approx3.3\times10^4$, the factor quoted in the paper. Row~11 of Table~\ref{S-tab:verify} evaluates the closed form.

\section{Supplementary details to Sections~\ref{sec:theory} and~\ref{sec:lst}}\label{S-sec:supp}
\subsection{Canonical dissipative structures}\label{S-sec:dissipative}
Table~\ref{S-tab:dissipative} lists the canonical instabilities referred to in Section~\ref{sec:linreg} as dissipative structures, with the gradient that drives each and the transport that the structure enhances.

\begin{table}[h]
\centering
\caption{Canonical instabilities as dissipative structures.}
\label{S-tab:dissipative}
\small\begin{tabular}{@{}p{0.22\linewidth}p{0.25\linewidth}p{0.45\linewidth}@{}}
\toprule
\textbf{Flow} & \textbf{Driving gradient} & \textbf{Structure and enhanced transport} \\ \midrule
Rayleigh--B\'enard & $\Delta T$ across layer & Rolls (hexagons when non-Boussinesq or Marangoni); heat flux \\
Taylor--Couette & Differential rotation & Toroidal Taylor vortices; angular momentum \\
Shear layer & $\Delta U$ & Kelvin--Helmholtz roll-up; momentum mixing \\
Turbulence & Large energy injection & Multiscale cascade to the Kolmogorov scale \\ \bottomrule
\end{tabular}
\end{table}

\subsection{The kinetic norm in Grad's thirteen-moment description}\label{S-sec:grad13}
In Grad's thirteen-moment description~\cite{grad1949} the non-hydrodynamic part of a disturbance is carried by the viscous stress $\tilde{\boldsymbol{\tau}}$, symmetric and traceless for a monatomic gas, and the heat-flux vector $\tilde{\mathbf{q}}$,
\begin{equation}
\phi_\perp=-\frac{\tilde{\boldsymbol{\tau}}:\mathbf{c}\mathbf{c}}{2\bar pR\bar T}+\frac{\tilde{\mathbf{q}}\cdot\mathbf{c}}{\bar pR\bar T}\Big(\frac{|\mathbf{c}|^2}{5R\bar T}-1\Big),\qquad
k_B\int M\,|\phi_\perp|^2\,d^3\mathbf{v}=\frac{\tilde{\boldsymbol{\tau}}^*:\tilde{\boldsymbol{\tau}}}{2\bar p\bar T}+\frac{2\,|\tilde{\mathbf{q}}|^2}{5\bar pR\bar T^2},
\label{S-a:grad13}
\end{equation}
with $\bar p=\bar\rho R\bar T$, and with $\tilde{\boldsymbol{\tau}}=-m\int\big(\mathbf{c}\mathbf{c}-\tfrac13|\mathbf{c}|^2\mathbf{I}\big)\tilde f\,d^3\mathbf{v}$ and $\tilde{\mathbf{q}}=\int\tfrac12m|\mathbf{c}|^2\mathbf{c}\,\tilde f\,d^3\mathbf{v}$ the viscous stress and the heat flux of the disturbance, the moments of $\tilde f$ that complete~(\ref{eq:hdecomp}). Both terms are orthogonal to the collision invariants, and the cross term vanishes by parity in $\mathbf{c}$. The kinetic norm thus adds to the continuum one the stress and heat-flux disturbances, weighted by the inverse base pressure. In the continuum limit these are slaved to the gradients of the hydrodynamic disturbances, $\tilde{\boldsymbol{\tau}}=\mu\big[\nabla\tilde{\mathbf{u}}+(\nabla\tilde{\mathbf{u}})^\mathsf{T}-\tfrac23(\nabla\cdot\tilde{\mathbf{u}})\mathbf{I}\big]$ and $\tilde{\mathbf{q}}=-\kappa\nabla\tilde T$, so that the added norm is of relative order $\Kn^2$, and it becomes comparable with the hydrodynamic part only when $\Kn$ is no longer small.

\subsection{The damped Mathieu oscillator}\label{S-sec:mathieu}
The three properties of Floquet budgets stated in Section~\ref{sec:floquet} are illustrated on the simplest periodic system that exhibits them, chosen for this purpose because its Floquet exponents can be computed to machine precision and compared directly with the period-averaged quotient. This is the damped Mathieu oscillator~\cite{mathieu1868} $\ddot x+\gamma\dot x+(1+\varepsilon\cos2t)x=0$, measured in the energy $E=\frac12(\dot x^2+x^2)$, a one-degree-of-freedom model of parametric forcing by a periodic base state. The parametric term $-\varepsilon\cos(2t)\,x\dot x$ is the production. The period-averaged quotient~(\ref{eq:floquetbudget}) was found to equal $\sigma_r$ of the monodromy operator to $10^{-13}$ in every case computed. At $(\gamma,\varepsilon)=(0.1,0.5)$, the instantaneous quotient ranges over $[-0.101,0.203]$ and averages to $\sigma_r=0.0742$, so the mode is unstable although it decays during part of each cycle. At $(\gamma,\varepsilon)=(0.3,0.5)$ it ranges over $[-0.300,0.125]$ and averages to $\sigma_r=-0.0254$, so the mode is stable in the Floquet sense although the disturbance grows during part of each cycle.

\subsection{A check of the entropy-variable adjoint}\label{S-sec:adjcheck}
The properties of the inviscid part of (\ref{eq:entadjoint}) were checked for a single-species gas on a strongly non-uniform periodic base state, $\bar\rho=1+0.3\sin y$, $\bar U=0.8\cos y$, $\bar T=1+0.4\cos2y+0.1\sin y$, for which Fourier collocation confirmed $\langle\mathbf{a},\mathcal{M}_\mathrm{inv}\mathbf{b}\rangle=\langle(-\mathcal{M}_\mathrm{inv}-\partial_y\mathbf{B}_y)\mathbf{a},\mathbf{b}\rangle$ and $\langle\mathbf{b},\mathcal{M}_\mathrm{inv}\mathbf{b}\rangle=-\frac12\langle\mathbf{b},(\partial_y\mathbf{B}_y)\mathbf{b}\rangle$ to round-off, $10^{-14}$--$10^{-13}$, for smooth fields $\mathbf{a},\mathbf{b}$ with $16\le N\le128$.

\section{Remarks on the applications}\label{S-sec:appremarks}
\subsection{The streamwise-independent optimum of plane Couette flow}
That the energy optimum of plane Couette flow (Section~\ref{sec:pcouette}) is streamwise independent has been questioned, on the argument that streamwise-independent disturbances decay eventually even when their energy grows initially, which would make Orr's two-dimensional value the threshold for asymptotic energy stability~\cite{falsaperla2021}. $\Rey_E$ as defined in the main paper is the threshold for \emph{monotonic} decay, and the numerical abscissa crosses zero at $20.67$ irrespective of that argument.

\subsection{Floquet analysis of Stokes layers}
The flat Stokes layer of Section~\ref{sec:stokes} also served Thomas, Blennerhassett, Bassom and Davies~\cite{thomas2015} as the test case for Floquet analysis of Stokes layers under high-frequency perturbations.

\subsection{Receptivity of the second mode}
The amplitude with which the second mode reaches the lower branch of the neutral curve of Section~\ref{sec:mack} is set upstream, where modes F and S are excited near the leading edge~\cite{fedorov2022} and mode F synchronizes with mode S~\cite{fedorov2011}. In the present framework receptivity enters through the adjoint of step~6 in the exergy metric, the receptivity coefficient being the exergy inner product of the adjoint eigenfunction with the forcing, and not through the modal budget. A two-mode cross budget near synchronization would make the exchange between modes F and S visible in the exergy norm.

\section{Verification of the main results}\label{S-sec:verify}
Each result of Sections~\ref{sec:theory} and~\ref{sec:cases} of the main paper that does not follow from a cited source was checked independently by a Fortran~90 program with LAPACK, in double precision, or in quadruple precision where cancellation demands it, with randomized disturbances. Derivatives are complex-step derivatives, exact to rounding, and velocity moments are evaluated by Gauss--Hermite quadrature, which is exact for the polynomial moments involved. Table~\ref{S-tab:verify} lists the checks and their outcomes. Rows 1--25 follow the order of the text, rows 26--29 test the viscous and source parts of the theory and the kinetic bound~(\ref{eq:kabsc}), and row 30 verifies the second-mode neutral curve of Section~\ref{sec:mack}. Rows~31 and~32 were added in revision and check the Routh--Hurwitz threshold~(\ref{eq:relaxexact}) and the difference of weights~(\ref{eq:weightdiff}). Row~38 checks Bertolotti's flat plate of Section~\ref{sec:bertolotti}, whose base-flow, stability and budget solvers were written in Python for that section, by closure and against Bertolotti~\cite{bertolotti1998}. \new{Row~39 checks Malik's second mode at $\mathrm{Ma}=10$ of Section~\ref{sec:mack}.} The rows are of three kinds. Rows 1--9, 11, 14, 16--18, 23 and 26--32 verify a derivation independently of the way it was obtained. Rows 10, 20, 22, 25 and~30 reproduce published results and so test the solvers. Rows 12, 13, 15, 19, 21 and~24 check identities, exact by construction, and so measure only the internal consistency of the implementation and the accuracy of eigenvectors and quadratures.

{\footnotesize
\begin{longtable}{@{}>{\raggedright\arraybackslash}p{0.03\linewidth}>{\raggedright\arraybackslash}p{0.26\linewidth}>{\raggedright\arraybackslash}p{0.32\linewidth}>{\raggedright\arraybackslash}p{0.28\linewidth}@{}}
\caption{Verification of the results of Sections~\ref{sec:theory} and~\ref{sec:cases}.} \label{S-tab:verify}\\
\toprule
& \textbf{Result} & \textbf{Check} & \textbf{Outcome} \\ \midrule
\endfirsthead
\toprule
& \textbf{Result} & \textbf{Check} & \textbf{Outcome} \\ \midrule
\endhead
1 & Generalized Chu energy~(\ref{eq:genchu}) & Hessian of $\eta$ in quadruple precision, transformed to primitive variables: one species; binary mixture; binary mixture with frozen vibration & Max.\ rel.\ error $6.3\times10^{-15}$, $1.1\times10^{-15}$, $4.9\times10^{-16}$ \\
2 & Entropy variable of $\rho e_v$ in~(\ref{eq:entvar}) & Complex-step gradient of $\eta$, quadruple precision & $z_{\rho e_v}=1/T-1/T_v$ to $2\times10^{-33}$ \\
3 & Symmetry of $\mathbf{B}_j=\partial\mathbf{F}_j/\partial\mathbf{z}$ & Complex-step Jacobians, single species, three velocity components, 200 random states & $|\mathbf{B}_y-\mathbf{B}_y^{\mathsf T}|/|\mathbf{B}_y|\le1.8\times10^{-15}$ \\
4 & Inviscid production of~(\ref{eq:master}), parallel shear flow, uniform $\bar\rho,\bar T$ & $-\frac12\tilde{\mathbf{z}}\cdot(\partial_y\mathbf{B}_y)\tilde{\mathbf{z}}$ against $-\bar\rho \bar U'\tilde u\tilde v/\bar T$ & $6\times10^{-16}$ \\
5 & Proposition, chemistry, and~(\ref{eq:chemsrc}) & $\mathrm{A_2}\rightleftharpoons2\mathrm{A}$, ideal mixture, $\varpi^f=AT^{-1.6}e^{-113200/T}c_{\mathrm{A_2}}$, $\rho_{\mathrm{A_2}}=0.01$\,kg\,m$^{-3}$, $\bar T=6000$\,K; 200 random disturbances per base state & (\ref{eq:chemsrc}) agrees with direct evaluation to $1.7\times10^{-13}$ \\
& & Eigenvalues of the symmetric part of $\tilde{\mathbf{z}}\cdot\mathbf{S}_1$ & Equilibrium: $\le0$ (two zero to round-off). Dissociating ($\bar a=3.2$) and recombining ($\bar a=-3.2$) bases: one positive eigenvalue each \\
6 & Proposition, relaxation, and~(\ref{eq:relaxsrc}) & N$_2$-like gas, Millikan--White $\tau$, $\bar\rho=0.01$\,kg\,m$^{-3}$; 200 random disturbances per base state & (\ref{eq:relaxsrc}) agrees to $3.6\times10^{-13}$ \\
& & Eigenvalues as in row 5 & $(\bar T,\bar T_v)=(3000,3000)$\,K: $\le0$. Post-shock $(6000,1500)$\,K and expansion $(1500,4000)$\,K: one positive eigenvalue each \\
7 & Kinetic gradient terms~(\ref{eq:gradM}) & Complex-step $\partial_y(-\ln M)$ with $\bar\rho(y),\bar U(y),\bar T(y)$ & $2\times10^{-13}$ \\
8 & Kinetic streaming production on hydrodynamic disturbances, and~(\ref{eq:compprod}) & Gauss--Hermite velocity moments of~(\ref{eq:kmaster}) against the continuum inviscid production with $\bar\rho(y),\bar U(y),\bar T(y)$ & $6.6\times10^{-12}$; against~(\ref{eq:compprod}) $5.5\times10^{-14}$ \\
9 & $\bar T\mathcal{H}_2=\mathcal{E}_\mathrm{Chu}$ (monatomic gas) & Gauss--Hermite moments & $3.8\times10^{-15}$ \\
10 & $\Rey_E$ of plane Couette and Poiseuille flows & Chebyshev collocation ($N=80$) of~(\ref{eq:couette}) and~(\ref{eq:poiseuille}), $\alpha=0$, optimized over $\beta$ & $20.668$ at $\beta=1.558$; $49.622$ at $\beta=2.044$ \\
11 & Water-layer estimate $\Ra_E\lesssim7$ & Closed form with $g\alpha=2.03\times10^{-3}$, $\bar T=293$\,K, $d=1$\,cm & $\Ra_E=7.29$; weight ratio at onset $3.3\times10^4$ \\
12 & Budget~(\ref{eq:TSbudget}) of the Tollmien--Schlichting wave & Orr--Sommerfeld, Chebyshev collocation $N=100$, Clenshaw--Curtis quadrature & $c$ of~\cite{orszag1971} to 8 digits; $(\mathcal{P}-\mathcal{D})/2\mathcal{E}=\omega_i$ to $2.9\times10^{-8}$, a consistency check of eigenvector and quadrature, since~(\ref{eq:rayleighq}) is an identity \\
13 & Rayleigh-quotient identity for~(\ref{eq:relaxsys}) & All four modes, $10^{-2}\le ka_f\bar\tau\le10^2$, $\frac14\le\theta\le4$, $0\le n_T\le11.9$ & Agreement to $3.9\times10^{-15}$; no growth for $\theta\le1$ \\
14 & Closed form~(\ref{eq:relaxcrit}) & Growth rate at $ka_f\bar\tau=10^3$; onset by bisection in $\theta$ over all modes, growth tolerance $10^{-10}$ & Six digits; onset equals~(\ref{eq:relaxcrit}) at every wavenumber, Table~\ref{tab:relax}; proved in row~31 \\
15 & Spatial budget~(\ref{eq:spatialbudget}) & Spatial TS mode, plane Poiseuille, $\Rey=10^4$, $\omega=0.2375265$; secant in complex $\alpha$ on the Orr--Sommerfeld operator, $N=100$ & $-\alpha_i$ to $5.6\times10^{-8}$; $1.8\times10^{-8}$ with the residual $\omega_i=3.4\times10^{-10}$ retained \\
16 & Entropy-variable adjoint~(\ref{eq:entadjoint}), inviscid part & Single species, non-uniform periodic $\bar\rho,\bar U,\bar T$, Fourier collocation $16\le N\le128$, weak form on smooth fields & Transpose and production identities to $2.6\times10^{-13}$ \\
17 & Time-dependence term~(\ref{eq:dtA0}) & Single species, base $\bar\rho(t),\bar u(t),\bar T(t)$, fourth-order differences & $6.4\times10^{-11}$ \\
18 & Kinetic trajectory form in~(\ref{eq:kmaster}), time part & Pointwise in velocity & $4\times10^{-16}$ \\
19 & Period-averaged budget~(\ref{eq:floquetbudget}) & Damped Mathieu oscillator, monodromy by RK4, six $(\gamma,\varepsilon)$ pairs & $\sigma_r$ reproduced to $4\times10^{-15}$; intracyclic growth in a Floquet-stable case \\
20 & Stokes-layer Floquet exponent,~(\ref{eq:stokes}) & Monodromy as product of sub-period propagators (Magnus, [13/13] Pad\'e exponential), restarted Arnoldi; $(N,Y,n_t)=(100,30,2000)$ and $(120,40,3000)$ & $\sigma(0.38,708)$ agrees to $10^{-5}$ between the two; neutral $\Rey=709.11$, $708.69$, $708.99$ at $\alpha=0.37$, $0.375$, $0.38$, against $708$~\cite{blennerhassett2002} \\
21 & Period-averaged budget, Table~\ref{tab:stokes} & Instantaneous $dE/d\tau=P-D$ along the Floquet mode; period averages & $\sigma_r$ to $7\times10^{-7}$; $dE/d\tau$ balance to $2\times10^{-6}$ \\
22 & Linearized compressible equations and solver & Couette eigenvalues of~\cite{hu1998}, six modes, $N=160$ and $240$ & $|\Delta c|\le1\times10^{-11}$ for their Table~II, $\le6\times10^{-10}$ for their Table~III (published to nine digits) \\
23 & Production~(\ref{eq:thermprod}) & $-\frac12\tilde{\mathbf{z}}\cdot(\partial_y\mathbf{B}_y)\tilde{\mathbf{z}}$ with $\bar U(y),\bar\rho(y),\bar T(y)$, 200 random states & General closed form $2\times10^{-11}$; (\ref{eq:thermprod}) at uniform pressure $7\times10^{-12}$ \\
24 & Budget closure, Table~\ref{tab:compbudget} & $2\omega_i\mathcal{E}=\mathcal{P}_U+\mathcal{P}_T-\mathcal{D}+\mathcal{K}(+\mathcal{N})$ from eigenvectors, $\tilde{\mathbf{G}}=\bar{\mathbf{K}}\partial\tilde{\mathbf{z}}+\mathbf{K}_1\partial\bar{\mathbf{z}}$ & Couette $\le1\times10^{-9}$; Mack mode $6\times10^{-10}$ with the non-parallel term \\
25 & Boundary-layer solver & Malik's case~3 (temporal, $\mathrm{Ma}=2.5$) and case~6 (spatial, $\mathrm{Ma}=4.5$)~\cite{malik1990} & $\omega$ to $7\times10^{-7}$; $\alpha$ to $7\times10^{-7}$ of~\cite{tumin2007} \\
26 & Source part of~(\ref{eq:entadjoint}): Onsager symmetry of $\mathbf{C}=\partial\mathbf{S}/\partial\mathbf{z}$ & Bases of rows 5 and 6 & Symmetric at equilibrium, to $1\times10^{-7}$ (chemistry) and $5\times10^{-22}$ (relaxation); asymmetry of order one away from it \\
27 & Viscous part of~(\ref{eq:entadjoint}) and of~(\ref{eq:master}): $\mathbf{K}$ in entropy variables & $15\times15$ matrix of $\mathbf{K}_{jk}$ from the Navier--Stokes--Fourier fluxes, 200 random states & Symmetric to $2\times10^{-16}$; smallest eigenvalue $\ge-4\times10^{-16}$ of the largest \\
28 & Dissipation term of~(\ref{eq:master}) & $\partial\tilde{\mathbf{z}}\cdot\bar{\mathbf{K}}\partial\tilde{\mathbf{z}}$ against $\Phi(\tilde{\mathbf{u}})/\bar T+k|\nabla \tilde T|^2/\bar T^2$; divergence-free Fourier modes & $5\times10^{-16}$; reduction to $\mu|\nabla\tilde{\mathbf{u}}|^2/\bar T$ to $7\times10^{-16}$ \\
29 & Inviscid bound~(\ref{eq:kabsc}) & Hermitian part of the BGK operator in the $1/M$ norm, zero wavenumber, $8^3$ Gauss--Hermite velocities, $|\bar U'|=1$ & Numerical abscissa $\ge\frac12$ for all $\nu_\mu$: $8.49$, $7.59$, $0.554$, $0.505$, $0.5005$ at $\nu_\mu=10^{-1}$ to $10^{3}$ \\
30 & Neutral curve, Section~\ref{sec:mack} & Continuation in $(\Rey,\alpha)$, $N=160$, $|\omega_i|<10^{-12}$ at every point; wind-tunnel flows at $T_\mathrm{st}=311$ and $329$\,K & Nose $\Rey=241$ against $235$~\cite{mack1984}; $3018<\Rey<3803$ against $3020<\Rey<3800$ at $F=0.6\times10^{-4}$~\cite{malik2007}; budget closes to $10^{-5}$ along the curve \\
31 & Routh--Hurwitz threshold,~(\ref{eq:relaxexact}) and \S\ref{S-sec:rh} & Eigenvalues of the $4\times4$ system against $\{0\}\cup\{$roots of $\mathcal{Q}\}$; sign of the largest growth rate against $B>0$, $A>B$; $\frac14\le\theta\le4$, $10^{-2}\le K\le10^3$, three $(n_\rho,n_T)$ pairs & Roots to $2\times10^{-12}$; prediction correct in all 9180 cases, including $\theta=\theta_c(1\pm10^{-6})$ \\
32 & Difference of weights~(\ref{eq:weightdiff}) & BGK Chapman--Enskog base, $10^3$-point Gauss--Hermite moments, 200 random hydrodynamic disturbances, $\varepsilon=10^{-2},10^{-3},10^{-4}$ & $|E_{\bar f}-E_M+\mathcal{P}/\nu_\mu|\le5.1\,\varepsilon^2E_M$ \\
33 & Kinetic budget of the Tollmien--Schlichting wave, Table~\ref{tab:kbudget} & kLST code of~\cite{theofilis2026kLST}, BGK and full hard-sphere operators, $\mathrm{Ma}=0.1$, 97 LGL points, $20^3$ velocity nodes; Rayleigh quotient of each operator part on the eigenvector & Budget closes to $2\times10^{-9}$ (BGK) and $3\times10^{-8}$ (full); $\mathcal{D}_c=\mathcal{D}$ to four digits \\
34 & Kinetic budgets at finite Knudsen number, Table~\ref{tab:kbudgetKn} & As row 33 for $\Rey=10^3$ to 3; Orr--Sommerfeld reference by Chebyshev collocation, $N=100$ & Kinetic budgets close to $3\times10^{-8}$, Orr--Sommerfeld budgets to $6\times10^{-8}$ \\
35 & Departure from local equilibrium in the $\mathrm{Ma}=8$ shock, Table~\ref{tab:shock} & Moments, relative entropy and Grad estimate from the converged distribution of~\cite{theofilis2026sw}, $48^3$ nodes & Ahead of the shock, where $H<10^{-3}$, $H$ and its quadratic part agree to $2\%$ \\
36 & Horizontal Rijke tube, Table~\ref{tab:rijke} & Juniper's linearized model, $N=3$ and 10; transient gain by eigen-decomposition and singular values of $e^{Lt}$, $0\le t\le10$; entropy disturbance of the least stable mode in closed form & $G_{\max}=1.5178$ and $1.5880$ against $1.518$ and $1.588$~\cite{juniper2011}; acoustic budget closes to $1.3\times10^{-15}$, full exergy budget to $4.5\times10^{-15}$ \\
37 & Kinetic norm split~(\ref{eq:kpyth}) and Grad example~\eqref{S-a:grad13} & Exact Gaussian moments of a Maxwellian (SymPy), monatomic gas & $\phi_\perp$ orthogonal to the collision invariants, stress--heat cross term zero, norm coefficients $1/(2\bar p\bar T)$ and $2/(5\bar pR\bar T^2)$ exact; hydrodynamic part equal to $\tilde{\mathbf{w}}\cdot\bar{\mathbf{A}}^{-1}\tilde{\mathbf{w}}$ of the monatomic entropy, difference identically zero \\
38 & Bertolotti's flat plate, Table~\ref{tab:bertolotti} & Two-temperature similarity base flows; six-variable linearized equations derived with SymPy, Chebyshev collocation on 101 and 161 points; spatial march in $\Rey$; budget of the temporal mode at every station and Gaster integration & Wall temperatures of~\cite{bertolotti1998} to $1.5\%$, edge state to $0.2\%$; equilibrium amplification within $6\%$ of~\cite{bertolotti1998}; eigenvalues converged to $10^{-6}$; budget closes to $8\times10^{-4}$ of the production; integrated budget equals the spatial $\ln(A/A_0)$ to $0.03$\new{; peaks of $|\tilde u|$ and $|\tilde T|$ of his figure~11 to $5\%$; source and $\bar T_v'$ coupling removed change $A/A_0$ by less than $0.1\%$} \\
\new{39} & \new{Second mode at $\mathrm{Ma}=10$, test case 4 of~\cite{malik1990}, Section~\ref{sec:mack}} & \new{Cooled-wall similarity base flow, Chebyshev collocation on 161 and 201 points, budget of the temporal mode} & \new{Eigenvalue $0.0974339+0.0020772\,i$, against $0.0974837+0.0020304\,i$ of~\cite{malik1990}; amplitude functions agree with his figure~4 to the digitization accuracy, $0.05$; eigenvalue and budget terms unchanged to eight digits between grids; budget closes to $3\times10^{-9}$} \\
\bottomrule

\end{longtable}}

Rows 26--28 close the gaps left by the earlier checks: the viscous and source parts of~(\ref{eq:entadjoint}), which are symmetric and transposed by construction, and the dissipation term of~(\ref{eq:master}), which rests on the symmetric positive semidefinite form of the diffusive fluxes in entropy variables~\cite{hughes1986,giovangigli1999}, were confirmed directly. Row~29 confirms~(\ref{eq:kabsc}) on a discrete-velocity BGK operator. Its abscissa tends to the bound $\frac12|\bar U'|$ as the collision frequency grows and exceeds it at low collision frequency, where the velocity tails contribute, as Section~\ref{sec:kRO} states. Proposition~\ref{prop:sources} is proved in Section~\ref{sec:sources}; rows 5, 6 and 26 confirm it on examples but are not a substitute for the proof. Three statements remain arguments rather than checked results: the uniformity in velocity of the difference between the weights $1/M$ and $1/\bar f$, which is derived and checked to $O(\varepsilon^2)$ on hydrodynamic disturbances (row~32) but is non-uniform in the tails, the estimate $G_{\max}-1=O(\mathrm{Ma}\,\Kn)$ below $\Rey_E$, the hypocoercive functional, and the norm inside a kinetic shock. The programs are kept with the manuscript in the directory \texttt{verification}, whose \texttt{README.md} maps each program to the rows of Table~\ref{S-tab:verify}.

Table~\ref{S-tab:mainstatus} classifies the main results of the paper as exact, theorems, asymptotic estimates, numerical findings or open questions.

\begin{table}[h]
\centering
\caption{Status of the main results.}
\label{S-tab:mainstatus}
\footnotesize
\begin{tabular}{@{}>{\raggedright\arraybackslash}p{0.47\linewidth}>{\raggedright\arraybackslash}p{0.47\linewidth}@{}}
\toprule
\textbf{Result} & \textbf{Status} \\ \midrule
Generalized Chu energy~(\ref{eq:genchu}); symmetry of $\mathbf{B}_j$ & Exact \\
Master balance~(\ref{eq:master}) & Exact for the linearized dynamics under (H1)--(H5) of Section~\ref{sec:bregman} \\
Proposition; source forms~(\ref{eq:chemsrc}), (\ref{eq:relaxsrc}) & Theorem; exact for mass action and Landau--Teller exchange \\
Kinetic balance~(\ref{eq:kmaster}) about $\bar f$ & Exact; collision term sign-definite only about a local Maxwellian \\
Chu energy from the kinetic relative entropy; reduction~(\ref{eq:compprod}) & Exact on local-Maxwellian (hydrodynamic) disturbances \\
Rayleigh-quotient identities~(\ref{eq:rayleighq}), (\ref{eq:floquetbudget}), (\ref{eq:spatialbudget}) & Classical identities; new is the exergy metric ($\int\langle F_x\rangle dy\ne0$ for the spatial form) \\
Kinetic Reynolds--Orr balance~(\ref{eq:kRO}) & Derived for the Chapman--Enskog base in the weight $M^{-1}$; differs from the exact balance at $O(\mathrm{Ma}\,\Kn)$, non-uniformly in velocity; closed with BGK and full operators from $\Kn\approx10^{-5}$ to $3\times10^{-2}$ (Tables~\ref{tab:kbudget} and~\ref{tab:kbudgetKn}) \\
Lower bound~(\ref{eq:kabsc}) on the kinetic numerical abscissa & Theorem under the three hypotheses of Section~\ref{sec:kRO} \\
$G_{\max}-1=O(\mathrm{Ma}\,\Kn)$ below $\Rey_E$ & Asymptotic estimate \\
Threshold~(\ref{eq:relaxexact}) at every wavenumber & Theorem (Routh--Hurwitz, \S\ref{S-sec:rh}); classical in its high-frequency form~\cite{osipov1992} \\
Thermal production in supersonic Couette flow and Mack's second mode & Numerical finding, budgets closed to $10^{-9}$ \\
Uniform kinetic energy-stability bound; norm inside a kinetic shock & Open; departure from local equilibrium in a $\mathrm{Ma}=8$ shock quantified (Table~\ref{tab:shock}) \\
\bottomrule
\end{tabular}
\end{table}
\section{Status of the derivations}\label{S-sec:status}
Table~\ref{S-tab:status} lists each derivation of this supplement with the check applied to it, in the order of the sections. Checks marked P refer to the rows of Table~\ref{S-tab:verify}, which verifies the main paper. The Fortran~90 programs named in the last column are in the directory \texttt{verification}, with a Makefile and a \texttt{README.md} that maps every program to the rows of Table~\ref{S-tab:verify}. They use complex-step derivatives, quadruple precision where cancellation demands it, and Gauss--Hermite quadrature, which is exact for the velocity moments involved.

\begin{table}[h]
\centering
\caption{Derivations and their checks.}
\label{S-tab:status}
\small
\begin{tabular}{@{}p{5.6cm}p{5.6cm}p{4.8cm}@{}}
\toprule
\textbf{Derivation} & \textbf{Check} & \textbf{Program} \\ \midrule
Entropy variables~\eqref{S-a:z}, vibrational component & Complex-step gradient, quadruple precision (P, row 2) & \texttt{chu\_hessian.f90} \\
Availability~\eqref{S-a:avail} & Algebraic, Gibbs--Duhem; consistent with row 1 & -- \\
Generalized Chu energy~\eqref{S-a:genchu1} and vibrational term & Hessian in quadruple precision (P, row 1) & \texttt{chu\_hessian.f90} \\
Symmetry of $\mathbf{B}_j$ & Complex-step Jacobians (P, row 3) & \texttt{symmetrizer.f90} \\
Diffusive fluxes in entropy variables & Symmetry, semidefiniteness and dissipation identity (P, rows 27, 28) & \texttt{dissip.f90} \\
Time-derivative term of the master balance & Fourth-order differences (P, row 17) & \texttt{floquet.f90} \\
Shear production by hand & Complex-step Jacobians (P, row 4) & \texttt{symmetrizer.f90} \\
Thermal production~(\ref{eq:thermprod}) & Against $-\frac12\tilde{\mathbf{z}}\cdot(\partial_y\mathbf{B}_y)\tilde{\mathbf{z}}$ (P, row 23) & \texttt{dissip.f90} \\
Proposition & Proof; examples (P, rows 5, 6, 26) & \texttt{sources.f90} \\
Chemistry and relaxation source forms & Complex-step Jacobians (P, rows 5 and 6) & \texttt{sources.f90} \\
Relative entropy to Chu energy & Gauss--Hermite moments (P, row 9) & \texttt{kinetic.f90} \\
Kinetic time-derivative term & Pointwise in velocity (P, row 18) & \texttt{floquet.f90} \\
$\partial_y(-\ln M)$ and the compressible production & Complex step; Gauss--Hermite moments (P, rows 7 and 8) & \texttt{kinetic.f90} \\
BGK collisional dissipation equals $\Phi/\bar T$ & Gauss--Hermite moments, this supplement & \texttt{kinetic.f90} \\
Inviscid lower bound on the kinetic numerical abscissa & Discrete-velocity BGK operator (P, row 29) & \texttt{dissip.f90} \\
Wall term $\mathcal{D}_w\ge0$ & Quoted~\cite{darrozes1966,sone2007}, not re-derived & -- \\
Normal-mode averaging and the TS budget & Orr--Sommerfeld (P, row 12) & \texttt{ts\_spatial.f90} \\
Spatial budget & Secant in complex $\alpha$ (P, row 15) & \texttt{ts\_spatial.f90} \\
Floquet identity & Mathieu oscillator; Stokes layer (P, rows 19--21) & \texttt{floquet.f90}, \texttt{stokes.f90} \\
Compressible budgets & Hu \& Zhong, Malik, Tumin eigenvalues; closure (P, rows 22, 24, 25) & \texttt{ccouette.f90}, \texttt{blmack.f90} \\
Adjoint in entropy variables & Weak form (P, row 16); viscous and source parts (P, rows 26, 27) & \texttt{adjoint.f90}, \texttt{dissip.f90}, \texttt{sources.f90} \\
High-frequency relaxing-gas threshold & Dispersion relation (P, row 14); proved for all wavenumbers (P, row 31) & \texttt{relax\_gas.f90} \\
Residual term~\eqref{S-a:N} of a non-exact base state & Budget closure of the second mode (P, row 24) & \texttt{blmack.f90} \\
Boundary terms, (H5) & Algebraic, case by case & -- \\
Equilibrium-orthogonality condition & Algebraic; examples (P, rows 5, 6) & \texttt{sources.f90} \\
Difference of the weights $1/M$ and $1/\bar f$ & Gauss--Hermite moments (P, row 32) & \texttt{rh\_weights.f90} \\
Lower bound on the kinetic numerical abscissa & Proof (Lemma); BGK operator (P, row 29) & \texttt{dissip.f90} \\
Energy flux and group velocity & Standard result, quoted & -- \\
Stokes-layer budget & Instantaneous balance (P, row 21) & \texttt{stokes.f90} \\
Adjoint boundary conditions & Algebraic, from the concomitant & -- \\
Dispersion relation~\eqref{S-a:Q} and Routh--Hurwitz threshold & Eigenvalues and stability prediction (P, row 31) & \texttt{rh\_weights.f90} \\
Rayleigh--B\'enard bound in the exergy weight & Closed form (P, row 11) & \texttt{rb\_water.f90} \\
Kinetic budget of an eigenmode & Closure of the four parts on the eigenvector (P, row 33) & kLST code~\cite{theofilis2026kLST}, \texttt{budget} \\
Two-temperature boundary-layer budget & Closure; Bertolotti's amplification (P, row 38) & \texttt{base.py}, \texttt{lst.py}, \texttt{budget.py} (Python) \\
Relation to the classical amplification conditions & Algebraic; equality with~\cite{osipov1992} checked numerically & -- \\
\bottomrule
\end{tabular}
\end{table}

\clearpage

\bibliographystyle{RS}
\bibliography{Theofilis_hydrodynamic_instability_thermodynamics}
\end{document}

%% file: text/introduction.tex
They concern the base state about which the equations are linearized, the norm in which disturbances are measured, and the terms of the disturbance balance credited with their growth. In incompressible flow the norm and the balance are settled by the kinetic energy and the Reynolds--Orr equation, respectively~\cite{reynolds1895,orr1907,serrin1959}. As the scope of flow physics broadens to include compressibility, thermal and chemical non-equilibrium or rarefaction, none of these choices remains obvious. Which norm is physically meaningful when density, temperature, species and internal energies fluctuate together with the velocity? Which terms of the disturbance balance can supply energy, and which can only remove it? Do the answers survive the passage from the Navier--Stokes--Fourier to the Boltzmann description? In global analyses of base states that depend on two or three spatial coordinates, how much of a computed growth rate is due to the physics, and how much to the base state and to the boundary conditions with which the eigenvalue problem is closed? And what do the thermodynamic statements made about instability, namely minimum and maximum entropy production, dissipative structures and excess entropy production~\cite{prigogine1967,glansdorff1971,nicolis1977,prigogine1978,martyushev2006,girimaji2026}, add to the classical energy method?

These questions are answered here in the framework of a single object, the Bregman divergence~\cite{bregman1967} of the entropy, also called the relative entropy~\cite{dafermos1979,diperna1979},
\begin{equation}
\mathcal{B}(\mathbf{w};\bar{\mathbf{w}})\equiv\eta(\mathbf{w})-\eta(\bar{\mathbf{w}})-\frac{\partial\eta}{\partial\mathbf{w}}\Big|_{\bar{\mathbf{w}}}\cdot(\mathbf{w}-\bar{\mathbf{w}})\ \ge0,
\label{eq:bregmanintro}
\end{equation}
where $\mathbf{w}=(\rho_1,\dots,\rho_N,\rho\mathbf{u},\rho E)^{T}$ is the vector of conserved variables of a gas, of partial densities, momentum and total energy per unit volume, $\bar{\mathbf{w}}$ a base state and $\eta(\mathbf{w})=-\rho s$ the mathematical entropy, with $\rho$ the density and $s$ the specific entropy. $\mathcal{B}$ is the amount by which $\eta$ exceeds its tangent plane at $\bar{\mathbf{w}}$. Physically, multiplied by the base temperature $\bar T$, $\mathcal{B}$ is the exergy, or available energy, of the disturbed fluid with the base state as dead state, the work the disturbance could deliver in returning reversibly to the base state~\cite{gibbs1873,bejan2016}. By the Gouy--Stodola theorem~\cite{gouy1889,stodola1927}, $\mathcal{B}$ itself is the entropy that would be produced if the disturbance relaxed irreversibly to the base state. Two qualifications apply. The dead state is the local base state, not a fixed reference environment as in engineering exergy, and the temperature is that of the base state, not the local one. When $\bar T$ varies in space, $\bar T\mathcal{B}$ is a local exergy density whose integral is not the exergy of the flow relative to a single environment, and the balances of $\int\mathcal{B}\,dV$ and $\int\bar T\mathcal{B}\,dV$ differ by a term in $\nabla\bar T$. The former is used here, because it yields the master balance~\eqref{eq:master}. Since $\eta$ is strictly convex wherever matter is thermodynamically stable, $\mathcal{B}$ is non-negative and vanishes only for $\mathbf{w}=\bar{\mathbf{w}}$.

The relative entropy was introduced into the theory of hyperbolic conservation laws by Dafermos~\cite{dafermos1979} and DiPerna~\cite{diperna1979} as the link between the second law of thermodynamics and the evolution of solutions, and underlies the relative-entropy method for their stability and uniqueness~\cite{dafermos2016}. In that tradition it compares two solutions of the same conservation law, typically a smooth one and a weak one, and defines stability as the situation in which solutions with nearby initial data remain close, as exemplified by the weak--strong stability and uniqueness of the theory of conservation laws, a statement about the distance between two solutions rather than about disturbances to a base state. To the author's knowledge, the relative entropy has not been used to provide the disturbance norm and the disturbance balance of hydrodynamic stability theory, about base states that are one- or multi-dimensional, steady, time-periodic or out of thermodynamic equilibrium, in the kinetic as well as in the continuum description. Four results follow as the novel contributions of the present work.

First, the quadratic part of the relative entropy fixes the disturbance norm without free choices. For a single ideal gas, multiplied by the base temperature, it is Chu's energy~\cite{chu1965}, which has so far been justified by the cancellation of pressure-work terms in its balance~\cite{hanifi1996,tumin2001,rowley2004} rather than derived. George and Sujith~\cite{george2011,george2012} showed that Chu's energy defines an inner product in which the equations linearized about a uniform base flow are self-adjoint, and they compared it with the other disturbance energies in use, among them the exact disturbance-energy corollary of Myers for arbitrary steady flows~\cite{myers1991}, and found Myers' energy preferable at low mean-flow Mach number. Myers' energy was extended to chemically non-equilibrium gases by Brear et al.~\cite{brear2012}, who noted that at zero mean flow it reduces to Chu's energy, written in pressure and entropy~\cite{myers1991,brear2012}. With a mean flow, however, the cross term $\tilde\rho\,\bar{\mathbf{u}}\cdot\tilde{\mathbf{u}}$ of Myers' energy is not positive definite, nor are the mass-fraction terms of its reacting extension~\cite{myers1991,brear2012}. Neither energy is therefore a norm, and none has been extended to rarefied flow. In the relative entropy the kinetic energy enters as $\frac12\rho|\mathbf{u}-\bar{\mathbf{u}}|^2$, \eqref{eq:avail}, so that velocity and thermodynamic disturbances decouple at second order, and its quadratic part is positive definite for non-uniform, reacting and rarefied base states alike. It is shown in Section~\ref{sec:theory} that, for reacting mixtures and for gases with a vibrational mode out of equilibrium, the same construction yields a generalized Chu energy, with a mixing-entropy term for every species and a vibrational term weighted by $\bar T/\bar T_v^2$, which reduces to the familiar form only in thermal equilibrium. The Hessian that defines the norm also makes the inviscid flux Jacobians symmetric. This explains why the acoustic exchange cancels identically in this norm, and why only base-state non-uniformity in space or time can produce energy through the inviscid terms.

Second, the disturbance balance in this norm has a short and fixed list of energy sources: base-state gradients in space and time, disturbances of the transport coefficients, and thermochemical source terms. For the last of these a proposition, formulated and proven in what follows, establishes that a thermochemical process is dissipative whenever the base state is in local equilibrium with respect to that process, namely chemical equilibrium for a reaction, equal translational and vibrational temperatures for relaxation, and the explicit source forms show that it can supply energy otherwise. The same statement holds for chemistry, vibrational relaxation and molecular collisions. Base-state non-equilibrium therefore enters stability theory as an energy source of its own, without incompressible counterpart. In a vibrationally excited gas it is the only source, and the energy balance gives the instability threshold in closed form, recovering, for a relaxation time inversely proportional to pressure, the high-frequency amplification condition of non-equilibrium acoustics~\cite{osipov1992}. It is further shown that thermoacoustic instability has the same structure: an unsteady heat release enters the balance through its correlation with the temperature disturbance, which is the extension of Rayleigh's criterion~\cite{rayleigh1878} to entropy disturbances advocated by Nicoud and Poinsot~\cite{nicoud2005} and reduces to Rayleigh's pressure--heat-release correlation for isentropic disturbances. The Rijke tube~\cite{rijke1859}, whose non-normal and nonlinear dynamics were analyzed by Balasubramanian and Sujith~\cite{balasubramanian2008} and by Juniper and co-workers with adjoint sensitivity methods~\cite{juniper2011,magri2013,junipersujith2018}, is thus a source-driven instability of a base state held out of equilibrium by an external supply of energy, as the vibrationally excited gas is.

Third, the quadratic part of the Bregman divergence turns out to provide the same norm in the continuum and in the kinetic description. The quadratic part of the kinetic relative entropy, evaluated on local-Maxwellian disturbances of a monatomic gas and multiplied by the temperature, is exactly Chu's energy, and the streaming production of the kinetic balance reduces on hydrodynamic disturbances to the continuum inviscid production. Continuum and kinetic stability problems are thus measured in one and the same norm, and their exergy budgets can be compared term by term. The comparison shows that viscous dissipation is the collisional dissipation of the slaved non-equilibrium part of the distribution, delayed by a time of the order of the collision time, and that, in the norm weighted by the local Maxwellian, the numerical abscissa of the linearized Boltzmann operator about a sheared Chapman--Enskog base state is bounded below by its inviscid value at every Reynolds and Knudsen number. The local Maxwellian replaces the exact base distribution as weight to $O(\mathrm{Ma}\,\Kn)$, with $\mathrm{Ma}$ the Mach and $\Kn$ the Knudsen number (Section~\ref{sec:kRO}).

Fourth, the norm and the balance are formulated as an algorithm that recovers known linear stability results and, in addition, attributes each growth rate to its sources. The growth rate of every temporal and Floquet mode, and of every spatial mode that carries energy in a definite direction, becomes an exergy budget in this norm, which separates production from dissipation in the Tollmien--Schlichting wave as well as in compressible and thermochemically active flows. The budget complements the biorthogonal decomposition of Salwen and Grosch~\cite{salwen1981} and of Tumin~\cite{tumin2003,tumin2007}, which measures how much of each mode is present, by stating where each mode draws its energy from. The same symmetrization yields the adjoint of the linearized equations almost mechanically, and the inviscid operator turns out to be skew-adjoint apart from a single base-gradient term, which is precisely the production.

The fourth result bears in particular on global linear instability analysis~\cite{theofilis2011}, in which the base state depends on two or three spatial coordinates and the disturbance is resolved in all of them. Global analysis revealed instabilities inaccessible to local theory, such as the stationary three-dimensional global mode of a steady two-dimensional laminar separation bubble, which leaves the separation line unaffected while rendering the reattachment line three-dimensional~\cite{theofilis2000}, and the stationary three-dimensional global mode of the separated interaction of an oblique shock with a laminar boundary layer~\cite{robinet2007}. Its results have, however, remained open to question on two grounds that concern the problem posed rather than its numerical solution, inexact base states and inflow and outflow conditions on a truncated domain, the origin of the debate over physical and ``box'' modes. Both enter the eigenvalue together with the physics, whereas the exergy budget separates them, as a residual term of no physical origin and as an exergy flux through the truncation boundaries, set against a volume production that maps where a physical global mode draws its energy and complements the structural sensitivity~\cite{hill1992,giannetti2007} (Section~\ref{sec:budget}).

These four results do not carry equal weight: the first two rest on a single theorem, from which the third follows in the kinetic description and on which the fourth builds. The central theorem is the master balance~\eqref{eq:master} in the exergy norm, with Proposition~\ref{prop:sources}, under the hypotheses stated in Section~\ref{sec:bregman}. The generalized Chu energy, the source forms of chemistry and relaxation, the kinetic recovery of Chu's energy and the instability threshold of the vibrationally excited gas follow from it exactly. That threshold is classical in its high-frequency form~\cite{osipov1992}, and new are its derivation from the energy balance and its proof at every wavenumber by a Routh--Hurwitz argument. The Rayleigh-quotient identities of Section~\ref{sec:lst} are classical, and new there is the metric that gives their terms a physical meaning. The Maxwellian-weighted kinetic Reynolds--Orr balance and the estimates built on it are asymptotic in $\mathrm{Ma}\,\Kn$, and the lower bound~\eqref{eq:kabsc} on the kinetic numerical abscissa is a theorem under the hypotheses of Section~\ref{sec:kRO}. A uniform kinetic energy-stability bound and the norm inside a kinetic shock are open. The classical functionals recovered in Section~\ref{sec:classical} validate the framework and are not its result. The physical result is that a disturbance can draw energy from the departure of the base state from local thermodynamic equilibrium, as well as from its gradients, and ESM Table~\ref{S-tab:mainstatus} lists the status of each statement. The derivations are given step by step in the electronic supplementary material (ESM), cited as ESM~\S\ref{S-sec:dict} and so on.

Section~\ref{sec:theory} develops the theory for the continuum description of reacting, thermally non-equilibrium gases and the kinetic description of a monatomic gas, the latter extending to polyatomic and reacting gases whose collision operators satisfy an $H$-theorem. Section~\ref{sec:classical} recovers the classical thermodynamic functionals as special cases and states where they are rigorous and where they are heuristic. Section~\ref{sec:lst} recasts linear stability theory in the resulting norm, for steady, unsteady and time-periodic base states, addressing modal and non-modal linear instability. Section~\ref{sec:numerics} states the procedure as an algorithm that runs on top of any continuum or kinetic stability solver, with the details needed to reproduce it, and Section~\ref{sec:cases} applies the framework to canonical problems with exact energy-method results, the time-periodic Stokes layer, supersonic Couette flow, Mack's second mode, a vibrationally excited gas, Bertolotti's supersonic boundary layer with frozen vibrational energy, computed for the present work, and the Rijke tube, and Section~\ref{sec:discussion} discusses what the framework adds and what remains open.

Before discussing the theory one point of caution is in order. The statement that instability drives a flow toward states of maximum dissipation is not a theorem. Maximum-entropy-production arguments remain conjectural~\cite{martyushev2006}, and the answer depends on what is held fixed: in a channel driven at fixed flow rate the turbulent state dissipates more than the laminar one, whereas at fixed pressure gradient the turbulent flow rate, and hence the total dissipation $-(\mathrm{d}p/\mathrm{d}x)\,Q$, is lower. The place of flow instabilities among the regimes of non-equilibrium thermodynamics is taken up in Section~\ref{sec:linreg}.

%% file: text/theory.tex
\section{Theory}\label{sec:theory}\label{sec:background}
All quantities appearing in the paper are collected, with the section in which each is introduced, in the nomenclature that opens the ESM.

\subsection{Linear regime and dissipative structures}\label{sec:linreg}
In a fluid in local thermodynamic equilibrium, the entropy produced per unit volume and time by irreversible processes at each point, the source $\sigma_s$ of the entropy balance, to be defined shortly in~\eqref{eq:entropy}, is a sum of products, $\sigma_s=\sum_i\mathbf{J}_i\cdot\mathbf{X}_i\ge0$, of the irreversible fluxes $\mathbf{J}_i$, namely heat flux, diffusive mass fluxes, viscous stress and reaction rates, and the thermodynamic forces $\mathbf{X}_i$ conjugate to them, namely gradients of intensive variables over temperature, such as $\nabla(1/T)$, $-\nabla(\mu_s/T)$ and $\nabla\mathbf{u}/T$, and the chemical affinities over temperature~\cite{degroot1962}. Close to equilibrium the fluxes depend linearly on the forces, $\mathbf{J}_i=\sum_j L_{ij}\mathbf{X}_j$, with Onsager symmetry $L_{ij}=L_{ji}$ for variables that are even under time reversal~\cite{onsager1931}. For a single-component isotropic fluid the Curie principle~[\citen{curie1894},\citen{degroot1962}] prevents coupling between the heat flux (a vector) and the viscous stress (a tensor), so that the matrix $L_{ij}$ is diagonal and reciprocity holds trivially. It acquires content only for cross effects between fluxes of the same tensorial order, such as thermal diffusion~\cite{soret1879} and the diffusion-thermo effect~\cite{dufour1873} in mixtures. Prigogine's minimum-entropy-production theorem~\cite{prigogine1967} holds for steady states under these linear laws with constant coefficients and time-independent boundary conditions, but it does not cover inertial dynamics, that is, the advective term $\mathbf{u}\cdot\nabla\mathbf{u}$, which in the linear stability problem governs the interaction of base flow and disturbance through $\bar{\mathbf{u}}\cdot\nabla\tilde{\mathbf{u}}+\tilde{\mathbf{u}}\cdot\nabla\bar{\mathbf{u}}$. Its fluid-mechanical counterpart is the Helmholtz--Korteweg theorem, by which Stokes flow minimizes viscous dissipation among solenoidal fields with the same boundary data. Plane Couette and plane Poiseuille base flows are exact Stokes solutions and therefore remain minimum-dissipation states at every Reynolds number, which shows that their instability cannot be explained by a breakdown of the linear thermodynamic regime.

Beyond critical driving, instabilities produce \emph{dissipative structures}~\cite{nicolis1977}: coherent patterns that persist only while energy flows through the system. ESM Table~\ref{S-tab:dissipative} lists the canonical examples. Rayleigh--B\'enard rolls raise the heat flux above conduction (Nusselt number above unity), Taylor vortices raise the torque and hence angular-momentum transport, shear-layer roll-up enhances momentum mixing, and turbulence transfers kinetic energy to the Kolmogorov scale. In each case the increased transport is a consequence of the dynamics, not a variational principle that selects the pattern. Girimaji~\cite{girimaji2026} has recently read instability in these energy-throughput terms from the continuum to the rarefied regime, a reading to which the exergy budget gives quantitative form. Flow instabilities are often placed in the second of two regimes of non-equilibrium thermodynamics~\cite{prigogine1978,kondepudi2015}. Close to equilibrium, where fluxes are linear in the forces~\cite{onsager1931,onsager1931b,degroot1962}, entropy increases strictly, whereas far from equilibrium entropy may decrease locally as structures form~\cite{glansdorff1971,nicolis1977}. The distinction is sound, but local entropy production is non-negative in both regimes. What can decrease is the entropy content of an open region, when the entropy flux out of it exceeds the production within it~\cite{schrodinger1944,prigogine1978}. Nor is the distance from equilibrium that separates the regimes the size of the thermodynamic forces. The flux--force relations of Navier, Stokes and Fourier remain linear at any Reynolds or Rayleigh number, and Rayleigh--B\'enard rolls and Tollmien--Schlichting waves nevertheless form. The nonlinearity relevant to transition is kinematic ($\mathbf{u}\cdot\nabla\mathbf{u}$), not thermodynamic, and the relevant distance is that of the control parameter from its critical value, as throughout the theory of pattern formation~\cite{cross1993}. Linear flux--force relations break down only at finite Knudsen number, which distinguishes the rarefied regime. In the present framework the two regimes are the two cases of the balance~\eqref{eq:master} and of Proposition~\ref{prop:sources}. About a base state in equilibrium every production term vanishes, every source is dissipative, the relative entropy~\eqref{eq:bregman} is a Lyapunov functional and every disturbance decays, which is the near-equilibrium regime. About a non-equilibrium base state the gradients and the thermochemical sources supply production, and instability sets in where production first exceeds dissipation. Since $\mathcal{B}_2$ is minus the second variation of the entropy about the base state, its growth is precisely the local reduction of entropy, relative to the base state, that accompanies the formation of a structure. It is driven by the production terms, that is, by the base state, and the second law is respected because the base state is itself held away from equilibrium by an entropy flux through the boundaries. Structures thus form by crossing the instability threshold of a base state already out of equilibrium, which is also the content of the Glansdorff--Prigogine criterion, recovered in Section~\ref{sec:gp} below as item~(i), whose range of validity was questioned early on~\cite{keizer1974,landauer1975}.

\subsection{Continuum entropy and exergy balances}\label{sec:contentropy}
For $\Kn\ll 1$, with $\Kn=\lambda/L$ the Knudsen number, $\lambda$ the mean free path and $L$ a characteristic length of the flow, chosen per application, local thermodynamic equilibrium holds and the specific entropy $s$ satisfies
\begin{equation}
\rho\frac{Ds}{Dt}+\nabla\cdot\frac{\mathbf{q}}{T}=\sigma_s,\qquad
\sigma_s=-\frac{\mathbf{q}\cdot\nabla T}{T^2}+\frac{\boldsymbol{\tau}:\nabla\mathbf{u}}{T}\ \ge 0,
\label{eq:entropy}
\end{equation}
with $\boldsymbol{\tau}$ the viscous stress. With Fourier's and Newton's laws, $\sigma_s=\kappa|\nabla T|^2/T^2+\Phi/T$, where $\kappa$ is the thermal conductivity and $\Phi\ge 0$ the viscous dissipation function, proportional to the dynamic viscosity $\mu$. Relative to a reference environment $(T_\mathrm{r},p_\mathrm{r})$, the exergy (available energy) $e_x$ satisfies~\cite{bejan2016}
\begin{equation}
\rho\frac{De_x}{Dt}+\nabla\cdot\mathbf{J}_{e_x}=-T_\mathrm{r}\,\sigma_s ,
\label{eq:exergy}
\end{equation}
where the right-hand side is the Gouy--Stodola destruction rate~\cite{gouy1889,stodola1927}. The reference temperature is written $T_\mathrm{r}$ to keep it distinct from the base-flow temperature $\bar T$ used below.

\subsection{Kinetic regime and the $H$-theorem}\label{sec:kinregime}
For $\Kn$ no longer small (slip effects appear from $\Kn\sim 10^{-3}$--$10^{-2}$), the distribution function $f(\mathbf{x},\mathbf{v},t)$ satisfies the Boltzmann equation~\cite{boltzmann1872,chapman1970,cercignani1988}
\begin{equation}
\partial_t f+\mathbf{v}\cdot\nabla_{\mathbf{x}}f+\mathbf{F}\cdot\nabla_{\mathbf{v}}f=\mathcal{C}(f,f),
\end{equation}
with $\mathbf{F}$ the force per unit mass and $\mathcal{C}(f,f)$ the collision operator. Boltzmann's $H$-function, $H(\mathbf{x},t)=\int f\ln f\,d^3\mathbf{v}$, gives the entropy per unit volume as $-k_BH$, with $k_B$ the Boltzmann constant. For velocity-independent forcing it satisfies the $H$-theorem
\begin{equation}
\partial_tH+\nabla_{\mathbf{x}}\cdot\mathbf{J}_{H}=\int \mathcal{C}(f,f)\ln f\,d^3\mathbf{v}\le 0 ,
\label{eq:Htheorem}
\end{equation}
with $\mathbf{J}_H=\int\mathbf{v}f\ln f\,d^3\mathbf{v}$ the flux of $H$, with equality if and only if $f$ is a local Maxwellian~\cite{boltzmann1872,cercignani1994}. Chapman--Enskog expansion~\cite{chapman1916,enskog1917,chapman1970} of~\eqref{eq:Htheorem} recovers~\eqref{eq:entropy} at first order in $\Kn$, and Burnett-order corrections are nonlinear in the gradients. Increasing $\Kn$ tends to weaken the collisional coupling that sustains coherent advective structures, but rarefied gases do become unstable: Rayleigh--B\'enard, Taylor--Couette and Rayleigh--Taylor instabilities have all been reproduced with DSMC~\cite{bird1994} and kinetic solvers.
\subsection{The Bregman functional of the entropy}\label{sec:bregman}
The relative entropy requires only that the governing equations be balance laws endowed with a strictly convex entropy. The balance laws of a reacting gas, possibly in thermal non-equilibrium, written in conservation form, satisfy this requirement,
\begin{equation}
\partial_t\mathbf{w}+\partial_j\mathbf{F}_j(\mathbf{w})=\partial_j\mathbf{G}_j(\mathbf{w},\nabla\mathbf{w})+\mathbf{S}(\mathbf{w}),\qquad
\mathbf{w}=(\rho_1,\dots,\rho_N,\rho\mathbf{u},\rho E,\rho e_v),
\label{eq:cons}
\end{equation}
with partial densities $\rho_s$, momentum, total energy and, when the internal modes are not in equilibrium with translation, the vibrational energy $\rho e_v$ at temperature $T_v$. The fluxes $\mathbf{F}_j$ are inviscid, $\mathbf{G}_j$ diffusive (viscous stress, heat conduction, species diffusion), and $\mathbf{S}$ collects chemistry and energy exchange between modes. The mathematical entropy $\eta(\mathbf{w})=-\rho s$ is strictly convex wherever matter is thermodynamically stable (positive heat capacities and compressibility)~\cite{callen1985,landau1980}. Its gradient, the vector of entropy variables, follows from the Gibbs relation,
\begin{equation}
\mathbf{z}=\frac{\partial\eta}{\partial\mathbf{w}}=\frac1T\Big(\mu_1-\tfrac12|\mathbf{u}|^2,\dots,\mu_N-\tfrac12|\mathbf{u}|^2,\ \mathbf{u},\ -1,\ 1-\frac{T}{T_v}\Big),
\label{eq:entvar}
\end{equation}
with $\mu_s$ the chemical potentials per unit mass~\cite{godunov1961,harten1983,hughes1986,giovangigli1999}. Here and below an overbar denotes the base state, a tilde its disturbance, $\mathbf{w}=\bar{\mathbf{w}}+\tilde{\mathbf{w}}$, and a hat the amplitude function of a normal mode. A prime on a base-state quantity of a parallel flow denotes $d/dy$. About a base state $\bar{\mathbf{w}}(\mathbf{x})$, not necessarily in equilibrium, the disturbance functional is the Bregman divergence~\cite{bregman1967} of $\eta$, eq.~\eqref{eq:bregmanintro} written with the entropy variables $\bar{\mathbf{z}}=\partial\eta/\partial\mathbf{w}|_{\bar{\mathbf{w}}}$, introduced as a stability functional for conservation laws, under the name relative entropy, by Dafermos~\cite{dafermos1979} and DiPerna~\cite{diperna1979} (see also~\cite{dafermos2016}),
\begin{equation}
\mathcal{B}(\mathbf{w};\bar{\mathbf{w}})=\eta(\mathbf{w})-\eta(\bar{\mathbf{w}})-\bar{\mathbf{z}}\cdot(\mathbf{w}-\bar{\mathbf{w}})\ \ge 0,
\label{eq:bregman}
\end{equation}
which vanishes only for $\mathbf{w}=\bar{\mathbf{w}}$. Subtracting $\bar{\mathbf{z}}\cdot\tilde{\mathbf{w}}$ removes exactly the linear term that does not vanish about a non-equilibrium base state (as discussed in Section~\ref{sec:split}). Three properties make~\eqref{eq:bregman} the natural disturbance measure.

\emph{(i) Relation of $\mathcal{B}$ to available energy (exergy).} Multiplying by the base temperature and using the Gibbs--Duhem relation $\rho e-T\rho s-\sum_s\mu_s\rho_s=-p$ gives, at a single temperature,
\begin{equation}
\bar T\,\mathcal{B}=\rho e+\tfrac12\rho|\mathbf{u}-\bar{\mathbf{u}}|^2-\bar T\rho s-\sum_s\bar\mu_s\rho_s+\bar p ,
\label{eq:avail}
\end{equation}
which is Gibbs' availability~\cite{gibbs1873} of the disturbed fluid with the local base state as dead state. The kinetic energy relative to the base flow appears because momentum is a conserved variable, not because it is added. Throughout the paper, the \emph{exergy norm}, the \emph{exergy budget} and the \emph{exergy flux} refer to the quadratic part $\mathcal{B}_2$ defined below, the second-order disturbance exergy per unit base temperature, to its balance and to its flux, and the Hessian $\eta''(\bar{\mathbf{w}})$ that defines it is called the \emph{exergy metric}. For a uniform base temperature these are the exergy and its balance up to a constant factor.

\emph{(ii) Generalized Chu energy.} With $\tilde{\mathbf{z}}=\bar{\mathbf{A}}^{-1}\tilde{\mathbf{w}}$ and $\bar{\mathbf{A}}=\partial\mathbf{w}/\partial\mathbf{z}|_{\bar{\mathbf{w}}}=[\eta''(\bar{\mathbf{w}})]^{-1}$, the quadratic part is $\mathcal{B}_2=\frac12\tilde{\mathbf{w}}\cdot\eta''(\bar{\mathbf{w}})\tilde{\mathbf{w}}=\frac12\tilde{\mathbf{z}}\cdot\bar{\mathbf{A}}\tilde{\mathbf{z}}$. For a mixture of ideal gases with gas constants $R_s$ and with constant translational--rotational heat capacities $c_{v,s}$ and vibrational heat capacities $c_{vv,s}$, in the primitive disturbances $(\tilde\rho_s,\tilde{\mathbf{u}},\tilde T,\tilde T_v)$,
\begin{equation}
\bar T\,\mathcal{B}_2=\frac12\Big[\bar\rho|\tilde{\mathbf{u}}|^2+\sum_s\frac{R_s\bar T}{\bar\rho_s}\tilde\rho_s^2+\frac{\bar\rho c_v}{\bar T}\tilde T^2+\frac{\bar\rho c_{vv}\bar T}{\bar T_v^2}\tilde T_v^2\Big],
\label{eq:genchu}
\end{equation}
with $\bar\rho c_v=\sum_s\bar\rho_sc_{v,s}$ and $\bar\rho c_{vv}=\sum_s\bar\rho_sc_{vv,s}$. All cross terms cancel identically by the Maxwell relations, and velocity does not couple to the thermodynamic disturbances at second order. Equation~\eqref{eq:genchu} was verified symbolically (ESM Table~\ref{S-tab:verify}). For a single species~\eqref{eq:genchu} is Chu's energy~\cite{chu1965}, obtained here from the entropy Hessian instead of being postulated. The species terms are the second variation of the entropy of mixing. The vibrational term carries the weight $\bar T/\bar T_v^2$, which reduces to $1/\bar T$ only when the base state is in thermal equilibrium.

\emph{(iii) Symmetrization of the dynamics.} The flux Jacobians in entropy variables, $\mathbf{B}_j=\partial\mathbf{F}_j/\partial\mathbf{z}$, are symmetric~\cite{godunov1961,friedrichslax1971,mock1980}, and the diffusive fluxes take the form $\mathbf{G}_j=\mathbf{K}_{jk}\partial_k\mathbf{z}$ with $\mathbf{K}$ symmetric positive semidefinite~\cite{hughes1986,giovangigli1999}. The base state may be steady, time-periodic, or otherwise time-dependent, $\bar{\mathbf{w}}(\mathbf{x},t)$. The quadratic part $\mathcal{B}_2=\frac12\tilde{\mathbf{w}}\cdot\eta''(\bar{\mathbf{w}})\,\tilde{\mathbf{w}}$ then depends on time also through its weight. Since $\eta''(\bar{\mathbf{w}})=\bar{\mathbf{A}}^{-1}$ and $\partial_t\bar{\mathbf{A}}^{-1}=-\bar{\mathbf{A}}^{-1}(\partial_t\bar{\mathbf{A}})\bar{\mathbf{A}}^{-1}$,
\begin{equation}
\frac{d\mathcal{B}_2}{dt}=\tilde{\mathbf{z}}\cdot\partial_t\tilde{\mathbf{w}}-\tfrac12\,\tilde{\mathbf{z}}\cdot(\partial_t\bar{\mathbf{A}})\,\tilde{\mathbf{z}},
\label{eq:dtA0}
\end{equation}
and $\partial_t\tilde{\mathbf{w}}=\mathcal{R}(\mathbf{w})-\mathcal{R}(\bar{\mathbf{w}})$, with $\mathcal{R}$ the right-hand side of~\eqref{eq:cons}, whose linear part is $\mathcal{R}_1$. Integration by parts results in the \emph{master balance}
\begin{align}
\frac{d}{dt}\int_V\mathcal{B}_2\,dV={}&-\oint_{\partial V}\Big(\tfrac12\tilde{\mathbf{z}}\cdot\mathbf{B}_n\tilde{\mathbf{z}}-\tilde{\mathbf{z}}\cdot\mathbf{G}_{n,1}\Big)dS\nonumber\\
&\underbrace{-\tfrac12\int_V\tilde{\mathbf{z}}\cdot\big(\partial_t\bar{\mathbf{A}}+\overline{\partial_j\mathbf{B}_j}\big)\,\tilde{\mathbf{z}}\,dV}_{\text{inviscid production}}\nonumber\\
&\underbrace{-\int_V\partial_j\tilde{\mathbf{z}}\cdot\bar{\mathbf{K}}_{jk}\,\partial_k\tilde{\mathbf{z}}\,dV}_{\text{dissipation }\le0}\nonumber\\
&\underbrace{-\int_V\partial_j\tilde{\mathbf{z}}\cdot\mathbf{K}_{jk,1}\,\partial_k\bar{\mathbf{z}}\,dV}_{\text{transport-coefficient production}}
\;+\underbrace{\int_V\tilde{\mathbf{z}}\cdot\mathbf{S}_1\,dV}_{\text{source term}}
\;+\;O(|\tilde{\mathbf{w}}|^3).
\label{eq:master}
\end{align}
The pressure-work and acoustic exchanges are antisymmetric and cancel identically, so inviscid energy production requires a base state that is non-uniform in space or in time. The temporal variation of the base state acts as the time component of the inviscid production, and the two combine into a space--time divergence. This is the classical Friedrichs energy estimate for symmetric hyperbolic systems~\cite{friedrichs1954}, with $\bar{\mathbf{A}}$ in the role of the time-flux Jacobian.

For a steady base state $\partial_t\bar{\mathbf{A}}=0$, and this is the case treated in most of what follows. Equation~\eqref{eq:master} holds, however, for any unsteady base state, periodic or not, and so covers start-up and decelerating flows and transient growth on an evolving base flow as well as Floquet problems. In incompressible flow $\bar{\mathbf{A}}$ is constant, so that a Stokes layer or a pulsating channel flow still draws its energy only through the familiar shear production, now with $\bar U(y,t)$. In compressible or heated flow a base state with oscillating $\bar\rho$ or $\bar T$ adds a genuinely new energy source. This is the thermodynamic form of parametric pumping, relevant for example to thermoacoustics and to flows subject to periodic heating. Dissipation is the second-order excess entropy production $\partial\tilde{\mathbf{z}}\cdot\bar{\mathbf{K}}\partial\tilde{\mathbf{z}}$, which is sign-definite. The exergy balance~\eqref{eq:exergy} and the Gouy--Stodola theorem follow from~\eqref{eq:master} as a special case. Equation~\eqref{eq:avail} is the exergy with the local base state as dead state. Replacing $\bar{\mathbf{w}}$ by a uniform environment at rest $(T_\mathrm{r},p_\mathrm{r})$ gives $e_x$. The dissipation term of~\eqref{eq:master} times $T_\mathrm{r}$ is then the Gouy--Stodola destruction rate $T_\mathrm{r}\sigma_s$. The $\mathbf{K}_1$ term, from disturbances of the transport coefficients acting on base gradients, and the source term are the only other contributions. For a parallel shear flow $\bar{\mathbf{u}}=\bar U(y)\hat{\mathbf{x}}$ of an ideal gas with uniform $\bar\rho$ and $\bar T$, the inviscid production reduces to $-\int\bar\rho \bar U'\tilde u\tilde v\,dV/\bar T$, as further discussed in ESM~\S\ref{S-sec:verify}.

To make explicit what~\eqref{eq:bregman} establishes beyond a suitably chosen symmetrizer of the linearized equations, note that symmetrizers of the Euler equations are not unique, and any positive definite $\bar{\mathbf{A}}$ that makes the inviscid Jacobians symmetric yields a balance with a cancelling acoustic exchange. The entropy Hessian is the one member of that family with four further properties. It makes the diffusive fluxes symmetric positive semidefinite in the same variables, so that dissipation is sign-definite without a separate argument~\cite{hughes1986,giovangigli1999}, the property on which Kawashima and Shizuta based the symmetric hyperbolic--parabolic normal form of conservation laws with dissipation~\cite{kawashima1988}. It makes every source dissipative about a base state in equilibrium with respect to it, by Proposition~\ref{prop:sources}, which a generic symmetrizer does not. It extends without free choices to mixtures and to internal modes out of equilibrium, through~\eqref{eq:genchu}. And it continues into the kinetic description as the quadratic part of the relative entropy~\eqref{eq:relent}, introduced in Section~\ref{sec:relent}. Besides the elegant closed form of the norm, these four properties of the entropy Hessian are the criterion by which it has been selected in the present work.

The balance~\eqref{eq:master} rests on five hypotheses, derived in ESM~\S\ref{S-sec:hyp}. (H1) The base state $\bar{\mathbf{w}}$ is a smooth solution of the full equations~\eqref{eq:cons}, sources and boundary conditions included. A prescribed field that is not a solution, such as a similarity profile used as a parallel base flow, leaves a residual $\mathcal{R}(\bar{\mathbf{w}})-\partial_t\bar{\mathbf{w}}\neq0$ that enters the balance as an additional term, quadratic in the disturbance and linear in the residual, whenever the linearized operator is written in non-conservative variables. The non-parallel term encountered in Section~\ref{sec:mack} is an instance. (H2) $\eta$ is strictly convex on the range of states considered, which is local thermodynamic stability. (H3) $\mathbf{K}_{jk}$ is symmetric positive semidefinite. This holds when the shear and bulk viscosities and the thermal conductivity are non-negative and the multicomponent diffusion matrix, Soret and Dufour cross-effects included, is symmetric positive semidefinite, which the second law and Onsager reciprocity guarantee~\cite{giovangigli1999}. Semidefiniteness, not definiteness, is what the argument requires. The null space of $\mathbf{K}$, which contains at least the density directions, is the origin of the degeneracy of Section~\ref{sec:nullspace}. (H4) The remainder $O(|\tilde{\mathbf{w}}|^3)$ is discarded, so~\eqref{eq:master} is a statement about the linearized dynamics and not an exact nonlinear energy equation. The nonlinear relative-entropy identity of Dafermos~\cite{dafermos2016} exists, but it carries cubic flux terms. (H5) The boundary term vanishes at periodic boundaries and at impermeable no-slip walls that are isothermal or adiabatic, and for a reacting gas non-catalytic. It does not vanish at open boundaries, where it is the exergy flux used in the spatial budget~\eqref{eq:spatialbudget} of Section~\ref{sec:budget}, nor at kinetic walls, where it is the non-negative $\mathcal{D}_w$ of the kinetic Reynolds--Orr balance in Section~\ref{sec:kRO}, nor at the inflow and outflow of spatially developing flows, nor for the continuous-spectrum modes of a boundary layer of Salwen and Grosch~\cite{salwen1981} and Tumin~\cite{tumin2003}, whose exergy flux through the free stream is the channel by which free-stream disturbances supply energy to the boundary layer, so that the same budget quantifies receptivity in the sense of Fedorov and Tumin~\cite{fedorov2003} and Tumin~\cite{tumin2007} (ESM~\S\ref{S-sec:hyp}).

\subsection{Source terms: dissipation at equilibrium, production otherwise}\label{sec:sources}
\begin{proposition}\label{prop:sources}
Let $\sigma_\mathrm{S}=-\mathbf{z}\cdot\mathbf{S}\ge0$ be the entropy production of a source. If the base state is in equilibrium with respect to that process, in the sense that $\mathbf{S}(\bar{\mathbf{w}})=0$ and $\bar{\mathbf{z}}\cdot\mathbf{S}(\mathbf{w})=0$ for all $\mathbf{w}$, then the source term of~\eqref{eq:master} satisfies $\tilde{\mathbf{z}}\cdot\mathbf{S}_1\le0$.
\end{proposition}
\begin{proof}
Since $\mathbf{S}(\bar{\mathbf{w}})=0$, $\tilde{\mathbf{z}}\cdot\mathbf{S}_1$ is the quadratic part of $(\mathbf{z}-\bar{\mathbf{z}})\cdot\mathbf{S}=\mathbf{z}\cdot\mathbf{S}=-\sigma_\mathrm{S}$. Since $\sigma_\mathrm{S}\ge0$ everywhere and $\sigma_\mathrm{S}(\bar{\mathbf{w}})=0$, $\bar{\mathbf{w}}$ minimizes $\sigma_\mathrm{S}$, so the linear part of $\sigma_\mathrm{S}$ vanishes and its quadratic part is non-negative.
\end{proof}

In the mathematical theory of balance laws, relative-entropy arguments usually assume that the source terms dissipate the relative entropy~\cite{dafermos2016}. Proposition~\ref{prop:sources} states when they do. If the base state is not in equilibrium with respect to a process, for example a gas that is still reacting, or whose vibrational temperature lags behind the translational one, then $\bar{\mathbf{z}}\cdot\mathbf{S}\ne0$ and the source term of~\eqref{eq:master} contains a part of either sign. That part is proportional to the net rate at which the process runs in the base state, and where it is positive the ongoing reaction or relaxation of the base flow hands energy to the disturbance, much as the base shear does through the Reynolds stress. Three cases make this explicit: chemical reactions and vibrational relaxation, the two non-equilibrium processes of hypersonic flow, and an imposed heat release. Of the two conditions of Proposition~\ref{prop:sources}, $\bar{\mathbf{z}}\cdot\mathbf{S}(\mathbf{w})=0$ for all $\mathbf{w}$ is the stronger. The condition $\mathbf{S}(\bar{\mathbf{w}})=0$ requires only that the process have no net rate in the base state, which reactions that run but balance one another also achieve, whereas $\bar{\mathbf{z}}\cdot\mathbf{S}(\mathbf{w})=0$ requires $\bar{\mathbf{z}}$ to be orthogonal to the range of $\mathbf{S}$, that is, the base state to exert no thermodynamic force on the process.

\emph{Chemical reactions.} Reaction $r$ proceeds at the molar rate of progress $\varpi_r$, its forward minus its backward rate, and species $s$ is produced at the mass rate $W_s\sum_r\nu_{sr}\varpi_r$, with $\nu_{sr}$ the stoichiometric coefficients and $W_s$ the molar masses. These production rates are the chemical entries of $\mathbf{S}$. The thermodynamic force that drives reaction $r$ is its affinity $A_r=-\sum_s\nu_{sr}W_s\mu_s$~\cite{degroot1962}, with $\mu_s$ the chemical potential of species $s$ per unit mass. It is positive when the reaction runs forward, negative when it runs backward, and zero at the equilibrium of that reaction, and the entropy production of chemistry is $\sigma_\mathrm{ch}=T^{-1}\sum_rA_r\varpi_r\ge0$. In the product $\bar{\mathbf{z}}\cdot\mathbf{S}$ each species production rate is multiplied by its base-state chemical potential divided by the base temperature, and because reactions conserve mass and energy the sum collapses to $\bar{\mathbf{z}}\cdot\mathbf{S}(\mathbf{w})=-\bar T^{-1}\sum_r\bar A_r\varpi_r(\mathbf{w})$. This vanishes for every $\mathbf{w}$, whatever rates the disturbance produces, if and only if $\bar A_r=0$ for every reaction of an independent set, the affinities of dependent reactions being linear combinations of these, that is, if and only if the base state is in chemical equilibrium. About any base state,~\eqref{eq:entvar} gives $\tilde{\mathbf{z}}\cdot\mathbf{S}_1=-\sum_r\delta(A_r/T)\,\delta\varpi_r$. For elementary reactions satisfying mass action and detailed balance~\cite{vincenti1965,giovangigli1999}, $\varpi_r=\varpi_r^f(1-e^{-a_r})$ with $a_r=A_r/(\mathcal{R}_uT)$, and
\begin{equation}
\tilde{\mathbf{z}}\cdot\mathbf{S}_1=-\mathcal{R}_u\sum_r\bar\varpi^b_r\,(\delta a_r)^2\;-\;\mathcal{R}_u\sum_r\frac{\bar\varpi_r}{\bar\varpi^f_r}\,\delta a_r\,\delta\varpi_r^f ,
\label{eq:chemsrc}
\end{equation}
with $\bar\varpi^b_r=\bar\varpi^f_re^{-\bar a_r}$ the backward rate. The first sum is dissipative. The second is sign-indefinite, vanishes at chemical equilibrium ($\bar\varpi_r=0$), and couples the affinity disturbance to the Arrhenius sensitivity $\delta\varpi_r^f$ of the forward rate (to temperature, among others). Its weight is the net fraction $\bar\varpi_r/\bar\varpi^f_r$ of the base reaction. A reacting base flow can therefore feed a disturbance only through reactions that run out of equilibrium, in proportion to how far they do so, and through the temperature sensitivity of their forward rates. A base flow in chemical equilibrium, or a frozen one, cannot.

\emph{Vibrational relaxation.} The vibrational mode, at temperature $T_v$, exchanges energy with the translational and rotational modes, at temperature $T$, at the rate $Q$, counted positive into the vibrational mode, and the entropy production is $\sigma_\mathrm{v}=(1/T_v-1/T)\,Q\ge0$. In the product $\bar{\mathbf{z}}\cdot\mathbf{S}$ the exchange rate $Q$ is multiplied by $1/\bar T-1/\bar T_v$, so that $\bar{\mathbf{z}}\cdot\mathbf{S}(\mathbf{w})=(1/\bar T-1/\bar T_v)\,Q(\mathbf{w})$, which vanishes for every $\mathbf{w}$ if and only if $\bar T_v=\bar T$, that is, if and only if the base state is in thermal equilibrium. With Landau--Teller exchange~\cite{landau1936,vincenti1965} $Q=\rho c_{vv}(T-T_v)/\tau$, with $\tau$ the relaxation time,
\begin{equation}
\tilde{\mathbf{z}}\cdot\mathbf{S}_1=\Big(\frac{\delta T_v}{\bar T_v^2}-\frac{\delta T}{\bar T^2}\Big)\Big[\overline{\Big(\frac{\rho c_{vv}}{\tau}\Big)}(\delta T-\delta T_v)+(\bar T-\bar T_v)\,\delta\Big(\frac{\rho c_{vv}}{\tau}\Big)\Big].
\label{eq:relaxsrc}
\end{equation}
For $\bar T_v=\bar T$ this reduces to $-\overline{\rho c_{vv}/\tau}(\delta T-\delta T_v)^2/\bar T^2\le0$. For $\bar T_v\ne \bar T$ (behind a shock, or in a nozzle expansion) it is sign-indefinite. Vibrational relaxation can therefore feed a disturbance only where the base flow is out of thermal equilibrium, through the base temperature difference $\bar T-\bar T_v$ and the disturbance of the relaxation rate that it multiplies.

For chemical reactions and vibrational relaxation alike the equilibrium condition is pointwise, so local chemical and thermal equilibrium at each point suffices, and global equilibrium (uniform composition and temperature) is not required (ESM~\S\ref{S-sec:orth}). Proposition~\ref{prop:sources} holds for any constitutive law with $\sigma_\mathrm{S}\ge0$ that vanishes at the base state. The forms~\eqref{eq:chemsrc} and~\eqref{eq:relaxsrc} are specific to mass action with detailed balance and to Landau--Teller exchange, and other rate laws give other sign-indefinite parts with the same dissipative limit.

\emph{Heat release.} A heat release $\dot q$ per unit volume that is imposed or modeled rather than resolved, as at the heater of a Rijke tube~\cite{rijke1859} or in a flame described by a heat-release law, enters $\mathbf{S}$ in the energy equation only. Its entropy variable is $-1/T$ by~\eqref{eq:entvar}, so that
\begin{equation}
\tilde{\mathbf{z}}\cdot\mathbf{S}_1=\frac{\tilde T\,\tilde{\dot q}}{\bar T^2}.
\label{eq:heatsrc}
\end{equation}
Multiplied by $\bar T$ this is the source $\tilde T\tilde{\dot q}/\bar T$ of the fluctuation energy of Chu~\cite{chu1965} and of Nicoud and Poinsot~\cite{nicoud2005}, and for isentropic disturbances, $\tilde T/\bar T=(\gamma-1)\tilde p/(\gamma\bar p)$, it is Rayleigh's source $(\gamma-1)\tilde p\tilde{\dot q}/(\bar\rho\bar c^2)$~\cite{rayleigh1878}, with $\gamma=c_p/c_v$ the ratio of specific heats and $\bar c$ the sound speed. The agreement with Nicoud and Poinsot extends to their fluctuation energy, which is $\bar T\mathcal{B}_2$ for a single gas written in pressure and entropy, and to the term they added to Chu's equation for a non-uniform mean entropy, the counterpart of the thermal production~\eqref{eq:thermprod} up to the term that weighting by $\bar T(\mathbf{x})$ inside the integral introduces (Section~\ref{sec:chu}). Proposition~\ref{prop:sources} does not apply, because an imposed heat release is not an entropy-producing process of the gas, and the sign of~\eqref{eq:heatsrc} is set by the phase between temperature and heat release, which is Rayleigh's criterion written in the exergy norm. The non-normality and triggering of the Rijke tube, analyzed by Balasubramanian and Sujith~\cite{balasubramanian2008} and by Juniper~\cite{juniper2011}, and the adjoint sensitivity of its growth rate of Magri and Juniper~\cite{magri2013} and Juniper and Sujith~\cite{junipersujith2018} can therefore be formulated in this norm, as Section~\ref{sec:rijke} does for the horizontal Rijke tube of Juniper.

In the incompressible limit, for a single fluid at uniform base density and temperature,~\eqref{eq:master} multiplied by $\bar T$ reduces term by term to the Reynolds--Orr equation (Section~\ref{sec:ro}; see also the author's kLST~\cite{theofilis2026kLST}), whose only production is the shear term. In hypersonic flow, base-state non-equilibrium adds production terms of thermochemical origin. These terms involve no free choice. Given the equation of state, the entropy $\eta$ fixes $\bar{\mathbf{z}}$ and $\bar{\mathbf{A}}^{-1}$, and with them the weight of every source in~\eqref{eq:master}, so that the split of each source into a dissipative and a sign-indefinite part is a property of the gas, not of the analyst. Near equilibrium the reason is Onsager's reciprocity. With linear flux--force relations the linearized source is a relaxation $\mathbf{S}_1\tilde{\mathbf{w}}=-\mathbf{L}\tilde{\mathbf{z}}=-\mathbf{L}\bar{\mathbf{A}}^{-1}\tilde{\mathbf{w}}$, with $\mathbf{L}$ symmetric positive semidefinite, so that $\bar{\mathbf{A}}^{-1}\mathbf{S}_1=-\bar{\mathbf{A}}^{-1}\mathbf{L}\bar{\mathbf{A}}^{-1}$ is symmetric and non-positive: the relaxation is self-adjoint and dissipative in the metric of the entropy Hessian. In another quadratic norm $\tilde{\mathbf{w}}\cdot\mathbf{N}\tilde{\mathbf{w}}$ the source contributes $\tilde{\mathbf{w}}\cdot\mathbf{N}\mathbf{S}_1\tilde{\mathbf{w}}=-\tilde{\mathbf{w}}\cdot\mathbf{N}\mathbf{L}\bar{\mathbf{A}}^{-1}\tilde{\mathbf{w}}$, which is in general of either sign, so that a chemically or vibrationally relaxing gas can appear to supply energy to a disturbance even about an equilibrium base state, and away from equilibrium the division between dissipation and production shifts with the weights $\mathbf{N}$. In the exergy norm neither can happen, and the thermochemical production terms measure a physical supply of energy by the non-equilibrium of the base state.

\subsection{Kinetic theory}\label{sec:kinetic}
The kinetic mathematical entropy $\eta_\mathrm{k}(f)=k_B\int(f\ln f-f)\,d^3\mathbf{v}$ has entropy variable $k_B\ln f$, and its Bregman divergence about $\bar f$ is the relative entropy~\eqref{eq:relent} of Section~\ref{sec:relent}~\cite{kullback1951,cercignani1994}. Because $\ln M$ is a linear combination of the collision invariants $\psi_m$~\cite{chapman1970,cercignani1988}, the divergence restricted to local-Maxwellian disturbances is~\eqref{eq:bregman}, and $\bar T$ times its quadratic part reproduces~\eqref{eq:genchu}. This identity places the continuum and the kinetic stability problems in one norm. For polyatomic and reacting gases the same holds whenever the collision operator has an $H$-theorem, as for the Wang Chang--Uhlenbeck equation~\cite{wangchang1951} and for reactive kinetic models with microreversibility. The kinetic form of~\eqref{eq:master} for a base state $\bar f(\mathbf{x},\mathbf{v},t)$ is
\begin{equation}
\frac{d}{dt}\,\frac{k_B}2\!\int\!\!\int\frac{\tilde f^2}{\bar f}\,d^3\mathbf{v}\,d\mathbf{x}
=-\mathcal{D}_w+\frac{k_B}2\int\!\!\int\frac{\tilde f^2}{\bar f}\,\big(\partial_t+\mathbf{v}\cdot\nabla\big)\big(-\ln\bar f\big)\,d^3\mathbf{v}\,d\mathbf{x}
+k_B\int\!\!\int\frac{\tilde f}{\bar f}\,\delta\mathcal{C}\,d^3\mathbf{v}\,d\mathbf{x} ,
\label{eq:kmaster}
\end{equation}
with $\delta\mathcal{C}$ the linearized collision term and $\mathcal{D}_w$ the boundary flux. Production is the rate of change of $-\ln\bar f$ along molecular trajectories, the kinetic counterpart of $\partial_t\bar{\mathbf{A}}+\partial_j\mathbf{B}_j$ in~\eqref{eq:master}. For a steady parallel base state $\bar f(y,\mathbf{v})$ the trajectory derivative reduces to $v_y\partial_y$, and for $\bar f\simeq M(\mathbf{v};\bar\rho,\bar U,\bar T)$,
\begin{equation}
\partial_y(-\ln M)=-\frac{\bar\rho'}{\bar\rho}+\frac32\frac{\bar T'}{\bar T}-\frac{\bar U'c_x}{R\bar T}-\frac{|\mathbf{c}|^2}{2R\bar T}\frac{\bar T'}{\bar T},\qquad \mathbf{c}=\mathbf{v}-\bar U\hat{\mathbf{x}},
\label{eq:gradM}
\end{equation}
and the streaming term splits into shear production, the third term, and density- and temperature-gradient production, the remaining terms. On hydrodynamic disturbances $(\tilde\rho,\tilde{\mathbf{u}},\tilde T)$ of a monatomic gas it reduces exactly to the inviscid production of~\eqref{eq:master},
\begin{equation}
\bar T\,\mathcal{P}=-\tilde v\Big[\bar\rho \bar U'\tilde u+\frac{\bar p'}{\bar\rho}\tilde\rho+R\bar\rho'\tilde T+\frac72R\bar\rho\frac{\bar T'}{\bar T}\tilde T\Big],\qquad \bar p=\bar\rho R\bar T ,
\label{eq:compprod}
\end{equation}
per unit volume, with primes on base quantities denoting $d/dy$. For uniform $\bar\rho$ and $\bar T$ it is the Reynolds--Orr production. This is a statement about the hydrodynamic restriction of the kinetic production, not an equality of the continuum and kinetic operators, since the kinetic operator acts also on velocity-space components without continuum counterpart. The remaining terms are the compressible production of a stratified base state, and they act only through the wall-normal velocity disturbance $\tilde v$. Proposition~\ref{prop:sources} applies with $\bar{\mathbf{z}}=k_B\ln\bar f$, and $\ln\bar f$ is a collision invariant if and only if $\bar f$ is a local Maxwellian. Hence the collision term is dissipative exactly when the base state is locally Maxwellian, and the part of $\bar f$ that is not Maxwellian (a Chapman--Enskog correction, or the bimodal interior of a shock) contributes a sign-indefinite term, the kinetic counterpart of~\eqref{eq:chemsrc} and~\eqref{eq:relaxsrc}. Equation~\eqref{eq:kmaster} is therefore exact for the linearized dynamics about any base distribution, but its collision term is sign-definite only about a local Maxwellian, and the ordinary $H$-theorem gives no sign to it about a Chapman--Enskog or shock-interior base state. For fluid instabilities the consequence is that rarefaction adds no production mechanism of its own about a locally Maxwellian base state. Shear and stratification feed a disturbance through the same terms in the kinetic as in the continuum description, \eqref{eq:compprod}, and rarefaction acts only on the other side of the balance: collisions take the place of viscosity and heat conduction as the dissipation, and diffusely reflecting walls add the slip loss $\mathcal{D}_w$. Differences between kinetic and continuum growth rates can therefore be attributed term by term, as in Table~\ref{tab:kbudgetKn} of Section~\ref{sec:ppoiseuille}. A genuinely kinetic production appears only where the base distribution itself departs from a local Maxwellian, in the Chapman--Enskog correction at finite Knudsen number and inside shocks, just as thermochemical production appears only where the base state departs from chemical or thermal equilibrium.

\subsection{Open questions: hypocoercivity and the kinetic shock}\label{sec:nullspace}\label{sec:shocknorm}\label{sec:open}
At $t=0^+$ a process dissipates only the disturbance components outside its null space. For the Boltzmann operator that null space is spanned by the collision invariants~\cite{hilbert1912,cercignani1988}, so hydrodynamic disturbances are not damped instantaneously, and the numerical abscissa of the kinetic operator is the inviscid value~\eqref{eq:kabsc} of Section~\ref{sec:kRO}. In a polyatomic reacting gas the null space depends on the regime. When vibrational relaxation and chemistry are slow, the internal energy and the species densities are additional, approximate, invariants: their disturbances are effectively undamped at $t=0^+$ and enter the inviscid production. When these processes are fast, those components are damped instantly at the rates of~\eqref{eq:chemsrc} and~\eqref{eq:relaxsrc}. A finite energy-stability bound therefore needs a hypocoercive modification of~\eqref{eq:bregman}~\cite{villani2009,dolbeault2015} that holds uniformly in the Knudsen, Damk\"ohler and relaxation numbers. As far as is known to the author no such functional has been constructed.

The second open question concerns shocks. Across a strong shock no Maxwellian is close to $\bar f$, which is bimodal. The weight $1/\bar f$ follows from~\eqref{eq:kmaster}, but the collision term about a non-Maxwellian $\bar f$ is not dissipative by Proposition~\ref{prop:sources}, and no $H$-theorem holds relative to a non-equilibrium steady state of the nonlinear Boltzmann equation. The operator linearized about $\bar f$ is self-adjoint in no evident inner product. The natural norm for kinetic shock-layer stability, and hence the meaning of non-modal growth there, remains open. How far the shock interior lies from the regime of the present theory can be measured on a base state. Table~\ref{tab:shock} gives, across a $\mathrm{Ma}=8$ shock in a hard-sphere gas computed by a discrete-velocity solution of the full Boltzmann equation~\cite{theofilis2026sw}, the relative entropy of $\bar f$ with respect to its local Maxwellian, its quadratic part in the Maxwellian weight of Section~\ref{sec:kRO}, the Grad 13-moment estimate $\boldsymbol{\tau}{:}\boldsymbol{\tau}/4p^2+|\mathbf{q}|^2/5p^2T$ of that quadratic part, and the largest value of $|\bar f/M-1|$ within three thermal speeds of the local mean velocity. Ahead of the shock the relative entropy and its quadratic part agree, while the Grad estimate exceeds both by orders of magnitude, because the precursor heat flux is carried by molecules faster than five thermal speeds. Near the density midpoint the relative entropy peaks at $1.41\,k_B$ per molecule, its quadratic part is six times larger and $|\bar f/M-1|$ reaches 34. Inside the shock the Maxwellian weight is thus not a perturbation of the exact one, the quadratic and moment descriptions of the departure from equilibrium both fail, and a kinetic shock stability analysis must be built on the weight $1/\bar f$ itself. The shock interior is the one place in this paper where the base state is far from local equilibrium in the constitutive sense, that of large thermodynamic forces, as well as in the dynamical sense of Section~\ref{sec:linreg}.

\input{tables/shock}

%% file: tables/shock.tex
\begin{table}[h]
\centering
\caption{Hard-sphere shock at $\mathrm{Ma}=8$ (full Boltzmann operator, $48^3$ velocity nodes), per molecule in units of $k_B$; $x$ from the density midpoint in upstream mean free paths.}
\label{tab:shock}
\footnotesize
\begin{tabular}{@{}rrrrrrr@{}}
\toprule
$x/\lambda_1$ & $n/n_1$ & $T/T_1$ & $\mathcal{H}[\bar f\,|\,M]/n$ & $\tfrac12\|\bar f-M\|^2_{1/M}/n$ & Grad & $\max|\bar f/M-1|$ \\ \midrule
$-4.94$ & 1.003 & 1.16 & 0.0156 & 0.0148 & 0.775 & 0.44 \\
$-3.86$ & 1.011 & 1.60 & 0.138 & 0.132 & 4.01 & 0.90 \\
$-2.77$ & 1.043 & 3.25 & 0.668 & 1.04 & 6.14 & 3.7 \\
$-1.69$ & 1.182 & 8.65 & 1.41 & 8.11 & 2.57 & 16.6 \\
$-0.61$ & 1.744 & 17.7 & 0.753 & 2.73 & 0.376 & 33.6 \\
$0.48$ & 2.978 & 21.0 & 0.0724 & 0.162 & 0.0171 & 12.0 \\
$1.56$ & 3.672 & 21.0 & 0.00164 & 0.00189 & 0.00033 & 1.17 \\ \bottomrule
\end{tabular}
\end{table}

%% file: text/classical.tex
\section{Classical functionals as special cases}\label{sec:classical}\label{sec:recovery}
This section recovers from~\eqref{eq:bregman}--\eqref{eq:kmaster}, as special cases, five functionals that have served, explicitly or implicitly, as the norm or the energy balance of stability analyses: the excess entropy of Glansdorff and Prigogine, Chu's energy, the kinetic relative entropy, and the incompressible and kinetic Reynolds--Orr balances. Each is stated in its original form, recovered, and assessed for where it is rigorous, what it omits and its role in the linear stability theory of Section~\ref{sec:lst}. Together the recoveries show the exergy norm to be the common origin of the classical norms and the reference against which other choices, such as Mack's energy or the primitive-variable norms of Hanifi, Schmid and Henningson~\cite{hanifi1996}, can be assessed.

\subsection{The Glansdorff--Prigogine criterion}\label{sec:gp}
The oldest attempt to found stability on the second law is that of Glansdorff and Prigogine~\cite{glansdorff1971}. Near equilibrium, where the thermodynamic fluxes are linear in the forces, the total entropy production is minimal in the steady state and decreases towards it, and therefore serves as a Lyapunov function~\cite{prigogine1967}. This minimum principle fails far from equilibrium, where hydrodynamic instabilities arise, and Glansdorff and Prigogine turned instead to the entropy itself, expanded about the steady state, $s=\bar s+\delta s+\tfrac12\delta^2 s+\cdots$. Thermodynamic stability of matter ($c_v>0$, positive compressibility) gives $\delta^2 s<0$, so that $-\delta^2 s$ is a positive measure of the size of a disturbance, and for purely dissipative systems its rate of change is the \emph{excess entropy production}, the entropy production of the disturbance fluxes $\delta\mathbf{J}_i$ and forces $\delta\mathbf{X}_i$ alone,
\begin{equation}
\frac12\frac{d}{dt}\int_V\rho\,\delta^2 s\,dV=\int_V\sum_i\delta\mathbf{J}_i\cdot\delta\mathbf{X}_i\,dV ,
\label{eq:GP}
\end{equation}
so a non-negative excess entropy production is \emph{sufficient} for stability. Negative excess production does not imply instability. For moving fluids Glansdorff and Prigogine added the perturbation kinetic energy to $\delta^2 s$, and~\eqref{eq:GP} then acquires convective terms of either sign, through which the base flow feeds the disturbance. The general validity of the criterion has been disputed~\cite{keizer1974}, and its hydrodynamic thresholds are bounds, not sharp values.

In the language of linear stability theory, $-\frac12\delta^2(\rho s)$ is a disturbance norm,~\eqref{eq:GP} is its energy balance and the criterion is an energy method. The present theory makes this correspondence exact.
\begin{enumerate}\setcounter{enumi}{0}
\item \emph{Glansdorff--Prigogine,~\eqref{eq:GP}.} $\mathcal{B}_2=-\frac12\delta^2(\rho s)$ with the variation taken in the conserved variables $\mathbf{w}$. In primitive variables this is $-\frac12\delta^2(\rho s)$ at fixed $(\rho,\rho e)$ plus $\bar\rho|\tilde{\mathbf{u}}|^2/(2\bar T)$. The kinetic-energy term that Glansdorff and Prigogine added for moving fluids is therefore automatic. For a uniform base state without sources,~\eqref{eq:master} reduces to~\eqref{eq:GP} with $\sum_i\delta\mathbf{J}_i\cdot\delta\mathbf{X}_i=\partial\tilde{\mathbf{z}}\cdot\bar{\mathbf{K}}\partial\tilde{\mathbf{z}}$. The convective terms of either sign noted above are the inviscid and $\mathbf{K}_1$ productions, the same terms that feed disturbances in the budgets to be derived in Section~\ref{sec:lst}. The Glansdorff--Prigogine criterion is therefore the energy method in the exergy norm, introduced as~\eqref{eq:energymethod} in Section~\ref{sec:lst}, and its thresholds are energy-method thresholds, of the kind that Table~\ref{tab:thresholds} of Section~\ref{sec:cases} will show to lie one to two orders of magnitude below the modal thresholds of shear flows. What the criterion lacks is the modal and non-modal analysis in the same norm, which Section~\ref{sec:lst} supplies.
\end{enumerate}

\subsection{Chu's energy as a disturbance exergy}\label{sec:chu}
For a compressible ideal gas perturbed by $(\tilde{\mathbf{u}},\tilde\rho,\tilde T)$ about $(\bar{\mathbf{u}},\bar\rho,\bar T)$, Chu~\cite{chu1965} defined the disturbance energy
\begin{equation}
\mathcal{E}_\mathrm{Chu}=\frac12\int_V\left[\bar\rho|\tilde{\mathbf{u}}|^2+\frac{R \bar T}{\bar\rho}\tilde\rho^2+\frac{\bar\rho c_v}{\bar T}\tilde T^2\right]dV ,
\label{eq:chu}
\end{equation}
in which the density weight is $R\bar T/\bar\rho=\bar c^2/(\gamma\bar\rho)$, not $\bar c^2/\bar\rho$. The weights were chosen so that, for a uniform base state, the pressure-work exchange between the kinetic and the potential parts cancels exactly, and this cancellation, rather than a derivation from first principles, has remained the justification of~\eqref{eq:chu} in compressible stability analysis~\cite{hanifi1996}. In general, $d\mathcal{E}_\mathrm{Chu}/dt$ contains (i) production terms built from base-flow gradients ($\nabla\bar{\mathbf{u}}$, $\nabla \bar T$, $\nabla\bar\rho$, $\nabla\cdot\bar{\mathbf{u}}$), (ii) a sign-definite dissipation that is the \emph{second-order} excess entropy production times $\bar T$ (not the first variation $\delta\sigma_s$, which is linear in the disturbance and sign-indefinite), and (iii) cubic terms. Unlike the incompressible case the cubic terms do not integrate to zero, so a compressible energy method based on~\eqref{eq:chu} is a linear (or small-amplitude) statement only.
\begin{enumerate}\setcounter{enumi}{1}
\item \emph{Chu,~\eqref{eq:chu}.} A single species without a separate vibrational mode reduces~\eqref{eq:genchu} to $\mathcal{E}_\mathrm{Chu}=\int_V\bar T\mathcal{B}_2\,dV$. The three ingredients of its balance listed above are the inviscid production, the dissipation, and the cubic remainder of~\eqref{eq:master}.
\end{enumerate}
Beyond deriving the weights of~\eqref{eq:chu} from the entropy Hessian, which makes the pressure-work cancellation a consequence of the symmetrization of Section~\ref{sec:bregman}, the present theory extends Chu's balance to non-uniform base states, steady or unsteady, that satisfy (H1)--(H5). The terms the cancellation leaves behind are then the thermal and inviscid productions of~\eqref{eq:master}, and the balance holds exactly for the unweighted functional $T_\mathrm{r}\int\mathcal{B}_2\,dV$, whereas weighting by $\bar T(\mathbf{x})$ inside the integral, as in~\eqref{eq:chu}, adds a term in $\nabla\bar T$ that matters about the boundary layer of Section~\ref{sec:mack}. For linear stability theory, in which Chu's energy has been the norm of most compressible non-modal analyses since the optimal disturbances of Hanifi, Schmid and Henningson~\cite{hanifi1996}, a convenient choice of norm is thus replaced by a derived one, continuous across thermochemical and kinetic descriptions through~\eqref{eq:genchu} and Section~\ref{sec:relent}.

\subsection{Relative entropy in the kinetic regime}\label{sec:relent}
In kinetic theory the state of a monatomic gas is described by the distribution function $f(\mathbf{x},\mathbf{v},t)$, and the distance of $f$ from a reference distribution $\bar f$ is measured by the relative entropy~\cite{kullback1951,cercignani1994}
\begin{equation}
\mathcal{H}[f\,|\,\bar f]=k_B\int_V\!\int\left(f\ln\frac{f}{\bar f}-f+\bar f\right)d^3\mathbf{v}\,dV\ \ge 0 ,
\label{eq:relent}
\end{equation}
where the terms $-f+\bar f$ make the integrand pointwise non-negative also when $f$ and $\bar f$ carry different mass, so that $\mathcal{H}$ vanishes only for $f=\bar f$. It is the kinetic counterpart of Chu's energy~\eqref{eq:chu}, in a sense made precise below. Boltzmann's $H$-theorem makes $\mathcal{H}$ decrease monotonically when $\bar f$ is a global Maxwellian compatible with the boundary conditions, which is the classical kinetic statement of the stability of equilibrium~\cite{cercignani1994}.

For a small disturbance, $f=\bar f(1+\phi)$, the relative entropy is quadratic in $\phi$ to leading order,
\begin{equation}
\mathcal{H}\simeq\mathcal{H}_2=\frac12 k_B\int_V\int \bar f\phi^2\,d^3\mathbf{v}\,dV=\frac12 k_B\int_V\int \frac{\tilde f^2}{\bar f}\,d^3\mathbf{v}\,dV ,\qquad \tilde f=\bar f\phi .
\label{eq:relent2}
\end{equation}
Its relation to Chu's energy appears when the base state is a local Maxwellian and the disturbance is itself a perturbed local Maxwellian, that is, a disturbance of density, velocity and temperature alone. Expanding the Maxwellian to first order in $(\tilde\rho,\tilde{\mathbf{u}},\tilde T)$ gives
\begin{equation*}
\phi=\frac{\tilde\rho}{\bar\rho}+\frac{\tilde{\mathbf{u}}\cdot\mathbf{c}}{R\bar T}+\frac{\tilde T}{\bar T}\left(\frac{c^2}{2R\bar T}-\frac32\right),\qquad \mathbf{c}=\mathbf{v}-\bar{\mathbf{u}},
\end{equation*}
whose three terms, the density, momentum and temperature disturbances, are mutually orthogonal in the Maxwellian weight $\bar f$. Inserting $\phi$ in $\mathcal{H}_2$, the cross terms vanish, and the Gaussian velocity moments of the remaining squares give, term by term, the three parts of Chu's energy,
\begin{equation}
\int_V \bar T\,\frac{k_B}{2}\int \bar f\phi^2\,d^3\mathbf{v}\,dV=\mathcal{E}_\mathrm{Chu}\quad (c_v=\tfrac32R),
\label{eq:relentchu}
\end{equation}
so that $\bar T\mathcal{H}_2$ is exactly Chu's energy of a monatomic gas, kinetic part included. This is the natural bridge from the continuum to the kinetic description.

One restriction matters. The $H$-theorem holds only about a global Maxwellian. About a sheared or heated base state, the evolution of $\frac12\int \bar f\phi^2$ contains production terms from the base gradients alongside free streaming and the negative semidefinite linearized collision operator, which makes it a kinetic Reynolds--Orr balance and not a Lyapunov identity. Free streaming, the term $\mathbf{v}\cdot\nabla f$ of the Boltzmann equation, is skew-adjoint in the weight $1/\bar f$ and therefore transports the disturbance without changing its norm, as advection does in the continuum. It nevertheless reshapes the disturbance. A disturbance of wavenumber $k$ oscillates in velocity space with frequency $kt$, so that molecules of different velocities drift out of phase and increasingly fine structure develops in $\mathbf{v}$ (phase mixing). Collisions act most strongly on such structure and damp it, so that free streaming accelerates the collisional decay without dissipating by itself, much as a shear flow tilts a disturbance into thin layers where viscosity damps it. The rate of the combined decay is the subject of hypocoercivity theory~\cite{villani2009,dolbeault2015}, taken up in Section~\ref{sec:open}.
\begin{enumerate}\setcounter{enumi}{2}
\item \emph{Relative entropy,~\eqref{eq:relent}.} Equation~\eqref{eq:relent} is the kinetic Bregman divergence, and its quadratic part on local-Maxwellian disturbances is the Chu energy of item~(ii). For linear stability theory, the quadratic part~\eqref{eq:relent2} is the disturbance norm of kLST, the kinetic quadratic part introduced as~\eqref{eq:kquad} in Section~\ref{sec:lst}, which weights the disturbance distribution function by $1/\bar f$ rather than measuring it in the unweighted $L^2$ norm. By~\eqref{eq:relentchu}, kinetic and continuum eigenmodes are then measured in the same norm. The restriction stated above is the kinetic form of the central result of Section~\ref{sec:theory}: about a global Maxwellian the norm can only decay, so that any kinetic instability must draw its energy from the non-equilibrium of the base state (Section~\ref{sec:kinetic}).
\end{enumerate}

\subsection{Incompressible limit: the Reynolds--Orr equation}\label{sec:ro}
For incompressible isothermal flow~\eqref{eq:chu} reduces to $\mathcal{E}=\frac12\bar\rho\int_V|\tilde{\mathbf{u}}|^2dV$. Exact nonlinear disturbances with no-slip (or stress-free, or periodic) boundaries then satisfy the Reynolds--Orr equation~\cite{reynolds1895,orr1907}
\begin{equation}
\frac{d\mathcal{E}}{dt}=-\int_V\bar\rho\,\tilde{\mathbf{u}}\cdot(\nabla\bar{\mathbf{u}})\cdot\tilde{\mathbf{u}}\,dV-\mu\int_V|\nabla\tilde{\mathbf{u}}|^2dV ,
\label{eq:RO}
\end{equation}
in which advection and pressure work have integrated to zero. The flow is monotonically and globally stable for all $\Rey<\Rey_E$, where $\Rey_E$ is the smallest value at which the right-hand side can vanish. This holds for any amplitude and any geometry, but it is only a \emph{sufficient} condition. Above $\Rey_E$ the disturbance energy can grow transiently, which is neither necessary nor sufficient for transition. At the linear level $\Rey_E$ is the value at which the numerical abscissa of the linearized operator in the energy norm crosses zero~\cite{trefethen1993,reddy1993,trefethen2005}.
\begin{enumerate}\setcounter{enumi}{3}
\item \emph{Reynolds--Orr,~\eqref{eq:RO}.} At uniform $\bar T$ and $\mathrm{Ma}\to0$ the terms of~\eqref{eq:master} reduce one by one. The source term vanishes, because without reactions, internal modes or heat release $\mathbf{S}=0$. The thermal parts of the inviscid production vanish with the base gradients of density and temperature, and the $\mathbf{K}_1$ term because the transport coefficients are disturbed only through $\tilde T$, absent in isothermal flow. The inviscid production becomes $-\bar\rho\tilde{\mathbf{u}}\cdot\nabla\bar{\mathbf{u}}\cdot\tilde{\mathbf{u}}$, the dissipation $\mu|\nabla\tilde{\mathbf{u}}|^2$, its heat-conduction part vanishing with $\tilde T$, and $\bar T\mathcal{B}_2\to\frac12\bar\rho|\tilde{\mathbf{u}}|^2$, the acoustic part $\tilde p^2/(2\bar\rho\bar c^2)$ vanishing as $\mathrm{Ma}\to0$. The cubic terms vanish because $\nabla\cdot\tilde{\mathbf{u}}=0$, which is why~\eqref{eq:RO} holds at finite amplitude only in the incompressible limit. For linear stability theory,~\eqref{eq:RO} is the balance by which shear flows are understood to extract energy from the base flow. Its maximization gives the energy Reynolds number $\Rey_E$, the transient growth of incompressible flows, defined in~\eqref{eq:gain} of Section~\ref{sec:lst}, is measured in its norm, and on a normal mode it becomes the Rayleigh quotient in the energy norm, derived as~\eqref{eq:rayleighq} in Section~\ref{sec:lst} and evaluated for the Tollmien--Schlichting wave in Section~\ref{sec:ppoiseuille}. The recovery fixes its domain of validity. In the incompressible isothermal limit the kinetic energy is the exergy norm, so that these results carry over unchanged, and compressibility, heat transfer, thermochemistry and rarefaction enter as additional terms of~\eqref{eq:master} and~\eqref{eq:kmaster}, not as a change of norm.
\end{enumerate}

\subsection{Kinetic Reynolds--Orr balance about a sheared base state}\label{sec:kRO}
The kinetic counterpart of the Reynolds--Orr equation was derived in the kLST of~\cite{theofilis2026kLST}. For a parallel shear flow $\bar U(y)$ the base state is $\bar f=M(\mathbf{c})+\bar U'(y)\bar g(\mathbf{c})$, where $M$ is the Maxwellian in the peculiar velocity $\mathbf{c}=\mathbf{v}-\bar U\hat{\mathbf{x}}$ ($R\bar T=1$) and $\mathcal{L}_M\bar g=c_xc_yM$ is the Chapman--Enskog correction~\cite{chapman1970}. Omitting body forces, the linearized equation for a disturbance $\hat f(y,\mathbf{c},t)e^{i(\alpha x+\beta z)}$, with $\alpha$ and $\beta$ the streamwise and spanwise wavenumbers, can be written in the peculiar velocity as
\begin{equation}
\partial_t\hat f=-c_y\partial_y\hat f-i\big(\alpha(c_x+\bar U)+\beta c_z\big)\hat f+\bar U'c_y\partial_{c_x}\hat f+\mathcal{L}_M\hat f+\bar U'\mathcal{L}_{\bar g}\hat f ,
\label{eq:kshear}
\end{equation}
whose terms are, in order, wall-normal streaming, streamwise and spanwise phase, velocity-space shear, and collisions about the Maxwellian and about its Chapman--Enskog correction. In the norm $E=\frac12\int\!\int|\hat f|^2M^{-1}\,d\mathbf{c}\,dy$ the streaming term reduces to a boundary flux, the phase term is imaginary, and one integration by parts in $c_x$, with $\partial_{c_x}M^{-1}=c_xM^{-1}$, turns the velocity-space shear into the production term. The result is the kinetic Reynolds--Orr equation, equation~(16) of~\cite{theofilis2026kLST},
\begin{equation}
\frac{dE}{dt}=\underbrace{-\frac12\int\!\!\int \bar U'c_xc_y\frac{|\hat f|^2}{M}\,d\mathbf{c}\,dy}_{\mathcal{P}}
\;\underbrace{+\langle\hat f,\mathcal{L}_M\hat f\rangle}_{-\mathcal{D}_c\le0}
\;\underbrace{-\frac12\Biggl[\int c_y\frac{|\hat f|^2}{M}\,d\mathbf{c}\Biggr]_{\rm lower}^{\rm upper}}_{-\mathcal{D}_w\le0}
\;+\;\mathrm{Re}\,\langle\hat f,\bar U'\mathcal{L}_{\bar g}\hat f\rangle .
\label{eq:kRO}
\end{equation}
Here the inner product is $\langle\hat f,\hat g\rangle=\int\!\int\hat f^*\hat g\,M^{-1}\,d\mathbf{c}\,dy$, with the asterisk denoting the complex conjugate, so that $E=\frac12\langle\hat f,\hat f\rangle$, and the four terms on the right-hand side are as follows. The production $\mathcal{P}$ is the energy exchanged with the base flow through the velocity-space shear, the kinetic counterpart of the Reynolds-stress production. The collisional dissipation $\mathcal{D}_c=-\langle\hat f,\mathcal{L}_M\hat f\rangle$ is non-negative because the collision operator linearized about a Maxwellian is self-adjoint and negative semidefinite in this inner product, which is the linearized $H$-theorem. The wall term $\mathcal{D}_w$ is the net flux of the norm through the lower and upper walls, carried by molecules with wall-normal velocity $c_y$, and it is non-negative for diffuse reflection by the Darrozes--Guiraud inequality~\cite{darrozes1966,sone2007}. The last term couples the disturbance to the non-equilibrium part $\bar U'\bar g$ of the base state through the collision operator linearized about it. It is of either sign and of relative order $\mathrm{Ma}\,\Kn$.

For a hydrodynamic disturbance, a perturbed local Maxwellian with amplitudes $(\hat\rho,\hat{\mathbf{u}},\hat T)$ of density, velocity and temperature,
\begin{equation}
\hat f=M\Big(\hat\rho+\hat{\mathbf{u}}\cdot\mathbf{c}+\hat T\,\frac{c^2-3}{2}\Big),
\label{eq:khydro}
\end{equation}
the velocity moments of the production term give
\begin{equation}
\mathcal{P}=-\int \bar U'\,\mathrm{Re}(\hat u_x\hat u_y^*)\,dy ,
\label{eq:kprodhydro}
\end{equation}
which is the continuum shear production of~\eqref{eq:RO}, and $E$ is Chu's energy of a monatomic gas, in agreement with~\eqref{eq:relentchu}. Examples of transient-growth and pseudospectrum computations in the norm $E$, for plane Couette, plane Poiseuille, mixing-layer and Blasius flows with the full Boltzmann collision operator and its BGK, ES-BGK and Shakhov models, are given in~\cite{theofilis2026kLST}.

The weight $M^{-1}$ makes $E$ the quadratic part of the relative entropy with respect to the \emph{local} Maxwellian $M$, not with respect to $\bar f$, so that~\eqref{eq:kRO} is not the exact relative-entropy balance~\eqref{eq:kmaster} about $\bar f$. For the BGK operator the two weights differ by the relative correction $\varepsilon\,c_xc_y$, with $\varepsilon=\bar U'/\nu_\mu=O(\mathrm{Ma}\,\Kn)$ the shear rate in units of the collision frequency, and on hydrodynamic disturbances the two energies differ by
\begin{equation}
E_{\bar f}-E_M=-\mathcal{P}/\nu_\mu+O(\varepsilon^2E_M)
\label{eq:weightdiff}
\end{equation}
as derived in ESM~\S\ref{S-sec:weights}.\footnote{Verified in ESM Table~\ref{S-tab:verify}, row~32.} The two balances are therefore equivalent for $\mathrm{Ma}\,\Kn\ll1$ on disturbances of bounded velocity support, but not uniformly in velocity (ESM~\S\ref{S-sec:weights}).

Unlike~\eqref{eq:RO},~\eqref{eq:kRO} has no dissipation acting on the macroscopic part of the disturbance. Collisions conserve mass, momentum and energy, so that $\mathcal{D}_c$ and the coupling term vanish on the projection $\Pi_h\hat f$ on the collision invariants, and a hydrodynamic disturbance supported away from the walls has $\mathcal{D}_w=0$. For such a disturbance $dE/dt=\mathcal{P}$, and maximizing over $\hat u_x=\pm\hat u_y$ localized at the maximum of $|\bar U'|$ bounds from below the numerical abscissa of the linearized kinetic operator $\mathcal{A}$, the right-hand side of the equation for $\hat f$, $\omega_N(\mathcal{A})=\sup_{\hat f}\mathrm{Re}\langle\hat f,\mathcal{A}\hat f\rangle/\langle\hat f,\hat f\rangle$ in the norm $E$, by the inviscid value,
\begin{equation}
\omega_N(\mathcal{A})\ \ge\ \tfrac12\max_y|\bar U'(y)|\qquad\text{for all }\Rey,\ \Kn .
\label{eq:kabsc}
\end{equation}
The bound holds for the Chapman--Enskog base state with continuous $\bar U'$ and for collision operators that annihilate the collision invariants, among them the linearized Boltzmann operator and its BGK, ES-BGK and Shakhov models (ESM~\S\ref{S-sec:abscissa}). It concerns the numerical abscissa in this norm, not the spectrum, and row~29 of ESM Table~\ref{S-tab:verify} shows the abscissa of the BGK operator approaching it as the collision frequency grows. Viscous dissipation is therefore not instantaneous in kinetic theory. It appears only on the collision time, after streaming has generated the non-equilibrium part of the disturbance. Consequently no finite kinetic energy Reynolds number exists in this norm. The classical energy method of Section~\ref{sec:ro} defines $\Rey_E$ as the Reynolds number below which $dE/dt<0$ for every disturbance, whereas here, at every Reynolds and Knudsen number, hydrodynamic disturbances localized where $|\bar U'|$ is largest have $dE/dt=\mathcal{P}>0$ at $t=0$, because neither collisions nor walls act on them. The degeneracy is, however, a property of the norm, not an instability of the flow. The initial growth lasts only about one collision time, after which the slaved non-equilibrium part is dissipated as in the continuum, so that the gain it produces is the production rate times the collision time, $\frac12|\bar U'|/\nu_\mu=\varepsilon/2$. Below the continuum $\Rey_E$ the largest transient energy gain of hydrodynamic initial data therefore exceeds unity only marginally,
\begin{equation}
G_{\max}=\max_{t\ge0}\ \max_{\hat f(0)}\frac{E(t)}{E(0)},\qquad G_{\max}-1=O(\mathrm{Ma}\,\Kn)\quad(\Rey<\Rey_E),
\label{eq:kGmax}
\end{equation}
with $\hat f(0)$ of the form~\eqref{eq:khydro}. A finite bound $\Rey_E(\Kn)$ requires a hypocoercive modification of the norm, discussed in Section~\ref{sec:open}.

For linear stability theory,~\eqref{eq:kRO} is the kinetic budget~\eqref{eq:kbudget}, evaluated for kLST eigenmodes of plane Poiseuille flow in Section~\ref{sec:ppoiseuille}.
\begin{enumerate}\setcounter{enumi}{4}
\item \emph{Kinetic Reynolds--Orr,~\eqref{eq:kRO}.} For an isothermal shear flow, $\bar f=M+\bar U'\bar g$ and the weight $1/M$ reduce~\eqref{eq:kmaster} to~\eqref{eq:kRO} to $O(\mathrm{Ma}\,\Kn)$, written in the lab rather than the peculiar velocity. The shear term of $\partial_y(-\ln M)$ gives $\mathcal{P}$, the Maxwellian part of the collision term gives $-\mathcal{D}_c$ by Proposition~\ref{prop:sources}, and $\bar U'\mathcal{L}_{\bar g}$ is the sign-indefinite non-equilibrium part.
\item \emph{Inviscid abscissa,~\eqref{eq:kabsc}.} This is the statement of Section~\ref{sec:nullspace} for a monatomic gas, under the hypotheses stated above.
\end{enumerate}

\input{tables/compare}

Table~\ref{tab:compare} summarizes the five functionals. The functionals give rigorous but conservative bounds, whereas modal LST gives the sharp threshold of exponential growth, in arbitrary geometries through BiGlobal and TriGlobal eigenvalue problems~\cite{theofilis2011} and in the rarefied regime by linearizing the Boltzmann or model kinetic equations directly, without a moment closure~\cite{theofilis2026kLST}. Section~\ref{sec:lst} combines the two, carrying out linear stability theory in the norm that the functionals share.

%% file: tables/compare.tex
\begin{table}[!htb]
\centering
\caption{Classical functionals recovered in Section~\ref{sec:classical}.}
\label{tab:compare}
\footnotesize\setlength{\tabcolsep}{3pt}\renewcommand{\arraystretch}{1.05}
\begin{tabular}{@{}>{\raggedright\arraybackslash}p{0.125\linewidth}*{5}{>{\raggedright\arraybackslash}p{0.157\linewidth}}@{}}
\toprule
 & \textbf{Glansdorff--Prigogine} $\delta^2 s$,~\eqref{eq:GP} & \textbf{Chu} $\mathcal{E}_\mathrm{Chu}$,~\eqref{eq:chu} & \textbf{Relative entropy} $\mathcal{H}$,~\eqref{eq:relent} & \textbf{Reynolds--Orr},~\eqref{eq:RO} & \textbf{Kinetic Reynolds--Orr},~\eqref{eq:kRO} \\ \midrule
\textbf{Original justification} & Stability of matter, $\delta^2 s<0$; excess entropy production & Cancellation of pressure work about a uniform base state & $H$-theorem & Advection and pressure work integrate to zero & Derived in the weight $M^{-1}$~\cite{theofilis2026kLST} \\[2pt]
\textbf{Recovered as} & $\mathcal{B}_2=-\frac12\delta^2(\rho s)$ in $\mathbf{w}$, item~(i) & $\int\bar T\mathcal{B}_2\,dV$, single species, item~(ii) & Kinetic Bregman divergence, item~(iii) & Incompressible isothermal limit, item~(iv) & \eqref{eq:kmaster} with weight $1/M$, to $O(\mathrm{Ma}\,\Kn)$, item~(v) \\[2pt]
\textbf{Rigorous when} & Purely dissipative, uniform base state; sufficient only & Small amplitude; single species in thermal equilibrium & Lyapunov only about a global Maxwellian & Any amplitude, incompressible only; sufficient only & $\mathrm{Ma}\,\Kn\ll1$, bounded velocity support \\[2pt]
\textbf{Added by the present theory} & Kinetic-energy term automatic; convective terms identified as production & Derived as exergy; exact about base states admitted by (H1)--(H5); extension to mixtures~\eqref{eq:genchu}; kinetic counterpart & $\bar T\mathcal{H}_2=\mathcal{E}_\mathrm{Chu}$ on hydrodynamic disturbances, \eqref{eq:relentchu}; production about non-equilibrium base states & Kinetic energy is the exergy norm; other effects enter as additional terms & Weight identified; degeneracy of the energy method~\eqref{eq:kabsc}, item~(vi) \\[2pt]
\textbf{Role in LST} & Energy method~\eqref{eq:energymethod}, bound $\Rey_E$ & Norm of compressible non-modal analyses and budgets & Norm of kLST~\eqref{eq:kquad} & $\Rey_E$, transient growth~\eqref{eq:gain}, Rayleigh quotient~\eqref{eq:rayleighq} & Kinetic budget~\eqref{eq:kbudget} \\ \bottomrule
\end{tabular}
\end{table}

%% file: text/lst.tex
\needspace{8\baselineskip}
\section{Linear stability theory in the exergy norm}\label{sec:lst}
\subsection{Base flow and linear and nonlinear disturbances}\label{sec:split}
The thermodynamic formulation does not itself separate base flow and disturbance; the separation is imposed by linear stability theory. The base state $\bar{\mathbf{Q}}$ is a steady, time-periodic or otherwise time-dependent solution of the full Navier--Stokes--Fourier or Boltzmann equations, and the disturbance is defined as $\tilde{\mathbf{Q}}=\mathbf{Q}-\bar{\mathbf{Q}}$, so that
\begin{equation}
\partial_t\tilde{\mathbf{Q}}=\mathcal{L}(\bar{\mathbf{Q}})\,\tilde{\mathbf{Q}}+\mathcal{N}(\tilde{\mathbf{Q}}),
\label{eq:disturbance}
\end{equation}
where, with the governing equations written as $\partial_t\mathbf{Q}=\mathcal{R}(\mathbf{Q})$,
\begin{equation}
\begin{aligned}
\mathcal{L}(\bar{\mathbf{Q}})\,\tilde{\mathbf{Q}}&=\lim_{\epsilon\to0}\frac{\mathcal{R}(\bar{\mathbf{Q}}+\epsilon\tilde{\mathbf{Q}})-\mathcal{R}(\bar{\mathbf{Q}})}{\epsilon},\\
\mathcal{N}(\tilde{\mathbf{Q}})&=\mathcal{R}(\bar{\mathbf{Q}}+\tilde{\mathbf{Q}})-\mathcal{R}(\bar{\mathbf{Q}})-\mathcal{L}(\bar{\mathbf{Q}})\,\tilde{\mathbf{Q}}=O\big(|\tilde{\mathbf{Q}}|^2\big),
\end{aligned}
\label{eq:LN}
\end{equation}
so that $\mathcal{L}$ is the G\^ateaux derivative of $\mathcal{R}$ at the base state, which for the smooth operators considered here is also its Fr\'echet derivative, and $\mathcal{N}$ collects the nonlinear terms, which linear stability theory discards. Thermodynamics contributes the \emph{metric}, not the decomposition. In the conservative variables of~\eqref{eq:cons}, for example $\mathbf{w}=(\rho,\rho u_1,\rho u_2,\rho u_3,\rho E)^\mathsf{T}$ for a single gas in thermal equilibrium, augmented by the partial densities $\rho_s$ and the vibrational energy $\rho e_v$ for a reacting two-temperature mixture, the Taylor expansion of the entropy about the base state reads
\begin{equation}
\eta(\mathbf{w})=\eta(\bar{\mathbf{w}})+\bar{\mathbf{z}}\cdot\tilde{\mathbf{w}}+\tfrac12\,\tilde{\mathbf{w}}\cdot\bar{\mathbf{A}}^{-1}\tilde{\mathbf{w}}+O\big(|\tilde{\mathbf{w}}|^3\big),
\label{eq:taylor}
\end{equation}
with $\eta=-\rho s$ the mathematical entropy of Section~\ref{sec:bregman}. The linear term $\bar{\mathbf{z}}\cdot\tilde{\mathbf{w}}$ does not integrate to zero, because a non-equilibrium base state is not an extremum of the total entropy, whereas the quadratic term $\mathcal{B}_2=\tfrac12\tilde{\mathbf{w}}\cdot\bar{\mathbf{A}}^{-1}\tilde{\mathbf{w}}$ is positive definite pointwise by local thermodynamic stability. The Bregman divergence~\eqref{eq:bregmanintro} removes the linear term by construction, and its quadratic part defines the \emph{exergy inner product}
\begin{equation}
\langle\tilde{\mathbf{Q}}_a,\tilde{\mathbf{Q}}_b\rangle=\int_V\tilde{\mathbf{w}}_a^*\cdot\bar{\mathbf{A}}^{-1}\tilde{\mathbf{w}}_b\,dV,\qquad \tilde{\mathbf{w}}=\frac{\partial\mathbf{w}}{\partial\mathbf{Q}}\Big|_{\bar{\mathbf{Q}}}\tilde{\mathbf{Q}},
\label{eq:thip}
\end{equation}
with the asterisk denoting the complex conjugate, whose weight is the entropy Hessian $\bar{\mathbf{A}}^{-1}$ of Section~\ref{sec:bregman}, so that $\langle\tilde{\mathbf{Q}},\tilde{\mathbf{Q}}\rangle=2\int_V\mathcal{B}_2\,dV$, and in which a disturbance written in any set of variables $\mathbf{Q}$ is mapped to the conservative variables $\mathbf{w}$. Its kinetic counterpart is given below, in~\eqref{eq:kquad}. The base state then enters the disturbance balance only through the production terms, which are built from $\nabla\bar{\mathbf{u}}$, $\nabla \bar T$ and $\nabla\bar\rho$ and are the coefficients of $\mathcal{L}(\bar{\mathbf{Q}})$. It is neither a minimum- nor a maximum-dissipation state, apart from the Stokes-flow exceptions noted in Section~\ref{sec:linreg}.

The amplitude functions differ in what is separated in time, with modal LST seeking
\begin{equation}
\tilde{\mathbf{Q}}=\begin{cases}
\hat{\mathbf{Q}}(x_1,x_2,x_3)\,e^{-i\omega t} & \text{(TriGlobal)},\\[2pt]
\hat{\mathbf{Q}}(x_1,x_2)\,e^{i(k_3x_3-\omega t)} & \text{(BiGlobal)},\\[2pt]
\hat{\mathbf{Q}}(x_2)\,e^{i(k_1x_1+k_3x_3-\omega t)} & \text{(Local)},
\end{cases}
\label{eq:ansatz}
\end{equation}
according to whether the base state is inhomogeneous in three, two or one spatial direction, respectively, with $(x_1,x_2,x_3)$ orthogonal coordinates and $k_1$, $k_3$ the wavenumbers of the homogeneous directions, real in temporal theory, and $(x_1,x_2,x_3)=(x,y,z)$, $(k_1,k_3)=(\alpha,\beta)$ in Section~\ref{sec:cases}. The eigenvectors of $\mathcal{L}$ govern the asymptotic time limit $t\to\infty$, while early times are described by non-modal theory. The energy method in the exergy norm maximizes the instantaneous growth rate of the norm over all disturbances,
\begin{equation}
\max_{\tilde{\mathbf{Q}}}\ \frac{1}{\langle\tilde{\mathbf{Q}},\tilde{\mathbf{Q}}\rangle}\,\frac{d\langle\tilde{\mathbf{Q}},\tilde{\mathbf{Q}}\rangle}{dt}
=\max_{\tilde{\mathbf{Q}}}\ \frac{2\,\langle\tilde{\mathbf{Q}},\tfrac12(\mathcal{L}+\mathcal{L}^\dagger)\tilde{\mathbf{Q}}\rangle}{\langle\tilde{\mathbf{Q}},\tilde{\mathbf{Q}}\rangle} ,
\label{eq:energymethod}
\end{equation}
with $\mathcal{L}^\dagger$ the adjoint of $\mathcal{L}$ in the inner product~\eqref{eq:thip}. Its Euler--Lagrange solutions have the same spatial ansatz~\eqref{eq:ansatz} but are eigenvectors of the Hermitian part $\tfrac12(\mathcal{L}+\mathcal{L}^\dagger)$, and they govern $t\to0^+$. Optimal transient growth is measured by the gain
\begin{equation}
G(t)=\max_{\tilde{\mathbf{Q}}(0)}\frac{\langle\tilde{\mathbf{Q}}(t),\tilde{\mathbf{Q}}(t)\rangle}{\langle\tilde{\mathbf{Q}}(0),\tilde{\mathbf{Q}}(0)\rangle}=\big\|e^{\mathcal{L}t}\big\|_\mathrm{th}^2 ,
\label{eq:gain}
\end{equation}
the largest amplification of the norm over all initial disturbances, attained by the leading right singular vector of the propagator $e^{\mathcal{L}t}$ in the inner product~\eqref{eq:thip}~\cite{butler1992,reddy1993,trefethen1993}, for compressible BiGlobal flow by Quintanilha et al.~\cite{quintanilha2022}, and computed as will be described in Section~\ref{sec:numerics}. Its initial slope $dG/dt|_{t=0^+}$ is the maximum~\eqref{eq:energymethod} of the energy method, and as $t\to\infty$ it grows as $e^{2\omega_{i}t}$ with $\omega_i$ the growth rate of the least stable eigenvalue. In between, when $\mathcal{L}$ is non-normal, $G$ can exceed the modal growth $e^{2\omega_it}$ by orders of magnitude, although never the bound $e^{2\omega_Nt}$ set by the energy method, with $\omega_N$, the numerical abscissa of $\mathcal{L}$, half the maximum~\eqref{eq:energymethod}. Because $G$ is defined through a norm, its value depends on the inner product, and in~\eqref{eq:thip} it measures the amplification of the quadratic relative entropy, that is, of the disturbance exergy divided by $\bar T$, rather than of an energy chosen for convenience. The modal eigenvectors, the optima of the energy method and the optimal initial conditions of transient growth coincide only when $\mathcal{L}$ is normal in the inner product~\eqref{eq:thip}, as in Rayleigh--B\'enard convection.

The same procedure, applied to the Boltzmann equation, is kinetic linear stability theory (kLST)~\cite{theofilis2026kLST}. In the kinetic setting the base state is the steady solution $\bar f(\mathbf{x},\mathbf{v})$ of the Boltzmann equation, which is not a Maxwellian at finite $\Kn$. The disturbance is written relative to it, $\tilde f=\bar f\phi$, and the ansatz~\eqref{eq:ansatz} becomes
\begin{equation}
\phi=\begin{cases}
\hat\phi(x_1,x_2,x_3,\mathbf{v})\,e^{-i\omega t} & \text{(TriGlobal)},\\[2pt]
\hat\phi(x_1,x_2,\mathbf{v})\,e^{i(k_3x_3-\omega t)} & \text{(BiGlobal)},\\[2pt]
\hat\phi(x_2,\mathbf{v})\,e^{i(k_1x_1+k_3x_3-\omega t)} & \text{(local)},
\end{cases}
\label{eq:kansatz}
\end{equation}
so that the amplitude function $\hat\phi$ lives in phase space. The quadratic part of the relative entropy,
\begin{equation}
\frac{k_B}{2}\int\!\!\int\frac{\tilde f^2}{\bar f}\,d^3\mathbf{v}\,d\mathbf{x}=\frac{k_B}{2}\int\!\!\int\bar f\,|\phi|^2\,d^3\mathbf{v}\,d\mathbf{x},
\label{eq:kquad}
\end{equation}
defines the kinetic exergy inner product
\begin{equation}
\langle\phi_a,\phi_b\rangle=k_B\int_V\!\!\int\bar f\,\phi_a^*\phi_b\,d^3\mathbf{v}\,d\mathbf{x},
\label{eq:kip}
\end{equation}
whose weight is the base distribution itself, the counterpart of $\bar{\mathbf{A}}^{-1}$ in~\eqref{eq:thip}.

The connection between continuum LST and kLST is explicit for a monatomic gas about a local Maxwellian, $\bar f=M$. The hydrodynamic moments of the disturbance, density $\tilde\rho=m\int\tilde f\,d^3\mathbf{v}$, velocity $\bar\rho\tilde{\mathbf{u}}=m\int\mathbf{c}\tilde f\,d^3\mathbf{v}$ and temperature $\tilde T$, with $\mathbf{c}=\mathbf{v}-\bar{\mathbf{u}}$ the peculiar velocity and $m$ the molecular mass, define the hydrodynamic part of $\phi$, and the remainder $\phi_\perp$ carries no density, momentum or energy,
\begin{equation}
\phi=\underbrace{\frac{\tilde\rho}{\bar\rho}+\frac{\mathbf{c}\cdot\tilde{\mathbf{u}}}{R\bar T}+\Big(\frac{|\mathbf{c}|^2}{2R\bar T}-\frac32\Big)\frac{\tilde T}{\bar T}}_{\phi_h}+\phi_\perp,\qquad
\int M\,\phi_\perp\,\psi_m\,d^3\mathbf{v}=0,
\label{eq:hdecomp}
\end{equation}
with $\psi_m\in\{1,\mathbf{c},|\mathbf{c}|^2\}$ the collision invariants. The two parts are orthogonal in~\eqref{eq:kip}, because $\phi_h$ is a combination of collision invariants, and the hydrodynamic part reproduces the continuum norm, so that
\begin{equation}
\langle\phi,\phi\rangle=\langle\tilde{\mathbf{Q}},\tilde{\mathbf{Q}}\rangle+k_B\int_V\!\!\int M\,|\phi_\perp|^2\,d^3\mathbf{v}\,d\mathbf{x},\qquad \tilde{\mathbf{Q}}=(\tilde\rho,\tilde{\mathbf{u}},\tilde T)^\mathsf{T},
\label{eq:kpyth}
\end{equation}
the first term being the continuum inner product~\eqref{eq:thip}, $\bar T$ times which is the generalized Chu energy~\eqref{eq:genchu}.
In Grad's thirteen-moment description~\cite{grad1949} the non-hydrodynamic part of a disturbance is carried by its viscous stress and heat flux, which the kinetic norm adds to the continuum one weighted by the inverse base pressure (ESM~\S\ref{S-sec:grad13}). In the continuum limit these are slaved to the gradients of the hydrodynamic disturbances, so that the added norm is of relative order $\Kn^2$, and it becomes comparable with the hydrodynamic part only when $\Kn$ is no longer small.

Three consequences follow. First, continuum and kinetic modes are measured in one norm, and the kinetic norm exceeds the continuum one by exactly the non-hydrodynamic content $\phi_\perp$ of the disturbance. Second, the Rayleigh quotient~\eqref{eq:rayleighq} of the next subsection applies to kLST unchanged, with $\mathcal{L}$ the linearized Boltzmann operator and~\eqref{eq:kip} the inner product, and on hydrodynamic disturbances its production reduces to the continuum one~\eqref{eq:compprod}, as shown in Section~\ref{sec:kinetic}. Third, the kLST spectrum contains the hydrodynamic modes of continuum LST, modified at $O(\Kn)$ as found for incompressible parallel shear flows~\cite{theofilis2026kLST}, together with modes dominated by $\phi_\perp$, which have no continuum counterpart and are damped on the collision time. For a non-Maxwellian base state the split~\eqref{eq:kpyth} holds only approximately, because the weight $\bar f$ no longer makes $\phi_h$ and $\phi_\perp$ exactly orthogonal, and replacing $\bar f$ by $M$ in the weight is valid to $O(\mathrm{Ma}\,\Kn)$ (Section~\ref{sec:kRO}). The equality of the continuum and kinetic norms on hydrodynamic disturbances is illustrated in Section~\ref{sec:ppoiseuille}, where the continuum and kinetic budgets of the Tollmien--Schlichting wave of plane Poiseuille flow are compared term by term.

\subsection{The growth rate of a normal mode as an energy budget}\label{sec:budget}
\emph{Temporal growth rate.} For any linear operator $\mathcal{L}$ and any eigenpair $\mathcal{L}\hat{\mathbf{Q}}=-i\omega\,\hat{\mathbf{Q}}$, the inner product with $\hat{\mathbf{Q}}$ gives
\begin{equation}
\omega_i=\frac{\mathrm{Re}\langle\hat{\mathbf{Q}},\mathcal{L}\hat{\mathbf{Q}}\rangle}{\langle\hat{\mathbf{Q}},\hat{\mathbf{Q}}\rangle}=\frac{\langle\hat{\mathbf{Q}},\tfrac12(\mathcal{L}+\mathcal{L}^\dagger)\hat{\mathbf{Q}}\rangle}{\langle\hat{\mathbf{Q}},\hat{\mathbf{Q}}\rangle},
\label{eq:rayleighq}
\end{equation}
so the growth rate of every eigenmode is the Rayleigh quotient of the Hermitian part of the operator~\cite{golub2013,trefethen2005}. In the exergy norm of Section~\ref{sec:bregman}, which has so far served to compare solutions of conservation laws~\cite{dafermos1979,diperna1979}, this quotient becomes an exergy budget of the mode. This is the Reynolds--Orr balance evaluated on a normal mode. It is standard in energy-budget analyses of instability modes and goes back to the Reynolds--Orr energy method itself~\cite{reynolds1895,orr1907}. Because~\eqref{eq:rayleighq} is an identity, the agreement of a computed budget with the computed eigenvalue is a consistency check: it measures the accuracy of the eigenvector and of the quadrature, not independent physics. The eight-digit agreement of the eigenvalue with~\cite{orszag1971}, reported in Section~\ref{sec:ppoiseuille}, is a separate check of the eigenvalue solver. Three kinds of statement are therefore kept apart below. Identities, such as~\eqref{eq:rayleighq}, \eqref{eq:floquetbudget} and~\eqref{eq:spatialbudget}, hold by construction and serve as consistency checks. Interpretations are what the exergy metric attaches to their terms. Predictions are tested independently, for example the threshold~\eqref{eq:relaxcrit} of Section~\ref{sec:relax} against the full dispersion relation, the second-mode neutral curve of Section~\ref{sec:mack} against Mack, and the dominance of thermal production in the second mode against the shear-only picture.

The value of~\eqref{eq:rayleighq} lies elsewhere. It holds in any inner product and for any linearized system. The physics enters through the choice of norm in which each term has a meaning. In the exergy norm of Section~\ref{sec:bregman} the terms are production, dissipation and sources, and~\eqref{eq:rayleighq} then states which mechanism pays for the growth. In the relaxing gas treated in Section~\ref{sec:relax} this yields the instability threshold in closed form. The identity carries over directly to the following settings.
\begin{enumerate}
\item \emph{Compressible flow.} The terms of~\eqref{eq:compprod} split the growth rate of a Mack mode into shear production and stratification production, as will be computed in Section~\ref{sec:mack}.
\item \emph{BiGlobal and TriGlobal modes.} The production density becomes a spatial map. This map is related to the wavemaker but distinct from it. The wavemaker, the region in which the feedback that sustains a global mode acts, was first located through the adjoint by Hill~\cite{hill1992}, whose map of the cylinder wake reproduced the positions at which a small control cylinder suppresses vortex shedding in the experiments of Strykowski and Sreenivasan~\cite{strykowski1990}, and was formalized as the structural sensitivity by Giannetti and Luchini~\cite{giannetti2007}. The production density shows where the disturbance energy is drawn from, whereas the structural sensitivity shows where the feedback acts. The two maps were compared for the incompressible wake of a rotating cylinder by Pralits, Brandt and Giannetti~\cite{pralits2010}; see Luchini and Bottaro~\cite{luchini2014} for the adjoint background. The exergy norm extends the production map to compressible and thermochemically active flows, where it includes the stratification and source terms of~\eqref{eq:master}.
\item \emph{The neutral curve.} Along it $\mathcal{P}=\mathcal{D}$, so the neutral curve can be read as an energy balance.
\item \emph{Spatial theory.} The spatial counterpart requires the energy-flux form of the balance in place of its time-derivative form, and is derived next.
\end{enumerate}

\emph{Spatial growth rate.} For a time-harmonic disturbance with real $\omega$, the time average of~\eqref{eq:master} removes $d\mathcal{B}_2/dt$ and leaves the streamwise divergence of the averaged exergy flux $\langle F_x\rangle=\langle\frac12\tilde{\mathbf{z}}\cdot\mathbf{B}_x\tilde{\mathbf{z}}-\tilde{\mathbf{z}}\cdot\mathbf{G}_{x,1}\rangle$, integrated across the layer, balanced by production, dissipation and sources. For a spatial mode $\propto e^{i(\alpha x-\omega t)}$, $\partial_x\langle F_x\rangle=-2\alpha_i\langle F_x\rangle$, so that
\begin{equation}
-\alpha_i=\frac{\langle\mathcal{P}-\mathcal{D}+\tilde{\mathbf{z}}\cdot\mathbf{S}_1\rangle}{2\int\langle F_x\rangle\,dy},
\label{eq:spatialbudget}
\end{equation}
the spatial counterpart of~\eqref{eq:rayleighq}, with the energy flux in place of the energy. The $N$-factor of the $e^N$ method, $N=\int_{x_0}^{x}-\alpha_i\,dx$, originally formulated by Schlichting~\cite{schlichting1933}\footnote{Schlichting computed the largest amplification factor $e^{N}$ over all frequencies along the flat plate and found amplitude ratios of about 4 and 9 at the observed transition Reynolds numbers.} but commonly attributed to Smith and Gamberoni~\cite{smith1956} and van Ingen~\cite{vaningen1956}, is therefore the streamwise integral of this budget. It is the logarithm of the amplitude ratio in the exergy norm, and~\eqref{eq:spatialbudget} splits it into the contributions of the individual production and dissipation terms. The quotient requires $\int\langle F_x\rangle\,dy\neq0$. For a weakly growing wave the averaged flux is the group velocity times the averaged energy (ESM~\S\ref{S-sec:flux}), so~\eqref{eq:spatialbudget} applies to modes that carry energy in a definite direction. It fails near points of zero group velocity, which are the saddle points of the transition between convective and absolute instability, and a negative flux identifies an upstream-propagating mode, for which the sign of $-\alpha_i$ is read accordingly.

As an example, for incompressible flow the averaged energy flux of a temporal mode, with real $\alpha$, is
\begin{equation}
\langle F_x\rangle=\frac14\bar U\big(|\hat u|^2+|\hat v|^2\big)+\frac12\mathrm{Re}(\hat p\hat u^*),
\label{eq:incfluxT}
\end{equation}
the sum of advection and pressure work of the disturbance energy, which is periodic in $x$ and therefore does not enter~\eqref{eq:rayleighq}, while its spatial counterpart, with complex $\alpha$, acquires a viscous diffusion term,
\begin{equation}
\langle F_x\rangle=\frac14\bar U\big(|\hat u|^2+|\hat v|^2\big)+\frac12\mathrm{Re}(\hat p\hat u^*)+\frac12\nu\alpha_i\big(|\hat u|^2+|\hat v|^2\big),
\label{eq:incflux}
\end{equation}
and the dissipation then contains $|\alpha|^2$ in place of $\alpha^2$. Both are derived in full in ESM~\S\ref{S-sec:spatialflux}, where~\eqref{eq:incflux} leads to~\eqref{eq:spatialbudget}.

\emph{Local and global theory.} Identity~\eqref{eq:rayleighq} holds for any linear operator and so does not distinguish local from global stability problems, but the terms it produces do. In local theory the base state depends on $y$ alone, only $\overline{\partial_y\mathbf{B}_y}$ contributes to the inviscid production, the disturbance is periodic in the homogeneous directions, and the boundary term of~\eqref{eq:master} vanishes by (H5). In BiGlobal and TriGlobal theory~\cite{theofilis2011} every component $\overline{\partial_j\mathbf{B}_j}$ contributes, and the production density becomes a map over the two- or three-dimensional domain. Three classes of terms absent from local theory then appear. Streamwise deceleration enters through the normal-stress production $-\bar\rho\,|\tilde u|^2\,\partial_x\bar U$, which is positive wherever an adverse pressure gradient decelerates the flow, and through the strain term $-\bar\rho\,\tilde u\tilde v\,\partial_x\bar V$, which adds to the shear term $-\bar\rho\,\tilde u\tilde v\,\partial_y\bar U$ of~\eqref{eq:compprod}. Separation adds reversed flow and a detached, inflectional shear layer. The stationary three-dimensional global mode of a steady two-dimensional laminar separation bubble, inaccessible to local analysis, peaks just downstream of the maximum extent of the recirculation region and persists past reattachment~\cite{theofilis2000}, and the global budget identifies which of these terms feeds it. Streamwise gradients of pressure, density and temperature finally give the stratification terms of~\eqref{eq:compprod} streamwise counterparts, in which $\tilde u$ multiplies $\partial_x\bar p$, $\partial_x\bar\rho$ and $\partial_x\bar T$ as $\tilde v$ multiplies their $y$-derivatives in local theory. All three classes act together when an oblique shock impinges on a laminar boundary layer: the shock imposes an adverse pressure gradient, the boundary layer decelerates and, if the shock is strong enough, separates, and pressure, density and temperature rise across the interaction over a few boundary-layer thicknesses, so that the streamwise gradients are comparable to the wall-normal ones. A local analysis at each station sees these effects only indirectly, through the modified wall-normal profiles, whereas the global budget attributes the growth of the stationary three-dimensional mode of such an interaction~\cite{robinet2007} to shear, deceleration and thermal production separately. Three consequences follow.

First, the global budget closes exactly only if the base state is an exact steady solution of the governing equations, so that (H1) holds, and it then carries none of the non-parallel residual of the parallel-flow approximation (Section~\ref{sec:mack}). Beyond the first bifurcation such states require dedicated methods, discussed in Section~\ref{sec:step1}, and the time-averaged mean flows~\cite{barkley2006} or partially converged solutions often analyzed instead do not satisfy (H1). The residual of a mean flow is the divergence of the Reynolds stresses and that of an unconverged solution its truncation error, and either enters the budget as a production term of no physical origin, whose size measures how far the base state is from a steady solution.

The kinetic setting does not ease the difficulty. Direct simulation Monte Carlo~\cite{bird1994}, the dominant method for rarefied flows, delivers the base state as a time or ensemble average whose statistical error decays only as the inverse square root of the sample size~\cite{hadjiconstantinou2003}. Such a base state satisfies (H1) only to within this noise, and its gradients, which enter the production directly, are noisier still. Deterministic solvers of the Boltzmann equation~\cite{malkov2015} and of its model equations~\cite{xu2010} do converge to steady states to round-off, but in two and three spatial dimensions the velocity space raises the dimension of phase space to five or six, and converged multidimensional kinetic base states remain costly and rare. In either setting the residual of (H1) should therefore be reported alongside any global budget.

Second, on a truncated domain the boundary term no longer vanishes at inflow and outflow, and the exergy flux through the open boundaries enters the budget of every global mode. In open flows, whose global modes grow towards the outflow, this flux can dominate. This bears on the long-standing debate over whether a global mode of an open flow is a physical instability or a ``box mode'' of the truncated domain, whose eigenvalue is set by the artificial inflow and outflow conditions and does not converge as the domain is lengthened~\cite{rodriguez2008,rodriguez2011box,lesshafft2018}. Boundary closures consistent with the field equations reduce this dependence. The author's linearized pressure Poisson equation~\cite{theofilis2017} removes the spurious modes that the pressure-compatibility condition introduces on collocated grids, in closed and open flows alike, and the Robin-type outflow conditions of Cui, Sigawi and Karp~\cite{cui2026}, informed by local stability analysis of the outflow profile, converge the global modes of bluff-body wakes on substantially shorter domains. Neither can by construction remove the dependence. The budget offers a quantitative diagnostic: a mode fed predominantly by the volume production terms is physical, whereas a mode whose growth is sustained by the boundary flux is a box mode, its budget measuring the truncation rather than the physics.

Third, the global modes of convectively unstable open flows are strongly non-normal~\cite{chomaz2005}, so that the cross terms of~\eqref{eq:Einterf} dominate the energy of any superposition, and the modal budget describes the asymptotic mode, not the convective amplification that the local spatial budget~\eqref{eq:spatialbudget} and its $N$-factor capture. The two budgets thus answer different questions: the local spatial budget the streamwise amplification of a wave, the global budget the energetics of a self-excited oscillation or of a mode on a closed or periodic domain.

The kinetic form of~\eqref{eq:rayleighq} is the kinetic Reynolds--Orr balance~\eqref{eq:kRO}, equation~(16) of~\cite{theofilis2026kLST}, evaluated on a kLST eigenmode,
\begin{equation}
\omega_i=\frac{\mathcal{P}-\mathcal{D}_c-\mathcal{D}_w+\mathrm{Re}\langle\hat f,\bar U'\mathcal{L}_{\bar g}\hat f\rangle}{2E}.
\label{eq:kbudget}
\end{equation}
The budgets~\eqref{eq:rayleighq},~\eqref{eq:spatialbudget} and~\eqref{eq:kbudget} are illustrated in Section~\ref{sec:cases}, in Section~\ref{sec:ppoiseuille} for the Tollmien--Schlichting wave of plane Poiseuille flow in the continuum and kinetic descriptions, temporally and spatially, the latter from the continuum limit into the rarefied regime, in Sections~\ref{sec:ccouette} and~\ref{sec:mack} for the acoustic modes of supersonic Couette flow and Mack's second mode, and in Sections~\ref{sec:relax} and~\ref{sec:rijke} for the source-driven instabilities of a vibrationally excited gas and of the Rijke tube.

\subsection{Floquet exponents of time- and space-periodic flows as period-averaged budgets}\label{sec:floquet}
Floquet theory~\cite{floquet1883} describes the linear instability of base states that are periodic in time, $\bar{\mathbf{w}}(\mathbf{x},t+T_\mathrm{p})=\bar{\mathbf{w}}(\mathbf{x},t)$ with period $T_\mathrm{p}$, or in space, $\bar{\mathbf{w}}(x_1+\Lambda_\mathrm{p},x_2,x_3,t)=\bar{\mathbf{w}}(x_1,x_2,x_3,t)$ with spatial period $\Lambda_\mathrm{p}$ along $x_1$~\cite{herbert1988}. For the time-periodic case, treated first,~\eqref{eq:rayleighq} generalizes directly. Write a Floquet mode as $\hat{\mathbf{Q}}(t)=e^{\sigma t}\mathbf{p}(t)$ with $\mathbf{p}(t+T_\mathrm{p})=\mathbf{p}(t)$, $\sigma=\sigma_r+i\sigma_i$ the Floquet exponent and $\mu=e^{\sigma T_\mathrm{p}}$ the Floquet multiplier, an eigenvalue of the monodromy operator, in the notation of Herbert~\cite{herbert1988} for secondary instability. With $\mathcal{L}_\mathrm{H}(t)$ the Hermitian part of the time-dependent operator, including the $\partial_t\bar{\mathbf{A}}$ term of~\eqref{eq:master}, the instantaneous balance reads
\begin{equation}
2\sigma_r\langle\mathbf{p},\mathbf{p}\rangle+\frac{d}{dt}\langle\mathbf{p},\mathbf{p}\rangle=2\langle\mathbf{p},\mathcal{L}_\mathrm{H}(t)\,\mathbf{p}\rangle ,
\label{eq:floqinst}
\end{equation}
in which $\langle\cdot,\cdot\rangle$ is the exergy inner product~\eqref{eq:thip}, evaluated at every instant with the time-dependent weight $\bar{\mathbf{A}}^{-1}(t)$. Its two quadratic forms are the disturbance energy, $\frac12\langle\mathbf{p},\mathbf{p}\rangle=\int_V\mathcal{B}_2\,dV$, and the instantaneous production minus dissipation, $\langle\mathbf{p},\mathcal{L}_\mathrm{H}(t)\,\mathbf{p}\rangle$. The $\partial_t\bar{\mathbf{A}}$ term of $\mathcal{L}_\mathrm{H}(t)$ is exactly the contribution of the time dependence of the weight, by~\eqref{eq:dtA0}.

Integration over one period removes the derivative of the periodic function and gives
\begin{equation}
\sigma_r=\frac{\displaystyle\int_0^{T_\mathrm{p}}\langle\mathbf{p},\mathcal{L}_\mathrm{H}(t)\,\mathbf{p}\rangle\,dt}{\displaystyle\int_0^{T_\mathrm{p}}\langle\mathbf{p},\mathbf{p}\rangle\,dt}.
\label{eq:floquetbudget}
\end{equation}
The Floquet exponent is the period-averaged Rayleigh quotient: production minus dissipation, averaged over the cycle, divided by the averaged energy. Three consequences follow.
\begin{itemize}
\item \emph{Intracyclic growth.} The instantaneous budget can be positive during part of the cycle and negative during the rest. This is the energy statement of growth and decay within a cycle, the behavior observed in oscillating boundary layers. A mode is unstable when production wins on average, not at every instant.
\item \emph{Non-normality of the monodromy operator.} The monodromy operator is generally non-normal. A disturbance can therefore grow transiently within a cycle although every Floquet multiplier lies inside the unit circle. The energy-method threshold becomes a statement about monotonic decay over every portion of the cycle, which is stricter than the Floquet threshold, by the same logic that places $\Rey_E$ below $\Rey_c$.
\item \emph{Non-equilibrium sources.} Proposition~\ref{prop:sources} applies instant by instant. A base state that remains in local equilibrium throughout the cycle keeps collisions, chemistry and relaxation dissipative. A periodic base state that lags equilibrium, such as a finite-amplitude acoustic wave in a relaxing gas, can feed disturbances through the source term. This is the time-periodic counterpart of the relaxing gas treated in Section~\ref{sec:relax}.
\end{itemize}
The three properties are illustrated on the damped Mathieu oscillator~\cite{mathieu1868}, a one-degree-of-freedom model of parametric forcing by a periodic base state, for which the period-averaged quotient~\eqref{eq:floquetbudget} was found to equal $\sigma_r$ of the monodromy operator to $10^{-13}$, and the mode can be unstable although it decays during part of each cycle, or stable although it grows during part of it (ESM~\S\ref{S-sec:mathieu}). A steady base state is the special case of constant $\mathbf{p}$, for which~\eqref{eq:floquetbudget} reduces to~\eqref{eq:rayleighq} with $\sigma_r=\omega_i$.

Time-periodic flows have a long stability literature, reviewed by Davis~\cite{davis1976}, which treats both the Floquet and the energy approaches. What the present framework adds is the $\partial_t\bar{\mathbf{A}}$ production of~\eqref{eq:master} for compressible and thermochemically active base states, the kinetic trajectory form of~\eqref{eq:kmaster}, and the period-averaged budget~\eqref{eq:floquetbudget} expressed in the exergy norm.

For base states that are periodic in space the classical example is the secondary instability of a boundary layer carrying a finite-amplitude Tollmien--Schlichting wave, whose base state, the mean flow plus the primary wave, is periodic in the streamwise direction and steady in a frame moving with the phase speed of the primary wave, as in the theory of Herbert~\cite{herbert1988}. In that frame the growth rate of a secondary mode is the Rayleigh quotient~\eqref{eq:rayleighq} with the volume integral taken over one wavelength $\Lambda_\mathrm{p}$ of the primary wave, the spatial counterpart of the period average in~\eqref{eq:floquetbudget}, and its production separates into the part drawn from the mean flow and the part drawn from the primary wave.

In BiGlobal Floquet analysis of periodic wakes, for example the secondary instability of the cylinder wake of Barkley and Henderson~\cite{barkley1996} or of the periodic wakes of airfoils in massively separated flow at large angles of attack of He et al.~\cite{he2017}, the period-averaged production density becomes a spatial map of where, over a shedding cycle, the three-dimensional instability draws its energy. As for the steady case above, this map is distinct from the period-averaged structural sensitivity, which Luchini, Giannetti and Pralits~\cite{luchini2009} and Giannetti, Camarri and Luchini~\cite{giannetti2010} introduced for time-periodic base flows and computed for the mode~A and mode~B instabilities of the cylinder wake. The period-averaged identity~\eqref{eq:floquetbudget} in the exergy norm supplies the energetic counterpart of their analysis, including the $\partial_t\bar{\mathbf{A}}$ production of compressible periodic wakes. The period-averaged budget~\eqref{eq:floquetbudget} is applied to the Floquet instability of the Stokes layer in Section~\ref{sec:stokes}.

\subsection{Modal amplitudes, biorthogonality and energy budgets}\label{sec:biorth}
The identity~\eqref{eq:rayleighq} and the biorthogonality of direct and adjoint eigenfunctions sit on either side of one dividing line: the pairing of a mode with \emph{itself} in an energy norm, as opposed to the pairing of direct with \emph{adjoint} modes in a bilinear form.

Biorthogonality pairs direct and adjoint eigenfunctions, $\langle\hat{\mathbf{Q}}_j^\dagger,\hat{\mathbf{Q}}_k\rangle=\delta_{jk}$. Salwen and Grosch~\cite{salwen1981} derived it for the Orr--Sommerfeld equation, including the continuous spectrum. Tumin carried it to the decomposition of spatially growing disturbances in the incompressible boundary layer~\cite{tumin2003}, and, with co-workers, to compressible boundary layers~\cite{gaydos2004} and to three-dimensional compressible spatial normal modes~\cite{tumin2007}. Fedorov and Tumin~\cite{fedorov2003} used the temporal counterpart to solve the initial-value problem of the hypersonic boundary layer. Biorthogonality yields \emph{exact modal amplitudes}: projecting numerical or experimental data onto the adjoint modes picks out each mode, the entropy, vorticity and acoustic branches of the continuous spectrum included. The identity~\eqref{eq:rayleighq}, by contrast, pairs a mode with itself in a physical norm and yields the \emph{exergy budget} of one mode, that is, which mechanism pays for its growth.

The two meet when an arbitrary disturbance is expanded with the biorthogonal amplitudes $c_j(t)$ and measured in the exergy norm,
\begin{equation}
E(t)=\sum_j|c_j|^2\langle\hat{\mathbf{Q}}_j,\hat{\mathbf{Q}}_j\rangle+\sum_{j\ne k}c_j^*c_k\langle\hat{\mathbf{Q}}_j,\hat{\mathbf{Q}}_k\rangle .
\label{eq:Einterf}
\end{equation}
The diagonal terms are governed mode by mode by~\eqref{eq:rayleighq}, through the production, dissipation and sources of each mode. The cross terms exist only because the eigenvectors are not orthogonal in the norm, and they give rise to the transient growth. The exergy budget of the whole disturbance is therefore not the sum of the modal budgets, and the difference is exactly the interference that biorthogonality isolates. The biorthogonal decomposition and the exergy budget are complementary: the first states how much of each mode is present, the second where each mode's energy comes from and how strongly the modes interfere.

Two closer links follow. The first concerns spatial theory, in which Tumin's orthogonality relation for spatial modes~\cite{tumin2003} and the exergy flux of the spatial budget~\eqref{eq:spatialbudget} turn out to be two applications of one identity. For the linearized operator $\mathcal{L}$, its adjoint $\mathcal{L}^\dagger$ and any two fields $\mathbf{q}$ and $\mathbf{q}^\dagger$, integration by parts gives Green's formula, or Lagrange identity,
\begin{equation}
\langle\mathbf{q}^\dagger,\mathcal{L}\mathbf{q}\rangle=\langle\mathcal{L}^\dagger\mathbf{q}^\dagger,\mathbf{q}\rangle+\oint\mathbf{J}(\mathbf{q}^\dagger,\mathbf{q})\cdot\mathbf{n}\,dS ,
\label{eq:lagrange}
\end{equation}
in which $\mathbf{J}$, the bilinear concomitant, collects the boundary terms of the integrations by parts. Applied to a slab of the layer between $x$ and $x+dx$, whose walls and far field remove the wall-normal component, the boundary term becomes $\partial_x\int J_x\,dy\,dx$.

Paired with an adjoint solution, a direct spatial mode $\mathbf{q}_j\propto e^{i\alpha_jx}$ with $\mathcal{L}\mathbf{q}_j=0$ and an adjoint mode $\mathbf{q}_k^\dagger$ with $\mathcal{L}^\dagger\mathbf{q}_k^\dagger=0$ make both volume terms of~\eqref{eq:lagrange} vanish, so that $\int J_x(\mathbf{q}_k^\dagger,\mathbf{q}_j)\,dy$ is independent of $x$. Since it varies as $e^{i(\alpha_j-\alpha_k)x}$, it vanishes unless $\alpha_j=\alpha_k$. This is Tumin's orthogonality relation, whose normalization defines the amplitudes $c_j$ of the multimode decomposition.

Paired with itself, $\mathbf{q}^\dagger=\mathbf{q}$, the same identity splits the real part of $\langle\mathbf{q},\mathcal{L}\mathbf{q}\rangle$ into the Hermitian part $\frac12\langle\mathbf{q},(\mathcal{L}+\mathcal{L}^\dagger)\mathbf{q}\rangle$, which is the production minus dissipation, and the boundary term, in which the concomitant of a mode with itself is twice its exergy flux, $J_x(\mathbf{q},\mathbf{q})=2F_x$. For a time-harmonic mode the left-hand side averages to zero, and the result is~\eqref{eq:spatialbudget}. The two results thus differ only in the pairing. Between a direct and an adjoint solution the concomitant is conserved. Between a mode and itself it is not, because the operator is not self-adjoint, and its Hermitian part, the production minus dissipation, drives the flux. This is the dividing line stated at the start of this subsection.

The second link is that the entropy variables simplify the adjoint. With $\tilde{\mathbf{w}}=\bar{\mathbf{A}}\tilde{\mathbf{z}}$, the linearized system reads $\bar{\mathbf{A}}\partial_t\tilde{\mathbf{z}}=\mathcal{M}\tilde{\mathbf{z}}$ with
\begin{equation}
\mathcal{M}\tilde{\mathbf{z}}=-\partial_j(\mathbf{B}_j\tilde{\mathbf{z}})+\partial_j(\bar{\mathbf{K}}_{jk}\partial_k\tilde{\mathbf{z}})+\mathbf{C}\tilde{\mathbf{z}}+\dots,\qquad
\mathcal{M}^{\mathsf T}=-\mathcal{M}_\mathrm{inv}-\overline{\partial_j\mathbf{B}_j}+\mathcal{M}_\mathrm{visc}+\mathbf{C}^{\mathsf T},
\label{eq:entadjoint}
\end{equation}
where $\mathcal{M}_\mathrm{inv}$ and $\mathcal{M}_\mathrm{visc}$ are the inviscid and viscous parts, $\mathbf{C}=\overline{\partial\mathbf{S}/\partial\mathbf{w}}\bar{\mathbf{A}}$, the transpose is taken in the unweighted $L^2$ product, the adjoint in the norm $\int\tilde{\mathbf{z}}\cdot\bar{\mathbf{A}}\tilde{\mathbf{z}}$ is $\bar{\mathbf{A}}^{-1}\mathcal{M}^{\mathsf T}$, and the dots stand for the $\mathbf{K}_1$ term. The adjoint of the inviscid operator is minus the operator, corrected by the base-gradient term $-\overline{\partial_j\mathbf{B}_j}$, which is the production.

Fourier collocation on a strongly non-uniform periodic base state confirmed both properties of the inviscid operator to round-off (ESM~\S\ref{S-sec:adjcheck}). Dissipation is self-adjoint, and sources enter transposed. The adjoint of the linearized compressible equations, which a biorthogonal decomposition requires, is thus obtained almost mechanically, and the departure of the inviscid operator from skew-adjointness, $\frac12(\mathcal{M}_\mathrm{inv}+\mathcal{M}_\mathrm{inv}^{\mathsf T})=-\frac12\overline{\partial_j\mathbf{B}_j}$, is precisely the production. For non-reacting gases this is a modest simplification. For reacting and two-temperature gases, whose adjoints are laborious to derive by hand, it is a substantial one. The transpose formula fixes only the adjoint differential expression. The adjoint problem is completed by the boundary conditions that make the bilinear concomitant vanish, which depend on the domain and on the direct conditions. For a reacting two-temperature gas at a no-slip, isothermal, non-catalytic wall, the direct conditions $\tilde{\mathbf{u}}=0$, $\tilde T=\tilde T_v=0$ and $\mathbf{n}\cdot\tilde{\mathbf{J}}_s=0$ make the velocity and energy components of $\tilde{\mathbf{z}}$ vanish at the wall, and the concomitant then vanishes if and only if the corresponding components of the adjoint vanish and the adjoint species fluxes $\mathbf{n}\cdot\bar{\mathbf{K}}_{nk}\partial_k\mathbf{z}^\dagger$ vanish in the species rows (ESM~\S\ref{S-sec:adjbc}). The entropy variables thus give Dirichlet conditions of the same form for velocity and temperatures and natural conditions for the species.

%% file: text/numerics.tex
\section{Numerical implementation}\label{sec:numerics}
This section turns the theory of Sections~\ref{sec:theory}--\ref{sec:lst} into a step-by-step algorithm, written for the practitioner of local and global, modal and non-modal linear stability theory. The algorithm has nine steps in three stages. Steps~1--4 prepare the base state, classify the sources and construct the two objects that the theory adds to a standard analysis: the metric $\mathsf{W}$, obtained from the Hessian of the entropy at the base state, and the linearized operator kept as a sum of blocks $\mathsf{L}_k$, inviscid, dissipative and source, rather than assembled into a single matrix. Step~5 is the eigenvalue computation of standard LST. Steps~6--9 use $\mathsf{W}$ and the $\mathsf{L}_k$ alone to construct the adjoint, to decompose each growth rate into production, dissipation and source contributions, to integrate these along a boundary layer or over a period, and to repeat the non-modal analysis in the exergy norm. Steps~1 and~5 are therefore common to every stability analysis, steps~2--4 add the metric, the blockwise storage of the operator and the classification of the sources, and steps~6--9 are where the theory enters. The same nine steps apply in local and global, temporal, spatial and Floquet, continuum and kinetic analyses, and only the quadrature, the grid and the form of the budget change from one setting to another.

The theory changes no eigenvalue, because the spectrum of a linearized operator does not depend on the norm in which its eigenvectors are measured. What it supplies is a metric, which fixes every non-modal result and every energy-stability bound, an adjoint consistent with that metric, and a term-by-term reading of every growth rate. The algorithm can therefore be added to any existing stability solver without touching the eigenvalue computation, and all results of Section~\ref{sec:cases} below were obtained in this way. Algorithm~1 is stated below, and its nine steps are described, in the same order and with the numerical details needed to reproduce the results, in Sections~\ref{sec:step1}--\ref{sec:step9}, one subsection for each step. The kinetic implementation follows in the last subsection.

\begin{center}
\fbox{\begin{minipage}{0.94\linewidth}
\small
\textbf{Algorithm~1.} Linear stability analysis and exergy budget.

\emph{Input:} the balance laws~\eqref{eq:cons} or the kinetic equation, the entropy $\eta$ or $k_B\int(f\ln f-f)\,d^3\mathbf{v}$, the transport and source models, and the boundary conditions.
\renewcommand{\labelenumi}{\arabic{enumi}.}
\begin{enumerate}
\item \emph{Base state.} Compute $\bar{\mathbf{w}}$ or $\bar f$, steady, time-periodic or slowly varying, and the residual of the full equations.
\item \emph{Exergy norm.} Form the weight matrix of the quadratic part $\mathcal{B}_2$ in the variables of the solver, and its discrete counterpart $\mathsf{W}$ on the grid.
\item \emph{Operator.} Assemble the linearized operator as the sum of its inviscid, dissipative and source parts, and, for an unsteady base state, the $\partial_t\bar{\mathbf{A}}$ term.
\item \emph{Sources.} Test each thermochemical source against the equilibrium condition~\eqref{eq:eqtest} of Proposition~\ref{prop:sources}.
\item \emph{Direct eigenvalue problem.} Solve the local temporal or spatial, BiGlobal, TriGlobal, Floquet or kinetic eigenvalue problem with the solver at hand.
\item \emph{Adjoint eigenvalue problem.} Form the adjoint in the metric $\mathsf{W}$ and normalize the direct and adjoint eigenvectors biorthogonally.
\item \emph{Modal budget.} Evaluate the Rayleigh quotient term by term and check its closure against the eigenvalue.
\item \emph{Integration and mapping.} Split the $N$-factor into mechanisms, average over the period, or map the production density of a global mode.
\item \emph{Non-modal analysis.} Compute transient growth, optimal disturbances, pseudospectra, the numerical abscissa and $\Rey_E$ in the metric $\mathsf{W}$.
\end{enumerate}
\emph{Output:} the eigenvalues of standard LST, their exergy budgets, biorthogonal amplitudes, and the non-modal results in the exergy norm.
\end{minipage}}
\end{center}
Steps~1 and~5 are those of any stability analysis and are unchanged. Steps~2--4 replace the choice of a norm by hand, and steps~6--9 replace the derivation of the adjoint by hand, attach a physical reading to the results and extend them to non-modal growth. The formulas of steps~2--4 depend only on the gas model and are derived once for a given set of equations, and the cost of steps~6--8 is that of a few matrix--vector products with the eigenvectors, negligible beside step~5. Only step~9 involves a computation of the cost of a standard non-modal analysis, and it is the same computation performed in a different metric.

\subsection{Step 1: base state and its residual}\label{sec:step1}
The base states of local theory are similarity or parallel solutions: the Blasius and compressible boundary layers obtained from the Howarth--Dorodnitsyn or Levy--Lees transformations, Couette and Poiseuille profiles, and the Stokes layer. Those of global theory are numerical solutions of the full equations, obtained by time marching while the flow is stable and by Newton--Krylov iteration~\cite{knoll2004}, selective frequency damping~\cite{akervik2006} or residual recombination~\cite{citro2017} beyond the first bifurcation, as discussed in Section~\ref{sec:budget}. Those of kinetic theory are Chapman--Enskog distributions or solutions of the steady kinetic equation by DSMC~\cite{bird1994} or deterministic solvers. Whatever its origin, the base state is substituted into the full equations on the grid of the stability computation, and the residual $\bar{\mathbf{r}}=\mathcal{R}(\bar{\mathbf{w}})-\partial_t\bar{\mathbf{w}}$ is evaluated with the differentiation matrices that will be used for the disturbance. If $\bar{\mathbf{r}}$ is small compared with the truncation error of the stability computation, (H1) holds to that accuracy. Otherwise the residual is retained as a term of the budget, $\langle\hat{\mathbf{Q}},\mathsf{R}\hat{\mathbf{Q}}\rangle$ with $\mathsf{R}$ the linearization of the residual operator, which is how the non-parallel term of the boundary layer is carried in Section~\ref{sec:mack} and how a time-averaged mean flow or a statistically sampled kinetic base state would be assessed. The base-state derivatives that enter the production terms are computed with the same differentiation matrices, so that the discrete production is consistent with the discrete operator.

\subsection{Step 2: exergy norm and its weight matrix}\label{sec:step2}
A stability solver may be written in primitive variables, $(\rho_s,\mathbf{u},T,T_v)$ in the general case and $(\rho,\mathbf{u},T)$ or $(p,\mathbf{u},T)$ for a single species, in the conserved variables $\mathbf{w}$, or in the entropy variables $\mathbf{z}=\eta'(\mathbf{w})$. Denoting the variables of the solver by $\mathbf{Q}$ and the Jacobian of the change of variables at the base state by $\mathbf{J}$, so that $\tilde{\mathbf{w}}=\mathbf{J}\tilde{\mathbf{Q}}$, the quadratic part of the relative entropy becomes a quadratic form in the disturbance of the solver,
\begin{equation}
\mathbf{J}=\frac{\partial\mathbf{w}}{\partial\mathbf{Q}}\bigg|_{\bar{\mathbf{Q}}},\qquad
\mathcal{B}_2=\frac12\,\tilde{\mathbf{Q}}\cdot\mathbf{W}\tilde{\mathbf{Q}},\qquad
\mathbf{W}=\mathbf{J}^{\mathsf T}\eta''(\bar{\mathbf{w}})\,\mathbf{J}.
\label{eq:JBW}
\end{equation}
The weight matrix is simplest in primitive variables. For an ideal mixture the cross terms then cancel by the Maxwell relations, and~\eqref{eq:genchu} gives $\mathbf{W}$ in the diagonal form
\begin{equation}
\mathbf{W}=\mathrm{diag}\Big(\frac{R_s}{\bar\rho_s},\ \frac{\bar\rho}{\bar T},\frac{\bar\rho}{\bar T},\frac{\bar\rho}{\bar T},\ \frac{\bar\rho c_v}{\bar T^2},\ \frac{\bar\rho c_{vv}}{\bar T_v^2}\Big),
\label{eq:Wdiag}
\end{equation}
where $R_s$, $c_v$ and $c_{vv}$ are the species gas constants and the mixture heat capacities of~\eqref{eq:genchu}. For a single species~\eqref{eq:Wdiag} reduces to the weights $(R/\bar\rho,\bar\rho/\bar T,\bar\rho c_v/\bar T^2)$ of $(\tilde\rho,\tilde{\mathbf{u}},\tilde T)$, that is to Chu's energy divided by $\bar T$.\footnote{For a gas at rest, the block of $\eta''(\bar{\mathbf{w}})$ for the partial densities and the internal energy is, up to the factor $k_B$, the Hessian of the entropy density that defines the Ruppeiner metric of equilibrium fluctuation theory~\cite{ruppeiner1995}. The matrix $\mathbf{W}$ is therefore that metric written in primitive variables and supplemented by the kinetic-energy block $\bar\rho/\bar T$, and $\exp(-\int\mathcal{B}_2\,dV/k_B)$ is Einstein's probability of an equilibrium fluctuation $\tilde{\mathbf{w}}$.} In incompressible isothermal flow $\mathbf{W}$ reduces to the identity on the velocity, up to the constant factor $\rho/T$, and the pressure, which acts as a Lagrange multiplier, carries zero weight. For a single species in $(\rho,\mathbf{u},T)$, with $E=c_vT+\tfrac12|\mathbf{u}|^2$, the Jacobian is
\begin{equation}
\mathbf{J}=\begin{pmatrix}1&\mathbf{0}^{\mathsf T}&0\\ \bar{\mathbf{u}}&\bar\rho\,\mathbf{I}&\mathbf{0}\\ \bar E&\bar\rho\,\bar{\mathbf{u}}^{\mathsf T}&\bar\rho c_v\end{pmatrix},
\label{eq:Jprim}
\end{equation}
and the Jacobian of a mixture with vibrational non-equilibrium has the same structure, with one column for each partial density and a further column for $T_v$. The weight matrices in the other variables follow from~\eqref{eq:Wdiag} and~\eqref{eq:Jprim} without differentiating $\eta$. A solver in $(p,\mathbf{u},T)$ multiplies $\mathbf{J}$ on the right by the Jacobian of $(\rho,\mathbf{u},T)$ with respect to $(p,\mathbf{u},T)$, a solver in conserved variables uses $\eta''(\bar{\mathbf{w}})=\mathbf{J}^{-\mathsf T}\mathbf{W}\mathbf{J}^{-1}$, and a solver in entropy variables uses its inverse. The cross terms that appear in these variables are part of the metric and must be retained.

On collocation nodes $y_i$ with quadrature weights $\varsigma_i$, Clenshaw--Curtis weights for Chebyshev nodes and Gauss--Lobatto weights for Legendre--Gauss--Lobatto nodes, including the Jacobian of any coordinate mapping, the discrete inner product is
\begin{equation}
\langle\mathbf{a},\mathbf{b}\rangle=\mathbf{a}^{\mathsf H}\mathsf{W}\,\mathbf{b},\qquad \mathsf{W}=\mathrm{diag}(\varsigma_i)\otimes\mathbf{W}(y_i),
\label{eq:discreteip}
\end{equation}
with the tensor-product extension $\mathrm{diag}(\varsigma_i\varsigma_j)\otimes\mathbf{W}(x_i,y_j)$ in BiGlobal and $\mathrm{diag}(\varsigma_i\varsigma_j\varsigma_k)\otimes\mathbf{W}(x_i,y_j,z_k)$ in TriGlobal analysis, the superscript $\mathsf H$ denoting the conjugate (Hermitian) transpose. The matrix $\mathsf{W}$ is diagonal for an ideal mixture in primitive variables, block diagonal otherwise, and positive definite by the convexity of $\eta$. Its Cholesky factor $\mathsf{F}$, with $\mathsf{W}=\mathsf{F}^{\mathsf H}\mathsf{F}$, is therefore trivial to form, and it is the only object through which the metric enters steps~6--9.

\subsection{Step 3: linearized operator and its decomposition}\label{sec:step3}
The eigenvalue problem of step~5 needs only the assembled operator $\mathsf{L}$. The budget needs more, because it attributes the growth rate to the physical processes of which $\mathsf{L}$ is composed. The operator is therefore stored as the sum of its physical parts,
\begin{equation}
\mathsf{L}=\mathsf{L}_\mathrm{inv}+\mathsf{L}_\mathrm{dis}+\mathsf{L}_\mathrm{src}+\mathsf{L}_\mathrm{t},
\label{eq:Lsplit}
\end{equation}
where $\mathsf{L}_\mathrm{inv}$ collects the convective and pressure terms, $\mathsf{L}_\mathrm{dis}$ the viscous, conductive and diffusive terms together with the linearization of the transport coefficients, $\mathsf{L}_\mathrm{src}$ the Jacobian of the thermochemical sources, and $\mathsf{L}_\mathrm{t}$ the term $-\frac12\partial_t\bar{\mathbf{A}}$ of a time-dependent base state. The four blocks correspond one to one to the terms of the master balance~\eqref{eq:master}: production and boundary flux, dissipation, sources, and the unsteadiness of the base state.

A stability code assembles $\mathsf{L}$ term by term, as coefficient matrices built from the base state multiplied by differentiation matrices, and each term is placed in its block according to its physical origin instead of being added into a single matrix. The blocks are formed in the variables of the solver, and no transformation to entropy variables is required, because the thermodynamics enters only through the metric $\mathsf{W}$ of step~2.

The contribution of each block to the growth rate is measured by its Hermitian part in the metric $\mathsf{W}$,
\begin{equation}
\mathsf{H}_k=\tfrac12\big(\mathsf{L}_k+\mathsf{W}^{-1}\mathsf{L}_k^{\mathsf H}\mathsf{W}\big),
\label{eq:Hpart}
\end{equation}
which is the discrete counterpart of the corresponding term of~\eqref{eq:master}, and each Hermitian part has a definite physical meaning. Transport is skew-adjoint in the exergy metric, so convection and pressure work drop out of the Hermitian part of $\mathsf{L}_\mathrm{inv}$, which consists of the production $-\frac12\overline{\partial_j\mathbf{B}_j}$, non-zero only where the base state is non-uniform, and of the exergy flux through the boundary. The Hermitian part of $\mathsf{L}_\mathrm{dis}$ is minus the dissipation, which is negative semi-definite, together with the term from the linearized transport coefficients, which has no definite sign. The Hermitian part of $\mathsf{L}_\mathrm{src}$ is the source term, negative semi-definite for a source that satisfies~\eqref{eq:eqtest} of step~4, and $\mathsf{L}_\mathrm{t}$ contributes the rate of change of the metric of an unsteady base state, which vanishes for a steady one.

The production can be resolved further into its mechanisms. The production terms of $\mathsf{L}_\mathrm{inv}$ are each proportional to one base-state derivative, of the velocity, the temperature or the density, the pressure gradient being expanded into the last two. Grouping the terms by that derivative splits $\mathsf{L}_\mathrm{inv}$ into blocks whose Hermitian parts are the shear production and the thermal and density-stratification production of~\eqref{eq:compprod}, and in BiGlobal and TriGlobal analyses the same grouping separates the contributions of the gradients in each direction.

As an example, Malik~\cite{malik1990} writes the compressible LST equations of a parallel boundary layer for $\hat{\mathbf{Q}}=(\hat u,\hat v,\hat p,\hat T,\hat w)$ as $(\mathbf{A}D^2+\mathbf{B}D+\mathbf{C})\hat{\mathbf{Q}}=\mathbf{0}$, with $D=d/dy$, $\bar\rho=1/\bar T$ and each equation multiplied by $\Rey/\bar\mu$, so that the viscous terms carry coefficients of order one and the inviscid terms the factor $\Rey/\bar\mu$. Each non-zero entry of his matrices, listed in his Appendix~I, is assigned to a block by its origin. Into $\mathsf{L}_\mathrm{dis}$ go the constant matrix $\mathbf{A}=\mathrm{diag}(1,1,0,1,1)$ of the second derivatives, the terms in $\alpha^2$, $\alpha\beta$ and $\beta^2$ and the cross-derivative entries $B_{12}$, $B_{21}$, $B_{25}$ and $B_{52}$, which contain the second viscosity, and the entries containing $d\bar\mu/d\bar T$, $d^2\bar\mu/d\bar T^2$, $\bar\kappa'/\bar\kappa$ or $\bar\kappa''/\bar\kappa$, which linearize the transport coefficients. So do the viscous-heating entries $B_{41}=2(\gamma-1)\mathrm{Pr}\,\mathrm{Ma}^2\bar U'$, $B_{45}=2(\gamma-1)\mathrm{Pr}\,\mathrm{Ma}^2\bar W'$, with $\mathrm{Pr}$ the Prandtl number, and the first term of $C_{42}$, which linearize the dissipation function. Into $\mathsf{L}_\mathrm{inv}$ go the entries that carry $\Rey$: the convective terms in $\alpha\bar U+\beta\bar W$, the pressure gradient $C_{13}$, $B_{23}$ and $C_{53}$, the pressure work $C_{43}$, and the continuity equation, the third row; the frequency $\omega$, which Malik combines with the convective terms, is the eigenvalue. Four of the entries of $\mathsf{L}_\mathrm{inv}$ multiply $\hat v$ and a base-flow derivative, and they are the production: $C_{12}=-\Rey\,\bar U'/(\bar\mu\bar T)$ and $C_{52}=-\Rey\,\bar W'/(\bar\mu\bar T)$, apart from their viscous parts, give the shear production, while the second term of $C_{42}$, $-\mathrm{Pr}\,\Rey\,\bar T'/(\bar\mu\bar T)$, and $C_{32}=-\bar T'/\bar T=\bar\rho'/\bar\rho$, which carry the temperature and density gradients, give together the thermal and density-stratification production of~\eqref{eq:compprod}.

\subsection{Step 4: sources}\label{sec:step4}
Each thermochemical source is classified before the eigenvalue problem is solved, by asking whether the base state is at equilibrium with respect to it. The question is the familiar one of the thermodynamics of irreversible processes~\cite{degroot1962}. Every process produces entropy at the rate $\sigma_\mathrm{S}=\sum_kX_kJ_k\ge0$, the product of a thermodynamic force and the rate that it drives: for reaction $r$ the affinity over temperature, $A_r/T$, times the rate of progress $\varpi_r$, and for vibrational relaxation $1/T_v-1/T$ times the energy-exchange rate $Q$. The forces are linear in the entropy variables, and the source term of the budget~\eqref{eq:master} is
\begin{equation}
\tilde{\mathbf{z}}\cdot\mathbf{S}_1=-\sum_k\delta X_k\,\delta J_k ,
\label{eq:forcerate}
\end{equation}
the product of the disturbances of the force and of the rate of each process.

At equilibrium the forces vanish,
\begin{equation}
\bar X_k=0,\qquad\text{that is}\qquad \bar A_r=0,\quad \bar T_v=\bar T :
\label{eq:eqtest}
\end{equation}
the reaction quotient $\Pi_r$ of each reaction equals its equilibrium constant $K_r$ at the local base temperature, $\bar A_r=\mathcal{R}_u\bar T\ln(K_r/\bar\Pi_r)$ vanishing, and the vibrational temperature equals the translational one. A disturbance then displaces the process from equilibrium, and the rate responds in proportion to the displacement and in the direction that restores equilibrium, $\delta J_k=\sum_lL_{kl}\delta X_l$, with Onsager coefficients $L_{kl}$ of Section~\ref{sec:linreg}, whose symmetric part is positive semi-definite, in the spirit of Le~Chatelier's principle~\cite{lechatelier1884}. The source term~\eqref{eq:forcerate} is then non-positive, which is Proposition~\ref{prop:sources}. Away from equilibrium the base reaction or relaxation runs at a net rate $\bar J_k$, and a temperature disturbance changes its rate coefficient, through the Arrhenius or the Landau--Teller dependence, by an amount proportional to $\bar J_k$. This part of $\delta J_k$ is not tied to $\delta X_k$, has no definite sign, and is the production through which the ongoing chemistry of the base flow feeds the disturbance: the second sum of~\eqref{eq:chemsrc}, weighted by the net fraction $\bar\varpi_r/\bar\varpi_r^f$, and the part of~\eqref{eq:relaxsrc} proportional to $\bar T-\bar T_v$. An imposed heat release does not relax toward an equilibrium at all, and its whole contribution~\eqref{eq:heatsrc} is production.

In practice the test~\eqref{eq:eqtest} is the evaluation of $\bar A_r/(\mathcal{R}_u\bar T)$ for an independent set of reactions and of $\bar T-\bar T_v$ on the grid of the stability computation. Where they are below the truncation error, $\mathsf{L}_\mathrm{src}$ is dissipative. Elsewhere, as in a reacting boundary layer away from equilibrium or behind a shock where the vibrational temperature lags, $\mathsf{L}_\mathrm{src}$ is split into its equilibrium part, the terms in $L_{kl}$, and its production part, the terms proportional to $\bar J_k$, which are kept as separate blocks in step~3. A source Jacobian evaluated in a metric other than $\mathsf{W}$ loses the sign of its equilibrium part, and its contribution to the budget is then not interpretable.

Malik and Anderson~\cite{malik1991} assumed chemical equilibrium for both the base flow and the disturbance, so that the equilibrium condition~\eqref{eq:eqtest} is satisfied by construction and, in addition, the perturbation reactions are taken to restore equilibrium instantly. In this limit $\mathsf{L}_\mathrm{src}$ vanishes, the chemistry is absorbed into the equilibrium heat capacities of $\mathsf{W}$, and its whole effect on the growth rate, a more unstable second mode at lower frequency, acts through $\mathsf{W}$ and the production of $\mathsf{L}_\mathrm{inv}$. Bertolotti's study of thermal relaxation in supersonic boundary layers~\cite{bertolotti1998} realizes both outcomes of~\eqref{eq:eqtest} at finite rate. Rotational relaxation passes it: the base flow is in rotational equilibrium, \eqref{eq:forcerate} reduces to its part in $L_{kl}$, and $\mathsf{L}_\mathrm{src}$ can only dissipate. This is why he found rotational relaxation to damp second-mode waves, most strongly where $\omega\tau_\mathrm{rot}$ approaches one, and why a bulk viscosity, a term of $\mathsf{L}_\mathrm{dis}$, reproduces the damping. Vibrational relaxation fails it where the vibrational energy freezes in a nozzle or around a blunt nose, $\bar T_v\ne\bar T$. The increase of amplification by up to fifty times that he found then reaches the growth rate along three routes, which the budget separates: the colder base flow, through $\mathsf{W}$ and the production of $\mathsf{L}_\mathrm{inv}$; the convection of $\tilde T_v$ across the base gradient of $\bar T_v$, a production term weighted by the vibrational entry of~\eqref{eq:genchu}; and the source production of~\eqref{eq:relaxsrc}, proportional to $\bar T-\bar T_v$. Bertolotti attributed the effect to the first route combined with the other two, without apportioning them, and the budget apportions them from a single eigenvector. Section~\ref{sec:bertolotti} does so for his flat plate, where the first route turns out to carry the whole increase.

The blocks of step~3 also organize two later studies. The three competing effects that Miró Miró \emph{et al.}~\cite{miromiro2021} isolated by re-solving the eigenvalue problem under different assumptions are the production of $\mathsf{L}_\mathrm{inv}$, destabilizing, and the equilibrium part of $\mathsf{L}_\mathrm{src}$ and the diffusive part of $\mathsf{L}_\mathrm{dis}$, both non-positive in the exergy metric, so that their stabilizing effect follows from Proposition~\ref{prop:sources} and from the positive semi-definiteness of the diffusion matrix in the entropy variables. The budget of Russo \emph{et al.}~\cite{russo2024} in Chu's norm, applied to spatial growth without explicit justification, is the single-species case of the spatial budget~\eqref{eq:spatialbudget} in the generalized Chu energy~\eqref{eq:genchu}, and their perfect-gas perturbations omit the source term wherever~\eqref{eq:eqtest} fails, that is wherever $\bar T_v\ne\bar T$.

\subsection{Step 5: direct eigenvalue problem}\label{sec:step5}
The eigenvalue problem is solved using the appropriate full-spectrum or subspace iteration tools~\cite{theofilis2003}: the QZ algorithm or shift-and-invert Arnoldi iteration~\cite{lehoucq1998} for local and global temporal problems, companion linearization or a secant iteration started through Gaster's relation~\cite{gaster1962} for spatial problems, and Arnoldi iteration on the monodromy operator, applied as a product of sub-period propagators, for time-periodic base states. The eigenvalue of the Tollmien--Schlichting wave of Section~\ref{sec:ppoiseuille}, obtained with 100 Chebyshev nodes, reproduces~\cite{orszag1971} to eight digits. In the Floquet case the eigenvector is propagated over one period to provide $\mathbf{p}(t)$ for the budget of step~7. None of these computations involves the metric.

\subsection{Step 6: adjoint eigenvalue problem}\label{sec:step6}
The adjoint is where the discrete exergy metric $\mathsf{W}$ of~\eqref{eq:discreteip} first affects a result. Its eigenvalues are the complex conjugates of the direct ones whatever the inner product, but the adjoint eigenvectors, and everything formed from them, the amplitudes of a multimode decomposition, receptivity coefficients, structural sensitivities and eigenvalue condition numbers, change with the inner product in which the adjoint is taken. That inner product is usually either the Euclidean product of the discretized solver variables, which gives $\mathsf{L}^{\mathsf H}$, or the one adopted when continuous adjoint equations are derived by hand, and the results depend on that choice and on the variables of the solver. In the metric $\mathsf{W}$ the discrete adjoint is
\begin{equation}
\mathsf{L}^\dagger=\mathsf{W}^{-1}\mathsf{L}^{\mathsf H}\mathsf{W},
\label{eq:discadj}
\end{equation}
or, for the generalized problem $\mathsf{A}\hat{\mathbf{Q}}=\omega\mathsf{B}\hat{\mathbf{Q}}$ that arises when algebraic constraints such as incompressibility are present, $\mathsf{A}^{\mathsf H}\mathsf{W}\hat{\mathbf{Q}}^\dagger=\omega^*\mathsf{B}^{\mathsf H}\mathsf{W}\hat{\mathbf{Q}}^\dagger$. Because $\mathsf{W}$ is diagonal or block diagonal, the adjoint eigenvectors cost no more than the direct ones, and the same factorization serves both in a shift-and-invert iteration.

Three properties of~\eqref{eq:discadj} follow from the theory. First, the adjoint does not depend on the variables of the solver. Under the change of variables $\tilde{\mathbf{w}}=\mathbf{J}\tilde{\mathbf{Q}}$ the operator transforms as $\mathbf{J}^{-1}\mathsf{L}\mathbf{J}$ and the metric as in~\eqref{eq:JBW}, so that $\mathsf{L}^\dagger$ transforms in the same way as $\mathsf{L}$. Adjoint eigenvectors computed in primitive, conserved or entropy variables are then images of one another, $\hat{\mathbf{Q}}^\dagger=\mathbf{J}^{-1}\hat{\mathbf{w}}^\dagger$, and every quantity formed from a direct--adjoint pair takes the same value in all of them. Second, \eqref{eq:discadj} is consistent with the continuous adjoint~\eqref{eq:entadjoint} to the accuracy of the quadrature, with the boundary conditions of Section~\ref{sec:biorth}, which are those that make the bilinear concomitant of~\eqref{eq:lagrange} vanish. Neither the adjoint equations nor their boundary conditions need be derived by hand, which for compressible, reacting or kinetic systems is long and prone to error. Both are obtained algebraically from the discretized direct problem: once $\mathsf{L}$ has been assembled with its boundary conditions in step~3 and $\mathsf{W}$ formed in step~2, $\mathsf{L}^\dagger$ follows from~\eqref{eq:discadj} by one conjugate transposition and two block-diagonal scalings, and the adjoint boundary conditions are carried by the conjugate transpose of the rows of $\mathsf{L}$ that impose the direct ones. Third, the blocks of step~3 carry over to the adjoint, $\mathsf{L}_k^\dagger=2\mathsf{H}_k-\mathsf{L}_k$, so that the adjoint of each block differs from minus the block only by twice its Hermitian part. The adjoint of the inviscid block is the direct transport reversed in direction with the production retained, as~\eqref{eq:entadjoint} states in the continuum. Pure transport is normal in the exergy metric, and the non-normality that separates direct from adjoint eigenvectors, and makes the modes of LST sensitive, requires production, dissipation or a source that does not commute with transport; the budget of step~7 identifies which.

With the normalization $\langle\hat{\mathbf{Q}}^\dagger_j,\hat{\mathbf{Q}}_k\rangle=\delta_{jk}$, the amplitudes of an initial condition or of a forcing are $c_j=\langle\hat{\mathbf{Q}}^\dagger_j,\mathbf{Q}_0\rangle$, and the receptivity coefficient of mode $j$ to a localized forcing is formed from the same pair of vectors. The structural sensitivity~\cite{hill1992,giannetti2007}, the product of the local norms of the adjoint and direct eigenvectors, is evaluated with the local metric $\hat{\mathbf{Q}}^{\mathsf H}\mathbf{W}\hat{\mathbf{Q}}$, which combines velocity, density and temperature disturbances in units of entropy, and so removes the choice that a pointwise norm of a compressible eigenvector otherwise requires. The condition number $\kappa_j=\|\hat{\mathbf{Q}}^\dagger_j\|\,\|\hat{\mathbf{Q}}_j\|/|\langle\hat{\mathbf{Q}}^\dagger_j,\hat{\mathbf{Q}}_j\rangle|$, which measures the sensitivity of $\omega_j$ to perturbations of the operator, is taken in the same metric as the pseudospectra of step~9. In the spatial problem the corresponding pairing is Tumin's orthogonality relation~\cite{tumin2003}, the bilinear form $\int J_x(\hat{\mathbf{Q}}^\dagger_k,\hat{\mathbf{Q}}_j)\,dy$ of Section~\ref{sec:biorth}, which is evaluated with the quadrature of step~2.

\subsection{Step 7: modal budget and its closure}\label{sec:step7}
With the eigenvector $\hat{\mathbf{Q}}$ of step~5 and the blocks of step~3, each term of the temporal budget~\eqref{eq:rayleighq} is a quadratic form,
\begin{equation}
\omega_i=\sum_k\frac{\mathrm{Re}\langle\hat{\mathbf{Q}},\mathsf{L}_k\hat{\mathbf{Q}}\rangle}{\langle\hat{\mathbf{Q}},\hat{\mathbf{Q}}\rangle}=\sum_k\frac{\langle\hat{\mathbf{Q}},\mathsf{H}_k\hat{\mathbf{Q}}\rangle}{\langle\hat{\mathbf{Q}},\hat{\mathbf{Q}}\rangle},
\label{eq:discbudget}
\end{equation}
so that the production, dissipation and source contributions to the growth rate are read off one by one, and the pointwise integrands, before summation with the quadrature weights, give the production density at every point of the field: along the wall-normal coordinate with the weights $\varsigma_i$ in local theory, and over the cross-sectional plane or the volume with the weights $\varsigma_i\varsigma_j$ or $\varsigma_i\varsigma_j\varsigma_k$ in BiGlobal and TriGlobal analyses. For the spatial budget~\eqref{eq:spatialbudget} the time-averaged volume terms are formed in the same way and divided by the exergy flux, which for incompressible flow is~\eqref{eq:incflux} and is integrated with the same quadrature. For the Floquet budget~\eqref{eq:floquetbudget} the terms are evaluated at every time step of the cycle and averaged with the trapezoidal rule, which is spectrally accurate for periodic integrands. For the kinetic budget~\eqref{eq:kbudget} the procedure is that of Section~\ref{sec:kimpl}.

Because~\eqref{eq:rayleighq} is an identity, the closure error
\begin{equation}
\epsilon_\mathrm{cl}=\left|\sum_k\frac{\mathrm{Re}\langle\hat{\mathbf{Q}},\mathsf{L}_k\hat{\mathbf{Q}}\rangle}{\langle\hat{\mathbf{Q}},\hat{\mathbf{Q}}\rangle}-\omega_i\right|
\label{eq:closure}
\end{equation}
measures the accuracy of the eigenvector, of the base-state derivatives and of the quadrature, not physics, and it is the diagnostic that should accompany every budget. A closure error larger than the truncation error of the eigenvalue indicates an inconsistency between the operator and its blocks, typically a base-state derivative computed on a different grid or a boundary term omitted. In the applications of Section~\ref{sec:cases} it was $3\times10^{-8}$ for the Tollmien--Schlichting wave with 100 Chebyshev nodes, $10^{-9}$ for supersonic Couette flow, $5\times10^{-10}$ for the second mode with the non-parallel residual retained, $2.5\times10^{-8}$ for the spatial budget of the Tollmien--Schlichting wave, $10^{-6}$ for the period averages of the Stokes layer, and round-off for the relaxing gas and the Rijke tube, whose budgets are algebraic.

\subsection{Step 8: integration and mapping}\label{sec:step8}
The modal budget is local in the parameters and is integrated, or followed through parameter space, to split the quantities through which the results of LST are used: amplification factors, neutral curves and critical parameters, growth over a cycle, and the spatial structure of global modes. Along a boundary layer the $N$-factor at fixed frequency is the integral of the spatial growth rate, and by~\eqref{eq:spatialbudget} it splits into mechanisms,
\begin{equation}
N(x)=\int_{x_0}^{x}-\alpha_i\,dx'=\sum_k N_k(x),\qquad N_k(x)=\int_{x_0}^{x}\frac{\int\langle\mathcal{T}_k\rangle\,dy}{2\int\langle F_x\rangle\,dy}\,dx',
\label{eq:Nsplit}
\end{equation}
where $\mathcal{T}_k$ are the volume terms of the budget, so that the part of the amplification due to shear production, to thermal production and to dissipation is known at every station. When the $N$-factor is computed by parabolized stability equations the non-parallel residual of step~1 appears as an additional $N_k$. The envelope $N$-factor, the maximum of~\eqref{eq:Nsplit} over frequency and spanwise wavenumber used in the $e^N$ method, splits in the same way along its maximizing path, and so does the integrated amplification of stationary crossflow vortices at zero frequency. On a neutral curve the budget terms sum to zero, and the terms that balance along it identify which production sets the critical Reynolds number and which dissipation bounds the unstable band, as seen in Section~\ref{sec:ro}. These are the balances that set the energy-stability thresholds of Section~\ref{sec:cases}, shear or buoyancy production against dissipation. The split~\eqref{eq:Nsplit} is not defined at points of zero group velocity, the saddle points that separate convective from absolute instability, where the averaged exergy flux vanishes, as seen in Section~\ref{sec:budget}. For a time-periodic base state the instantaneous budget~\eqref{eq:floqinst} is integrated over the cycle, and the intracyclic phases of growth and decay are identified with the instantaneous production. For a global mode the pointwise integrands of~\eqref{eq:discbudget} on the two- or three-dimensional grid form the production density map of Section~\ref{sec:budget}, which is compared with the structural sensitivity of step~6 to separate where the mode draws its energy from where its feedback acts, and the boundary-flux terms on the truncation boundaries are compared with the volume production to assess the dependence of the mode on the domain, as discussed in Sections~\ref{sec:intro} and~\ref{sec:budget}.

\subsection{Step 9: non-modal analysis}\label{sec:step9}
The only results of the procedure that depend on the exergy metric, besides the quantities formed from the adjoint eigenvectors in step~6, are the non-modal ones. With the Cholesky factor $\mathsf{F}$ of step~2, every non-modal quantity of standard LST is computed in the exergy norm by the change of variables $\hat{\mathbf{Q}}\mapsto\mathsf{F}\hat{\mathbf{Q}}$, which maps the metric $\mathsf{W}$ onto the Euclidean norm. The transient gain~\eqref{eq:gain} is $G(t)=\|\mathsf{F}e^{\mathsf{L}t}\mathsf{F}^{-1}\|_2^2$, computed from the singular value decomposition of the propagator or, in a reduced basis of eigenvectors, from the Gram matrix of that basis in the metric $\mathsf{W}$~\cite{reddy1993}, as done for compressible BiGlobal transient growth by Quintanilha et al.~\cite{quintanilha2022}, and the optimal initial disturbance is $\mathsf{F}^{-1}$ times the leading right singular vector. The $\epsilon$-pseudospectrum is the set of $z$ for which the smallest singular value of $\mathsf{F}(z\mathsf{I}-\mathsf{L})\mathsf{F}^{-1}$ does not exceed $\epsilon$~\cite{trefethen2005}, and the resolvent gain of a harmonic forcing is the inverse of that singular value. The numerical abscissa $\omega_N$, the initial slope of $G$, is the largest eigenvalue of $\frac12\big(\mathsf{F}\mathsf{L}\mathsf{F}^{-1}+(\mathsf{F}\mathsf{L}\mathsf{F}^{-1})^{\mathsf H}\big)$, and its zero crossing as the Reynolds number is lowered gives $\Rey_E$, as seen in Section~\ref{sec:ro}. In incompressible isothermal flow $\mathsf{F}$ is, up to a constant factor, the square root of the quadrature weights on the velocity, and the results coincide with the familiar kinetic-energy results. In compressible flow they differ from those in Mack's energy or in primitive-variable norms, by the weights~\eqref{eq:Wdiag}, and the exergy norm is then the one in which the energy method is rigorous and the source terms have their sign.

\subsection{Kinetic implementation}\label{sec:kimpl}
In the kinetic description, as implemented in the kinetic linear stability theory of~\cite{theofilis2026kLST}, the eigenvector $\hat f(y,\mathbf{c})$ lives on Legendre--Gauss--Lobatto nodes $y_i$ and a tensor velocity grid $\mathbf{c}_v$ with weights $w_v$, Gauss--Hermite or discrete-velocity. Steps~1--9 carry over with the following changes. The metric of step~2 is the weight $1/M$, or $1/\bar f$ where the expansion of Section~\ref{sec:kRO} is not uniform, and the discrete inner product is
\begin{equation}
\langle f,g\rangle=\sum_i\sum_v\varsigma_iw_v\,\frac{f^*_{iv}g_{iv}}{M_{iv}},
\label{eq:kdiscreteip}
\end{equation}
where $f$ and $g$ are disturbance distribution functions, $f_{iv}=f(y_i,\mathbf{c}_v)$ their nodal values, $M_{iv}=M(y_i,\mathbf{c}_v)$ the local Maxwellian of Section~\ref{sec:kRO} at the nodes, and $\varsigma_i$ the quadrature weights of step~2, so that $\tfrac12k_B\langle\tilde f,\tilde f\rangle$ is the discrete form of~\eqref{eq:relent2} with $\bar f$ replaced by $M$. The matrix of~\eqref{eq:kdiscreteip} is again diagonal. The operator of step~3 splits into free streaming, velocity-space shear, collisions about the Maxwellian and collisions about the Chapman--Enskog correction, the terms of~\eqref{eq:kshear}, and the four terms of~\eqref{eq:kbudget} are their Hermitian parts. The production is the velocity moment of $\bar U'c_xc_y|\hat f|^2/M$, the collisional dissipation the Rayleigh quotient $-\langle\hat f,\mathcal{L}_M\hat f\rangle$ of the BGK or the full collision operator, the latter evaluated as in~\cite{theofilis2026kLST}, the wall term the moment of $c_y|\hat f|^2/M$ at the wall nodes, and the exchange term $\mathrm{Re}\langle\hat f,\bar U'\mathcal{L}_{\bar g}\hat f\rangle$.

Two conditions matter, the first in any kinetic analysis and the second in the local analysis of a sheared base state with the Maxwellian weight. The velocity quadrature must conserve the collision invariants discretely, otherwise $\mathcal{D}_c$ acquires a spurious part on the hydrodynamic component, and the check is that $\mathcal{D}_c$ vanishes on $\Pi_h\hat f$ to round-off. And the velocity grid must satisfy $c_{\max}^2\ll\nu_\mu/|\bar U'|$, the range in which the Maxwellian weight is close to the exact one. The hydrodynamic part of a kinetic eigenvector, its projection~\eqref{eq:hdecomp} on the collision invariants, is measured in the same norm as a continuum eigenvector by~\eqref{eq:kpyth}, which allows the kinetic and continuum budgets to be compared term by term. The budgets of Tables~\ref{tab:kbudget} and~\ref{tab:kbudgetKn} were computed with the solver of~\cite{theofilis2026kLST}, with 97 nodes in $y$ and $20^3$ velocity nodes, closed to $2\times10^{-9}$ (BGK) and $3\times10^{-8}$ (full operator), and were converted to the units of the Orr--Sommerfeld problem by the scale factors of ESM~\S\ref{S-sec:kbudget}.

%% file: text/applications.tex
\section{Applications}\label{sec:cases}

The nine cases below exercise the terms of the master balance~\eqref{eq:master} one at a time, each in the simplest setting in which it can be isolated, and are ordered from the simplest and best known to the least explored. Each opens with what it shows, follows the steps of Algorithm~1 that apply, and closes with the lesson it teaches. None requires the adjoint of step~6.

The computations are verified independently of any physical reading of the budget terms, by the closure~\eqref{eq:closure} of every budget and by the reproduction of published eigenvalues. Every term of every budget is an integral of the computed eigenvector, evaluated with the quadrature weights of the discrete exergy metric of step~7. Every result that does not follow from a cited source was also checked by an independent Fortran~90 program with LAPACK, in double or quadruple precision, with complex-step derivatives and Gauss--Hermite velocity moments. Every number in this section is the output of a check listed in ESM Table~\ref{S-tab:verify}, and the Fortran/LAPACK programs that produce them are available from the author on reasonable request (see Data accessibility).

\subsection{Plane Couette flow}\label{sec:pcouette}
Plane Couette flow, the simplest shear flow, opens the sequence. In isothermal incompressible flow the exergy norm is the kinetic energy and the energy method in it is the classical one of Section~\ref{sec:ro}, so that the case checks that the theory recovers the classical results, and it shows how large the gap between energy stability and linear stability can be. The continuum results are compared with the classical energy analysis of Joseph~\cite{joseph1966} and the linear-stability proof of Romanov~\cite{romanov1973}.

\emph{Steps 1--3: base state, norm and operator.} For walls at $y=\pm h$ moving at $\pm U_w$ the base flow is $\bar{\mathbf{u}}=(U_w y/h)\hat{\mathbf{x}}$, the only block of the operator besides dissipation is the shear production, and~\eqref{eq:RO} becomes
\begin{equation}
\frac{d\mathcal{E}}{dt}=-\bar\rho\frac{U_w}{h}\int_V \tilde u\tilde v\,dV-\mu\int_V|\nabla\tilde{\mathbf{u}}|^2dV.
\label{eq:couetteRO}
\end{equation}
Scaling with $U_w$ and $h$, $\Rey=U_wh/\nu$,
\begin{equation}
\frac{1}{\Rey_E}=\max_{\nabla\cdot\tilde{\mathbf{u}}=0}\frac{-\int \tilde u\tilde v\,dV}{\int|\nabla\tilde{\mathbf{u}}|^2dV}.
\label{eq:couette}
\end{equation}

\emph{Step 5: modal stability.} The flow is linearly stable at every $\Rey$~\cite{romanov1973}.

\emph{Step 9: energy stability.} The maximizer of~\eqref{eq:couette}, which Orr~\cite{orr1907} sought among two-dimensional disturbances, is three-dimensional and streamwise independent~\cite{joseph1966}, with $\alpha=0$, $\beta\approx1.56$ and $\Rey_E\approx20.7$ ($82.6$ when based on $2h$ and $2U_w$). An independent Chebyshev computation gave $\Rey_E=20.67$ at $\beta=1.558$, the Reynolds number at which the numerical abscissa crosses zero. Above it transient growth through lift-up is possible~\cite{butler1992,trefethen1993}, and transition is observed near $\Rey\approx360$~\cite{tillmark1992,daviaud1992}. A remark on the streamwise-independent optimum is given in ESM~\S\ref{S-sec:appremarks}.

In plane Couette flow, then, energy stability and modal stability are separated by the whole range of Reynolds numbers, and the observed transition lies between $\Rey_E$ and infinity. In this limit the theory adds nothing to the classical energy method, which it recovers exactly.

\subsection{Rayleigh--B\'enard convection between stress-free plates}\label{sec:rb}
Rayleigh--B\'enard convection adds a second disturbance field, the temperature, and with it the first weight that the exergy norm fixes instead of leaving it free. The question it raises is whether this weight also gives the sharpest energy bound. It does not, and the case marks where the classical energy method and the exergy norm part ways. The continuum results are compared with the classical linear threshold of Rayleigh~\cite{rayleigh1916} and the energy analysis of Joseph~\cite{joseph1966}.

\emph{Step 1: base state.} A Boussinesq layer of depth $d$ between stress-free, perfectly conducting plates~\cite{rayleigh1916} has the conduction base state $\bar T(z)=T_\mathrm{bot}-\beta z$, $\beta=\Delta T/d$, and disturbances $(\tilde{\mathbf{u}},\tilde\theta)$ with $\tilde w=\partial_{zz}\tilde w=\tilde\theta=0$ at $z=0,d$.

\emph{Steps 2 and 3: norm and operator.} With the disturbance equations $\partial_t\tilde{\mathbf{u}}+\tilde{\mathbf{u}}\cdot\nabla\tilde{\mathbf{u}}=-\bar\rho^{-1}\nabla \tilde p+g\alpha\tilde\theta\hat{\mathbf{z}}+\nu\nabla^2\tilde{\mathbf{u}}$ and $\partial_t\tilde\theta+\tilde{\mathbf{u}}\cdot\nabla\tilde\theta=\beta \tilde w+\kappa\nabla^2\tilde\theta$, the functional $\mathcal{E}_\lambda=\int_V\frac12(|\tilde{\mathbf{u}}|^2+\lambda\tilde\theta^2)\,dV$ satisfies
\begin{equation}
\frac{d\mathcal{E}_\lambda}{dt}=(g\alpha+\lambda\beta)\int_V \tilde w\tilde\theta\,dV-\int_V\left(\nu|\nabla\tilde{\mathbf{u}}|^2+\lambda\kappa|\nabla\tilde\theta|^2\right)dV ,
\end{equation}
in which both buoyancy couplings are productions from the base gradient $\beta$ under gravity. In the classical energy method the coupling parameter $\lambda>0$ is free~\cite{joseph1966}, and the exergy norm fixes it. For an incompressible substance $\rho s=\bar\rho c\ln T$ gives $\bar T\mathcal{B}_2=\frac12\bar\rho(|\tilde{\mathbf{u}}|^2+c\,\tilde\theta^2/\bar T)$, that is $\lambda=c/\bar T$.

\emph{Steps 5 and 9: thresholds.} Rescaling $\theta_*=(\lambda\kappa/\nu)^{1/2}\tilde\theta$ and solving the Euler--Lagrange problem with $\tilde w,\theta_*\propto\sin(\pi z/d)e^{ikx}$ gives
\begin{equation}
\Ra_E(\lambda)=\frac{4\,g\alpha\,\lambda\beta}{(g\alpha+\lambda\beta)^2}\,\Ra_c,\qquad
\Ra_c=\min_k\frac{(k^2+\pi^2)^3}{k^2}=\frac{27\pi^4}{4}\approx 657.51\ \ (k_c^2=\pi^2/2),
\end{equation}
with $\Ra=g\alpha\beta d^4/(\nu\kappa)$ and $k$ scaled by $1/d$. The bound reaches the linear threshold only for the symmetrizing choice $\lambda=g\alpha/\beta$, for which the linearized Boussinesq operator is self-adjoint and energy and linear stability coincide. The exergy weight $\lambda=c_p/\bar T$ is far from this choice: near onset in a 1\,cm water layer it exceeds $g\alpha/\beta$ by a factor of about $3\times10^4$. Solving the bound self-consistently with $\beta$ then gives $\Ra_E^2\simeq4\Ra_c(g\alpha)^2\bar Td^4/(c_p\nu\kappa)$, so that stability is guaranteed only for $\Ra\lesssim7$, about two orders of magnitude below $\Ra_c$.

The sharp energy bound of Rayleigh--B\'enard convection therefore comes from optimizing the functional, not from thermodynamics. The symmetrizing weight $g\alpha/\beta$ has no entropy origin, and the exergy norm, whose role is to attach a meaning to every term of the balance, is not designed to give the sharpest bound.

\subsection{Plane Poiseuille flow}\label{sec:ppoiseuille}
Plane Poiseuille flow brings in an unstable mode, the Tollmien--Schlichting wave, and with it the central use of the theory: a modal growth rate read as an exergy budget, term by term and point by point. The same budget is obtained here in the temporal, the kinetic and the spatial framework. The continuum results are compared with the classical Orr--Sommerfeld eigenvalue of Orszag~\cite{orszag1971} and the energy analysis of Joseph and Carmi~\cite{josephcarmi1969}.

\emph{Steps 1--3: base state, norm and operator.} For $\bar{\mathbf{u}}=U_c(1-y^2/h^2)\hat{\mathbf{x}}$ the base shear $d\bar U/dy=-2U_cy/h^2$ vanishes on the centerline and peaks at the walls, and~\eqref{eq:RO} gives
\begin{equation}
\frac{d\mathcal{E}}{dt}=\frac{2\bar\rho U_c}{h^2}\int_V y\,\tilde u\tilde v\,dV-\mu\int_V|\nabla\tilde{\mathbf{u}}|^2dV,\qquad
\frac{1}{\Rey_E}=\max_{\nabla\cdot\tilde{\mathbf{u}}=0}\frac{2\int (y/h)\,\tilde u\tilde v\,dV}{\int|\nabla\tilde{\mathbf{u}}|^2dV},
\label{eq:poiseuille}
\end{equation}
with $\Rey=U_ch/\nu$.

\emph{Steps 5 and 9: thresholds.} The maximizer is again a set of streamwise-independent rolls, with $\beta\approx2.04$ and $\Rey_E\approx49.6$ ($99.2$ when based on $2h$)~\cite{josephcarmi1969}, and the independent computation gave $\Rey_E=49.62$ at $\beta=2.044$. Transition is observed near $\Rey\approx1000$~\cite{carlson1982}, while Tollmien--Schlichting waves become unstable only at $\Rey_c=5772.22$ with $\alpha=1.02$~\cite{orszag1971}, about 116 times $\Rey_E$.

\emph{Step 7: the exergy budget of the Tollmien--Schlichting wave.} For a normal mode $\hat{\mathbf{u}}(y)e^{i(\alpha x-\omega t)}$, the balance~\eqref{eq:RO} averaged over one wavelength is the identity~\eqref{eq:rayleighq} for the temporal growth rate,
\begin{equation}
\begin{gathered}
\omega_i=\frac{\mathcal{P}-\mathcal{D}}{2\mathcal{E}},\qquad
\mathcal{P}=-\int_{-1}^{1}\bar U'\,\mathrm{Re}(\hat u\hat v^*)\,dy,\qquad
\mathcal{E}=\frac12\int_{-1}^{1}\big(|\hat u|^2+|\hat v|^2\big)dy,\\
\mathcal{D}=\frac1\Rey\int_{-1}^{1}\big(|D\hat u|^2+\alpha^2|\hat u|^2+|D\hat v|^2+\alpha^2|\hat v|^2\big)dy,
\end{gathered}
\label{eq:TSbudget}
\end{equation}
in the dimensionless variables of~\eqref{eq:poiseuille}, with $D=d/dy$. For the wave at $(\Rey,\alpha)=(10^4,1)$, an Orr--Sommerfeld computation reproduced the complex phase speed $c=\omega/\alpha=0.23752649+0.00373967\,i$ of~\cite{orszag1971} to all eight digits and turned out to give $\mathcal{P}/2\mathcal{E}=9.807\times10^{-3}$ and $\mathcal{D}/2\mathcal{E}=6.068\times10^{-3}$, whose difference recovers $\omega_i=3.7397\times10^{-3}$, a closure of $3\times10^{-8}$ with 100 Chebyshev nodes. The growth rate is thus the small difference of two terms that are each larger than it. The production density is non-negative across the half channel and peaks at $1+y=0.109$, between the wall and the critical layer at $1+y=0.127$. About $78\%$ of the production lies in $0.05\le1+y<0.25$, $3\%$ in the viscous wall layer $1+y<0.05$, and the remainder in the core. In inviscid theory the Reynolds stress $-\langle \tilde u\tilde v\rangle$ is constant on either side of the critical layer and vanishes at the wall, so that without viscosity there would be no production between the wall and the critical layer, where the computed production is concentrated. The production that drives the wave therefore exists because viscosity shifts the phase between $\hat u$ and $\hat v$ in the wall and critical layers: the dissipative mechanism is what switches the production on. Whether saturated Tollmien--Schlichting waves qualify as dissipative structures in the sense of Section~\ref{sec:background} is a question for the nonlinear theory.

\emph{Step 7, kinetic.} The kinetic exergy budget~\eqref{eq:kbudget} of the same wave, evaluated as described in Section~\ref{sec:kimpl}, checks a kinetic stability code and compares the two descriptions term by term. Table~\ref{tab:kbudget} lists the continuum values and the kinetic values computed with the BGK and the full hard-sphere operators of~\cite{theofilis2026kLST} at $\mathrm{Ma}=0.1$. Its rows are the shear production, common to both descriptions; the dissipation, viscous in the continuum and collisional in the kinetic description; the wall term and the exchange with the base non-equilibrium, both absent in the continuum; and the growth rate. The collisional dissipation was found to equal the viscous dissipation to four digits, $6.068\times10^{-3}$ (BGK) and $6.067\times10^{-3}$ (full operator) against $6.068\times10^{-3}$, as the theory requires. The production, $9.793\times10^{-3}$ for both operators, falls below the continuum value by $0.14\%$, an $O(\mathrm{Ma}^2)$ compressibility effect that also accounts for the $0.5\%$ difference in $\omega_i$. The wall term and the exchange term are three orders of magnitude smaller than the production. As far as is known to the author, no kinetic budget of a Tollmien--Schlichting wave has been published before.

\emph{Steps 5 and 7, kinetic, into the rarefied regime.} To follow the budget out of the continuum limit, the least-damped mode at the same $(\alpha,\mathrm{Ma})$ was computed as the Reynolds number decreases from $10^4$ to 3, which raises the Knudsen number, based on $h$, from $8\times10^{-6}$ to $2.7\times10^{-2}$. Table~\ref{tab:kbudgetKn} lists the growth rates of the Orr--Sommerfeld, BGK and full-operator modes and the four terms of the kinetic budget for the full operator, with the viscous dissipation of the Orr--Sommerfeld mode alongside the collisional one; the kinetic budgets close to $3\times10^{-8}$ or better throughout. The kinetic growth rate departs from the continuum one in a progression, from $0.2\%$ at $\Rey=10^3$ to $1\%$ at $\Rey=30$, $3.5\%$ at $\Rey=10$ and $11\%$ at $\Rey=3$, the kinetic mode being less damped. The budget shows why: the collisional dissipation falls below the viscous dissipation, by $20\%$ at $\Rey=3$, while the wall term grows from $10^{-3}$ of the decay rate at $\Rey=10^3$ to $10\%$ at $\Rey=3$, so that part of the dissipation moves from the bulk to the Knudsen layers at the walls, where the gas slips, and the total decreases. The exchange with the base non-equilibrium stays below $0.2\%$ of the decay rate, as its order $\mathrm{Ma}\,\Kn$ requires.

\input{tables/kbudget}
\input{tables/kbudgetkn}

\emph{Steps 5 and 7, spatial.} For the real frequency $\omega=0.2375265$ of the temporal mode at $\Rey=10^4$, the spatial eigenvalue turned out to be $\alpha=1.0006019-0.0109421\,i$. The spatial budget~\eqref{eq:spatialbudget}, with the incompressible exergy flux of Section~\ref{sec:budget}, reproduces $-\alpha_i$ to $1.2\times10^{-7}$, a residual that is the imaginary part, $8.5\times10^{-10}$, left in $\omega$ by the root finder; retaining it as $2\omega_i\langle E\rangle$ closes the balance to $2.5\times10^{-8}$. Of the exergy flux, $60\%$ is carried by advection, $40\%$ by pressure work and a fraction $3\times10^{-6}$ by viscous diffusion.

In summary, the growth of the Tollmien--Schlichting wave is a small difference between production and dissipation, the production is switched on by viscosity in the wall and critical layers, and the same production and dissipation are found in the temporal, the spatial and the kinetic budget, the kinetic description adding a wall term that grows with rarefaction. Table~\ref{tab:thresholds} collects the thresholds of the first three cases: Rayleigh--B\'enard convection, being self-adjoint, has a single threshold, whereas in the two non-normal shear flows the energy bound, the observed transition and the modal threshold are separated by one to two orders of magnitude, or the modal threshold does not exist at all.

\input{tables/thresholds}

\subsection{Floquet instability of the Stokes layer}\label{sec:stokes}
The Stokes layer carries the budget over to a time-periodic base state. The growth rate is then assembled from instantaneous exergy budgets over one cycle, as in Section~\ref{sec:floquet}, and the case shows why a disturbance that neither grows nor decays from cycle to cycle can still be amplified many times within each cycle. The continuum results are compared with the classical Floquet analysis of Blennerhassett and Bassom~\cite{blennerhassett2002}.

\emph{Step 1: base state.} The flat Stokes layer above a plate oscillating in its own plane with velocity $U_0\cos\Omega t$ is the simplest time-periodic base state. With $y$ scaled by $\delta=(2\nu/\Omega)^{1/2}$, time by $1/\Omega$ and velocity by $U_0$, it is $\bar U(y,\tau)=e^{-y}\cos(\tau-y)$, an exact solution, so that the residual of step~1 vanishes.

\emph{Steps 2 and 3: norm and operator.} The flow is isothermal and incompressible, so the exergy norm reduces to the kinetic energy, the uniform base temperature being a factor that cancels from every growth rate, and two-dimensional disturbances $\psi(y,\tau)e^{i\alpha x}$ satisfy~\cite{hall1978,blennerhassett2002}
\begin{equation}
\partial_\tau L\psi=\tfrac12L^2\psi-i\alpha \Rey\,(\bar U L\psi-\bar U''\psi),\qquad L=\partial_y^2-\alpha^2,\qquad \Rey=\frac{U_0\delta}{2\nu},
\label{eq:stokes}
\end{equation}
with $\psi=\partial_y\psi=0$ at the wall and far from it. The operator has two blocks, the shear term proportional to $\Rey$ and the viscous term $\frac12L^2$, and the exergy satisfies at every instant a balance whose period average, as in~\eqref{eq:floquetbudget}, gives the Floquet growth rate,
\begin{equation}
\begin{gathered}
\frac{dE}{d\tau}=P(\tau)-D(\tau),\qquad
\sigma_r=\frac{\langle P\rangle-\langle D\rangle}{2\langle E\rangle},\\
E=\frac12\int\big(|\partial_y\psi|^2+\alpha^2|\psi|^2\big)dy,\qquad
P=-\Rey\int\partial_y\bar U\,\mathrm{Re}(\hat u^*\hat v)\,dy,\qquad
D=\frac12\int|L\psi|^2dy,
\end{gathered}
\label{eq:stokesbudget}
\end{equation}
with $\langle\cdot\rangle$ the average over one period.

\emph{Step 5: eigenvalue.} The Floquet exponent $\sigma$~\cite{herbert1988} was computed from the monodromy operator of~\eqref{eq:stokes}, discretized by clamped Chebyshev collocation~\cite{trefethen2000} and integrated with a fourth-order Magnus scheme. The intracyclic amplification makes the monodromy matrix too ill-conditioned for a direct eigenvalue computation, so it was applied as a product of sub-period propagators inside an Arnoldi iteration. The neutral Reynolds number turned out to be $\Rey=708.7$ at $\alpha=0.375$, in agreement with $\Rey_c\approx708$ of Blennerhassett and Bassom~\cite{blennerhassett2002}.

\emph{Step 7: the cycle-averaged exergy budget.} Table~\ref{tab:stokes} gives the period averages of~\eqref{eq:floquetbudget} at $\alpha=0.38$ on either side of onset, and in all three rows they reproduce $\sigma_r$ of the monodromy operator to better than $10^{-6}$. At $\Rey=700$ the averaged production, $0.784$ in units of $2\langle E\rangle$, falls short of the averaged dissipation, $0.824$, and $\sigma_r=-0.0403$. At $\Rey=708$ the two are $0.849$ and $0.853$, and $\sigma_r=-0.0043$. At $\Rey=716$ production exceeds dissipation, $0.903$ against $0.867$, and $\sigma_r=+0.0351$. Near $\Rey=700$ two real multipliers $\mu=e^{2\pi\sigma}$ are about to coalesce into the complex pair found at $\Rey=708$, which makes the leading one sensitive to the discretization, and its value is given to three digits.

\emph{Step 8: within the cycle.} The instantaneous rate $(P-D)/2E$ ranges over $[-0.60,2.30]$ at $\Rey=708$, and the energy of the periodic factor $\mathbf{p}$ varies by a factor of $57$ over the cycle, against $3$ at $\Rey=700$ and $102$ at $\Rey=716$.

In the Stokes layer, onset is thus decided by an imbalance of at most a few per cent between production and dissipation, each about two hundred times the growth rate, which is the time-periodic counterpart of the exergy budget~\eqref{eq:TSbudget} of the Tollmien--Schlichting wave. A disturbance that is neutral from cycle to cycle is amplified and damped by more than an order of magnitude within each cycle, and the instantaneous exergy budget shows when. Nothing differs in principle for the periodic wake of a circular cylinder~\cite{barkley1996} or of a sphere~\cite{tomboulides2000}, where the exergy production density becomes a spatial map over the shedding cycle.

\input{tables/stokes}

\subsection{Acoustic modes of supersonic Couette flow}\label{sec:ccouette}
Supersonic Couette flow adds compressibility and a non-uniform base temperature. The exergy norm then reveals a second inviscid source beside the shear production, the thermal production by the disturbance heat flux down the base temperature gradient, here at work in a bounded flow. The continuum results are compared with the classical linear analyses of Duck, Erlebacher and Hussaini~\cite{duck1994} and Hu and Zhong~\cite{hu1998}.

\emph{Step 1: base state.} Compressible plane Couette flow between a stationary adiabatic wall at $y=0$ and an isothermal wall at $y=1$ moving at $U_\infty$ is the simplest shear flow with a non-uniform temperature~\cite{duck1994,hu1998}. Viscous heating raises the lower-wall temperature to the recovery value $T_w=1+\frac12\mathrm{Pr}(\gamma-1)\mathrm{Ma}^2$. With variables scaled by the upper-wall state, the base flow at uniform pressure is $\bar T=T_w-\frac12\mathrm{Pr}(\gamma-1)\mathrm{Ma}^2\bar U^2$ with $y(\bar U)=\int_0^{\bar U}\bar\mu\,d\bar U/\int_0^1\bar\mu\,d\bar U$, and Sutherland's law with $C=0.5$, $\mathrm{Pr}=0.72$ and $\gamma=1.4$ are used as in~\cite{hu1998}.

\emph{Steps 2 and 3: norm and operator.} For a parallel base flow at uniform pressure the inviscid production of~\eqref{eq:master} reduces, for a normal mode, to
\begin{equation}
\bar T\,\mathcal{P}=-\bar\rho \bar U'\,\mathrm{Re}(\hat u^*\hat v)-\bar\rho c_p\,\frac{\bar T'}{\bar T}\,\mathrm{Re}(\hat T^*\hat v),
\label{eq:thermprod}
\end{equation}
the shear production $\mathcal{P}_U$ and a thermal production $\mathcal{P}_T$, with the asterisk denoting the complex conjugate. The kinetic result~\eqref{eq:compprod} reduces to it at uniform pressure, with $c_p=\frac52R$. These are the only inviscid terms that survive in the exergy norm, and the growth rate of every mode is
\begin{equation}
\omega_i=\frac{\mathcal{P}_U+\mathcal{P}_T-\mathcal{D}+\mathcal{K}}{2\mathcal{E}},
\label{eq:ccouettebudget}
\end{equation}
with $\mathcal{E}=\int\mathcal{B}_2\,dy$, $\mathcal{D}\ge0$ the dissipation and $\mathcal{K}$ the transport-coefficient term of~\eqref{eq:master}. For a single perfect gas the norm is the first three terms of~\eqref{eq:genchu}, and the two viscous terms are written in primitive variables by splitting the disturbance gradients as $\nabla\hat{\mathbf{u}}=\mathbf{G}+\mathbf{g}$ and $\nabla\hat T=\mathbf{h}+2\hat T\nabla\bar T/\bar T$, where $\mathbf{G}=\bar T(\nabla\hat{\mathbf{z}}_u+\bar{\mathbf{u}}\otimes\nabla\hat z_e)$ and $\mathbf{h}=\bar T^2\nabla\hat z_e$ are the gradients of the momentum and energy entropy variables $\hat{\mathbf{z}}_u=(\hat{\mathbf{u}}-\bar{\mathbf{u}}\hat T/\bar T)/\bar T$ and $\hat z_e=\hat T/\bar T^2$, and $\mathbf{g}=(\hat{\mathbf{u}}\otimes\nabla\bar T+\hat T\,\nabla\bar{\mathbf{u}})/\bar T$, with $(\nabla\hat{\mathbf{u}})_{ij}=\partial_j\hat u_i$. Then
\begin{equation}
\begin{gathered}
\bar T\mathcal{B}_2=\frac12\Big[\bar\rho|\hat{\mathbf{u}}|^2+\frac{R\bar T}{\bar\rho}|\hat\rho|^2+\frac{\bar\rho c_v}{\bar T}|\hat T|^2\Big],\qquad
\mathcal{D}=\int\Big[\frac{\bar\mu}{\Rey\,\bar T}\,\Phi(\mathbf{G})+\frac{\bar\kappa}{\bar T^2}\,|\mathbf{h}|^2\Big]dy,\\
\mathcal{K}=-\int\mathrm{Re}\Big[\frac{\mathbf{G}^*\!:\hat{\boldsymbol{\tau}}}{\bar T}+\frac{\mathbf{h}^*\cdot\big(\bar{\boldsymbol{\tau}}\hat{\mathbf{u}}+\hat\kappa\nabla\bar T+2\bar\kappa\hat T\nabla\bar T/\bar T\big)}{\bar T^2}\Big]dy,
\end{gathered}
\label{eq:compterms}
\end{equation}
with $\mathsf{S}(\mathbf{X})=\mathbf{X}+\mathbf{X}^{\mathsf T}-\frac23(\mathrm{tr}\,\mathbf{X})\mathbf{I}$, $\Phi(\mathbf{G})=\mathrm{Re}[\mathbf{G}^*\!:\mathsf{S}(\mathbf{G})]\ge0$, the base and disturbance stresses $\bar{\boldsymbol{\tau}}=\bar\mu\,\mathsf{S}(\nabla\bar{\mathbf{u}})/\Rey$ and $\hat{\boldsymbol{\tau}}=[\hat\mu\,\mathsf{S}(\nabla\bar{\mathbf{u}})+\bar\mu\,\mathsf{S}(\mathbf{g})]/\Rey$, $\hat\mu=\bar\mu'(\bar T)\hat T$, and the conductivity $\kappa=\mu/[(\gamma-1)\mathrm{Ma}^2\Rey\,\mathrm{Pr}]$. The dissipation thus acts on the parts $\mathbf{G}$ and $\mathbf{h}$ of the gradients that the entropy variables carry, and $\mathcal{K}$ collects the disturbance transport coefficients and the remainders $\mathbf{g}$ and $2\hat T\nabla\bar T/\bar T$ acting on the base gradients. For uniform $\bar T$ and $\bar{\mathbf{u}}$, $\mathbf{G}=\nabla\hat{\mathbf{u}}$, $\mathbf{h}=\nabla\hat T$ and $\mathcal{K}=0$.

\emph{Step 5: eigenvalues.} The linearized Navier--Stokes--Fourier equations were derived symbolically and discretized by Chebyshev collocation with $\tilde T=0$ at the upper wall and $\partial_y\tilde T=0$ at the lower wall, and the six eigenvalues tabulated by Hu and Zhong~\cite{hu1998} were reproduced to $10^{-11}$, or to all nine digits where fewer are published.

\emph{Step 7: exergy budgets.} Table~\ref{tab:compbudget} lists the budgets, which close to $10^{-9}$ in every case. In the first two rows, modes~I and~II at $\mathrm{Ma}=2$, $\Rey=2\times10^5$ and $\alpha=0.1$, the shear production is negative, so that both modes return exergy to the base flow, and both decay. In the third row, mode~I at $\mathrm{Ma}=5$, $\Rey=5\times10^6$ and $\alpha=2.1$, the thermal production is positive but less than half the dissipation. In the fourth row, mode~II at the same parameters, shear and thermal production are comparable, $1.55\times10^{-3}$ and $1.33\times10^{-3}$, and together exceed the dissipation, so the mode grows. In the fifth and sixth rows, at $\Rey=5\times10^5$ and $\alpha=3$, mode~I again decays while the thermal production of mode~II, $3.45\times10^{-3}$, exceeds its shear production, $2.18\times10^{-3}$, and the mode is unstable although dissipation removes $97\%$ of their sum. The transport-coefficient term is positive and below $5\%$ of the dissipation throughout. Of the production of the unstable mode~II, $76\%$ at $\Rey=5\times10^6$ and $82\%$ at $\Rey=5\times10^5$ lies between the relative sonic line, $y=0.53$ and $0.65$, and the moving wall, where the wave is supersonic relative to the flow.

\input{tables/compbudget}

The budget thus shows that mode~II is an acoustic wave trapped between the sonic line and the wall~\cite{hu1998}, and it draws its energy where it is trapped, with a peak in the viscous layer at the moving wall. Thermal production can exceed shear production, a channel that does not exist in incompressible flow and that the kinetic-energy norm cannot see.

\subsection{Mack's second mode}\label{sec:mack}
Mack's second mode follows the same two productions into an open flow, where the spatial growth rate follows from the temporal budget through the Gaster transformation. The case also shows the effect of a base state that is not an exact solution (step~1), and how the budget is followed along a neutral curve (step~8). The continuum results are compared with the classical analyses of Mack~\cite{mack1984} and Malik~\cite{malik1990} and with the spatial eigenvalue of Tumin~\cite{tumin2007}.

\emph{Steps 1 and 5: base state and eigenvalue.} The second mode of hypersonic boundary layers~\cite{mack1984} is the standard acoustic instability of an open flow. Malik's case~\cite{malik1990} is an adiabatic flat plate at $\mathrm{Ma}=4.5$ with stagnation temperature $T_\mathrm{st}=611.11$\,K, Sutherland's law, $\mathrm{Pr}=0.70$ and $\Rey=(U_ex/\nu_e)^{1/2}=1500$, with lengths scaled by $\ell=(\nu_ex/U_e)^{1/2}$, in the parallel-flow approximation on the similarity profile. At $\omega=0.23$ the spatial eigenvalue was found to be $\alpha=0.2534417-0.0027744\,i$, against $0.2534420-0.0027738\,i$ of Tumin~\cite{tumin2007} and $0.2534048-0.0024921\,i$ of Malik~\cite{malik1990}. The temporal mode at $\alpha=0.2534$ has $\omega=0.23011933+0.00213265\,i$ and group velocity $0.7768$, and $-\omega_i/c_g=-0.002746$ agrees with the spatial $\alpha_i$ to $1\%$, as the Gaster transformation~\cite{gaster1962} requires. The similarity profile does not satisfy the parallel-flow equations exactly, and the residual $-(\bar\mu \bar U')'/\Rey$ of the base streamwise momentum enters the balance as the non-parallel term $\mathcal{N}=-\Rey^{-1}\int(\bar\mu\bar U')'\,\mathrm{Re}(\hat T^*\hat u)\,\bar T^{-2}\,dy$, the residual weighted by the energy entropy variable $\hat z_e=\hat T/\bar T^2$.

\begin{figure}[!htb]
\centering
\includegraphics[width=\textwidth]{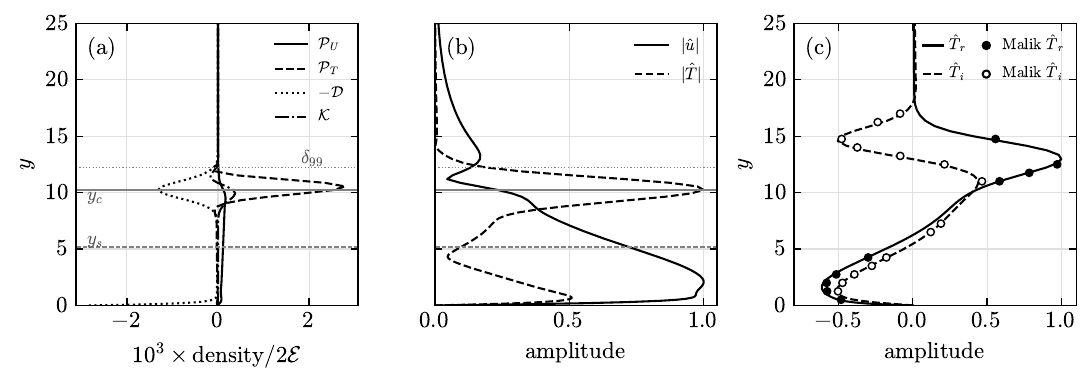}
\caption{\new{(a) Budget densities over $2\mathcal{E}$ and (b) amplitude functions at $(\mathrm{Ma},\Rey,\alpha)=(4.5,1500,0.2534)$; (c) $\hat T$ at $(\mathrm{Ma},\Rey,\alpha,T_w/T_{ad})=(10,2000,0.105,0.1)$, with values of Malik~\cite{malik1990} (symbols) digitized from his figure~4.}}
\label{fig:mack}
\end{figure}

\emph{Step 7: exergy budget.} With the non-parallel term $\mathcal{N}$ of step~1 added to~\eqref{eq:ccouettebudget}, and $\mathcal{P}_U$, $\mathcal{P}_T$, $\mathcal{E}$, $\mathcal{D}$ and $\mathcal{K}$ from~\eqref{eq:thermprod} and~\eqref{eq:compterms}, the temporal growth rate is
\begin{equation}
\omega_i=\frac{\mathcal{P}_U+\mathcal{P}_T-\mathcal{D}+\mathcal{K}+\mathcal{N}}{2\mathcal{E}},
\label{eq:mackbudget}
\end{equation}
and the last row of Table~\ref{tab:compbudget} gives its terms. The thermal production, $3.85\times10^{-3}$, is three times the shear production, $1.17\times10^{-3}$, and the second mode grows because their sum exceeds the dissipation, $3.27\times10^{-3}$. The non-parallel term is $-5.1\times10^{-6}$, $0.2\%$ of the growth rate, and with it the budget closes to $5\times10^{-10}$. \new{Figure~\ref{fig:mack}(a) presents the densities of the terms across the layer, and figure~\ref{fig:mack}(b) the amplitude functions $|\hat u|$ and $|\hat T|$, each scaled by its own maximum, with $|\hat T|$ peaking at the critical layer and $|\hat u|$ near the wall, below the relative sonic line.} Of the production, $89\%$ lies in $8\le y<12.2$, around the critical layer at $y=10.2$ and below the edge $\delta_{99}=12.2$, and $81\%$ of the total is thermal production in that band. The region between the wall and the relative sonic line at $y=5.2$, in which the acoustic wave is trapped, contributes $7\%$.

\emph{Step 8: along the neutral curve.} The neutral curve was traced by continuation from one neutral point, as Mack did~\cite{mack1984}, with a predictor along the tangent of $\omega_i(\Rey,\alpha)=0$ and a corrector along its gradient, and was verified against the wind-tunnel curves of Mack~\cite{mack1984} and of Malik and Balakumar~\cite{malik2007} (ESM Table~\ref{S-tab:verify}). For Malik's case the nose lies at $\Rey=367$, $\alpha=0.231$ and $F=\omega/\Rey=5.7\times10^{-4}$. Along the curve production balances dissipation, and the thermal share of it is $71$--$88\%$ everywhere. It rises along the upper branch from $76\%$ at the nose to $88\%$ at $\Rey=3000$ and falls along the lower branch to $71\%$, so that shear production matters most on the lower branch, where a wave of fixed frequency first becomes unstable.

\new{\emph{A second case at $\mathrm{Ma}=10$.} Malik's test case~4~\cite{malik1990}, the second mode at $\mathrm{Ma}=10$, $\Rey=2000$ and $\alpha=0.105$ over a wall cooled to $T_w/T_{ad}=0.1$, was computed in the same way.} \new{The temporal eigenvalue was found to be $\omega=0.0974339+0.0020772\,i$, compared with $0.0974837+0.0020304\,i$ of Malik, and figure~\ref{fig:mack}(c) shows that the real and imaginary parts of $\hat T$, normalized by $\hat T$ at the maximum of $|\hat T|$, agree with his figure~4 to the accuracy of the digitization.} \new{The budget, which closes to $3\times10^{-9}$, is qualitatively the same as at $\mathrm{Ma}=4.5$ and quantitatively different.} \new{Thermal production supplies $68\%$ of the production and peaks at $y=14.2$, between the critical layer at $y=13.3$ and the edge $\delta_{99}=15.7$, but the production is less concentrated there, $61\%$ of it lying between $y_c-3$ and $\delta_{99}$.}

The picture that emerges is that the second mode is an acoustic wave trapped near the wall, as in Fedorov~\cite{fedorov2011}, that draws its energy at the critical layer near the edge of the boundary layer, mainly from the disturbance heat flux down the base temperature gradient. This supports the thermoacoustic interpretation of Kuehl~\cite{kuehl2018}, in which the second mode is a resonance of acoustic energy trapped between the wall and the edge, sustained by thermoacoustic Reynolds stresses. The exergy norm gives that interpretation a closed budget, in which the thermal production $\mathcal{P}_T$ of~\eqref{eq:thermprod} is the counterpart of those stresses and is measured against the shear production and the dissipation. Shear production alone would not sustain the mode in this case.

\subsection{Acoustic waves in a vibrationally excited gas}\label{sec:relax}
The vibrationally excited gas removes every base-state gradient and leaves the source term of~\eqref{eq:master} acting alone. It shows what happens when the equilibrium condition~\eqref{eq:eqtest} of step~4 fails. The continuum results are compared with the classical amplification conditions of non-equilibrium acoustics of Srinivasan and Vincenti~\cite{srinivasan1975}, Bauer and Bass~\cite{bauer1973}, Kogan and Molevich~\cite{kogan1986} and Osipov and Uvarov~\cite{osipov1992}.

\emph{Step 1: base state.} The cases above draw their energy from base-state gradients, in space or in time. The source term can be isolated in a uniform gas at rest whose vibrational temperature $\bar T_v$ differs from the translational--rotational temperature $\bar T$, held steady by a constant volumetric supply of vibrational energy and an equal removal of translational energy, as in gas-discharge and laser media~\cite{srinivasan1975,osipov1992}.

\emph{Step 3: operator.} The disturbance equations for $(\tilde\rho,\tilde u,\tilde T,\tilde T_v)e^{i(kx-\omega t)}$ in an inviscid, non-conducting gas are
\begin{equation}
\begin{aligned}
&\partial_t\tilde\rho+\bar\rho\partial_x\tilde u=0,\qquad \bar\rho\partial_t\tilde u+R\,\partial_x(\bar\rho \tilde T+\bar T\tilde\rho)=0,\\
&\bar\rho c_v\partial_t\tilde T+\bar p\partial_x\tilde u=-\tilde Q,\qquad \bar\rho c_{vv}\partial_t\tilde T_v=\tilde Q,\\
&\tilde Q=\bar\Gamma\Big[(\tilde T-\tilde T_v)+(\bar T-\bar T_v)\Big(n_\rho\frac{\tilde\rho}{\bar\rho}+n_T\frac{\tilde T}{\bar T}\Big)\Big],
\end{aligned}
\label{eq:relaxsys}
\end{equation}
where $Q=\Gamma\,(T-T_v)$ is the Landau--Teller exchange~\cite{landau1936} with $\Gamma=\rho c_{vv}/\tau$, $\bar\Gamma=\bar\rho c_{vv}/\bar\tau$, $n_\rho=\partial\ln \Gamma/\partial\ln\rho$ and $n_T=\partial\ln \Gamma/\partial\ln T$, and $k$ is the wavenumber. For a relaxation time $\tau=g(T)/p$, $n_\rho=2$ and $n_T=1-d\ln g/d\ln T$, and with the Millikan--White correlation~\cite{millikan1963} for nitrogen $n_T=1+(A_\mathrm{MW}/3)T^{-1/3}$, $A_\mathrm{MW}\approx221$\,K$^{1/3}$, that is $n_T\approx12$ at 300\,K and $7.4$ at 1500\,K. The parameters are $\theta=\bar T_v/\bar T$, $n_\rho$, $n_T$, the heat capacities $c_v=\frac52R$ and $c_{vv}=R$, and $ka_f\bar\tau$, with $a_f$ the frozen sound speed.

\emph{Steps 2, 4, 5 and 7: norm, source test and budget.} The base state is uniform, so the inviscid production vanishes, and every disturbance gains or loses exergy only through the source term~\eqref{eq:relaxsrc}. For $\theta=1$ the condition~\eqref{eq:eqtest} holds and the source can only dissipate; for $\theta\ne1$ it fails. For each eigenmode of~\eqref{eq:relaxsys} the growth rate must equal the Rayleigh quotient
\begin{equation}
\begin{gathered}
\omega_i=\frac{\langle\tilde{\mathbf{z}}\cdot\mathbf{S}_1\rangle}{2\langle\mathcal{B}_2\rangle},\qquad
\tilde{\mathbf{z}}\cdot\mathbf{S}_1=\Big(\frac{\tilde T_v}{\bar T_v^2}-\frac{\tilde T}{\bar T^2}\Big)\tilde Q,\\
\bar T\mathcal{B}_2=\frac12\Big[\bar\rho\tilde u^2+\frac{R\bar T}{\bar\rho}\tilde\rho^2+\frac{\bar\rho c_v}{\bar T}\tilde T^2+\frac{\bar\rho c_{vv}\bar T}{\bar T_v^2}\tilde T_v^2\Big],
\end{gathered}
\label{eq:relaxbudget}
\end{equation}
with $\tilde Q$ from~\eqref{eq:relaxsys}, the source~\eqref{eq:relaxsrc} and the norm~\eqref{eq:genchu} for this gas, $\langle\cdot\rangle$ the average over one wavelength, and over $10^{-2}\le ka_f\bar\tau\le10^2$, $\frac14\le\theta\le4$ and $0\le n_T\le11.9$ this identity was found to hold to $4\times10^{-15}$ relative to the largest eigenvalue. For $\theta\le1$ no mode of any wavenumber grows, although for $\theta<1$ the source form is indefinite:\footnote{ESM Table~\ref{S-tab:verify}, row~6.} a positive eigenvalue of the source form is necessary for instability but not sufficient.

\begin{figure}[!htb]
\centering
\includegraphics[width=\textwidth]{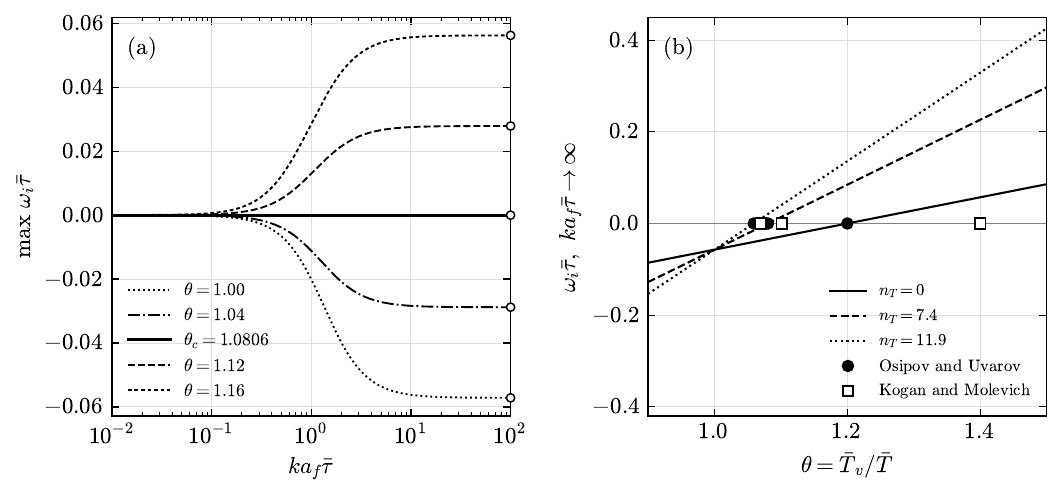}
\caption{\new{(a) Largest growth rate of~\eqref{eq:relaxsys} at $(n_\rho,n_T,\gamma_f,c_{vv}/R)=(2,7.4,1.4,1)$, with the high-frequency limit~\eqref{eq:relaxcrit} (circles); (b) high-frequency growth rate~\eqref{eq:relaxcrit} at $(n_\rho,\gamma_f,c_{vv}/R)=(2,1.4,1)$, with the thresholds of Osipov and Uvarov~\cite{osipov1992} (filled circles) and Kogan and Molevich~\cite{kogan1986} (squares).}}
\label{fig:relax}
\end{figure}

\emph{Step 7, in closed form.} In the high-frequency limit $ka_f\bar\tau\gg1$ the vibrational temperature is frozen, $\tilde T_v\to0$, and the acoustic eigenvector is $\tilde u/a_f=\tilde\rho/\bar\rho=\tilde T/[(\gamma_f-1)\bar T]$, with $\gamma_f=1+R/c_v$. Inserting it into the Rayleigh quotient gives the growth rate and the threshold in closed form,
\begin{equation}
\omega_i\bar\tau=\frac{c_{vv}}{R}\,\frac{\gamma_f-1}{2\gamma_f}\Big[(\theta-1)\big(n_\rho+(\gamma_f-1)n_T\big)-(\gamma_f-1)\Big],\qquad
\theta_c=1+\frac{\gamma_f-1}{n_\rho+(\gamma_f-1)\,n_T}.
\label{eq:relaxcrit}
\end{equation}
Amplification thus requires $\bar T_v>\bar T$, and a relaxation rate that increases with temperature lowers the threshold, in agreement with the amplification conditions of non-equilibrium acoustics~\cite{srinivasan1975,bauer1973,kogan1986,osipov1992} (ESM~\S\ref{S-sec:classicalrelax}). Table~\ref{tab:relax} compares~\eqref{eq:relaxcrit} with the onset of instability computed from~\eqref{eq:relaxsys} by bisection in $\theta$ over all modes, for $n_T=0$, $7.4$ and $11.9$, and the two were found to coincide at every wavenumber from $ka_f\bar\tau=10^3$ down to $10^{-2}$. \new{Figure~\ref{fig:relax}(a) shows the largest growth rate against wavenumber for $n_T=7.4$ below, at and above $\theta_c$, and figure~\ref{fig:relax}(b) compares the high-frequency growth rate~\eqref{eq:relaxcrit} and its zero with the high-frequency thresholds of Osipov and Uvarov~\cite{osipov1992}, which coincide with $\theta_c$, and of Kogan and Molevich~\cite{kogan1986}, which lie higher, a difference traced in ESM~\S\ref{S-sec:classicalrelax} to how the non-equilibrium is maintained.} This is no numerical coincidence. A Routh--Hurwitz analysis of the full dispersion relation (ESM~\S\ref{S-sec:rh}) shows that, for $n_\rho\ge0$ and $n_\rho+(\gamma_f-1)n_T>0$,
\begin{equation}
\theta_c=1+\frac{\gamma_f-1}{n_\rho+(\gamma_f-1)\,n_T}\qquad\text{exactly, for all }ka_f\bar\tau ,
\label{eq:relaxexact}
\end{equation}
and that at $\theta_c$ the neutral wave is the frozen acoustic wave at every wavenumber, so that no mode becomes unstable first at an intermediate wavenumber. Only the growth rate above threshold depends on the wavenumber, and it decreases toward long waves, from $\omega_i\bar\tau=1.8\times10^{-3}$ at $ka_f\bar\tau=0.1$ to $1.8\times10^{-5}$ at $ka_f\bar\tau=0.01$ for $\theta=1.2$ and $n_T=7.4$, while the growth rates at $ka_f\bar\tau=10^3$ agree with~\eqref{eq:relaxcrit} to six digits.

The lesson is that when the base state is out of equilibrium the source term of step~4 is no longer dissipative, and it can drive an instability on its own. The exergy budget then delivers the instability criterion of a non-equilibrium medium in one line, without solving the dispersion relation.

\input{tables/relax}

\subsection{A supersonic boundary layer with frozen vibrational energy}\label{sec:bertolotti}
Bertolotti's flat plate~\cite{bertolotti1998} joins the two productions of Mack's second mode to the vibrational non-equilibrium of Section~\ref{sec:relax}. It shows how the budget apportions a change of amplification among its causes, the question raised in step~4 (Section~\ref{sec:step4}). \new{The two-temperature base-flow solver, the linear stability solver with a vibrational energy equation and the exergy budget of the two-temperature gas used below were written for the present work, and every number of this section was computed with them.}

\emph{Steps 1 and 5: base state and eigenvalue.} The flow is air at $\mathrm{Ma}=4.5$, $T_\infty=216$\,K and $\rho_\infty=0.31$\,kg\,m$^{-3}$ over an adiabatic thin plate, with stagnation temperature $T_\mathrm{st}=1041$\,K. In Bertolotti's wind-tunnel case the vibrational energy of N$_2$ and O$_2$ is frozen in the nozzle at $T_\mathrm{st}$, so that the translational temperature at the edge is $0.771\,T_\infty$ and the edge Mach number $5.12$, in his free-flight case $\bar T_v=\bar T$ in the free stream, and the reference case is in thermal equilibrium. His vibrational relaxation times, $10^{-3}$\,s at the wall and $0.35$\,s at the edge, to which a Landau--Teller fit of $p\tau_v(T)$ was made, exceed the residence time across the boundary layer by two to five orders of magnitude, so that the base vibrational energy is convected and diffused without relaxing and equals the translational energy at the wall. \new{The similarity solutions with Sutherland viscosity, a translational--rotational Prandtl number of $0.69$, vibrational conductivity $1.2\,\bar\mu c_{vv}$ and Bertolotti's bulk viscosity give wall temperatures of $4.10$, $4.33$ and $4.20\,T_\infty$ in the wind-tunnel, free-flight and equilibrium cases, respectively, compared with Bertolotti's $4.04$, $4.33$ and $4.20\,T_\infty$, and reproduce his edge state to within $0.2\%$.} The linearized equations for $(\tilde\rho,\tilde{\mathbf{u}},\tilde T,\tilde T_v)$, with the Landau--Teller source, were derived symbolically and discretized by Chebyshev collocation on 101 points, with eigenvalues converged to $10^{-6}$ against 161 points, and in the equilibrium case the vibrational equation is added to the energy equation and replaced by $\tilde T_v=\tilde T$. Waves of fixed frequency $F=10^6\omega/\Rey$, with $\Rey=(\rho_\infty U_\infty x/\mu_\infty)^{1/2}$, were followed downstream in the parallel-flow approximation, the first mode at a wave angle of $60^\circ$ at $\Rey=300$ and fixed dimensional spanwise wavenumber, the second mode two-dimensional. \new{In thermal equilibrium the total amplification was found to be $5.68$, $2.43$ and $3.26$ for the first mode at $F=35$ and $50$ and the second mode at $F=150$, respectively, compared with Bertolotti's $6.0$, $2.5$ and $3.1$.} \new{In the wind tunnel the total amplification is $117$, $17.8$ and $10.1$, compared with his $286$, $35$ and $14$, and so larger than in equilibrium by factors of $21$, $7.3$ and $3.1$, compared with his $47$, $14$ and $4.5$.} \new{The free-flight case reproduces his ordering, more amplified than equilibrium in the first mode and less in the second.} \new{The wind-tunnel case is sensitive to the base state, a $2\%$ change of the wall temperature changing the amplification at $F=35$ by a factor of $2.7$.}

\begin{figure}[!htb]
\centering
\includegraphics[width=\textwidth]{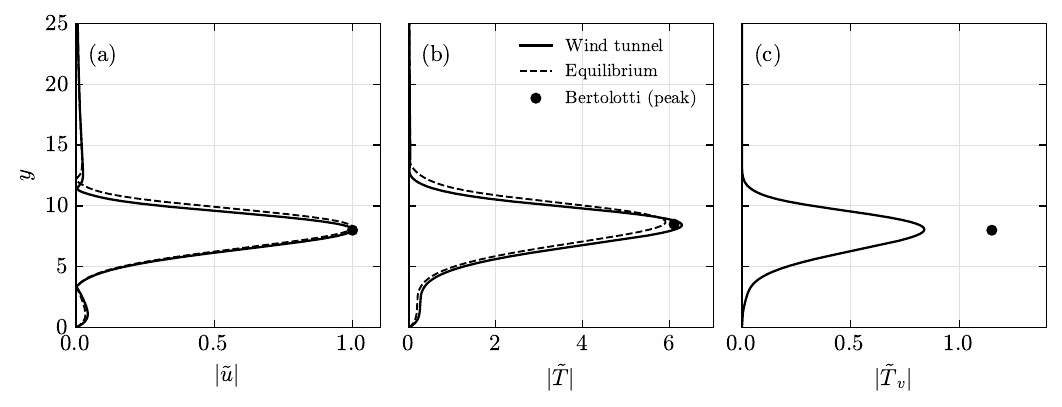}
\caption{\new{(a) $|\tilde u|$, (b) $|\tilde T|$ and (c) $|\tilde T_v|$ of the first mode at $(\mathrm{Ma},\Rey,F)=(4.5,1370,35)$, scaled by $|\tilde u|_{\max}$, with the peak values of Bertolotti~\cite{bertolotti1998} (symbols) digitized from his figure~11.}}
\label{fig:bertolotti}
\end{figure}

\new{Relaxation in the base flow, neglected in the similarity solutions above, reaches Damk\"ohler numbers of $0.1$ to $1$ near the wall.} \new{Including it in the present base-flow computation, in local similarity, changes the wall temperature by less than $0.2\%$.} \new{Base-flow relaxation is therefore not the cause of the remaining difference, which is close to a constant fraction, the present $\ln(A/A_0)$ in the wind tunnel being $0.81$ to $0.88$ of his.} \new{One possible cause is his non-similar base flow, started at $\Rey=200$ with finite accommodation at the wall, whereas the similarity solutions used here impose equilibrium at the wall from the leading edge.} \new{Another is his use of the Mason--Monchick conductivities with Wilke's mixing rule, whereas a constant translational--rotational Prandtl number of $0.69$ and a vibrational conductivity of $1.2\,\bar\mu c_{vv}$ are used here.} \new{Figure~\ref{fig:bertolotti} presents the disturbance at $\Rey=1370$ and $F=35$, which agrees with his figure~11: with $|\tilde u|$ scaled to one, $|\tilde u|$ peaks at $y=8.0$ and $|\tilde T|$ reaches $6.3$ at $y=8.3$, compared with $8$, $6.1$ and $8.5$ in his figure, respectively, the equilibrium wave peaking slightly higher in both, and the vibrational temperature of the disturbance reaches $0.13|\tilde T|_{\max}$, compared with his $0.19$ for N$_2$, the difference being consistent with the single vibrational temperature used here.}

\emph{Steps 4 and 7: source and exergy budget.} The weight~\eqref{eq:Wdiag} now carries the vibrational entry $\bar\rho c_{vv}/\bar T_v^2$, the inviscid production splits into $\mathcal{P}_U$, $\mathcal{P}_T$ and the production $\mathcal{P}_V$ by the base gradient of $\bar T_v$, and the Landau--Teller source gives a term $\mathcal{S}$, so that
\begin{equation}
\omega_i=\frac{\mathcal{P}_U+\mathcal{P}_T+\mathcal{P}_V+\mathcal{S}-\mathcal{D}+\mathcal{K}+\mathcal{N}}{2\mathcal{E}}.
\label{eq:bertbudget}
\end{equation}
The budget closes to within $8\times10^{-4}$ of the production at every station, and in the equilibrium case, where $\bar T_v=\bar T$, $\mathcal{P}_V$ is part of $\mathcal{P}_T$. Each term of~\eqref{eq:bertbudget}, divided by the group velocity and integrated over the unstable range of $\Rey$ with the Gaster transformation, gives its contribution to $\ln(A/A_0)$ in Table~\ref{tab:bertolotti}, and the contributions add up to the logarithm of the spatial amplification to $0.003$ for the first mode and $0.03$ for the second.

\begin{figure}[!htb]
\centering
\includegraphics[width=\textwidth]{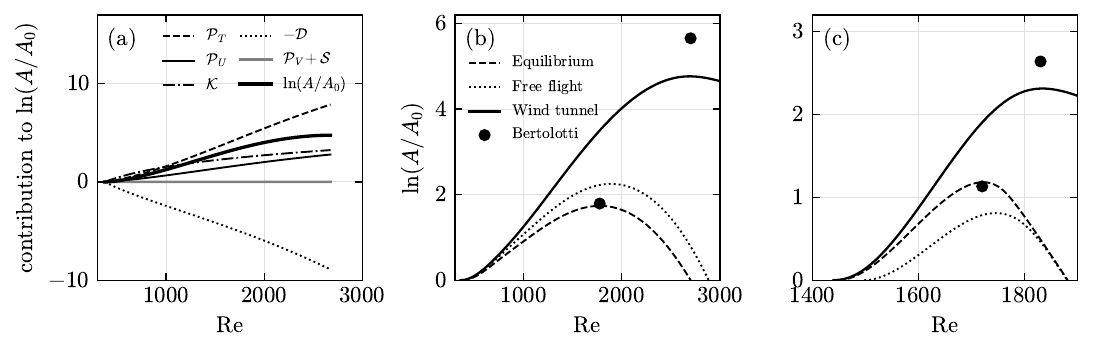}
\caption{\new{(a) Contributions of the budget terms to (b) in the wind tunnel, and $\ln(A/A_0)$ of (b) the first mode at $F=35$ and (c) the second mode at $F=150$, with the total amplification of Bertolotti~\cite{bertolotti1998} (symbols) plotted at the present maximum.}}
\label{fig:bertamp}
\end{figure}

\new{\emph{Step 8: along the amplification path.} Figure~\ref{fig:bertamp}(a) presents the accumulated contributions of the budget terms to $\ln(A/A_0)$ in the wind tunnel at $F=35$, and figures~\ref{fig:bertamp}(b) and~(c) $\ln(A/A_0)$ along $\Rey$ for the three cases at $F=35$ and $F=150$, with the total amplification of Bertolotti.} For the first mode at $F=35$ the wind-tunnel case exceeds equilibrium by $\Delta\ln(A/A_0)=3.03$. Thermal production supplies $+4.02$ of it, shear production $+0.69$ and the transport-coefficient term $+1.26$, against $-2.88$ of additional dissipation and $-0.06$ of the non-parallel term. The relaxation source and the production by the base gradient of $\bar T_v$ together supply $0.005$, $0.2\%$ of the increase. For the second mode at $F=150$ the increase, $1.11$, is again thermal, $+1.38$, against $-0.43$ of dissipation, while the source and $\mathcal{P}_V$ supply $0.001$. The vibrational part of the disturbance exergy is $2\times10^{-4}$ of the total, because $\omega\tau_v\ge2\times10^3$ at the wall freezes the vibrational temperature of the disturbance, which is a passive scalar convected across $\bar T_v'$. Of the three routes of step~4, the first, the colder base flow acting through $\mathsf{W}$ and the production of $\mathsf{L}_\mathrm{inv}$, thus carries the whole increase.

\input{tables/bertolotti}

\new{\emph{Bertolotti's interpretation.} Bertolotti stated that vibrational relaxation affects the growth of disturbances by changing the laminar mean flow and, from the observation of the disturbance temperature profiles of his figure~11, proposed that the destabilization in the wind tunnel combines the colder translational temperature of the free stream with non-equilibrium effects in the stability process itself.} \new{He drew both conclusions from the amplification of three computations, wind tunnel, free flight and equilibrium, and from profiles, without a budget.} \new{Three further computations separate his two causes.} \new{With the equilibrium base flow and a vibrationally frozen disturbance the amplification is $5.98$ at $F=35$ and $2.36$ at $F=150$, against $5.68$ and $3.26$ in equilibrium, so that freezing the vibration of the disturbance, the one non-equilibrium effect in the stability process that matters, raises the first mode by $5\%$ and lowers the second by $28\%$.} \new{With the wind-tunnel base flow and the relaxation source and the coupling to $\bar T_v'$ removed from the disturbance equations, the amplification is $117.3$ and $10.10$, against $117.4$ and $10.10$ with them, a difference below $0.1\%$, in agreement with the budget.} \new{The remaining factors, $19.6$ at $F=35$ and $4.3$ at $F=150$, come from the base flow.} \new{The present results therefore give quantitative support to his statement that vibrational relaxation acts through the mean flow and to the first half of his proposal, and refine the second: the non-equilibrium of the stability process is the frozen heat capacity of the disturbance, which opposes the destabilization of the second mode, while relaxation and the transport of vibrational energy, the mechanisms that his large $\tilde T_v$ suggested, contribute less than $0.3\%$.} Vibrational non-equilibrium destabilizes this boundary layer through the base state alone, and the budget shows it as a larger thermal production in a colder layer, not as a source.

\subsection{The horizontal Rijke tube}\label{sec:rijke}
The horizontal Rijke tube closes the sequence with a source to which Proposition~\ref{prop:sources} does not apply, heat release, and shows how the exergy norm splits into an acoustic and an entropic part whose relative weight matters for the choice of norm. The continuum results are compared with the eigenvalues and transient gains computed by Juniper~\cite{juniper2011} in his analysis of triggering in this configuration.

\emph{Steps 1, 2 and 4: base state, norm and source.} The heat-release source~\eqref{eq:heatsrc} is isolated in the horizontal Rijke tube of Balasubramanian and Sujith~\cite{balasubramanian2008} and Juniper~\cite{juniper2011}: a tube of unit length, open at both ends, with a hot wire at $x_f$, a uniform base state and a mean flow of Mach number $\mathrm{Ma}$. Its acoustic disturbances satisfy Juniper's equations (2.19)--(2.21), expanded in $N$ Galerkin modes, in which the heat release responds to the velocity at the wire after a delay $\tau_d$, linearized in the delay, with heat-release parameter $\beta_h$ and modal damping $\zeta_j=c_1j^2+c_2j^{1/2}$. In Juniper's scales the acoustic part of $\bar T\mathcal{B}_2$ is his acoustic energy $E_a=\frac12(\|\mathbf{u}\|^2+\|\mathbf{p}\|^2)$, and~\eqref{eq:heatsrc} splits, through $\tilde T/\bar T=(\gamma-1)\tilde p/(\gamma\bar p)+\tilde s/c_p$, into Rayleigh's term, which acts on the acoustics, and a term that drives the entropy disturbance. The entropy disturbance is convected from the wire at speed $\mathrm{Ma}$ and, in a uniform base state at zero Mach number, does not act back on the acoustics (ESM~\S\ref{S-sec:rijke}). For a normal mode $\propto e^{-i\omega t}$ it is a wave proportional to $e^{i\omega(x-x_f)/\mathrm{Ma}}$ behind the wire, with energy $E_s$, fed at the wire and carried out at $x=1$.

\input{tables/rijke}

\emph{Steps 5, 7 and 9: eigenvalue, budget and transient growth.} Table~\ref{tab:rijke} lists the least stable mode for Juniper's parameters, $x_f=0.3$, $\tau_d=0.02$, $c_1=0.05$, $c_2=0.01$ and $\beta_h=0.75$, with $N=3$ and~10 in its two rows. The largest transient gains in the acoustic energy, $1.5178$ and $1.5880$, reproduce Juniper's $1.518$ and $1.588$. The growth rate is the difference of Rayleigh's term $\mathcal{R}$ and the acoustic damping $\mathcal{D}_a$ of Juniper's eq.~(2.22). With $\hat u=\sum_j\hat u_j\cos(j\pi x)$, $\hat p=\sum_j\hat p_j\sin(j\pi x)$ and the subscript $f$ for values at the wire,
\begin{equation}
\begin{gathered}
\omega_i=\frac{\mathcal{R}-\mathcal{D}_a}{2E_a},\qquad
\mathcal{R}=\sqrt3\,\beta_h\,\mathrm{Re}\Big[\hat p_f^*\Big(\hat u_f-\tau_d\frac{d\hat u_f}{dt}\Big)\Big],\\
\mathcal{D}_a=\sum_j\zeta_j|\hat p_j|^2,\qquad
E_a=\frac12\sum_j\big(|\hat u_j|^2+|\hat p_j|^2\big),
\end{gathered}
\label{eq:rijkebudget}
\end{equation}
with $\mathcal{R}$ and $\mathcal{D}_a$ listed in Table~\ref{tab:rijke} in units of $2E_a$, the mode being stable by a margin of $9\%$ and $15\%$ of the damping, and the budget of the full mode in the exergy norm, acoustic and entropic parts together, was found to close to $5\times10^{-15}$ at every Mach number. The ratio $E_s/E_a$ grows roughly as $\mathrm{Ma}^{-2}$, from $2\times10^3$ at $\mathrm{Ma}=0.01$ to above $10^5$ at $\mathrm{Ma}=0.002$: small modulations of the heat transfer leave temperature spots that are large compared with the acoustic pressure fluctuation, which is of relative order $\gamma\mathrm{Ma}$.

In the exergy norm the Rijke mode thus turns out to be almost entirely entropic, but the entropic part is passive: it leaves through the downstream end and has no bearing on the eigenvalue or on triggering. Juniper's acoustic energy is then the part of the norm that governs the instability, and a transient growth measured in the full norm would be dominated by entropy that the acoustics never feels. This is the low-Mach-number limit in which George and Sujith~\cite{george2011,george2012} found Myers' energy preferable to Chu's. The two parts couple once a mean temperature jump at a non-compact heater, or an accelerated outflow, converts entropy disturbances into sound, and only then does the full norm measure the disturbance that matters for stability.

%% file: tables/kbudget.tex
\begin{table}[h]
\centering
\caption{Energy budget of the Tollmien--Schlichting wave at $(\Rey,\alpha)=(10^4,1)$, terms divided by $2E$ (continuum: $2\mathcal{E}$); kLST at $\mathrm{Ma}=0.1$.}
\label{tab:kbudget}
\small
\begin{tabular}{@{}llll@{}}
\toprule
Term & Orr--Sommerfeld & kLST, BGK & kLST, full operator \\ \midrule
$\mathcal{P}$ & $9.807\times10^{-3}$ & $9.793\times10^{-3}$ & $9.793\times10^{-3}$ \\
$\mathcal{D}$, $\mathcal{D}_c$ & $6.068\times10^{-3}$ & $6.068\times10^{-3}$ & $6.067\times10^{-3}$ \\
$\mathcal{D}_w$ & -- & $5.9\times10^{-6}$ & $1.04\times10^{-5}$ \\
$\mathrm{Re}\langle\hat f,\bar U'\mathcal{L}_{\bar g}\hat f\rangle$ & -- & $-7.6\times10^{-7}$ & $3.8\times10^{-6}$ \\
$\omega_i$ & $3.7397\times10^{-3}$ & $3.7191\times10^{-3}$ & $3.7202\times10^{-3}$ \\ \bottomrule
\end{tabular}
\end{table}

%% file: tables/kbudgetkn.tex
\begin{table}[h]
\centering

\caption{Least-damped mode of plane Poiseuille flow at $(\alpha,\mathrm{Ma})=(1,0.1)$, terms divided by $2E$; $\mathcal{P}$, $\mathcal{D}_c$, $\mathcal{D}_w$ and the exchange term from the full operator.}
\label{tab:kbudgetKn}
\small
\setlength{\tabcolsep}{4pt}
\resizebox{\linewidth}{!}{%
\begin{tabular}{@{}rrrrrrrrrr@{}}
\toprule
$\Rey$ & $\Kn$ & $\omega_i$, OS & $\omega_i$, BGK & $\omega_i$, full & $\mathcal{P}$ & $\mathcal{D}$, OS & $\mathcal{D}_c$ & $\mathcal{D}_w$ & exchange \\ \midrule
$10^4$ & $8.1\times10^{-6}$ & $3.740\times10^{-3}$ & $3.719\times10^{-3}$ & $3.720\times10^{-3}$ & $9.79\times10^{-3}$ & $6.07\times10^{-3}$ & $6.07\times10^{-3}$ & $1.0\times10^{-5}$ & $3.8\times10^{-6}$ \\
$10^3$ & $8.1\times10^{-5}$ & $-0.04213$ & $-0.04206$ & $-0.04205$ & $-0.0249$ & $0.0171$ & $0.0171$ & $2.9\times10^{-5}$ & $4.8\times10^{-6}$ \\
$10^2$ & $8.1\times10^{-4}$ & $-0.1629$ & $-0.1628$ & $-0.1628$ & $-0.0543$ & $0.1085$ & $0.1082$ & $4.9\times10^{-4}$ & $8.3\times10^{-5}$ \\
$30$ & $2.7\times10^{-3}$ & $-0.3356$ & $-0.3323$ & $-0.3324$ & $-0.0193$ & $0.3156$ & $0.3096$ & $3.8\times10^{-3}$ & $2.9\times10^{-4}$ \\
$10$ & $8.1\times10^{-3}$ & $-0.9398$ & $-0.9054$ & $-0.9065$ & $-0.0032$ & $0.9331$ & $0.8730$ & $0.0312$ & $9.3\times10^{-4}$ \\
$3$ & $2.7\times10^{-2}$ & $-3.107$ & $-2.755$ & $-2.764$ & $0.0120$ & $3.105$ & $2.503$ & $0.276$ & $3.6\times10^{-3}$ \\ \bottomrule
\end{tabular}}
\end{table}

%% file: tables/thresholds.tex
\begin{table}[h]
\centering
\caption{Critical parameters of the three canonical flows (Rayleigh--B\'enard with stress-free boundaries).}
\label{tab:thresholds}
\footnotesize\setlength{\tabcolsep}{3pt}\begin{tabular}{@{}lllll@{}}
\toprule
\textbf{Flow} & \textbf{Energy bound} & \textbf{Optimal mode} & \textbf{Transition} & \textbf{Modal LST} \\
 & & ($\alpha=0$) & \textbf{(exp.)} & \\ \midrule
Rayleigh--B\'enard & $\Ra_E=657.51$~\cite{joseph1966} & $k^2=\pi^2/2$ & -- & $\Ra_c=657.51$~\cite{rayleigh1916} \\
Plane Couette $(U_w,h)$ & $\Rey_E=20.7$~\cite{joseph1966} & $\beta=1.56$~\cite{joseph1966} & $\approx360$~\cite{tillmark1992,daviaud1992} & $\infty$~\cite{romanov1973} \\
Plane Poiseuille $(U_c,h)$ & $\Rey_E=49.6$~\cite{josephcarmi1969} & $\beta=2.04$~\cite{josephcarmi1969} & $\approx1000$~\cite{carlson1982} & $5772.22$, $\alpha=1.02$~\cite{orszag1971} \\ \bottomrule
\end{tabular}
\end{table}

%% file: tables/stokes.tex
\begin{table}[h]
\centering
\caption{Period-averaged budget of the Stokes-layer Floquet mode at $\alpha=0.38$, in units of $2\langle E\rangle$.}
\label{tab:stokes}
\small
\begin{tabular}{@{}cccccc@{}}
\toprule
$\Rey$ & $\sigma$ & $\langle P\rangle$ & $\langle D\rangle$ & $\langle P-D\rangle$ & $(P-D)/2E$ \\ \midrule
$700$ & $-0.0403$ & $0.7841$ & $0.8244$ & $-0.040268$ & $[-0.66,\,1.11]$ \\
$708$ & $-0.004264\pm0.233232\,i$ & $0.8491$ & $0.8533$ & $-0.004264$ & $[-0.60,\,2.30]$ \\
$716$ & $+0.035149\pm0.469075\,i$ & $0.9026$ & $0.8675$ & $+0.035149$ & $[-0.85,\,2.78]$ \\ \bottomrule
\end{tabular}
\end{table}

%% file: tables/compbudget.tex
\begin{table}[!htb]
\centering
\caption{Exergy budgets in units of $2\mathcal{E}$, all $\times10^{3}$: plane Couette flow (rows 1--6) and Mack's second mode (row 7).}
\label{tab:compbudget}
\footnotesize\setlength{\tabcolsep}{4pt}
\begin{tabular}{@{}rrrcrrrrrrr@{}}
\toprule
& $\mathrm{Ma}$ & $\Rey$ & Mode & $\alpha$ & $\omega_i$ & $\mathcal{P}_U$ & $\mathcal{P}_T$ & $\mathcal{D}$ & $\mathcal{K}$ & $\mathcal{N}$ \\ \midrule
1 & $2$ & $2\times10^5$ & I & $0.1$ & $-1.159$ & $-0.649$ & $0.118$ & $0.622$ & $-0.005$ & $0$ \\
2 & $2$ & $2\times10^5$ & II & $0.1$ & $-1.382$ & $-0.594$ & $-0.033$ & $0.757$ & $0.002$ & $0$ \\
3 & $5$ & $5\times10^6$ & I & $2.1$ & $-7.259$ & $-0.241$ & $4.883$ & $11.979$ & $0.078$ & $0$ \\
4 & $5$ & $5\times10^6$ & II & $2.1$ & $1.860$ & $1.550$ & $1.334$ & $1.044$ & $0.020$ & $0$ \\
5 & $5$ & $5\times10^5$ & I & $3.0$ & $-37.656$ & $-11.318$ & $10.346$ & $36.838$ & $0.154$ & $0$ \\
6 & $5$ & $5\times10^5$ & II & $3.0$ & $0.419$ & $2.181$ & $3.451$ & $5.458$ & $0.244$ & $0$ \\
7 & $4.5$ & $1500$ & Mack & $0.2534$ & $2.133$ & $1.173$ & $3.852$ & $3.274$ & $0.388$ & $-0.005$ \\ \bottomrule
\end{tabular}
\end{table}

%% file: tables/relax.tex
\begin{table}[h]
\centering
\caption{Onset $\theta_c=\bar T_v/\bar T$ of instability of~\eqref{eq:relaxsys}, $n_\rho=2$, $\gamma_f=1.4$.}
\label{tab:relax}
\small
\begin{tabular}{@{}cccccc@{}}
\toprule
$n_T$ & \eqref{eq:relaxcrit} & $ka_f\bar\tau=10^3$ & $1$ & $0.1$ & $0.01$ \\ \midrule
$0$ & $1.2000$ & $1.2000$ & $1.2000$ & $1.2000$ & $1.2000$ \\
$7.4$ & $1.0806$ & $1.0806$ & $1.0806$ & $1.0806$ & $1.0806$ \\
$11.9$ & $1.0592$ & $1.0592$ & $1.0592$ & $1.0592$ & $1.0592$ \\ \bottomrule
\end{tabular}
\end{table}

%% file: tables/bertolotti.tex
\begin{table}[!htb]
\centering
\caption{Contributions to $\ln(A/A_0)$ for Bertolotti's flat plate at $(\mathrm{Ma},T_\infty)=(4.5,216\,\mathrm{K})$: first mode at $F=35$, second mode at $F=150$.}
\label{tab:bertolotti}
\footnotesize\setlength{\tabcolsep}{3.5pt}
\begin{tabular}{@{}rlrrrrrrrrrr@{}}
\toprule
$F$ & Case & $A/A_0$ & \cite{bertolotti1998} & $\ln(A/A_0)$ & $\mathcal{P}_U$ & $\mathcal{P}_T$ & $\mathcal{P}_V$ & $\mathcal{S}$ & $\mathcal{D}$ & $\mathcal{K}$ & $\mathcal{N}$ \\ \midrule
35 & Equilibrium & $5.68$ & $6.0$ & $1.74$ & $2.13$ & $3.94$ & -- & $0.000$ & $6.21$ & $2.06$ & $-0.19$ \\
35 & Free flight & $9.49$ & -- & $2.25$ & $2.33$ & $4.53$ & $0.046$ & $0.000$ & $6.68$ & $2.20$ & $-0.18$ \\
35 & Wind tunnel & $117$ & $286$ & $4.77$ & $2.82$ & $7.96$ & $0.003$ & $0.002$ & $9.08$ & $3.32$ & $-0.25$ \\
150 & Equilibrium & $3.26$ & $3.1$ & $1.18$ & $0.90$ & $2.34$ & -- & $0.000$ & $2.31$ & $0.24$ & $0.00$ \\
150 & Free flight & $2.25$ & -- & $0.81$ & $0.74$ & $2.04$ & $0.023$ & $0.000$ & $2.21$ & $0.21$ & $0.00$ \\
150 & Wind tunnel & $10.1$ & $14$ & $2.31$ & $0.87$ & $3.72$ & $0.001$ & $0.000$ & $2.74$ & $0.41$ & $0.02$ \\ \bottomrule
\end{tabular}
\end{table}

%% file: tables/rijke.tex
\begin{table}[h]
\centering

\caption{Least stable mode of the horizontal Rijke tube at $(x_f,\tau_d,\beta_h)=(0.3,0.02,0.75)$; budget terms in units of $2E_a$.}
\label{tab:rijke}
\small
\setlength{\tabcolsep}{4pt}
\begin{tabular}{@{}rccccccc@{}}
\toprule
 & & & & & \multicolumn{3}{c}{$E_s/E_a$} \\ \cmidrule(l){6-8}
$N$ & $\omega$ & $G_{\max}$ & Rayleigh & Damping & $\mathrm{Ma}=0.01$ & $0.005$ & $0.002$ \\ \midrule
3  & $3.47971-0.002880\,i$ & $1.5178$ & $0.03056$ & $0.03344$ & $1.85\times10^3$ & $9.24\times10^3$ & $1.21\times10^5$ \\
10 & $3.46881-0.004935\,i$ & $1.5880$ & $0.02847$ & $0.03341$ & $2.02\times10^3$ & $1.21\times10^4$ & $3.11\times10^5$ \\ \bottomrule
\end{tabular}
\end{table}

%% file: text/assessment.tex
\section{Discussion}\label{sec:discussion}
The present contribution addresses linear stability theory through the introduction of a single mathematical object valid across the continuum and rarefied flow regimes, the relative entropy, whose quadratic part, the exergy norm, measures the disturbances and turns every growth rate into an exergy budget of production and dissipation. In isothermal incompressible flow the disturbance exergy is the kinetic energy, and the theory recovers the classical energy method (Sections~\ref{sec:pcouette}--\ref{sec:ppoiseuille}). The theory becomes informative as additional aspects of flow physics are included. The relative entropy fixes the disturbance norm, with no free choice, for a mixture, a two-temperature gas or the kinetic equation, through~\eqref{eq:genchu} and~\eqref{eq:relent}. The exergy norm cancels the acoustic exchange identically and reduces energy production to three sources: base-state gradients, disturbances of the transport coefficients, and thermochemical non-equilibrium of the base state. The third has no incompressible counterpart, and in the vibrationally excited gas of Section~\ref{sec:relax} it is the only source of energy, giving the instability threshold~\eqref{eq:relaxcrit} in closed form, the high-frequency amplification condition of Osipov and Uvarov~\cite{osipov1992} for a relaxation time inversely proportional to pressure, here proved at every wavenumber. Thermoacoustic instability has the same structure, with the heat-release source~\eqref{eq:heatsrc}, Rayleigh's criterion in the exergy norm, in place of the relaxation source, and in the Rijke tube of Section~\ref{sec:rijke} the norm splits into an acoustic part, governing the instability, and a passive entropic part, dominant at low Mach number unless entropy disturbances become sound. By Proposition~\ref{prop:sources} the source term is dissipative for a base state in local equilibrium, and otherwise has a sign-indefinite part of a form common to chemistry, vibrational relaxation and molecular collisions, \eqref{eq:chemsrc}--\eqref{eq:relaxsrc} and the collision term of~\eqref{eq:kmaster}. In supersonic boundary layers Bertolotti~\cite{bertolotti1998} found that rotational relaxation damps second-mode waves and that frozen vibrational energy increases their amplification up to fifty times, without apportioning the latter among its causes. In the present theory the two findings are the two cases of Proposition~\ref{prop:sources}, a base flow in rotational equilibrium but out of vibrational equilibrium. The computation of his flat plate made here with a two-temperature stability solver and budget (Section~\ref{sec:bertolotti}) reproduces his equilibrium amplification to $6\%$\new{ and his disturbance profiles, and recovers $81$ to $88\%$ of his $\ln(A/A_0)$ in the wind tunnel.} \new{It apportions the increase, }$\Delta\ln(A/A_0)=3.03$ for the first mode at $F=35$: the colder base flow supplies all of it, mainly as thermal production, $+4.02$ against $-2.88$ of additional dissipation, while the relaxation source and convection across the base gradient of $\bar T_v$ supply $0.2\%$. \new{This gives quantitative support to his conclusion that vibrational relaxation acts through the mean flow, and shows that the non-equilibrium of the stability process itself, which he proposed as a second cause from the profiles alone, is the frozen heat capacity of the disturbance, mildly destabilizing for the first mode and stabilizing for the second.} In parallel compressible shear flows at uniform pressure the exergy norm leaves two inviscid sources~\eqref{eq:thermprod}, shear production and thermal production by the disturbance heat flux down the base temperature gradient. The second was found to feed the unstable acoustic mode of supersonic Couette flow as much as the first or more, and to supply three quarters of the production of Mack's second mode at $\Rey=1500$ and 71--88\% along its neutral curve, the trapped acoustic wave of Mack~\cite{mack1984} and Fedorov~\cite{fedorov2011}, concentrated at its critical layer. For time-periodic base states the Floquet exponent is the period average of the same budget, as in the Stokes layer. In global analyses the residual of an inexact base state and the exergy flux through truncation boundaries enter the budget separately, distinguishing a mode fed by volume production from a box mode (Section~\ref{sec:budget}). The disturbance energy of Myers~\cite{myers1991} and its extension to reacting gases by Brear et al.~\cite{brear2012} reduce to Chu's energy at zero mean flow but are not positive definite in general (Section~\ref{sec:intro}), whereas the exergy norm is positive definite for any base flow and composition, has sign-definite dissipation and classified sources, and carries over unchanged to the kinetic description. Myers' corollary is exact at finite amplitude, the balance~\eqref{eq:master} linear by hypothesis (H4). The kinetic balance and its ingredients are checked in the ESM,\footnote{ESM Table~\ref{S-tab:verify}, rows~7--9, 18, 29 and~32.} and the kinetic budget of the Tollmien--Schlichting wave reproduces the continuum budget term by term up to $\Kn=2.7\times10^{-2}$ (Tables~\ref{tab:kbudget} and~\ref{tab:kbudgetKn}). ESM Table~\ref{S-tab:mainstatus} classifies each result as exact, proved under hypotheses, asymptotic, numerical or open.

Two questions remain open: a hypocoercive functional that gives finite energy-stability bounds uniformly across the Knudsen, Damk\"ohler and relaxation numbers, and the natural norm inside a kinetic shock, where the base state is far from local equilibrium in every measure (Table~\ref{tab:shock}), built on the exact base distribution (Section~\ref{sec:open}). A first direction of future work is a reacting-flow stability problem in the exergy norm, whose formulation and source forms are developed here and checked in the ESM.\footnote{ESM Table~\ref{S-tab:verify}, rows~5, 6 and~26.} A further direction is a kinetic multimode decomposition of the type introduced by Tumin~\cite{tumin2003,tumin2007} and applied by Fedorov and Tumin~\cite{fedorov2003} to hypersonic boundary layers, built on the kinetic adjoint of the author's kLST~\cite[eq.~(17)]{theofilis2026kLST} instead of its pseudospectra, the kinetic analogue of the biorthogonal decomposition of Section~\ref{sec:biorth}, for DSMC or discrete-velocity data, continuous spectrum included.

%% file: text/supp_nomenclature.tex
\section*{Nomenclature}\label{S-sec:nomenclature}
Symbols are listed with the section of the main paper in which they are introduced. Several letters are used with more than one meaning in different sections; each meaning is listed separately. An overbar denotes the base state, a tilde its disturbance and a hat the amplitude function of a normal mode; a prime on a base-state quantity of a parallel flow denotes $d/dy$. Symbols used only within a single table of the main paper are explained in that table and not repeated here.

\newcommand{\ms}[1]{\ref{sec:#1}}
\newcommand{\nomhead}[1]{\multicolumn{3}{@{}l}{\textbf{#1}}\\[2pt]}
{\small
\begin{longtable}{@{}p{2.9cm}p{12.2cm}p{1.4cm}@{}}
\toprule
\textbf{Symbol} & \textbf{Meaning} & \textbf{Main \S} \\ \midrule
\endfirsthead
\toprule
\textbf{Symbol} & \textbf{Meaning} & \textbf{Main \S} \\ \midrule
\endhead
\bottomrule
\endfoot
\nomhead{Roman}
$A/A_0$ & Total amplification of a wave of fixed frequency & \ms{bertolotti} \\
$A_r$ & Affinity of reaction $r$, $A_r=-\sum_s\nu_{sr}\mathcal{M}_s\mu_s$ & \ms{sources} \\
$A_\mathrm{MW}$ & Millikan--White constant, $n_T=1+(A_\mathrm{MW}/3)T^{-1/3}$ & \ms{relax} \\
$A$, $B$ & Coefficients of the relaxation cubic $\mathcal{Q}(s)$, eq.~\eqref{S-a:Q} & \ms{relax} \\
$\bar{\mathbf{A}}$ & Symmetrizer $\partial\mathbf{w}/\partial\mathbf{z}|_{\bar{\mathbf{w}}}=[\eta''(\bar{\mathbf{w}})]^{-1}$, the weight of the exergy norm & \ms{bregman} \\
$a_r$ & Reduced affinity $A_r/(\mathcal{R}_uT)$ & \ms{sources} \\
$a_f$ & Frozen speed of sound & \ms{relax} \\
$\mathbf{a}$, $\mathbf{b}$ & Smooth test fields in the check of the adjoint & \ms{biorth} \\
$\mathbf{B}_j$, $\mathbf{B}_n$ & Inviscid flux Jacobian in entropy variables, $\partial\mathbf{F}_j/\partial\mathbf{z}$ (symmetric); component normal to $\partial V$ & \ms{bregman} \\
$\mathbf{C}$ & Source Jacobian in entropy variables, $\overline{\partial\mathbf{S}/\partial\mathbf{w}}\bar{\mathbf{A}}$ & \ms{biorth} \\
$C$ & Sutherland constant & \ms{ccouette} \\
$c$ & Complex phase speed $\omega/\alpha$ of the Tollmien--Schlichting wave & \ms{ppoiseuille} \\
$c$ & Specific heat of an incompressible substance & \ms{rb} \\
$c_*$ & $c_{vv}/R$ in the dimensionless relaxation system~\eqref{S-a:relaxnd} & \ms{relax} \\
$\bar c$ & Speed of sound of the base state & \ms{sources} \\
$c_g$ & Group velocity & \ms{mack} \\
$c_j$ & Biorthogonal amplitude of mode $j$ & \ms{biorth} \\
$c_p$, $c_v$ & Specific heats at constant pressure and volume (translational--rotational) & \ms{bregman} \\
$c_{v,s}$, $c_{vv,s}$, $c_{vv}$ & Translational--rotational and vibrational heat capacities of species $s$; mixture vibrational heat capacity & \ms{bregman} \\
$c_{v\infty}$ & Equilibrium heat capacity in the condition of Kogan and Molevich & \ms{relax} \\
$\mathbf{c}$, $c$ & Peculiar velocity $\mathbf{v}-\bar U\hat{\mathbf{x}}$ (or $\mathbf{v}-\bar{\mathbf{u}}$), and its magnitude; components $c_x,c_y,c_z$ & \ms{kinetic} \\
$c_{\max}$ & Extent of the velocity grid & \ms{kRO} \\
$D$ & $d/dy$ & \ms{ppoiseuille} \\
$D(\tau)$, $P(\tau)$ & Instantaneous dissipation and production of the Stokes-layer mode & \ms{stokes} \\
$d$ & Depth of the Rayleigh--B\'enard layer & \ms{rb} \\
$E$ & Specific total energy (in $\mathbf{w}$) & \ms{bregman} \\
$E$ & Kinetic disturbance energy $\frac12\int\!\int|\hat f|^2M^{-1}d\mathbf{c}\,dy$ & \ms{kRO} \\
$E_M$, $E_{\bar f}$ & Disturbance energies in the weights $1/M$ and $1/\bar f$ & \ms{kRO} \\
$E_a$, $E_s$ & Acoustic and entropic energy of the Rijke-tube mode & \ms{rijke} \\
$E$ & Energy of the Mathieu oscillator; of the Stokes-layer mode; exergy-norm energy of an expanded disturbance~\eqref{eq:Einterf} & \ms{floquet}, \ms{stokes}, \ms{biorth} \\
$e$, $e_v$, $e_x$ & Specific internal, vibrational and exergy (available) energy & \ms{bregman}, \ms{contentropy} \\
$\mathbf{F}$ & Body force per unit mass in the Boltzmann equation & \ms{kinregime} \\
$\mathbf{F}_j$ & Inviscid flux in direction $j$ & \ms{bregman} \\
$F_x$ & Streamwise energy flux, $\frac12\tilde{\mathbf{z}}\cdot\mathbf{B}_x\tilde{\mathbf{z}}-\tilde{\mathbf{z}}\cdot\mathbf{G}_{x,1}$ & \ms{budget} \\
$F$ & Reduced frequency $\omega/R$; $10^6\omega/\Rey$ in Section~\ref{sec:bertolotti} & \ms{mack}, \ms{bertolotti} \\
$f$, $\tilde f$, $\hat f$ & Distribution function, its disturbance and amplitude function & \ms{kinregime} \\
$\bar f$ & Base distribution function & \ms{kinetic}, \ms{relent} \\
$\mathbf{G}_j$, $\mathbf{G}_{n,1}$ & Diffusive flux; linear part of its normal component & \ms{bregman} \\
$\mathbf{G}$, $\mathbf{g}$ & Parts of $\nabla\hat{\mathbf{u}}$ carried by the entropy variables and by the base gradients, \eqref{eq:compterms} & \ms{ccouette} \\
$\mathbf{h}$ & Part of $\nabla\hat T$ carried by the energy entropy variable, $\bar T^2\nabla\hat z_e$ & \ms{ccouette} \\
$G_{\max}$ & Largest transient energy gain, $\max_t\max E(t)/E(0)$ & \ms{kRO} \\
$g$ & Acceleration of gravity & \ms{rb} \\
$g(T)$ & Temperature factor of the relaxation time, $\tau=g(T)/p$ & \ms{relax} \\
$\bar g$ & Chapman--Enskog correction, $\bar f=M+\bar U'\bar g$ & \ms{kRO} \\
$H$ & Boltzmann $H$-function $\int f\ln f\,d^3\mathbf{v}$ & \ms{kinregime} \\
$h$ & Channel half-height; characteristic length $L$ in $\Kn$ for channel flows & \ms{pcouette}, \ms{budget} \\
$I$ & Identity operator & \ms{kRO} \\
$\mathbf{J}$ & Jacobian $\partial\mathbf{w}/\partial\mathbf{Q}$ of the conserved variables with respect to the variables of the solver, at the base state & \ms{step2} \\
$\mathbf{J}$ & Bilinear concomitant of the Lagrange identity & \ms{biorth} \\
$\mathbf{J}_i$, $\mathbf{X}_i$ & Thermodynamic fluxes and forces & \ms{linreg} \\
$\mathbf{J}_H$ & Flux of the $H$-function, $\int\mathbf{v}f\ln f\,d^3\mathbf{v}$ & \ms{kinregime} \\
$\mathbf{J}_{e_x}$, $\mathbf{J}_H$ & Fluxes of exergy and of $H$ & \ms{contentropy}, \ms{kinregime} \\
$\mathbf{K}_{jk}$ & Diffusion matrix in entropy variables, $\mathbf{G}_j=\mathbf{K}_{jk}\partial_k\mathbf{z}$; $\bar{\mathbf{K}}_{jk}$ and $\mathbf{K}_{jk,1}$ its base value and linear disturbance & \ms{bregman} \\
$K$ & Dimensionless wavenumber $ka_f\bar\tau$ & \ms{relax} \\
$K_r$ & Equilibrium constant of reaction $r$ & \ms{step4} \\
$k$ & Horizontal wavenumber of Rayleigh--B\'enard convection; $k_c$ critical & \ms{rb} \\
$k_B$ & Boltzmann constant & \ms{kinregime} \\
$L$ & Characteristic length in $\Kn=\lambda/L$, chosen per application & \ms{kinregime} \\
$L$ & Operator $\partial_y^2-\alpha^2$ & \ms{stokes} \\
$L_{ij}$, $L_{kl}$ & Onsager coefficients; of the source processes & \ms{linreg}, \ms{step4} \\
$\ell$ & Blasius length $(\nu_ex/U_e)^{1/2}$ & \ms{mack} \\
$M$ & Local Maxwellian & \ms{kinetic} \\
$m$ & Molecular mass, $R=k_B/m$ & \ms{split} \\
$N$ & Number of species & \ms{bregman} \\
$N$ & $N$-factor, $\int_{x_0}^x-\alpha_i\,dx$ & \ms{budget} \\
$N$ & Number of collocation points & \ms{biorth} \\
$n$ & Number density & \ms{open} \\
$n_\rho$, $n_T$ & Logarithmic derivatives of $\Gamma$ with respect to $\rho$ and $T$ & \ms{relax} \\
$\mathbf{n}$ & Outward unit normal & \ms{biorth} \\
$p$, $\bar p$, $p_\mathrm{r}$ & Pressure; base and reference values & \ms{bregman} \\
$\mathbf{p}(t)$ & Periodic factor of a Floquet mode & \ms{floquet} \\
$\mathbf{q}$ & Heat flux & \ms{contentropy} \\
$\dot q$ & Heat release rate per unit volume, imposed or modeled & \ms{sources} \\
$q_s$, $\hat q_s$ & Heat-release source at the wire in Juniper\'s scales; its amplitude & \ms{rijke} \\
$\mathbf{Q}$, $\bar{\mathbf{Q}}$, $\tilde{\mathbf{Q}}$, $\hat{\mathbf{Q}}$ & State vector, in the variables of the stability solver; base state; disturbance; amplitude function, the eigenvector of the discretized problem & \ms{split}, \ms{step2} \\
$Q$ & Translational--vibrational energy exchange rate & \ms{sources} \\
$Q$ & Volume flow rate & \ms{intro} \\
$\bar{\mathbf{r}}$ & Residual of the base state in the full equations on the stability grid & \ms{step1} \\
$R$, $R_s$ & Specific gas constant; of species $s$ & \ms{bregman} \\
$r$ & Reaction index & \ms{sources} \\
$\mathbf{S}$, $\mathbf{S}_1$ & Source vector (chemistry, energy exchange); its linear part & \ms{bregman} \\
$s$ & Specific entropy & \ms{intro} \\
$s$ & Species index & \ms{bregman} \\
$s$ & Growth exponent $-i\omega\bar\tau$ & \ms{relax} \\
$T$, $T_v$ & Translational--rotational and vibrational temperature & \ms{bregman} \\
$\bar T$, $\bar T_v$ & Base-state temperatures & \ms{contentropy} \\
$T_\mathrm{r}$ & Reference (environment) temperature & \ms{contentropy} \\
$T_w$, $T_\mathrm{st}$, $T_\mathrm{bot}$ & Wall, stagnation and lower-plate temperatures & \ms{ccouette}, \ms{mack}, \ms{rb} \\
$T_\mathrm{st}$ & Stagnation temperature & \ms{mack} \\
$T_\mathrm{p}$ & Period of a time-periodic base state & \ms{floquet} \\
$t$ & Time & \ms{kinregime} \\
$\bar{\mathbf{u}}$, $\bar U$ & Base velocity; streamwise component of a parallel base flow & \ms{chu}, \ms{bregman}, \ms{biorth} \\
$U_0$ & Velocity amplitude of the oscillating plate & \ms{stokes} \\
$U_w$, $U_c$, $U_e$, $U_\infty$ & Wall, centerline, edge and moving-wall velocities & \ms{pcouette}, \ms{ppoiseuille}, \ms{mack}, \ms{ccouette} \\
$\mathbf{u}$; $u$, $v$, $w$ & Velocity; its components & \ms{contentropy} \\
$V$, $\partial V$, $dS$ & Control volume, its boundary, surface element & \ms{bregman} \\
$\mathbf{v}$ & Molecular velocity & \ms{kinregime} \\
$\mathbf{w}$ & Conserved variables $(\rho_1,\dots,\rho_N,\rho\mathbf{u},\rho E,\rho e_v)$ & \ms{intro} \\
$w_v$ & Quadrature weights in velocity space & \ms{kimpl} \\
$\mathbf{x}$; $x$, $y$, $z$ & Position; streamwise, wall-normal, spanwise coordinates & \ms{kinregime} \\
$\mathbf{W}$ & Weight matrix of $\mathcal{B}_2$ in the variables of the solver, $\mathbf{J}^{\mathsf T}\eta''(\bar{\mathbf{w}})\mathbf{J}$ & \ms{step2} \\
$W_s$ & Molar mass of species $s$ & \ms{sources} \\
$x_f$ & Position of the hot wire & \ms{rijke} \\
$y_\infty$ & Height at which the domain is truncated for continuous-spectrum modes & \ms{bregman} \\
$\mathbf{z}$ & Entropy variables $\partial\eta/\partial\mathbf{w}$ & \ms{bregman} \\
$\hat{\mathbf{z}}_u$, $\hat z_e$ & Momentum and energy entropy variables of a normal mode & \ms{ccouette} \\
$\hat u_j$, $\hat p_j$ & Galerkin amplitudes of velocity and pressure in the Rijke tube & \ms{rijke} \\
$\hat\rho$, $\hat u$, $\hat T$, $\hat T_v$, $\hat q$ & Amplitudes of $\tilde\rho/\bar\rho$, $\tilde u/a_f$, $\tilde T/\bar T$, $\tilde T_v/\bar T$ and of the energy exchange in~\eqref{S-a:relaxnd} & \ms{relax} \\[4pt]
$X_k$, $J_k$ & Thermodynamic force and rate of a source process, $\sigma_\mathrm{S}=\sum_kX_kJ_k$ & \ms{step4} \\
\nomhead{Greek}
$\alpha$ & Streamwise wavenumber, complex in the spatial problem; $k_1$ in general coordinates & \ms{split} \\
$\alpha$ & Thermal expansion coefficient & \ms{rb} \\
$\beta$ & Spanwise wavenumber; $k_3$ in general coordinates & \ms{split} \\
$\beta$ & Base temperature gradient $\Delta T/d$ & \ms{rb} \\
$\beta_h$ & Heat-release parameter of the Rijke tube & \ms{rijke} \\
$\Gamma$, $\bar\Gamma$ & Landau--Teller rate coefficient $\rho c_{vv}/\tau$ and its base value & \ms{relax} \\
$\gamma$, $\gamma_f$ & Ratio of specific heats; frozen value $1+R/c_v$ & \ms{sources}, \ms{relax} \\
$\gamma$, $\varepsilon$ & Damping and parametric amplitude of the Mathieu oscillator & \ms{floquet} \\
$\Delta T$ & Temperature difference across the layer & \ms{rb} \\
$\delta$, $\delta^2$ & First and second variation & \ms{sources}, \ms{gp} \\
$\delta$ & Stokes-layer thickness $(2\nu/\Omega)^{1/2}$ & \ms{stokes} \\
$\delta$ & Coupling parameter of the hypocoercive functional & \ms{kRO} \\
$\delta$ & Departure of $s$ from $iK$ above threshold & \ms{relax} \\
$\delta_{jk}$ & Kronecker delta & \ms{biorth} \\
$\delta_{99}$ & Boundary-layer thickness & \ms{mack} \\
$\varepsilon$ & Shear rate in units of the collision frequency, $\bar U'/\nu_\mu$ & \ms{kRO} \\
$\eta$ & Mathematical entropy $-\rho s$ & \ms{intro} \\
$\eta_\mathrm{k}$ & Kinetic mathematical entropy $k_B\int(f\ln f-f)\,d^3\mathbf{v}$ & \ms{kinetic} \\
$\tilde\theta$, $\theta_*$ & Temperature disturbance; rescaled & \ms{rb} \\
$\zeta_j$ & Damping of Galerkin mode $j$ of the Rijke tube & \ms{rijke} \\
$\theta$, $\theta_c$ & $\bar T_v/\bar T$; its critical value & \ms{relax} \\
$\kappa$ & Thermal conductivity & \ms{contentropy} \\
$\chi$ & $c_p\nu\kappa/[\bar T(g\alpha)^2d^4]$, Rayleigh--B\'enard bound in the exergy weight & \ms{rb} \\
$\kappa$ & Thermal diffusivity & \ms{rb} \\
$\lambda$ & Mean free path; $\lambda_1$ upstream of the shock & \ms{kinregime} \\
$\Theta$ & Heaviside function & \ms{rijke} \\
$\lambda$ & Weight of the temperature term in $\mathcal{E}_\lambda$ & \ms{rb} \\
$\Lambda_\mathrm{p}$ & Spatial period of a space-periodic base state & \ms{floquet} \\
$\mu$ & Dynamic viscosity; Floquet multiplier $e^{\sigma T_\mathrm{p}}$ & \ms{contentropy}; \ms{floquet} \\
$\mu_s$ & Chemical potential of species $s$ per unit mass & \ms{bregman} \\
$\nu$, $\nu_e$ & Kinematic viscosity; at the boundary-layer edge & \ms{rb}, \ms{mack} \\
$\nu_{sr}$ & Stoichiometric coefficient of species $s$ in reaction $r$ & \ms{sources} \\
$\nu_\mu$ & Collision frequency & \ms{kRO} \\
$\Pi_r$ & Reaction quotient of reaction $r$ & \ms{step4} \\
$\Pi_h$ & Projection on the collision invariants & \ms{kRO} \\
$\rho$, $\rho_s$ & Density; partial density of species $s$ & \ms{contentropy}, \ms{bregman} \\
$\sigma_s$ & Entropy production per unit volume & \ms{contentropy} \\
$\sigma_\mathrm{S}$, $\sigma_\mathrm{ch}$, $\sigma_\mathrm{v}$ & Entropy production of a source; of chemistry; of vibrational relaxation & \ms{sources} \\
$\sigma=\sigma_r+i\sigma_i$ & Floquet exponent of secondary instability & \ms{floquet} \\
$\varsigma_i$ & Quadrature weights in physical space & \ms{step2} \\
$\boldsymbol{\tau}$ & Viscous stress tensor; also in the Grad estimate & \ms{contentropy} \\
$\bar{\boldsymbol{\tau}}$, $\hat{\boldsymbol{\tau}}$ & Base and disturbance stresses in~\eqref{eq:compterms} & \ms{ccouette} \\
$\hat\mu$, $\hat\kappa$ & Disturbances of viscosity and thermal conductivity & \ms{ccouette} \\
$\tau$, $\bar\tau$ & Vibrational relaxation time; base value & \ms{sources} \\
$\tau$ & Dimensionless time of the Stokes layer & \ms{stokes} \\
$\tau_d$ & Time delay of the heat release & \ms{rijke} \\
$\Phi$ & Viscous dissipation function; $\Phi(\mathbf{G})$ in~\eqref{eq:compterms} & \ms{contentropy}, \ms{ccouette} \\
$\phi$, $\hat\phi$ & Relative disturbance, $f=\bar f(1+\phi)$; amplitude function & \ms{relent}, \ms{split} \\
$\psi$ & Test function in velocity space & \ms{split} \\
$\psi_m$ & Collision invariants & \ms{kinetic} \\
$\psi$ & Stream function & \ms{stokes} \\
$\varpi_r$, $\varpi_r^f$, $\varpi_r^b$ & Net, forward and backward molar rates of progress of reaction $r$ & \ms{sources} \\
$\omega$ & Complex frequency, eigenvalue of primary instability ($\mathcal{L}\hat{\mathbf{Q}}=-i\omega\hat{\mathbf{Q}}$); $\omega_i$ temporal growth rate & \ms{split}, \ms{budget} \\
$\omega_N(\mathcal{A})$ & Numerical abscissa of the linearized kinetic operator $\mathcal{A}$ & \ms{kRO} \\
$\Omega$ & Angular frequency of the oscillating plate & \ms{stokes} \\[4pt]
\nomhead{Calligraphic and operators}
$\mathcal{C}$, $\delta\mathcal{C}$ & Collision operator; its linearization & \ms{kinregime}, \ms{kinetic} \\
$\mathcal{B}$, $\mathcal{B}_2$ & Bregman divergence of $\eta$ (relative entropy), eq.~\eqref{eq:bregmanintro}; its quadratic part & \ms{intro}, \ms{bregman} \\
$\mathcal{D}$ & Dissipation in a budget, $\ge0$ and subtracted & \ms{ppoiseuille} \\
$\mathcal{D}_c$, $\mathcal{D}_w$ & Collisional dissipation; energy flux through kinetic walls & \ms{kRO} \\
$\mathcal{D}_a$ & Acoustic damping of the Rijke tube & \ms{rijke} \\
$\mathcal{E}$ & Disturbance kinetic energy; $\int\mathcal{B}_2\,dy$ in Section~\ms{ccouette} & \ms{ro} \\
$\mathcal{E}_\mathrm{Chu}$, $\mathcal{E}_\lambda$ & Chu energy; Rayleigh--B\'enard functional & \ms{chu}, \ms{rb} \\
$\mathcal{H}[f\,|\,\bar f]$, $\mathcal{H}_2$ & Kinetic relative entropy; its quadratic part & \ms{relent} \\
$\mathcal{K}$ & Transport-coefficient production term & \ms{ccouette} \\
$\mathcal{K}$ & Operator in the mixed term of the hypocoercive functional & \ms{kRO} \\
$\mathcal{L}$, $\mathcal{L}^\dagger$ & Linearized operator about the base state; its adjoint & \ms{split} \\
$\mathcal{L}_\mathrm{H}(t)$ & Hermitian part of the time-dependent linearized operator & \ms{floquet} \\
$\mathcal{L}_M$, $\mathcal{L}_{\bar g}$ & Collision operator linearized about $M$; coupling to the non-equilibrium part $\bar g$ & \ms{kRO} \\
$\mathcal{M}$, $\mathcal{M}_\mathrm{inv}$, $\mathcal{M}_\mathrm{visc}$ & Linearized operator in entropy variables; inviscid and viscous parts & \ms{biorth} \\
$\mathcal{N}$ & Nonlinear terms; non-parallel term of the Mack budget & \ms{split}; \ms{mack} \\
$\mathcal{P}$, $\mathcal{P}_U$, $\mathcal{P}_T$ & Production; shear and thermal production & \ms{kinetic}, \ms{ccouette} \\
$\mathcal{P}_V$, $\mathcal{S}$ & Production by the base gradient of $\bar T_v$; relaxation source term of the budget & \ms{bertolotti} \\
$\mathcal{Q}(s)$ & Cubic factor of the relaxation dispersion relation & \ms{relax} \\
$\mathcal{R}$, $\mathcal{R}_1$ & Right-hand side of~\eqref{eq:cons}; its linear part & \ms{bregman} \\
$\mathcal{R}$ & Rayleigh term of the Rijke tube & \ms{rijke} \\
$\mathsf{S}(\mathbf{X})$ & $\mathbf{X}+\mathbf{X}^{\mathsf T}-\frac23(\mathrm{tr}\,\mathbf{X})\mathbf{I}$ & \ms{ccouette} \\
$\mathcal{R}_u$ & Universal gas constant & \ms{sources} \\
$\langle\cdot,\cdot\rangle$, $\langle\cdot\rangle$ & Inner product in the exergy metric; wavelength, period or time average & \ms{split} \\[4pt]
\nomhead{Matrices of the numerical implementation}
$\mathsf{F}$ & Cholesky factor of the discrete metric, $\mathsf{W}=\mathsf{F}^{\mathsf H}\mathsf{F}$ & \ms{step2} \\
$\mathsf{H}_k$ & Hermitian part of $\mathsf{L}_k$ in the metric $\mathsf{W}$ & \ms{step3} \\
$\mathsf{L}$, $\mathsf{L}^\dagger$ & Discretized linearized operator; its adjoint $\mathsf{W}^{-1}\mathsf{L}^{\mathsf H}\mathsf{W}$ & \ms{step3}, \ms{step6} \\
$\mathsf{L}_k$ & Inviscid, dissipative and source blocks of $\mathsf{L}$ & \ms{step3} \\
$\mathsf{R}$ & Linearization of the residual operator & \ms{step1} \\
$\mathsf{W}$ & Discrete metric, the weight matrix $\mathbf{W}$ times the quadrature weights & \ms{step2} \\[4pt]
\nomhead{Dimensionless groups}
$\Kn$ & Knudsen number $\lambda/L$, with $L$ the characteristic length & \ms{kinregime} \\
$\mathrm{Ma}$ & Mach number & \ms{intro} \\
$\Rey$, $\Rey_E$, $\Rey_c$ & Reynolds number, defined in each application ($U_0\delta/2\nu$ for the Stokes layer, $(U_ex/\nu_e)^{1/2}$ for the boundary layer); energy-stability and critical values & \ms{ro}, \ms{pcouette}, \ms{stokes}, \ms{mack} \\
$\Ra$, $\Ra_E$, $\Ra_c$ & Rayleigh number $g\alpha\beta d^4/\nu\kappa$; energy-stability and critical values & \ms{rb} \\
$\mathrm{Pr}$ & Prandtl number & \ms{step3} \\[4pt]
\nomhead{Subscripts, superscripts and accents}
$\bar{\ }$ & Base state; also $\bar g$, part of the base distribution & \ms{bregman} \\
$\tilde{\ }$ & Disturbance & \ms{bregman} \\
$0$ & Reference or amplitude value ($U_0$, $x_0$) & \ms{stokes} \\
$1$, $2$ & Linear and quadratic part; upstream state of the shock & \ms{bregman}, \ms{open} \\
${}'$ & On base quantities of a parallel flow, $d/dy$ & \ms{kinetic} \\
$\hat{\ }$ & Amplitude function & \ms{split} \\
${}^*$, ${}^\dagger$, ${}^{\mathsf T}$, ${}^{\mathsf H}$ & Complex conjugate; adjoint; transpose; conjugate (Hermitian) transpose & \ms{split}, \ms{biorth}, \ms{step2} \\
$i$, $r$ & Imaginary and real part ($\omega_i$, $\alpha_i$) & \ms{split} \\
$c$, $E$ & Critical; energy-stability threshold & \ms{pcouette} \\
$f$, $b$ & Forward, backward (reaction rates); $f$ also frozen ($a_f$, $\gamma_f$) & \ms{sources}, \ms{relax} \\
$s$, $r$ & Species, reaction & \ms{bregman}, \ms{sources} \\
$v$, $\mathrm{ch}$ & Vibrational, chemical & \ms{bregman}, \ms{sources} \\
$\mathrm{r}$ & Reference (environment) state & \ms{contentropy} \\
$w$, $e$, $\infty$ & Wall, boundary-layer edge, free stream & \ms{ccouette}, \ms{mack} \\
\end{longtable}
}